\documentclass[
PhD, 
DIC=off,
12pt,
bibliography=totoc, 
listof = totoc, 
index= totoc, 
onehalfspacing, 
a4paper 
]
{icldt}

\usepackage{graphicx}

\usepackage{comment}
\usepackage{textcomp}
\usepackage{chetnew}

\usepackage{amssymb,amsmath,amsfonts,mathrsfs,braket}
\usepackage[utf8]{inputenc}
\usepackage{graphicx,longtable,afterpage}
\usepackage{cleveref}

\usepackage{epigraph}

\usepackage{cancel}

\usepackage[backend=biber,style=numeric-comp,sorting=none]{biblatex}
\usepackage{floatrow}
\newfloatcommand{capbtabbox}{table}[][\FBwidth]

\def\one{{\,\hbox{1\kern-.8mm l}}}

\newcommand{\CC}{\mathcal{C}}

\allowdisplaybreaks

\def\makeatletter{\catcode`\@=11}
\makeatletter
\def\mathbox#1{\hbox{$\m@th#1$}}%
\def\math@ccstyles#1#2#3#4#5#6#7{{\leavevmode
      \setbox0\mathbox{#6#7}%
      \setbox2\mathbox{#4#5}%
      \dimen@ #3%
      \baselineskip\z@\lineskiplimit#1\lineskip\z@
      \vbox{\ialign{##\crcr
             \hfil \kern #2\box2 \hfil\crcr
             \noalign{\kern\dimen@}%
             \hfil\box0\hfil\crcr}}}}
\def\mathaccstyles{\math@ccstyles\maxdimen}
\def\maththroughstyles{\math@ccstyles{-\maxdimen}}
\def\unity%
 {\maththroughstyles{.45\ht0}\z@\displaystyle {\mathchar"006C}\displaystyle 1}

\def\AA{{\cal A}}
\def\BB{{\cal B}}
\def\CC{{\cal C}}
\def\DD{{\cal D}}
\def\EE{{\cal E}}
\def\FF{{\cal F}}
\def\GG{{\cal G}} 
\def\HH{{\cal H}}

\def\LL{{\cal L}}
\def\MM{{\cal M}}
\def\NN{{\cal N}}
\def\OO{{\cal O}}

\def\TT{{\cal T}}

\def\VV{{\cal V}}
\def\WW{{\cal W}}
\def\XX{{\cal X}}
\def\YY{{\cal Y}}

\def\beq{\begin{equation}}
\def\eeq{\end{equation}}
\newcommand{\bea}{\begin{eqnarray}}
\newcommand{\eea}{\end{eqnarray}}
\def\bal{\begin{align}}
\def\eal{\end{align}}

\usepackage{hyperref}

\hypersetup{colorlinks = true, linkcolor=blue}
            
\begin{document}

\begin{titlepage}

\newcommand{\HRule}{\rule{\linewidth}{0.5mm}} 

\begin{figure}[t]
    \centering
    \includegraphics[width = 8cm]{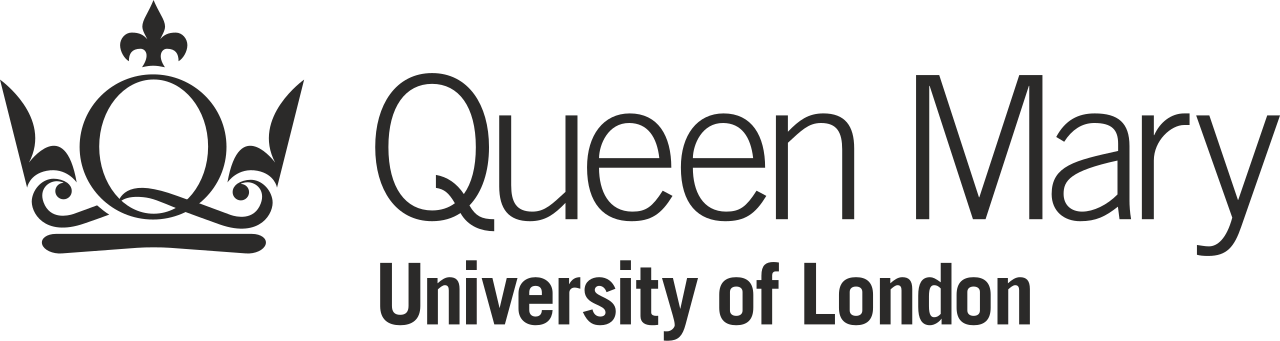}\\[0.5cm] 
\end{figure}

\begin{center} 

\begin{spacing}{2}
\vspace{-1cm}
\textsc{\Large Thesis submitted for the degree of\\Doctor of Philosophy}\\[0.5cm]

\HRule \\[0.4cm]
{ \huge \bfseries Twisting and Reducing the Superconformal Bootstrap}\\ 
\HRule \\[1cm]
\textsc{\LARGE Mitchell Woolley}\\
\vspace{1.5cm}
\Large Supervisor\\
\vspace{-0.5cm}
\textsc{\Large Dr. Constantinos Papageorgakis}\\
\vspace{1.5cm}
\Large June 25th, 2026\\
{\large \singlespacing Centre for Theoretical Physics\\
 School of Physical and Chemical Sciences\\\vspace{-0.9cm}
Queen Mary University of London}
\end{spacing}
\end{center}
\end{titlepage}
\begin{onehalfspace}
\chapter*{Declaration}

\begin{spacing}{1.15}
\noindent
I, Mitchell Woolley, confirm that the research included within this thesis is my own work or that where it has been carried out in collaboration with, or supported by others, that this is duly acknowledged below and my contribution indicated. Previously published material is also acknowledged below.
\newline
\newline
I attest that I have exercised reasonable care to ensure that the work is original, and does not to the best of my knowledge break any UK law, infringe any third party's copyright or other Intellectual Property Right, or contain any confidential material.
\newline
\newline
I accept that the College has the right to use plagiarism detection software to check the electronic version of the thesis.
\newline
\newline
I confirm that this thesis has not been previously submitted for the award of a degree by this or any other university. The copyright of this thesis rests with the author and no quotation from it or information derived from it may be published without the prior written consent of the author.
\newline
\newline
\noindent Signature: Mitchell Woolley
\newline
Date: 25/06/2026
\newline
\end{spacing}
\noindent
Details of collaboration and publications:
\newline
This thesis is comprised of the following independent research papers:
\begin{itemize}
    \item M. Woolley. “Reduced superblocks at next-to-next-to-extremality for all half-maximally supersymmetric CFTs”.
arXiv: \href{https://arxiv.org/abs/2604.08673}{\texttt{2604.08673 [hep-th]}}.
    \item M. Woolley. “Reduced superblocks at next-to-next-to-extremality for all maximally supersymmetric CFTs”.
arXiv: \href{https://arxiv.org/abs/2601.15407}{\texttt{2601.15407 [hep-th]}}.
    \item M. Woolley. “The $\mathcal{W}$-algebra bootstrap of 6d $\mathcal{N} = (2, 0)$ theories". In: SciPost Phys. 19, 074 (2025).
arXiv: \href{https://arxiv.org/abs/2506.08094}{\texttt{2506.08094 [hep-th]}}.
\end{itemize}
In addition, Appendix \ref{chapter:orthonormalbasis} is based on unpublished material. All other sources used in this thesis are cited in the bibliography.

\end{onehalfspace}
\chapter*{Abstract}
\label{ch:abstract}
\addcontentsline{toc}{chapter}{Abstract}
\section*{}
\singlespacing

In this PhD thesis, we explore two consequences of extended supersymmetry on four-point correlation functions in conformal field theories in dimensions $d=3,4,5,6$. Specifically, we demonstrate how solutions to the superconformal Ward identities can be ``twisted" to obtain exactly solvable correlators and ``reduced" such that all dynamical information is captured in ``reduced correlator" functions with a substantially simpler block decomposition. For the latter, we consider mixed correlators of 1/2-BPS operators in SCFTs with eight real Poincaré supercharges, namely the 3d $\mathcal{N}=4$, 4d $\mathcal{N}=2$, 5d $\mathcal{N}=1$, and 6d $\mathcal{N}=(1,0)$ theories and in SCFTs with sixteen real Poincaré supercharges, i.e. the 3d $\mathcal{N}=8$, 4d $\mathcal{N}=4$, and 6d $\mathcal{N}=(2,0)$ theories. Using the basis of solutions to the superconformal Ward identity introduced in \cite{Dolan:2004mu}, we demonstrate that the dynamical data in mixed correlators of extremality $\mathcal{E}=2$ is encoded in simpler functions that admit a block expansion. In addressing the former consequence, we focus our attention to the 6d (2,0) SCFTs of type $\mathfrak{g}$ which were conjectured in \cite{Beem:2014kka} to contain protected subsectors captured by $\WW_\mathfrak{g}$ algebras. We detail how a certain twist reduces systems of correlators in 6d to those in a 2d meromorphic CFT. We identify the 6d (2,0) $\WW$-algebras of type $\mathfrak{g} = \{A_{N-1},D_N\}$ as truncations of $\WW_{1+\infty}$ and solve OPE associativity conditions for their structure constants. With this, we extract closed-form expressions for 6d OPE coefficients from a system of 16 correlators.  We describe the implications of our CFT data on conformal Regge trajectories of the (2,0) theories and finally, demonstrate the consistency of our results with protected higher-derivative corrections to graviton scattering in M-theory on $AdS_7\times S^4/\mathbb{Z}_\mathfrak{o}$.

\chapter*{Acknowledgements}
\label{ch:acknowledgements}
\addcontentsline{toc}{chapter}{Acknowledgements}
\begin{spacing}{1.5}
It is hard to exaggerate the sense of gratitude I feel toward my advisor, Costis Papageorgakis, for his guidance and support over my PhD. He empowered me to pursue my own path in research and counseled me each time this lead me into trouble. He provided countless pieces of advice not only on physics, but on my career, sociological aspects of academia, and life. Costis's presence was pivotal in the completion of this thesis and my decision to pursue a postdoc. He is the mentor and leader I aspire to one day be.

I am also deeply indebted to the members of my collaborations, namely Vasilis Niarchos, Alex Stratoudakis\footnote{Beyond physics, I thank Alex for helping me experience Crete the right way.}, and Alex Stapleton; Francesco Aprile and Hector Puerta-Ramisa; and Nikolay Bobev and Hynek Paul, all of whose input and discussions have been formative of my PhD. I am also grateful to Congkao Wen for various discussions about SCFTs in 4d and 6d.

My time at Queen Mary would have not been the same without the warm environment I found in the CTP. I want to thank Chris, Gab, Andi, David Vegh, Congkao, Sanjaye, Ricardo, Gustav, Matt, and Lara for fostering this atmosphere. I also want to acknowledge Tarek, Pau, Katy, Rodolfo, and the members of the GaNG for embracing me into their group. I especially want to thank Tarek for countless discussions and advice about everything. I also benefited greatly from conversations and friendship with Anindya, Morteza, Jo\~ao, Paolo, Alan, Martín, and Priyadarshi. I finally want to thank Rob Miles for administrative support and Eliza Hunt for several outreach opportunities.

I have had the privilege to visit institutions in 10 countries over my PhD and I would especially like to acknowledge the gracious hospitality of Professors Spenta Wadia at ICTS-TIFR Bangalore, Abhijit Gadde at TIFR Mumbai, Balt van Rees at École Polytechnique, Nikolay Bobev at KU Leuven, Madalena Lemos and Daniele Dorigoni at Durham University, and Leonardo Rastelli at Stony Brook University.

I separately wish to thank Shai Chester, Neil Lambert, and Elli Pomoni for several discussions and encouragement over the last years. I also want to thank António Antunes for coordinating an invitation that lead to a fruitful visit to Paris.

Having started as a Philosophy, Politics, and Economics undergrad at the University of Exeter, there were several scientists who helped me transition into theoretical physics over a short span of three years. I am particularly grateful to Geoff Nash, Simon Horsley, Peter Uwer, Amihay Hanany, Jorge Santos, and Dominik Neuenfeld for taking a chance on me.

I am indebted to Mahesh for being my close friend and ally on all matters physics and Silvester House. Among many other things, I would like to thank Gus for his parties and kaleidoscopic attire, Alex for sharing my Steely Dangeneracy, and George for his efforts to bring the CTP PhD students together for activities. I want to thank Pablo for his unfaltering cheer and for putting up with Silvester House. I also want to thank James and Okasha for fun pub nights and interesting physics discussions.

I am deeply grateful to Sam and George for their friendship and resemblance to an older brother and uncle, respectively. I particularly appreciate their prompt graduation at the end of my 1st year, so as to let me begin doing work for my PhD. I am also grateful to Graham and Josh for their friendship and advice in the office, the gym, and the pub. I wish to acknowledge Adrian and Rashid as sage late-night office companions in my 1st year. I'd finally like to thank Chinmaya for various SCFT and non-SCFT advice, as well as Tancredi for his humor and Italian house parties.

I am also very grateful to the Math PhD students for accepting me during my defection to the SMS in my 3rd year, as well as to the Astronomy Unit PhDs, whose office I shared in my 4th year.

Finally, I want to dedicate this thesis to my friend Gab, as well to Mom, Dad, Cooper, Sienna, and Lucy, without whom I wouldn't have been able to do any of this.
\end{spacing}

\newpage
\vspace*{4cm}
\setlength\epigraphwidth{.5\textwidth}
\epigraph{\textit{``For whom is the funhouse fun? Perhaps for lovers. \\For Ambrose it is a place of} fear and confusion."}{Lost in the Funhouse\\\textsc{John Barth}}
\vspace*{3cm}
\setlength\epigraphwidth{.4\textwidth}
\epigraph{\textit{
``Thrown like a star in my vast sleep\\
I opened my eyes to take a peek\\
To find that I was by the sea\\
Gazing with tranquility\\
\vspace*{0.5cm}
'Twas then when the Hurdy Gurdy man\\
Came singing songs of love\\
Then when the Hurdy Gurdy man\\
Came singing songs of love..."}}{Hurdy Gurdy Man\\\textsc{Donovan}}

\tableofcontents

\doublespacing

\chapter{Introduction}
\label{chapter:intro}

The conformal bootstrap program in dimensions $d>2$ initiated in \cite{Rattazzi:2010yc} generated a surge of constraints on the non-perturbative dynamics of conformal field theories (CFTs). In its original formulation, this method imposed crossing symmetry on four-point correlation functions of conformal primaries to constrain scaling dimensions $\Delta_i$ and three-point coefficients $\lambda_{ijk}$ of the operators $\OO_i$ in these theories. A broader aim of this program is to rigorously carve out the space of consistent CFTs, thereby gaining structural insight into the landscape of quantum field theories. Furthermore, the AdS/CFT correspondence \cite{Maldacena:1997re} and its flat-space limit \cite{Penedones:2010ue} links the conformal bootstrap to the endeavor of bootstrapping string theory and M-theory, thereby charting the space of quantum gravity theories\footnote{We refer the reader to \cite{Gopakumar:2022kof} for a review of this program.}. Superconformal field theories (SCFTs) provide valuable stepping stones for such pursuits, in that supersymmetry gives rise to protected subsectors whose CFT data $\{\Delta_i,\lambda_{ijk}\}$ can be determined exactly, either using the superconformal bootstrap directly or through other analytical methods like localization or integrability. From a field theory perspective, SCFTs can also provide organizing principles for the space of CFTs, in that several families of SCFTs are putatively classified by their top-down realizations in string theory and M-theory. Such constructions also predict interacting SCFTs in $d=5,6$ whose existence, let alone their degrees of freedom, would have been difficult to deduce without this perspective.

The most distinguished SCFTs are the interacting theories with the maximal amount supersymmetry, i.e. sixteen real Poincaré supercharges. In $d>2$, these are\footnote{We note that the `` * " that distinguishes the superconformal algebras $\mathfrak{osp}(8^*|4)$ and $\mathfrak{osp}(8|4)$ appearing in the 6d $\NN=(2,0)$ and 3d $\NN=8$ theories, respectively, refers to two distinct real forms of the same complex Lie superalgebra. In particular, their bosonic subalgebras are differ with $\mathfrak{osp}(8^*|4)\subset\mathfrak{so}(6,2)\oplus\mathfrak{so}(5)_R$ while $\mathfrak{osp}(8|4)\subset\mathfrak{so}(3,2)\oplus\mathfrak{so}(8)_R$.}
\begin{itemize}
    \item the 6d $\NN=(2,0)$ theories with superconformal algebra $\mathfrak{osp}(8^*|4)$
     \item the 4d $\NN=4$ theories with superconformal algebra $\mathfrak{psu}(2,2|4)$
    \item the 3d $\NN=8$ theories with superconformal algebra $\mathfrak{osp}(8|4)$
\end{itemize}
These theories are not only of interest as quantum field theories - they are also holographically dual to quantum gravity on maximally superconformal backgrounds, namely M-theory on $AdS_4\times S^7$, type IIB string theory on $AdS_5\times S^5$, and M-theory on $AdS_7\times S^4$\footnote{We note that these backgrounds can be modified to include a supersymmetry-preserving $\mathbb{Z}_2$ action. The SCFTs dual to these configurations have modified spectra, as described in \cite{Witten:1998xy,Aharony:1998rm}.}.

While maximally supersymmetric CFTs provide a natural starting point in the superconformal bootstrap, the possibilities become far richer when considering theories with half of the maximal amount of supersymmetry, i.e. containing eight real Poincaré supercharges. In $d>2$, these are the\footnote{We note that in 5d, eight real Poincaré supercharges is in fact the maximum amount of supersymmetry to remain compatible with conformal symmetry.}
\begin{itemize}
    \item 6d $\NN=(1,0)$ SCFTs with superconformal algebra $\mathfrak{osp}(8^*|2)\supset\mathfrak{so}(6,2)\times\mathfrak{su}(2)_R$
    \item 5d $\NN=1$ SCFTs with superconformal algebra $\mathfrak{f}(4)\supset\mathfrak{so}(5,2)\times\mathfrak{su}(2)_R$
    \item 4d $\NN=2$ SCFTs with superconformal algebra $\mathfrak{su}(2,2|2)\supset\mathfrak{so}(4,2)\times\mathfrak{su}(2)_R\times\mathfrak{u}(1)_r$
    \item 3d $\NN=4$ SCFTs with superconformal algebra $\mathfrak{osp}(4|4)\supset\mathfrak{so}(3,2)\times\mathfrak{su}(2)_L\times\mathfrak{su}(2)_R$
\end{itemize}
In each of these SCFTs, the maximal bosonic subalgebra of the superconformal algebra contains an $\mathfrak{su}(2)_R$ R-symmetry factor which allows for a uniform treatment in Chapter \ref{chapter:halfmax}. Reduced supersymmetry opens the door to physically interesting features like the presence of global symmetries. In holographic examples, this paves the way to studying gluon scattering in gauge theories in AdS quantum gravity using the numerical and analytic bootstrap\footnote{See e.g. \cite{Chang:2017xmr,Chang:2017cdx,Beem:2014zpa,Chang:2019dzt} and \cite{Alday:2021odx,Chester:2023qwo,Behan:2024vwg,Chester:2025wti,Chester:2025jxg} for numerical and analytical bootstrap results in these directions, respectively.}.

The conditions imposed by supersymmetry on the superconformal bootstrap can be organized in terms of the generators of the superconformal algebra. While the bosonic generators produce kinematical constraints and R-symmetry selection rules, the fermionic generators constrain four-point correlators via superconformal Ward identities. In our context, these will take the form of partial differential equations obeyed by four-point correlators that constrain their spacetime and R-symmetry cross-ratio dependence. This thesis will build upon the foundational work in \cite{Dolan:2004mu,Beem:2013sza,Beem:2014kka} to explore two crucial implications of these Ward identities. In particular, solutions to the superconformal Ward identities split into 
\begin{enumerate}
    \item two-variable ``reduced correlator" solutions which often\footnote{As we will see, a reduced block decomposition is always available when $d=4$. Prior to the work in this thesis, reduced blocks were only known in one class of examples in $d=6$. The outcome of this thesis will be to derive their existence in next-to-next-to-extremal correlators for any $d=3,4,5,6$.} admit an expansion in ``reduced blocks" wherein the contributions of full superconformal multiplets are packaged into simple functions 
    \item single-variable solutions which, in certain cases, will turn out to encode protected subsectors captured by holomorphic or topological theories of lower dimension
\end{enumerate}
A thorough treatment of both solutions is essential for extracting the full set of kinematical and dynamical constraints from supersymmetry in the conformal bootstrap.

\section{Reduced blocks}
We start by considering the first implication of the superconformal Ward identities, namely reduced correlators and their block decomposition. A basic technical ingredient in any conformal bootstrap study is the decomposition of four-point correlators into conformal blocks, encoding the exchange of a conformal primary and all of its conformal descendants. For correlators involving 1/2-BPS operators, supersymmetry refines this structure by relating conformal primaries and packaging them into superconformal multiplets wherein all CFT data is related to that of the superconformal primary operator. The superconformal Ward identities allow one to decompose four-point functions in a superconformal block (superblock) decomposition which packages together the superconformal primary and its conformal descendants, together with superconformal descendant primaries and their conformal descendant operators.  

An implementation of this structure involves determining 1) the spectrum of conformal families in a given superconformal multiplet and 2) the proportionality constants that relate the three-point coefficients $\lambda_{ijk}$ of superconformal descendants to that of the superconformal primary. The former can be accomplished using the Racah-Speiser algorithm described e.g. in \cite{Cordova:2016emh,Buican:2016hpb} and implemented in Appendix B of \cite{Hayling:2020mbp}. This spectrum can be used to construct a superblock ansatz and the aforementioned proportionality constants can be determined by imposing the superconformal Ward identities order-by-order in a small conformal cross-ratio expansion, following the approach introduced in \cite{Chester:2014fya}\footnote{We refer the reader to \cite{Dolan:2001tt,Nirschl:2004pa,Bobev:2015jxa,Bobev:2017jhk,Chang:2017xmr,Baume:2019aid,Buric:2019rms,Aprile:2021pwd}
for a variety of other approaches to computing superconformal blocks in various dimensions and amounts of supersymmetry. We emphasize that these papers derived full superconformal blocks and that to our knowledge, our construction of reduced blocks in $d=3,5$ and for mixed correlators in 6d 
have not appeared elsewhere in the literature.}. This strategy is necessarily case-by-case and one of the aims of this thesis will be to provide an alternative derivation of the spectra of superconformal descendants and their corresponding proportionality constants for a general class of kinematic configurations, using only the superconformal Ward identities and a convenient basis of solutions.

In the seminal work \cite{Dolan:2004mu}, the authors expressed solutions to the superconformal Ward identities in terms of a differential operator $\Delta_{\varepsilon}$ acting on a set of two-variable functions $\TT^{\{k_i\}}_{I,J}$ $\left(b_n^{\{k_i\}}\right)$ and and $h^{\{k_i\}}_{I}$ $\left(f^{\{k_i\}}\right)$ that we will call reduced correlators in the context of (half-)maximally supersymmetric CFTs. These simpler functions encode all of the non-trivial dynamics of the full four-point function and provide an economical implementation of the superconformal bootstrap. In 4d, the operator $\Delta_{1}$ is a multiplicative factor and it has long been known how to work directly with the reduced correlators in a reduced block expansion. In 6d, $\Delta_{2}$ is a second order partial differential operator with a non-trivial kernel, which obfuscates the reduced correlator function formalism. The situation in odd dimensions is even worse, in that $\Delta_{\varepsilon}$ becomes a non-local operator defined only in terms of its action on the functional space spanned by the so-called Jack polynomials introduced in \cite{Jack:1970}. The result of Chapters \ref{chapter:RBMS} and \ref{chapter:halfmax} will be to overcome these obstacles and extract block decompositions of the reduced correlators appearing in a class of next-to-next-to-extremal four-point functions $\langle\OO_{k_1}\OO_{k_2}\OO_{k_3}\OO_{k_1+k_2+k_3-4}\rangle$ in each number of dimensions $d=2(\varepsilon+1)=3,4,5,6$\footnote{Note that there are additional subtleties in the 4d $\NN\geq2$ scenario stemming from the chiral algebra sub-sector discovered in \cite{Beem:2013sza}. For brevity, we refer the reader to \cite{Beem:2014zpa} and instead focus on aspects of superconformal blocks that hold in all $d=2(\varepsilon+1)=3,4,5,6$.}.

\section{Chiral algebras in the 6d $\NN=(2,0)$ theories}

We will address the second implication of the superconformal Ward identities in the context of the 6d $\NN=(2,0)$ SCFTs. We will use their protected operator subalgebras discovered in \cite{Beem:2014kka} to derive and interpret an infinite amount of CFT data that can be inserted into the full 6d bootstrap and show their compatability with holographic duality to M-theory. 

The 6d $\NN=(2,0)$ theories hold a distinguished place in the space of QFTs, both as non-Lagrangian, strongly-interacting SCFTs of maximal dimension and as a window into quantum aspects of M-theory. The existence of 6d (2,0) theories was deduced in \cite{Witten:1995zh} from a decoupling limit of type IIB string theory on ADE orbifold singularities, which implied their classification by a simply-laced Lie algebra $\mathfrak{g}=\{A_{N-1},D_N,E_6,E_7,E_8\}$. The $A_{N-1}$ theories were recognized in \cite{Strominger:1995ac} as the infrared limit of the worldvolume theory of $N$ coincident M5 branes which, along with the $D_N$ theories were identified as early examples of the AdS/CFT correspondence with duality to M-theory on $AdS_7\times S^{4}/\mathbb{Z}_\mathfrak{o}$ for $\mathfrak{o}=1,2$ \cite{Maldacena:1997re,Witten:1998xy,Aharony:1998rm}. Since then, the (2,0) theories have maintained their prominence and mystique by rationalizing a vast web of dualities among supersymmetric QFTs in lower dimensions, while remaining inaccessible directly via traditional field theory techniques.
\par
Lacking a Lagrangian formulation, the 6d (2,0) theories are studied naturally through the lens of the conformal bootstrap. In analogy to the discovery in 4d $\NN=2$ SCFTs in \cite{Beem:2013qxa}, the authors of \cite{Beem:2014kka} demonstrated that the algebra of 6d (2,0) operators admits a closed subalgebra isomorphic to that of a 2d chiral algebra. It was conjectured that the 2d chiral algebra of a 6d (2,0) theory of type $\mathfrak{g}$ is in fact a $\WW_\mathfrak{g}$ algebra with a central charge given by the 6d anomaly polynomial $c_\mathfrak{g}$. This construction implies that for these special protected 6d operators, we inherit an infinite set of CFT data from these solveable, yet non-trivial 2d meromorphic CFTs. 
\par
This discovery jump-started the numerical superconformal bootstrap program for 6d $(2,0)$ theories, as carried out by the authors of \cite{Beem:2015aoa} for four-point functions $\langle S_2S_2S_2S_2\rangle$ of 1/2-BPS superconformal primaries $S_2$ of the 6d stress tensor multiplet\footnote{The correlator $\langle S_2S_2S_2S_2\rangle$ was later revisited in \cite{Alday:2022ldo} using semidefinite programming with higher precision as well as using alternative conceptual and numerical strategies in \cite{Lemos:2021azv,Kantor:2022epi}.}. Without additional input, numerical bootstrap constraints on $\langle S_2S_2S_2S_2\rangle$ apply universally to any 6d (2,0) theory with a stress tensor. Moreover, the protected $\WW$-algebra type CFT data entering in this correlator is restricted to the universal Virasoro sector and could have even been computed without a chiral algebra interpretation. 

This situation changes when we consider more general four-point functions of 1/2-BPS operators $\langle S_{k_1}S_{k_2}S_{k_3}S_{k_4}\rangle$, where the spectrum of operators $S_{k_i}$ will depend on $\mathfrak{g}$ and the infinite set of protected CFT data provided by $\WW_\mathfrak{g}$ are non-trivial functions of 6d central charge $c_\mathfrak{g}$. The latter data could either be compared with numerical bounds or inputted into the bootstrap to obtain sharper bounds on the remaining data.
\par
The aim of Chapter \ref{chapter:Walgebra} is to compute explicit 6d (2,0) CFT data using meromorphic CFT and the vertex operator algebra (VOA) bootstrap. We achieve this by studying the system of eight non-trivial four-point functions of 1/2-BPS operators $\langle S_{k_1}S_{k_2}S_{k_3}S_{k_4}\rangle$ up to and including $\{k_{i}\}=4$. Along the way, we outline the structure of the multi-correlator bootstrap for (2,0) theories and address several technicalities. We also elaborate on the $\WW_\mathfrak{g}$-algebra conjecture for the $\mathfrak{g}=D_N$ family of (2,0) theories and use this to demonstrate the consistency of the conjecture and perturbative M-theory for both families of holographic 6d (2,0) theories.
\chapter{Reduced blocks in maximally supersymmetric CFTs}
\label{chapter:RBMS}

\section{Overview}
\label{introRBMS}

We have organized this Chapter as follows. In Section \ref{setup}, we review the mixed four-point functions of 1/2-BPS operators that are central to this work\footnote{By ``mixed", we mean correlators involving external operators with unequal scaling dimensions.}. After setting conventions and specifying the class of configurations $\langle\OO_{k_1}\OO_{k_2}\OO_{k_3}\OO_{k_1+k_2+k_3-2\EE}\rangle$ with $\EE=1,2$ that we will consider, we will define notation to collectively refer to the R-symmetry representations and supermultiplets appearing in such correlators in the 3d $\NN=8$, 4d $\NN=4$, and 6d $\NN=(2,0)$ SCFTs. With this, we review the superconformal Ward identities and the superconformal block decompositions of their solutions. To explicitly construct such superconformal blocks, we describe another method for satisfying the superconformal Ward identities introduced in \cite{Dolan:2004mu}. In Section \ref{E1}, we warm up to this perspective in the simple example of extremality $\EE=1$ correlators $\langle\OO_{k_1}\OO_{k_2}\OO_{k_3}\OO_{k_1+k_2+k_3-2}\rangle$, which turn out to be encoded by the single-variable reduced correlators $h^{\{k_i\}}_1$.

In a generalization to mixed correlators with $\EE=2$, Section \ref{E2} presents a system of six R-symmetry channel equations relating superblocks to a combination of $\Delta_\varepsilon$ acting on a two-variable reduced correlator $\TT^{\{k_i\}}$ and a number of single-variable functions $h^{\{k_i\}}_i$. We then describe how these operator equations can be solved to obtain explicit superblocks for $\langle\OO_{k_1}\OO_{k_2}\OO_{k_3}\OO_{k_1+k_2+k_3-4}\rangle$. In Section \ref{reducedblocks} we demonstrate how one can invert a particularly simple channel equation to obtain an expansion of $\TT^{\{k_i\}}$ in ``reduced" blocks with shifted external kinematics $(\tilde{\Delta}_{12},\tilde{\Delta}_{34})=\left(\Delta_{12},\Delta_{34}-2(\varepsilon-1)\right)$. Focusing on 6d and 3d, we describe the $\varepsilon$-dependent subtleties of these reduced block decompositions and point out an apparent paradox concerning single-variable reduced correlators in 3d.

Several technicalities are relegated to Appendices, while others appeared in the ancilliary \texttt{Mathematica} notebook that accompanied \cite{Woolley:2026cii}. In Appendix \ref{chapter:superblockconventions}, we set our conformal block and R-symmetry polynomial conventions, while in Appendix \ref{chapter:jackpolys}, we define and list useful properties obeyed by the Jack polynomials that can be used to express and deduce relations between conformal blocks. In Appendices \ref{chapter:hrecurrencerelations} and \ref{chapter:Trecurrencerelations}, we present recursion relations obeyed by conformal blocks $G^{\Delta_{12},\Delta_{34}}_{\Delta,\ell}$ in the presence of the operator $\Delta_\varepsilon$ which we use to solve the system of R-symmetry channel differential equations in \eqref{eq:AT1}-\eqref{eq:AE2h6}. In Appendix \ref{chapter:6dsupermultipletsinE2}, we give an 6d $\NN=(2,0)$ example of the outcome of the Racah-Speiser algorithm for enumerating superconformal descendant primaries in the supermultiplets exchanged in $\langle\OO_{k_1}\OO_{k_2}\OO_{k_3}\OO_{k_1+k_2+k_3-4}\rangle$. Finally, we refer the reader to the ancillary \texttt{Mathematica} notebook in the arXiv submission of \cite{Woolley:2026cii} for an implementation of the functions and recursion relations in Appendices \ref{chapter:hrecurrencerelations} and \ref{chapter:Trecurrencerelations} and R-symmetry channel equations in \eqref{eq:AT1}-\eqref{eq:AE2h6}.

\section{Four-point functions of 1/2-BPS operators}
\label{setup}
In this section, we define the class of four-point functions we will consider, set conventions, and write down the crossing equations obeyed by these mixed correlators. We will also outline structural similarities in the R-symmetry representation theory content of such correlators in the 3d $\NN=8$, 4d $\NN=4$, and 6d $\NN=(2,0)$ SCFTs and define a notation that unifies this. We go on to describe the superconformal Ward identities and two important decompositions of their solutions. The first is a superblock decomposition, which organizes operators into superblocks, wherein in all conformal primary operators have three-point coefficients proportional to that of the superconformal primary, with proportionality constants \textit{a priori} unknown. The second decomposition is that of \cite{Dolan:2004mu}, which in later sections we will use to solve for the proportionality constants in the superblock decomposition.

\subsection{Kinematics and crossing equations}
\label{maxsusysetup}
We will be concerned with four-point functions of 1/2-BPS superconformal primary operators $\OO_k$. These are rank-$k$ symmetric, traceless representations of the appropriate $\mathfrak{so}(\texttt{d})_R$ R-symmetry group with protected conformal dimension $\Delta=\varepsilon k$\footnote{Beyond this representation theory information, we will not make any specialization to a particular realization of these 1/2-BPS operators. For instance, we do not require these to be the ``single-trace" operators $S_k$ frequently studied as a starting point in the superconformal bootstrap.}. As is standard in the superconformal bootstrap, we will contract $\OO_{I_1\dots I_k}(x)$ with auxiliary complex $SO(\texttt{d})_R$ polarization vectors $t^I$:
\begin{align}
    \OO_k(x,t)\equiv \OO_{I_1\dots I_k}(x)t^{I_1}\cdots t^{I_k}.
\end{align}
This transfers $\mathfrak{so}(\texttt{d})_R$ representation theoretical information into polynomials of products of $t^{I_i}$, where tracelessness is encoded by the null condition $t^It_I=0$. Superconformal symmetry then allow us to factorize four-point functions of 1/2-BPS operators into a kinematic factor and a dynamical function $\mathcal{G}^{k_1k_2k_3k_4}$. Following \cite{Agmon:2019imm, Bissi:2020jve}, we extract a kinematical factor by writing our four-point function as\footnote{Our kinematic factor does not vary between ``Case I" and ``Case II" kinematics, as defined in e.g. \cite{Alday:2020dtb,Behan:2021pzk}. Instead, we will later compensate for negative powers of $t_{14}$ in ``Case II" by including appropriate powers of $\tau$ in $\mathcal{G}^{k_1k_2k_3k_4}$, following the 4d $\mathcal{N}=4$ analogy in \cite{Nirschl:2004pa}.} 
\begin{align}
    \langle \OO_{k_1}(x_1,t_1)\OO_{k_2}(x_2,t_2)\OO_{k_3}(x_3,t_3)\OO_{k_4}(x_4,t_4) \rangle =&\; \nonumber \\
    \left(\frac{t_{12}}{x^{2\varepsilon}_{12}}\right)^{\frac{k_1+k_2}{2}}
    \left(\frac{t_{34}}{x^{2\varepsilon}_{34}}\right)^{\frac{k_3+k_4}{2}}
    \left(\frac{t_{14}}{t_{24}}\right)^{\frac{k_{12}}{2}}&\;
    \left(\frac{t_{12}t_{34}}{t_{14}t_{24}}\right)^{\frac{k_{34}}{2}}
    \left(\frac{x_{14}^{2\varepsilon}x_{24}^{2\varepsilon}}{x_{12}^{2\varepsilon}x_{34}^{2\varepsilon}}\right)^{\frac{k_{34}}{2}}\mathcal{G}^{k_1k_2k_3k_4}(U,V;\sigma,\tau),
\label{eq:full4pt}
\end{align}
 where we consider operator orderings with $k_1,k_2,k_3\leq k_4$ and we define $x_{ij}=x_i-x_j$, $t_{ij}=t_i\cdot t_j$, and $k_{ij}=k_i-k_j$. The dynamical function $\mathcal{G}^{k_1k_2k_3k_4}$\footnote{To avoid clutter, we suppress the dependence of $\mathcal{G}^{k_1k_2k_3k_4}$ on $\varepsilon$, which will be made clear by the context.} depends on conformal cross-ratios $U$ and $V$ and $\mathfrak{so}(\texttt{d})_R$ cross-ratios $\sigma$ and $\tau$ defined by
 \begin{align}
    U=\frac{x_{12}^2x_{34}^2}{x_{13}^2x_{24}^2},\;\;\;\;V=\frac{x_{14}^2x_{23}^2}{x_{13}^2x_{24}^2},\;\;\;\;\sigma=\frac{t_{13}t_{24}}{t_{12}t_{34}},\;\;\;\;\tau=\frac{t_{14}t_{23}}{t_{12}t_{34}}.
\end{align}
 This organization implies that $\mathcal{G}^{k_1k_2k_3k_4}$ is a polynomial in $\sigma, \tau$ of degree min$\{k_i\}$, modulo a factor $\tau^{\frac{1}{2}\left(k_2+k_3-k_1-k_4\right)}$ that we include for kinematical configurations satisfying $k_1+k_4<k_2+k_3$. Permuting the operators $\OO_{k_i}(x_i,t_i)$ in  full correlator \eqref{eq:full4pt} imposes crossing relations between different channels. Swapping $1\leftrightarrow2$ gives the relation
\begin{align}
\mathcal{G}^{k_1k_2k_3k_4}(U,V;\sigma,\tau)=\mathcal{G}^{k_2k_1k_3k_4}\left(\frac{U}{V},\frac{1}{V};\tau,\sigma\right),
\label{eq:12cross}
\end{align}
while swapping $1\leftrightarrow3$ gives
\begin{align}
\mathcal{G}^{k_1k_2k_3k_4}(U,V;\sigma,\tau)=\left(\frac{U^{\varepsilon}}{V^\varepsilon}\tau\right)^{\frac{k_1+k_2+k_3-k_4}{2}}\mathcal{G}^{k_3k_2k_1k_4}\left(V,U;\frac{\sigma}{\tau},\frac{1}{\tau}\right),
\label{eq:13cross}
\end{align}
and finally, swapping $2\leftrightarrow3$
\begin{align}
\mathcal{G}^{k_1k_2k_3k_4}(U,V;\sigma,\tau)=\left(U^\varepsilon\sigma\right)^{\frac{k_1+k_2+k_3-k_4}{2}}\mathcal{G}^{k_1k_3k_2k_4}\left(\frac{1}{U},\frac{V}{U};\frac{1}{\sigma},\frac{\tau}{\sigma}\right).
\label{eq:23cross}
\end{align}
While the condition derived by swapping $1\leftrightarrow2$ is manifestly satisfied term-by-term in the block expansions appearing below, the remaining crossing relations \eqref{eq:13cross} and \eqref{eq:23cross} imply non-trivial constraints on four-point functions and are the foundation of the conformal bootstrap.


\subsection{Superconformal representation theory and superblock decompositions}
\label{maxsusyreptheory}
The bosonic subalgebra of the superconformal algebra allows us to decompose $\mathcal{G}^{k_1k_2k_3k_4}$ into a basis of exchanged irreducible representations (irreps) of the R-symmetry algebra $\mathfrak{so}(\texttt{d})_R$. For the R-symmetry algebras relevant to $\varepsilon=\frac{1}{2},1,2$ and assuming $k_1\leq k_2$, the allowed irrep exchanges in the OPE $\OO_{k_1}\times \OO_{k_2}$ are given by 
\begin{align}
    \mathfrak{so}(8)_R:\hspace{1cm} [0,0,k_1,0]\otimes[0,0,k_2,0]=&\;\bigoplus_{m=0}^{k_1} \bigoplus_{n=0}^{k_1-m}\left[0,n,k_1+k_2-2(m+n),0\right],
    \label{eq:so8tp}
    \\ 
    \mathfrak{so}(6)_R:\hspace{1cm} [0,k_1,0]\otimes [0,k_2,0]=&\;\bigoplus_{m=0}^{k_1} \bigoplus_{n=0}^{k_1-m}\left[n,k_1+k_2-2(m+n),n\right],
    \label{eq:so6tp}
    \\
    \mathfrak{so}(5)_R:\hspace{1cm} [k_1,0]\otimes [k_2,0]=&\;\bigoplus_{m=0}^{k_1} \bigoplus_{n=0}^{k_1-m} [k_1 + k_2-2(m+n), 2 n].
    \label{eq:so5tp}
\end{align}
It will be convenient to uniformize these selection rules by making the definitions
\begin{align}
    \mathfrak{so}(5)_R: \left[d_1,d_2\right],\hspace{1cm}\mathfrak{so}(6)_R: \left[\frac{d_2}{2},d_1,\frac{d_2}{2}\right],\hspace{1cm}\mathfrak{so}(8)_R: \left[0,\frac{d_2}{2},d_1,0\right].
\label{eq:uniformquantumnumbers}
\end{align}
This allows us to use \eqref{eq:so5tp} to collectively encode $\mathfrak{so}(\texttt{d})_R$ tensor products.

Focusing on the $s$-channel, the admissible $\mathfrak{so}(\texttt{d})_R$ 
irreps exchanged in $\mathcal{G}^{k_1k_2k_3k_4}$ are captured by $([k_1,0]\otimes [k_2,0])\cap([k_3,0]\otimes [k_4,0])$. Temporarily taking $k_1\leq k_2$ again, we can decompose $\mathcal{G}^{k_1k_2k_3k_4}\equiv\mathcal{G}^{\{k_i\}}$ into these irreps by writing 
\begin{align}
    \mathcal{G}^{\{k_i\}}(U,V;\sigma,\tau)=\tau^{\delta}\sum_{m=\frac{k_2-k_1}{2}}^{\frac{k_1+k_2}{2}} \sum_{n=\frac{k_2-k_1}{2}}^{m} Y_{mn}^{\frac{|k_{12}-k_{34}|}{2},\frac{|k_{23}-k_{14}|}{2}}(\sigma,\tau) A_{mn}^{k_{12},k_{34}}(U,V).
\label{eq:Adecomp}
\end{align}
The functions $Y_{mn}^{a,b}(\sigma,\tau)$ are eigenfunctions of the $\mathfrak{so}(\texttt{d})_R$ quadratic Casimir associated with exchanged irreps $[2n,2(m-n)]$. They are polynomials in $\sigma$ and $\tau$ of degree $m-\frac{a+b}{2}$ and can be computed as reviewed in Appendix \ref{chapter:superblockconventions}. The exponent $\delta$ is 
\begin{align}
    \delta=
    \begin{cases}
        0 \;\;\;& k_1+k_4\geq k_2+k_3,\\ \frac{k_2+k_3-k_1-k_4}{2} \;\;\;& k_1+k_4 < k_2+k_3,
    \end{cases}
\label{eq:delta}
\end{align}
and serves to cancel negative powers of $t_{14}$ in the kinematic factor, as described in \cite{Nirschl:2004pa}. The  complexity of the R-symmetry representations exchanged in $\GG^{\{k_i\}}$ is encoded by the extremality $\EE$, which is defined for general four-point correlators as
\begin{align}
    \EE=\sum_{ij=\{12,13,14\}}\min\left[\frac{k_i+k_j}{2},\Sigma-\frac{k_i+k_j}{2}\right]-\Sigma,
\end{align}
in terms of the sum
\begin{align}
    \Sigma=\frac{k_1+k_2+k_3+k_4}{2}.
\end{align}
To avoid unnecessarily many conditional expressions and without loss of generality, we will restrict to the class of configurations where $k_4=k_1+k_2+k_3-2\EE$. 
We do not impose any ordering among $k_1,k_2,k_3$ and these configurations are sufficient to consider all of the channels appearing in the crossing equations \eqref{eq:12cross}, \eqref{eq:13cross}, and \eqref{eq:23cross}. For this class of configurations, we always have that $|k_{12}|\leq|k_{34}|$ and $\delta=0$. We can then take the $s$-channel OPEs $\OO_{k_1}\times \OO_{k_2}$ and $\OO_{k_3}\times \OO_{k_4}$ and expand the R-symmetry channel functions $A_{mn}^{k_{12},k_{34}}$ in the $2(\varepsilon+1)$-dimensional bosonic conformal blocks $G_{\Delta,\ell}^{\Delta_{12},\Delta_{34}}(U,V)$ defined in Appendix \ref{chapter:superblockconventions} as 
\begin{align}
    A_{mn}^{k_{12},k_{34}}(U,V)=U^{\varepsilon\frac{k_{34}}{2}}\sum_{\Delta,\ell}\lambda_{k_1k_2\mathcal{O}_{\Delta,\ell,mn}}\lambda_{k_3k_4\mathcal{O}_{\Delta,\ell,mn}}G_{\Delta,\ell}^{\Delta_{12},\Delta_{34}}(U,V).
\label{eq:Ablockdecomp}
\end{align}

The fermionic generators of each superconformal algebra in $d=2(\varepsilon+1)$ dimensions imposes additional constraints which are captured by the superconformal Ward identities \cite{Dolan:2004mu}
\begin{align}
    \left(z\partial_z-\varepsilon\alpha\partial_\alpha\right)\mathcal{G}^{\{k_i\}}\left(z,\bar z;\alpha,\bar \alpha\right)\bigg|_{\alpha\rightarrow z^{-1}}=\left(\bar{z}\partial_{\bar{z}}-\varepsilon\bar{\alpha}\partial_{\bar{\alpha}}\right)\mathcal{G}^{\{k_i\}}\left(z,\bar z;\alpha,\bar \alpha\right)\bigg|_{\bar{\alpha}\rightarrow \bar{z}^{-1}}=0,
\label{eq:scwi}
\end{align}
where the variables $z,\bar{z}$ and $\alpha,\bar{\alpha}$ are related to conformal and R-symmetry cross-ratios by 
\begin{align}
    U=z \bar{z},\;\;\;\;\;\;V=(1-z)(1- \bar{z}),\;\;\;\;\;\;\;\;\sigma=\alpha \bar{\alpha},\;\;\;\;\;\;\tau=(1-\alpha) (1-\bar{\alpha}).
\end{align}
\par 
A consequence of these Ward identities is that, in the same way conformal symmetry allows us to decompose $\mathcal{G}^{\{k_i\}}$ in a sum of conformal blocks $G_{\Delta,\ell}^{\Delta_{12},\Delta_{34}}(U,V)$, i.e. in a basis of functions that individually satisfy the $\mathfrak{so}(d,2)$ conformal Casimir equation, superconformal symmetry allows us to repackage $\mathcal{G}^{\{k_i\}}$ into an expansion in superblocks $\mathfrak{G}_\mathcal{X}^{\Delta_{12},\Delta_{34}}(U,V;\sigma,\tau)$, i.e. a basis of functions that individually satisfy \eqref{eq:scwi}. So we can write  
\begin{align}
\mathcal{G}^{\{k_i\}}(U,V;\sigma,\tau)=\sum_{\mathcal{X}\in (\OO_1\times \OO_2)\cap(\OO_3\times \OO_4)}\lambda_{k_1 k_2 \mathcal{X}}\lambda_{k_3 k_4 \mathcal{X}}\mathfrak{G}_\mathcal{X}^{\Delta_{12},\Delta_{34}}(U,V;\sigma,\tau),
\label{eq:superblockdecomp}
\end{align}
where for $k_1\leq k_2$ superblocks  then take the form
\begin{align}
    \mathfrak{G}_\mathcal{X}^{\Delta_{12},\Delta_{34}}(U,V;\sigma,\tau)=&\;\tau^{\delta}\sum_{m=\frac{k_2-k_1}{2}}^{\frac{k_1+k_2}{2}}\sum_{n=\frac{k_2-k_1}{2}}^{m} Y_{mn}^{a,b}(\sigma,\tau)\sum_{\mathcal{O}\in\mathcal{X}} \mathcal{C}^{\mathcal{X},\Delta_{12},\Delta_{34}}_{\mathcal{O}_{\Delta,\ell,mn}}\;U^{\varepsilon\frac{k_{34}}{2}}\;G_{\Delta,\ell}^{\Delta_{12},\Delta_{34}}(U,V)\nonumber \\
    \equiv&\;\tau^{\delta}\sum_{m=\frac{k_2-k_1}{2}}^{\frac{k_1+k_2}{2}}\sum_{n=\frac{k_2-k_1}{2}}^{m} Y_{mn}^{a,b}(\sigma,\tau)A_{mn;\Delta',\ell'}^{k_{12},k_{34}}\left(U,V\right),
\label{eq:superblock}
\end{align}
where we abbreviated $\left(a,b\right)=\left(\frac{|k_{12}-k_{34}|}{2},\frac{|k_{23}-k_{14}|}{2}\right)$ and we defined $A_{mn;\Delta,\ell}^{k_{12},k_{34}}$ to be the channel contribution coming from the supermultiplet $\XX$ with (a unique) primary $(\Delta',\ell')$ transforming in the highest R-symmetry irrep $\left[\frac{k_1+k_2}{2},\frac{k_1+k_2}{2}\right]$.

In passing from the block decomposition in \eqref{eq:Adecomp} and \eqref{eq:Ablockdecomp} to the superblock decomposition in \eqref{eq:superblockdecomp}, supersymmetry has identified all products of three-point coefficients of superdescendent primaries $\mathcal{O}_{\Delta,\ell,mn}$ in a supermultiplet to be proportional to those of the superconformal primary, which we also denote $\mathcal{X}$. The proportionality constants $\mathcal{C}^{\mathcal{X},\Delta_{12},\Delta_{34}}_{\mathcal{O}_{\Delta,\ell,mn}}=\frac{\lambda_{k_1 k_2 \mathcal{O}_{\Delta,\ell,mn}}\lambda_{k_3 k_4 \mathcal{O}_{\Delta,\ell,mn}}}{\lambda_{k_1 k_2 \mathcal{X}}\lambda_{k_3 k_4 \mathcal{X}}}$ weight different primaries in a supermultiplet. One way to compute these is to follow the strategy in \cite{Chester:2014fya,Agmon:2017xes,Alday:2020tgi} by expanding the ansatz \eqref{eq:superblock} around $z,\bar{z}\ll1$ (e.g. using Jack polynomials) and imposing \eqref{eq:scwi} order-by-order. To actually generate the list of superdescendent primaries $\mathcal{O}_{\Delta,\ell,mn}$ in a given supermultiplet $\XX$, we used the Python implementation \cite{Hayling:2020mbp} of the Racah-Speiser algorithm \cite{Cordova:2016emh,Buican:2016hpb}, taking into account the R-symmetry selection rules and the $\ell$ selection rules discussed in the following Subsection. One of the results of this Chapter will be to provide an alternative derivation of the spectra of superconformal descendant primaries and their corresponding proportionality constants $\mathcal{C}^{\mathcal{X},\Delta_{12},\Delta_{34}}_{\mathcal{O}_{\Delta,\ell,mn}}$ in mixed correlators $\langle\OO_{k_1}\OO_{k_2}\OO_{k_3}\OO_{k_1+k_2+k_3-4}\rangle$.

The superconformal multiplets $\mathcal{X}$ that are allowed to appear in a given OPE $\OO_{k_1}\times \OO_{k_2}$ are dictated by the selection rules for 1/2-BPS operators worked out for the maximally supersymmetric CFTs in several studies, e.g. \cite{Ferrara:2001uj,Eden:2001ec,Nirschl:2004pa,Heslop:2004du}. It will be instructive to quote these superselection rules for each theory, using the language adopted in the numerical bootstrap studies in \cite{Chester:2014fya,Beem:2016wfs,Beem:2015aoa}\footnote{Our notation is slightly adapted to make the quantum numbers $(\Delta,\ell)$ appear explicitly. We also refer the reader to \cite{Cordova:2016emh}, whose authors introduced an alternative notation for uniformly referring to superconformal multiplets in diverse dimensions.}. Taking $k_1\leq k_2$, we have\footnote{We emphasize that in the context of SCFTs with 16 supercharges, the symbols $\AA$, $\BB$, $\CC$ $\DD$, and $\LL$ used in both 6d and 4d representation theory are conventional coincidences and the corresponding supermultiplets are unrelated.}
\\\\
\noindent
\underline{6d $\NN=(2,0)$:}
\begin{align}
    \mathcal{D}[k_1,0]_{2k_1,0}\otimes\mathcal{D}[k_2,0]_{2k_2,0}=&\; \bigoplus_{m=0}^{k_1}\bigoplus_{\substack{n=0}}^{k_1-m}\mathcal{D}[k_1+k_2-2(m+n),2n]_{2(k_1+k_2-2m),0} \nonumber \\
    \oplus&\;\bigoplus_{m=1}^{k_1}\bigoplus_{\substack{n=0}}^{k_1-m}\bigoplus_{\ell=0}^{\infty}\mathcal{B}[k_1+k_2-2(m+n),2n]_{4+\ell+2(k_1+k_2-2m),\ell} 
    \label{eq:6dsuperselect}
    \\ \oplus&\;\bigoplus_{m=2}^{k_1}\bigoplus_{\substack{n=0}}^{k_1-m}\bigoplus_{\ell=0}^{\infty}\bigoplus_{\Delta}\mathcal{L}[k_1+k_2-2(m+n),2n]_{\Delta>6+\ell+2(k_1+k_2-2m),\ell}. \nonumber
\end{align}
\noindent
\underline{4d $\NN=4$:}
\begin{align}
    \mathcal{B}_{[0,k_1,0],k_1,0}\otimes\mathcal{B}_{[0,k_2,0],k_2,0}=&\; \bigoplus_{m=0}^{k_1}\bigoplus_{\substack{n=0}}^{k_1-m}\mathcal{B}_{[n,k_1+k_2-2(m+n),n],k_1+k_2-2m,0} \nonumber \\
    \oplus&\;\bigoplus_{m=1}^{k_1}\bigoplus_{\substack{n=0}}^{k_1-m}\bigoplus_{\ell=0}^{\infty}\mathcal{C}_{[n,k_1+k_2-
    2(m+n),n],2+\ell+k_1+k_2-2m,\ell}
    \label{eq:4dsuperselect}
    \\ \oplus&\;\bigoplus_{m=2}^{k_1}\bigoplus_{\substack{n=0}}^{k_1-m}\bigoplus_{\ell=0}^{\infty}\bigoplus_{\Delta}\mathcal{A}_{[n,k_1+k_2-2(m+n),n],\Delta>2+\ell+k_1+k_2-2m,\ell}. \nonumber
\end{align}
\noindent
\underline{3d $\NN=8$:}
\begin{align}
    \left(B,+\right)_{\frac{k_1}{2},0}^{[0,0,k_1,0]}\otimes\left(B,+\right)_{\frac{k_2}{2},0}^{[0,0,k_2,0]}=& \bigoplus_{m=0}^{k_1}\bigoplus_{\substack{n=0}}^{k_1-m}\left(B,i\right)_{\frac{k_1+k_2-2m}{2},0}^{\left[0,n,k_1+k_2-2(m+n),0\right]}\nonumber \\
    \oplus&\;\bigoplus_{m=1}^{k_1}\bigoplus_{\substack{n=0}}^{k_1-m}\bigoplus_{\ell=0}^{\infty}(A,i)^{[0,n,k_1+k_2-2(m+n),0]}_{1+\ell+\frac{k_1+k_2-2m}{2},\ell}
    \label{eq:3dsuperselect}
    \\ \oplus&\;\bigoplus_{m=2}^{k_1}\bigoplus_{\substack{n=0}}^{k_1-m}\bigoplus_{\ell=0}^{\infty}\bigoplus_{\Delta}\left(A,0\right)^{[0,n,k_1+k_2-2(m+n),0]}_{\Delta>1+\ell+\frac{k_1+k_2-2m}{2},\ell}, \nonumber
\end{align}
where 
\begin{align}
    (B,i)^{[0,d_2,d_3,0]}_{\Delta,\ell}=&\;
    \begin{cases}
        (B,+)^{[0,0,d_3,0]}_{\frac{d_3}{2},0} \text{ for } d_2=0\\
        (B,2)^{[0,d_2,d_3,0]}_{\frac{d_2+d_3}{2},0} \text{ for } d_2>0
    \end{cases},\\
    (A,i)^{[0,d_2,d_3,0]}_{\Delta,\ell}=&\;
    \begin{cases}
        (A,+)^{[0,0,d_3,0]}_{1+\ell+\frac{d_3}{2},\ell} \text{ for } d_2=0\\
        (A,2)^{[0,d_2,d_3,0]}_{1+\ell+\frac{d_2+d_3}{2},\ell} \text{ for } d_2>0
    \end{cases}.
\end{align}

It is worth pointing out certain structural similarities that motivate the unified treatment in the following sections. First, we observe that in each number of dimensions $d=3,4,6$, the OPE of 1/2-BPS operators exchanges superconformal multiplets with the same degree of protection by supersymmetry, as we list in Table \ref{BPS}.

\begin{table}[H]
\begin{tabular}{|c|c||l|l|l|}
\hline BPS & type & 6d supermultiplet & 4d supermultiplet & 3d supermultiplet   \\
\hline \hline  1/2 & short & $\mathcal{D}[a,0]_{2a,0}$  & $\mathcal{B}_{[0,a,0],a,0}$ & $ \left(B,+\right)_{\frac{a}{2},0}^{[0,0,a,0]}$  \\
\hline 1/4&  short & $\mathcal{D}[a,b]_{2(a+b),0}$ & $\mathcal{B}_{[b,a,b],a+2b,0}$ & $(B,2)^{[0,b,a,0]}_{\frac{a+b}{2},0}$  \\
\hline \hline 1/4 & semi-short &  $\mathcal{B}[a,0]_{2a+\ell+4,\ell}$ & $\mathcal{C}_{[0,a,0],a+\ell+2,\ell}$ & $(A,+)^{[0,0,a,0]}_{\frac{a}{2}+\ell+1,\ell}$   \\
\hline 1/8 &  semi-short & $\mathcal{B}[a,b]_{2(a+b)+\ell+4,\ell}$ & $\mathcal{C}_{[b,a,b],a+2b+\ell+2,\ell}$ & $(A,2)^{[0,b,a,0]}_{\frac{a+b}{2}+\ell+1,\ell}$   \\
\hline
\hline
0 &  long & $\mathcal{\LL}[a,b]_{\Delta,\ell}$ & $\mathcal{A}_{[b,a,b],\Delta,\ell}$ &  $\left(A,0\right)^{[0,b,a,0]}_{\Delta,\ell}$  \\
\hline
\end{tabular}
\caption{The fraction of supercharges preserved by the superconformal primary of the five classes of superconformal multiplets exchanged in the OPE of 1/2-BPS operators in each maximally supersymmetric CFT in $d=3,4,6$.}
\label{BPS}
\end{table}
\noindent
To quantify the spectrum of operators exchanged in the kinematical configurations $\langle\OO_{k_1}\OO_{k_2}\OO_{k_3}\OO_{k_1+k_2+k_3-2\EE}\rangle$ studied in this Chapter, we define the combinations
\begin{align}
    m\left(\EE\right)=&\;\frac{1}{2}\min\left(k_1+k_2,k_3+k_4\right), \label{eq:mE}\\
p\left(\EE\right)=&\;\min\left(k_1+k_2,k_3+k_4\right)-2\EE,
    \label{eq:pE}
\end{align}
which will repeatedly appear in various quantum numbers. We will always have $m(\EE)=\frac{k_1+k_2}{2}$ and $p(\EE)=k_1+k_2-2\EE=-\frac{\Delta_{34}}{\varepsilon}$.

For any $\EE\geq2$, the exchanged supermultiplets come in three families (arranged in each of the three lines in Equations \eqref{eq:6dsuperselect}, \eqref{eq:4dsuperselect}, \eqref{eq:3dsuperselect}, or each of the three cell clusters in Table \ref{BPS}) characterized by their superformal primary. Consider the $\EE=2$ case that will be central in this work. In terms of our R-symmetry convention in Equation \eqref{eq:uniformquantumnumbers} and the parameter $p(2)=k_1+k_2-4\equiv p$, the superconformal primaries of exchanged supermultiplets are summarized by
\begin{enumerate}
    \item \underline{BPS scalars:} 
    \begin{itemize}
        \item $[p,0]$ with scaling dimension $\Delta=\varepsilon p$
        \item $[p+2,0]$ and $[p,2]$, both with $\Delta=\varepsilon(p+2)$
        \item $[p+4,0]$, $[p+2,2]$, and $[p,4]$, each with $\Delta=\varepsilon(p+4)$
    \end{itemize}
    \item \underline{Semi-short operators:} \\
    These have spin $\ell$ and come in families labeled by twist $t=\Delta-\ell$. We have
    \begin{itemize}
        \item $[p,0]$ with $t=\varepsilon(p+2)$ 
        \item $[p+2,0]$ and $[p,2]$, both with  $t=\varepsilon\left(p+4\right)$
    \end{itemize}
    \item \underline{Long operators:} 
    \begin{itemize}
        \item $[p,0]$ with spin $\ell$ and unprotected scaling dimension $\Delta>\varepsilon p+\ell+\lfloor\varepsilon\left(\varepsilon+1\right)+\frac{1}{4}\rfloor$
    \end{itemize}
\end{enumerate}
Since distinct supermultiplets will often have superconformal primaries with the same conformal quantum numbers $(\Delta,\ell)$, we will arrange superconformal block decompositions in terms of the quantum numbers $(\Delta',\ell')$ of the unique conformal primary in the top R-symmetry channel of each supermultiplet. Equivalently, such supermultiplets can be distinguished by the shortening condition of the superconformal primary and the resulting spectrum of superconformal descendant primaries. As an example, we present such spectra explicitly for 6d $\NN=(2,0)$ theories in Appendix \ref{chapter:6dsupermultipletsinE2}. 

The superselection rules in Equations \eqref{eq:6dsuperselect}-\eqref{eq:3dsuperselect} only describe what is allowed by superconformal symmetry and additional symmetries and physical principles may remove operators or even entire supermultiplets from these lists. For instance, an additional selection rule in each of these SCFTs is that when $k_1=k_2$, Bose symmetry dictates that irreps $[2a,2b]$ must have even/odd $\ell$ for even/odd $b$ (corresponding to a symmetric/antisymmetric $\mathfrak{so}(d)_R$ irrep). The proliferation of superdescendant primaries allowed in supermultiplets exchanged in mixed (i.e. $k_1\neq k_2$) correlators is the main way in which our results generalize the $\langle\OO_p\OO_p\OO_q\OO_q\rangle$ superblocks presented in \cite{Dolan:2004mu,Chester:2014fya}. A physical consideration is that certain low-twist protected multiplets in \eqref{eq:6dsuperselect}-\eqref{eq:3dsuperselect} can only be constructed using the free scalar $S_1$ which the authors of \cite{Maldacena:2011jn} argued decouple from interacting SCFTs. As a result, such contributions can be set to zero.

\subsection{An alternative solution to the superconformal Ward identities}
\label{DGSdecomp}
The authors of \cite{Dolan:2004mu} proposed a different way to solve the superconformal Ward identities \eqref{eq:scwi} for four-point correlators $\langle\OO_k\OO_k\OO_k\OO_k\rangle$ in all SCFTs with R-symmetry algebra $\mathfrak{so}(\texttt{d})_R$. They demonstrate that the superconformal Ward identities are satisfied by a sum of two-variable so-called ``reduced correlator" functions $\TT^{\{k_i\}}_{I,J}(U,V)$ and single-variable functions $h^{\{k_i\}}_I(z)$, acted on by differential operators. A crucial observation is that, aside from the extremality $\EE$, the superconformal Ward identities are insensitive to the kinematical configurations of the four-point correlators $\GG^{\{k_i\}}$ they constrain. This allows us to immediately generalize their expression to write $\GG^{\{k_i\}}$ as
\begin{align}
    \GG^{\{k_i\}}&\left(U,V;\sigma,\tau\right)=\nonumber \\
    &\sum_{I=0}^{\EE-2}\sum_{J=0}^{\EE-2-I}U^{\varepsilon(I+J+2)}V^{-\varepsilon J}\sigma^I\tau^J\Delta_{\varepsilon}\left[\left(z\alpha-1\right)\left(z\bar{\alpha}-1\right)\left(\bar{z}\alpha-1\right)\left(\bar{z}\bar{\alpha}-1\right)\frac{\TT^{\{k_i\}}_{I,J}\left(U,V\right)}{U^{3\varepsilon-1}}\right]\nonumber \\
    +&\sum_{I=1}^{\EE}U^{\varepsilon I}\sigma^{I-1}F_{I}^{\{k_{i}\}}\left(z,\bar{z};\alpha,\bar{\alpha}\right),
    \label{eq:DGSdecomp}
\end{align}
where the factor $U^{-(3\varepsilon-1)}$ multiplying $\TT^{\{k_i\}}_{I,J}$ is included for later convenience and where
\begin{align}
    F_{I}^{\{k_{i}\}}\left(z,\bar{z};\alpha,\bar{\alpha}\right)=\left(D_\varepsilon\right)^{\varepsilon-1}\left[\frac{(z \alpha-1)(z \bar{\alpha}-1)h^{\{k_{i}\}}_I(z)-(\bar{z} \alpha-1)(\bar{z} \bar{\alpha}-1)h^{\{k_{i}\}}_I(\bar{z})}{z-\bar{z}}\right].
    \label{eq:Fh}
\end{align}
The operator $\Delta_{\varepsilon}$ is defined as
\begin{align}
    \Delta_{f}=\left(D_{\varepsilon}\right)^{f-1}U^{f-1},
\label{eq:Deltaepsilon}
\end{align} 
in terms of the differential operator 
\begin{align}
    D_{\varepsilon}=\partial_ z\partial_{\bar{z}}-\frac{\varepsilon}{z-\bar{z}}\left(\partial_{z}-\partial_{\bar{z}}\right).
\label{eq:Depsilon}
\end{align}
Other than when $\varepsilon=1,2,3,\dots$ (corresponding to even number of dimensions $d\geq4$), the fractional and/or negative powers of $D_\varepsilon$ render the operator $\Delta_\varepsilon$ non-local, making it \textit{a priori} unclear how to work with the functions $\TT^{\{k_i\}}_{I,J}$ and $h^{\{k_i\}}_I$ directly without more global information about the four-point function $\GG^{\{k_i\}}$. Nevertheless, we can manipulate these expressions by noting that the operator $\Delta_\varepsilon$ has as its eigenfunctions a family of two-variable symmetric functions $P^{(\varepsilon)}_{a,b}$ known as Jack polynomials \cite{Jack:1970,Dolan:2000ut,Dolan:2011dv} which satisfy
\begin{align}
    \Delta_f P^{(\varepsilon)}_{a,b}(z,\bar{z})=(a+\varepsilon+1)_{f-1}(b+1)_{f-1}P^{(\varepsilon)}_{a,b}(z,\bar{z}),
\end{align}
in terms of the Pochhammer symbol $(x)_y=\Gamma[x+y]/\Gamma[x]$. The operator $\Delta_\varepsilon$ has a non-trivial kernel which implies an ambiguity in the definition of the reduced correlator functions. As originally described in \cite{Dolan:2004mu}, we can use this ambiguity to eliminate some of the single-variable contributions $h^{\{k_i\}}_I$ in \eqref{eq:Fh} through redefinitions of $\TT^{\{k_i\}}_{I,J}$ and the other single-variable functions $h^{\{k_i\}}_{I'}$. Finally, it will be useful to note that the conformal blocks $G_{\Delta,\ell}^{\Delta_{12},\Delta_{34}}$ appearing in Equations \eqref{eq:Ablockdecomp} and \eqref{eq:superblock} can also be expanded in Jack polynomials as
\begin{align}
    G_{\Delta,\ell}^{\Delta_{12},\Delta_{34}}(z,\bar{z})=(-1)^\ell\sum_{m=0}^\infty\sum_{n=0}^\infty r_{m,n;\Delta,\ell}^{\Delta_{12},\Delta_{34}}\;P^{(\varepsilon)}_{\frac{\Delta+\ell}{2}+m,\frac{\Delta-\ell}{2}+n}(z,\bar{z}).
\end{align}
In Appendix \ref{chapter:jackpolys}, we will collect several properties of Jack polynomials and the expansion coefficients $r_{m,n;\Delta,\ell}^{\Delta_{12},\Delta_{34}}$ that will be essential for the results of this Chapter. 

The appearance of single-variable functions $h^{\{k_i\}}_I(z)$ in Equation \eqref{eq:DGSdecomp} is related to a deeper consequence of the superconformal Ward identities in \eqref{eq:scwi}. In particular, it has been observed that the four-point functions $\GG^{\{k_i\}}$ become topological along certain loci in cross-ratio space, leading to the identification of protected subsectors of these theories. This is seen by relating the cross-ratios $z, \bar{z}$ and $\alpha,\bar{\alpha}$ in $\varepsilon$-dependent ways to transform the superconformal Ward identities in Equation \ref{eq:scwi} into holomorphicity constraints on a ``twisted" $\GG^{\{k_i\}}$. Specifically, in each $\varepsilon$ we have
\begin{align}
    \varepsilon=2:&\;\hspace{2cm}\frac{\partial}{\partial\bar{z}}\GG^{\{k_i\}}\left(z,\bar{z};\frac{1}{\bar{z}},\frac{1}{\bar{z}}\right)=0, \label{eq:6dtwistedSCWI}\\
    \varepsilon=1:&\;\hspace{2cm}\frac{\partial}{\partial\bar{z}}\GG^{\{k_i\}}\left(z,\bar{z};\alpha,\frac{1}{\bar{z}}\right)=0, \label{eq:4dtwistedSCWI}\\
    \varepsilon=\frac{1}{2}:&\;\hspace{2cm}\frac{\partial}{\partial\bar{z}}\GG^{\{k_i\}}\left(\bar{z},\bar{z};\alpha,\frac{1}{\bar{z}}\right)=0. \label{eq:3dtwistedSCWI}
\end{align}
The protected subsectors encoded by these holomorphic solutions have interpretations as lower-dimensional quantum theories which for each $\varepsilon$ can be summarized as 
\begin{itemize}
    \item 6d $\NN=(2,0)$: a unitary 2d $\WW_\mathfrak{g}$ algebra 
    \item 4d $\NN=4$: a non-unitary 2d small $\NN=4$ super $\WW$-algebra 
    \item 3d $\NN=8$: a theory of 1d topological quantum mechanics 
\end{itemize}
A full treatment of each case can found in the original papers \cite{Chester:2014mea,Beem:2013sza,Beem:2014kka}. As described in these references, the subset of supermultiplets that are captured by these subsectors are protected and contain conformal primaries with quantum numbers that obey the certain linear relations. Below, we list all multiplets appearing in the superselection rules \eqref{eq:3dsuperselect}-\eqref{eq:6dsuperselect} that contain such primaries:
\begin{itemize}
    \item 6d $\NN=(2,0)$:\hspace{1cm}$\;\;\mathcal{D}\left[d_1,0\right]_{\;2d_1,0},\;\;\;\;\mathcal{D}\left[d_1,2\right]_{\;2d_1+4,0},\;\;\;\;\mathcal{B}\left[d_1,0\right]_{2d_1+4+\ell,\ell}.$
    \item 4d $\NN=4$:\hspace{2cm}$\mathcal{B}_{\left[\frac{d_2}{2},d_1,\frac{d_2}{2}\right],\;d_1+d_2,0},\;\;\;\;\;\;\mathcal{C}_{\left[\frac{d_2}{2},d_1,\frac{d_2}{2}\right],\;d_1+d_2+2+\ell,\ell}.$
    \item 3d $\NN=8$:\hspace{2cm}$(B,+)^{[0,0,d_1,0]}_{\frac{d_1}{2},0},\;\;\;\;\;\;\;\;\;\;\;(B,2)^{[0,d_2,d_1,0]}_{d_1+\frac{d_2}{2},0}.$ 
\end{itemize}
The twists in Equations \eqref{eq:6dtwistedSCWI}-\eqref{eq:3dtwistedSCWI} devolve $\GG^{\{k_i\}}$ into a meromorphic function involving only the $h^{\{k_i\}}_I$ reduced correlators. While not apparent in the initial construction in \cite{Dolan:2004mu}, the twisted constructions in each $\varepsilon$ imply that the only operators captured by $h^{\{k_i\}}_I$ are those belonging to the protected supermultiplets listed above. 

With this setup in place, the following Sections will be devoted to solving for the spectrum of superconformal descendant primaries and their block coefficients $\mathcal{C}^{\mathcal{X},\Delta_{12},\Delta_{34}}_{\mathcal{O}_{\Delta,\ell,mn}}$ using the decomposition in \eqref{eq:DGSdecomp}. We derive a mixed-correlator generalization of the differential equations that encode each $\mathfrak{so}\left(\texttt{d}\right)_R$ channel and describe how these can be solved to derive full superblocks for all such correlators in each maximally supersymmetric CFT. 

\section{Warm-up: Next-to-extremality}
\label{E1}
We begin by studying correlators in the configuration $\langle\OO_{k_1}\OO_{k_2}\OO_{k_3}\OO_{k_1+k_2+k_3-2}\rangle$ which have extremality $\EE=1$. The superselection rules \eqref{eq:3dsuperselect}-\eqref{eq:6dsuperselect} show that these correlators only exchange BPS and semi-short operators and are strongly constrained by supersymmetry. These correlators are expected to vanish when the highest charge external operator $\OO_{k_4=k_1+k_2+k_3-2}$ is single-trace, however they are non-vanishing when we generalize to the case of external composite 1/2-BPS operators. The tensor products in \eqref{eq:so5tp} demonstrate that correlators in this configuration will exchange three  R-symmetry irreps. Using the temporary abbreviation $p(\EE=1)=k_1+k_2-2\equiv p$, these irreps can be expressed in the language of \eqref{eq:uniformquantumnumbers} as
\begin{align}
    \left([k_1,0]\otimes [k_2,0]\right)\cap\left([k_3,0]\otimes [k_4,0]\right)=
    &\;[p+2,0]\oplus[p+4,0]\oplus[p+2,2].
    \label{eq:so5tpE1}
\end{align}
These irreps are divided into symmetric and antisymmetric representations:
\begin{align}
    \left([k_1,0]\otimes [k_2,0]\right)\cap\left([k_3,0]\otimes [k_4,0]\right)\Big|_{\text{symm}}=&\;[p+2,0]\oplus[p+4,0],\\
    \left([k_1,0]\otimes [k_2,0]\right)\cap\left([k_3,0]\otimes [k_4,0]\right)\Big|_{\text{antisymm}}=&\;[p+2,2].
\end{align}
This distinction will be important for configurations where one of the OPEs involve operators with identical dimension, in which case Bose symmetry dictates that $\mathfrak{so}(\texttt{d})_R$ irreps $[2a,2b]$ must have even/odd spin $\ell$ for even/odd $b$. One instance where this comes into effect is when $k_1=k_2=1$, in which case our correlators involve the free scalar $S_1$ of dimension $\Delta=\varepsilon$. Beyond this section, we will ignore $S_1$ (and composite operators made thereof) and only consider external operators $\OO_{k_i}$ with $k_i\geq2$.

\subsection{$\mathfrak{so}(\texttt{d})_R$ channel equations}

The contribution of superconformal descendant blocks in each $\mathfrak{so}(\texttt{d})_R$ channel is captured by the channel functions $A_{mn}^{k_{12},k_{34}}$ appearing in Equations \eqref{eq:Adecomp} and \eqref{eq:Ablockdecomp}, where the labels $(m,n)$ translate to irreps with uniformized Dynkin labels $[2n,2(m-n)]$ defined in \eqref{eq:uniformquantumnumbers}. The decomposition of $\GG^{\{k_i\}}$ in Equation \eqref{eq:DGSdecomp} demonstrates that $\EE=1$ correlators can be expressed in terms of just one single-variable reduced correlator $h^{\{k_i\}}_1$. The three channels appearing in \eqref{eq:so5tpE1} are encoded in $A_{mn}^{k_{12},k_{34}}$ and it will prove instructive to write $\Delta_{12}=\varepsilon\left(k_1-k_2\right)$ and $\Delta_{34}=\varepsilon\left(2\EE-k_1-k_2\right)$ throughout the rest of this work.
In terms of $m(\EE=1)=\frac{k_1+k_2}{2}\equiv m$, the three $\mathfrak{so}(\texttt{d})_R$ channel equations take the form
\begin{align}
    A^{\{k_{i}\}}_{m\;m}=&\;\frac{1}{\mathcal{Y}_{m}^{k_{12},k_{34}}}U^{\varepsilon}\left(D_\varepsilon\right)^{\varepsilon-1}\left[\frac{z^2h^{\{k_{i}\}}_1(z)-\bar{z}^2h^{\{k_{i}\}}_1(\bar{z})}{z-\bar{z}}\right], 
    \label{eq:AE1h1}\\
    A^{\{k_{i}\}}_{m\;m-1}=&\;U^{\varepsilon}\left(D_\varepsilon\right)^{\varepsilon-1}\Bigg[\frac{\Delta _{12}}{2 \left(\Delta _{34}-2 \varepsilon \right)}\frac{z^2h^{\{k_{i}\}}_1(z)-\bar{z}^2h^{\{k_{i}\}}_1(\bar{z})}{z-\bar{z}}\nonumber \\
    &\;\hspace{5.75cm}
    +\frac{z(z-2)h^{\{k_{i}\}}_1(z)-\bar{z}(\bar{z}-2)h^{\{k_{i}\}}_1(\bar{z})}{2(z-\bar{z})}\Bigg], 
    \label{eq:AE1h2}\\
    A^{\{k_{i}\}}_{m-1\;m-1}=&\;U^{\varepsilon}\left(D_\varepsilon\right)^{\varepsilon-1}\Bigg[\frac{1}{4} \left(\frac{\Delta _{12}^2}{\Delta _{34}-2\varepsilon -2}-\frac{\Delta _{12}^2-1}{\Delta _{34}-2 \varepsilon -1}+1\right)\frac{z^2h^{\{k_{i}\}}_1(z)-\bar{z}^2h^{\{k_{i}\}}_1(\bar{z})}{z-\bar{z}} \nonumber \\
    &\;\hspace{3.1cm}+\frac{\Delta _{12}}{\Delta _{34}-2 (\varepsilon +1)}\frac{z(z-2)h^{\{k_{i}\}}_1(z)-\bar{z}(\bar{z}-2)h^{\{k_{i}\}}_1(\bar{z})}{2(z-\bar{z})}\nonumber \\
    &\;\hspace{6.2cm}+\frac{(1-z)h^{\{k_{i}\}}_1(z)-(1-\bar{z})h^{\{k_{i}\}}_1(\bar{z})}{z-\bar{z}}\Bigg],
    \label{eq:AE1h3}
    \end{align}
where
\begin{align}
    \mathcal{Y}_{\frac{p}{2}}^{k_{12},k_{34}}=\frac{p!\left(\frac{k_{12}-k_{34}}{2}\right)!}{\left(\frac{p+k_{12}}{2}\right)!\left(\frac{p-k_{34}}{2}\right)!},
\label{eq:Rgluing}
\end{align}
is a kinematical factor.
With these ingredients, we can construct the superconformal blocks $\mathfrak{G}_\mathcal{X}^{\Delta_{12},\Delta_{34}}$ as follows. First, we decompose each channel function $A_{mn}^{k_{12},k_{34}}$ into a sum over contributions from each exchanged supermultiplet $\XX$ by writing 
\begin{align}
    A_{mn}^{k_{12},k_{34}}\left(U,V\right)=\sum_{\mathcal{X}\in (\OO_1\times \OO_2)\cap(\OO_3\times \OO_4)}\lambda_{k_1 k_2 \mathcal{X}}\lambda_{k_3 k_4 \mathcal{X}}\;A_{mn;\Delta_\XX',\ell_\XX'}^{k_{12},k_{34}}\left(U,V\right).
\end{align}
The channel equations \eqref{eq:AE1h1}-\eqref{eq:AE1h3} hold for each $A_{mn;\Delta_\XX,\ell_\XX}^{k_{12},k_{34}}$ individually and yield a sum of superconformal descendant primary blocks in the $\mathfrak{so}(\texttt{d})_R$ channel $[2n,2(m-n)]$, weighted by the coefficients $\mathcal{C}^{\mathcal{X},\Delta_{12},\Delta_{34}}_{\mathcal{O}_{\Delta,\ell,mn}}$. We similarly partition the reduced correlator $h^{\{k_{i}\}}_1$ into ``reduced blocks" $h^{\{k_{i}\}}_{1;\ell_\XX}$ that generate each supermultiplet $\XX$:
\begin{align}
    h^{\{k_{i}\}}_1(z)=\sum_{\mathcal{X}\in (\OO_1\times \OO_2)\cap(\OO_3\times \OO_4)}\lambda_{k_1 k_2 \mathcal{X}}\lambda_{k_3 k_4 \mathcal{X}}\;\NN_\XX\;h^{\{k_{i}\}}_{1;\ell_\XX'}\left(z\right).
\end{align}
We organized Equations \eqref{eq:AE1h1}-\eqref{eq:AE1h3} in terms of the ingredients 
\begin{align}
    \left\{\frac{z^2h^{\{k_{i}\}}_1(z)-\bar{z}^2h^{\{k_{i}\}}_1(\bar{z})}{z-\bar{z}},\frac{z(z-2)h^{\{k_{i}\}}_1(z)-\bar{z}(\bar{z}-2)h^{\{k_{i}\}}_1(\bar{z})}{2(z-\bar{z})},\frac{(1-z)h^{\{k_{i}\}}_1(z)-(1-\bar{z})h^{\{k_{i}\}}_1(\bar{z})}{z-\bar{z}}\right\},
\label{eq:hrecuringredients}
\end{align}
in anticipation of the fact that for an appropriate function $h^{\{k_{i}\}}_{1;\ell_\XX}$ defined in \eqref{eq:h1at}, each of these expressions generates a linear combination of $2(\varepsilon+1)$-dimensional conformal blocks. The determination of these functions is found in Appendix \ref{chapter:hrecurrencerelations} and using these results, we find the conformal blocks contributing to each channel. For example, $\EE=1$ correlators will universally exchange a 1/2-BPS multiplet defined by a superconformal primary $(\Delta,\ell)=(2\varepsilon-\Delta_{34},0)$ in the $[2m,0]$ channel. Using our method with $h^{\{k_i\}}_{1,0}$, we find
\begin{align}
    &\;\;\;\;\;\;A^{\{k_{i}\}}_{m\;m;2\varepsilon-\Delta_{34},0}=U^{\frac{\Delta_{34}}{2}}G^{\Delta_{12},\Delta_{34}}_{2\varepsilon-\Delta_{34},0},
    \label{eq:AE1h1BPS}\\
    &\;\;\;A^{\{k_{i}\}}_{m\;m-1;2\varepsilon-\Delta_{34},0}=\frac{\varepsilon  \left(2 \varepsilon -\Delta _{12}-\Delta _{34}\right)}{2 \left(2 \varepsilon -\Delta _{34}\right) \left(2 \varepsilon +1-\Delta _{34}\right)}U^{\frac{\Delta_{34}}{2}}G^{\Delta_{12},\Delta_{34}}_{2 \varepsilon -\Delta _{34}+1,1}, 
    \label{eq:AE1h2BPS}\\
    &A^{\{k_{i}\}}_{m-1\;m-1;2\varepsilon-\Delta_{34},0}=\nonumber \\&\;\frac{\varepsilon  (\varepsilon +1) \left(2 \varepsilon -\Delta _{12}-\Delta _{34}\right) \left(2 \varepsilon +2-\Delta _{12}-\Delta _{34}\right) \left(\Delta _{12}-\Delta _{34}+2 \varepsilon +2\right)}{8 \left(-\Delta _{34}+2 \varepsilon +3\right) \left(\Delta _{34}-2 \varepsilon -1\right){}^2 \left(\Delta _{34}-2 (\varepsilon +1)\right)^2}U^{\frac{\Delta_{34}}{2}}G^{\Delta_{12},\Delta_{34}}_{2 \varepsilon -\Delta _{34}+2,2}. 
    \label{eq:AE1h3BPS}
    \end{align}
Superconformal blocks are specified up to an overall factor and we will fix our normalization by demanding that the coefficient $\mathcal{C}^{\mathcal{X},\Delta_{12},\Delta_{34}}_{\mathcal{O}_{\Delta_\XX,\ell_\XX,mn}}$ associated with the superconformal primary equals 1. In the above example, we achieved this by multiplying each channel by 
\begin{align}
    \NN_{\XX}=\mathcal{Y}_{\frac{2-k_{34}}{2}}^{k_{12},k_{34}}=\frac{2 \left(2 \varepsilon -\Delta _{34}\right)}{\Delta _{12}-\Delta _{34}+2 \varepsilon}.
\label{eq:AE1BPSnorm}
\end{align}
Correlators with any $\EE\geq1$ will universally exchange this BPS multiplet and its normalized superblock will continue to take the form in Equations \eqref{eq:AE1h1BPS}-\eqref{eq:AE1h3BPS}. An example of this is the stress tensor multiplet exchanged in any $\langle\OO_k\OO_k\OO_k\OO_k\rangle$.

\section{Next-to-next-to-extremality}
\label{E2}
We move our attention to the more complicated class of four-point correlators in the configuration $\langle\OO_{k_1}\OO_{k_2}\OO_{k_3}\OO_{k_1+k_2+k_3-4}\rangle$ with extremality $\EE=2$. In the following Subsections we will outline the representation theory of these correlators and specialize the decomposition in \eqref{eq:DGSdecomp} to $\EE=2$. We will redefine the reduced correlators $\TT^{\{k_i\}}_{0,0}$ and $h^{\{k_i\}}_1$ to eliminate $h^{\{k_i\}}_2$ (except when $\varepsilon=1$) and derive the contribution of these functions to each $\frak{so}(\texttt{d})_R$ channel equation. Finally, we will describe how these results can be combined with the recursion relations in Appendices \ref{chapter:hrecurrencerelations} and \ref{chapter:Trecurrencerelations} to construct superconformal blocks.

\subsection{$\frak{so}(\texttt{d})_R$ channel equations}
\label{E2Rchannels}

The tensor products in \eqref{eq:so5tp} demonstrate that correlators in this configuration will exchange six  R-symmetry irreps. Using the abbreviation $p(\EE=2)=k_1+k_2-4\equiv p$, the exchanged irreps are listed as
\begin{align}
    \left([k_1,0]\otimes [k_2,0]\right)\cap\left([k_3,0]\otimes [k_4,0]\right)=
    &\;[p,0]\oplus[p+2,0]\oplus[p,2]\oplus[p+4,0]\oplus[p+2,2]\oplus[p,4].
    \label{eq:sodtpE2}
\end{align}
These irreps are divided into symmetric and antisymmetric representations:
\begin{align}
    \left([k_1,0]\otimes [k_2,0]\right)\cap\left([k_3,0]\otimes [k_4,0]\right)\Big|_{\text{symm}}=&\;[p,0]\oplus[p+2,0]\oplus[p+4,0]\oplus[p,4],\\
    \left([k_1,0]\otimes [k_2,0]\right)\cap\left([k_3,0]\otimes [k_4,0]\right)\Big|_{\text{antisymm}}=&\;[p,2]\oplus[p+2,2].
\end{align}
Again, this distinction will be important for configurations where one or more of the OPEs involve operators with identical dimension, in which case Bose symmetry restricts the parity of exchanged Lorentz irreps. In the configuration $\langle\OO_{k_1}\OO_{k_2}\OO_{k_3}\OO_{k_1+k_2+k_3-4}\rangle$, this only comes into effect when $k_1=k_2=2$. The relaxation of this selection rule for mixed correlators and the resulting proliferation of superdescendant primary operators contributing to each supermultiplet poses a significant complication in deriving the superblocks in this work as compared to those previously derived in \cite{Dolan:2004mu,Chester:2014fya}. 

When $\EE=2$, the decomposition in Equation \eqref{eq:DGSdecomp} involves one two-variable reduced correlator $\TT^{\{k_i\}}_{0,0}\equiv\TT^{\{k_i\}}$ and two single-variable reduced correlators $h^{\{k_i\}}_1,h^{\{k_i\}}_{2}$:
\begin{align}
    \GG^{\{k_i\}}\left(U,V;\sigma,\tau\right)=&\;U^{2\varepsilon}\Delta_{\varepsilon}\left[\left(z\alpha-1\right)\left(z\alpha-1\right)\left(z\alpha-1\right)\left(z\alpha-1\right)\frac{\TT^{\{k_i\}}\left(U,V\right)}{U^{3\varepsilon-1}}\right] \nonumber \\
     +&\;U^{\varepsilon}\left(D_\varepsilon\right)^{\varepsilon-1}\left[\frac{(z \alpha-1)(z \bar{\alpha}-1)h^{\{k_{i}\}}_1(z)-(\bar{z} \alpha-1)(\bar{z} \bar{\alpha}-1)h^{\{k_{i}\}}_1(\bar{z})}{z-\bar{z}}\right] \nonumber \\
     +&\;U^{2\varepsilon}\sigma\left(D_\varepsilon\right)^{\varepsilon-1}\left[\frac{(z \alpha-1)(z \bar{\alpha}-1)h^{\{k_{i}\}}_2(z)-(\bar{z} \alpha-1)(\bar{z} \bar{\alpha}-1)h^{\{k_{i}\}}_2(\bar{z})}{z-\bar{z}}\right].
    \label{eq:DGSdecompE2}
\end{align}

We can again determine the way in which the reduced correlator functions $\TT^{\{k_i\}}_{I,J}$ and $h^{\{k_i\}}_I$ contribute to each channel by comparing Equations \eqref{eq:Adecomp} and \eqref{eq:DGSdecomp}. Equation \eqref{eq:DGSdecomp} shows that $\EE=2$ correlators are determined in terms of one two-variable function $\TT^{\{k_i\}}_{0,0}\equiv\TT^{\{k_i\}}$ and two one-variable functions $h_i$. To avoid clutter, we will partition the channel functions into contributions from each type of reduced correlator by writing
\begin{align}
    A_{mn}^{k_{12},k_{34}}\left(U,V\right)=A_{mn}^{k_{12},k_{34};\TT}\left(U,V\right)+A_{mn}^{k_{12},k_{34};h_1}\left(U,V\right)+A_{mn}^{k_{12},k_{34};h_2}\left(U,V\right).
\label{eq:Amnsplit}
\end{align}
The six channels appearing in \eqref{eq:sodtpE2} are encoded in $A_{mn}^{k_{12},k_{34}}$ in terms of   $m=\frac{k_1+k_2}{2}$. An implementation of the following results appeared in the \texttt{Mathematica} notebook accompanying the arXiv submission of \cite{Woolley:2026cii}.

\subsubsection*{Two-variable contribution}

Suppressing the dependence on $U,V$ and again choosing the abbreviation $\Delta_{12}=\varepsilon\left(k_1-k_2\right)$ and $\Delta_{34}=\varepsilon\left(2\EE-k_1-k_2\right)$ for $\EE=2$, the $\TT^{\{k_i\}}$-dependent contributions to the top three $\mathfrak{so}(\texttt{d})_R$ channel equations take the form
\begin{align}
    A^{\{k_{i}\};\TT}_{m\;m}=&\;\frac{1}{\mathcal{Y}_{m}^{k_{12},k_{34}}}U^{2\varepsilon}\Delta_\varepsilon\left[\frac{\mathcal{T}^{\{k_i\}}}{U^{3(\varepsilon-1)}}\right], 
    \label{eq:AT1}\\
    A^{\{k_{i}\};\TT}_{m\;m-1}=&\;\frac{1}{\mathcal{Y}_{m-1}^{k_{12},k_{34}}}U^{2\varepsilon}\Delta_\varepsilon\left[\left(
    \frac{\Delta _{12}}{\Delta _{34}-4 \varepsilon }
    +\frac{V-1}{U}\right)\frac{\mathcal{T}^{\{k_i\}}}{U^{3(\varepsilon-1)}}\right], 
    \label{eq:AT2}\\
    A^{\{k_{i}\};\TT}_{m\;m-2}=&\;U^{2\varepsilon}\Delta_\varepsilon\left[\left(\frac{\left(\Delta _{12}-\Delta _{34}+2\varepsilon\right) \left(\Delta _{12}+\Delta _{34}-2\varepsilon\right)}{4 \left(\Delta _{34}-2 \varepsilon\right) \left(\Delta_{34}-3 \varepsilon\right)}
    +\frac{\Delta _{12}}{2 \left(\Delta _{34}-2 \varepsilon\right)}\frac{V-1}{U}+\frac{V+1}{2U}
    \right)\frac{\mathcal{T}^{\{k_i\}}}{U^{3(\varepsilon-1)}}\right].
    \label{eq:AT3}
    \end{align}
The remaining three $\mathfrak{so}(\texttt{d})_R$ channel equations are more complicated and depend on $\texttt{d}$. The expressions simplify when we project onto the three physical SCFTs with sixteen supercharges by specifying $\texttt{d}=\frac{2(2\varepsilon+1)}{\varepsilon}$ for $\varepsilon=\frac{1}{2},1,2$. We then have
    \begin{align}
    &\;A^{\{k_{i}\};\TT}_{m-1\;m-1}=\nonumber \\
    &\;\frac{1}{\mathcal{Y}_{m-1}^{k_{12},k_{34}}}U^{2\varepsilon}\Delta_\varepsilon\Bigg[\Bigg(
    \frac{\left(\Delta _{12}^2+4 \varepsilon \right)(2 \varepsilon +1)+\Delta _{34}^2-2 \Delta _{34} (3 \varepsilon +1)}{2 \left(4 \varepsilon +1-\Delta _{34}\right) \left(4 \varepsilon +2-\Delta _{34}\right) (\varepsilon +1)}
     \nonumber \\
    &\;\hspace{4.5cm}
    +\frac{\Delta _{12} (2 \varepsilon +1)}{\left(\Delta _{34}-4 \varepsilon -2\right)(\varepsilon+1)}\frac{V-1}{U}
    +\frac{-2}{\varepsilon +1}\frac{V+1}{2U} +\frac{\left(V-1\right)^2}{U^2}\Bigg)\frac{\mathcal{T}^{\{k_i\}}}{U^{3(\varepsilon-1)}}\Bigg],
    \label{eq:AT4}
\end{align}
\begin{align}
    &\;A^{\{k_{i}\};\TT}_{m-1\;m-2}=\nonumber\\
  &\;U^{2\varepsilon}\Delta_\varepsilon\Bigg[\Bigg(
    \frac{\Delta _{12} \left(\left(\Delta _{34}-2 \varepsilon \right)^2-\Delta _{12}^2\right)}{4 \left(2 \varepsilon -\Delta _{34}\right) \left(3 \varepsilon +1-\Delta _{34}\right) \left(4 \varepsilon +2-\Delta _{34}\right)}
    \nonumber \\
    &\;\hspace{1.5cm}+\left(\frac{\Delta _{12}^2 \left(10 \varepsilon +2-3 \Delta _{34}\right)}{4 \left(2 \varepsilon -\Delta _{34}\right) \left(3 \varepsilon +1-\Delta _{34}\right) \left(4 \varepsilon +2-\Delta _{34}\right)}+\frac{\Delta _{34}-2 \varepsilon -2}{4 \left(3 \varepsilon +1-\Delta _{34}\right)}\right)\frac{V-1}{U}\nonumber \\
    &\;\hspace{2.5cm}+\frac{\Delta _{12} \left(2 \varepsilon -2-\Delta _{34}\right)}{\left(\Delta _{34} -2\varepsilon\right) \left(4 \varepsilon +2-\Delta _{34}\right)}\frac{V+1}{2U}
    +\frac{\Delta _{12}}{2 \left(\Delta _{34}-2 \varepsilon\right)}\frac{\left(V-1\right)^2}{U^2}+\frac{V^2-1}{2U^2}\Bigg)\frac{\mathcal{T}^{\{k_i\}}}{U^{3(\varepsilon-1)}}\Bigg],
    \label{eq:AT5}
\end{align}
\begin{align}
    &\;A^{\{k_{i}\};\TT}_{m-2\;m-2}= \nonumber \\
    &\;U^{2\varepsilon}\Delta_\varepsilon\Bigg[\Bigg(
    \frac{\left(\Delta _{12}+\Delta _{34}-2 \varepsilon \right) \left(\Delta _{12}+\Delta _{34}-2 (\varepsilon +1)\right) \left(\Delta _{12}-\Delta _{34}+2 \varepsilon \right) \left(\Delta _{12}-\Delta _{34}+2(\varepsilon +1)\right)}{16 \left(2 \varepsilon +1-\Delta _{34}\right) \left(2 \varepsilon +2-\Delta _{34}\right) \left(3 \varepsilon +1-\Delta _{34}\right) \left(3 \varepsilon +2-\Delta_{34}\right)}\nonumber \\
    &\;\hspace{1.5cm}
    +\frac{-\Delta _{12} \left(\Delta _{12}-\Delta _{34}+2 \varepsilon +2\right) \left(\Delta _{12}+\Delta _{34}-2 (\varepsilon +1)\right)}{4 \left(2 \varepsilon +1-\Delta _{34}\right) \left(2 \varepsilon +2-\Delta _{34}\right) \left(3 \varepsilon +2-\Delta _{34}\right)}\frac{V-1}{U}\nonumber \\
    &\;\hspace{1.5cm}
    +\frac{\left(2 \varepsilon -\Delta _{34}\right) \left(\Delta _{12}+\Delta _{34}-2 (\varepsilon +1)\right) \left(\Delta _{12}-\Delta _{34}+2(\varepsilon +1)\right)}{2 \left(2 \varepsilon +1-\Delta_{34}\right) \left(2 \varepsilon +2-\Delta_{34}\right) \left(3 \varepsilon +2-\Delta_{34}\right)}\frac{V+1}{2U}
     \nonumber \\
    &\;\hspace{1.5cm}
    +\frac{\Delta _{12}^2+\Delta _{34}-2 (\varepsilon +1)}{4 \left(2 \varepsilon +1-\Delta _{34}\right) \left(2 \varepsilon +2-\Delta _{34}\right)}\frac{\left(V-1\right)^2}{U^2}
    \nonumber \\
    &\;\hspace{8.25cm}
    +\frac{\Delta _{12}}{\Delta _{34}-2 (\varepsilon +1)}\frac{V^2-1}{2U^2}+\frac{\left(V+1\right)^2}{4U^2}
    \Bigg)\frac{\mathcal{T}^{\{k_i\}}}{U^{3(\varepsilon-1)}}\Bigg]. 
    \label{eq:AT6}
\end{align}
We organized each $A^{\{k_{i}\};\TT}_{mn}$ into the operator $U^{2\varepsilon}\Delta_{\varepsilon}$ acting on $U^{-3(\varepsilon-1)}\TT^{\{k_i\}}_{\Delta,\ell}$ multiplied by one of the following rational functions 
\begin{align}
    \left\{1,\frac{V-1}{U},\frac{V+1}{2U},\frac{(V-1)^2}{U^2},\frac{(V+1)^2}{4U^2},\frac{V^2-1}{2U^2}\right\},
\label{eq:recuringredients}
\end{align}
to facilitate the construction of superconformal blocks as described in Subsection \ref{superblockhowto}. Appendix \ref{chapter:Trecurrencerelations} will demonstrate that each ingredient in \eqref{eq:recuringredients}, combined with the action of $\Delta_\varepsilon$ and its inverse, will generate a linear combination of conformal blocks that will ultimately contribute to the superconformal descendant blocks in each channel. In both the coefficients in these equations and the coefficients in front of the blocks that the ingredients \eqref{eq:recuringredients} give rise to, an overall factor of $\Delta_{12}$ will switch off odd-parity blocks which are forbidden in operator product expansions of operators with equal dimension. In the configuration $\langle\OO_{k_1}\OO_{k_2}\OO_{k_3}\OO_{k_1+k_2+k_3-4}\rangle$, the only instance where $\Delta_{34}=0$ is when $k_1=k_2=2$ such that we also have $\Delta_{12}=0$. Our configuration means that $\Delta_{34}\leq0$ such that denominator factors involving $\Delta_{34}$ are never singular. Finally, we note that these channel equations also determine the contributions of $\TT_{0,0}$ to all $\EE>2$ four-point correlators.

\subsubsection*{Single-variable contribution}
As alluded to in Section \ref{DGSdecomp}, the non-trivial kernel of $\Delta_\varepsilon$ will allow us to simplify the decomposition \eqref{eq:DGSdecompE2} through redefinitions of other reduced correlators $\TT^{\{k_i\}}$ and $h^{\{k_i\}}_i$.  The first redefinition we will make is 
\begin{align}
    \frac{\TT^{\{k_i\}}}{U^{3(\varepsilon-1)}}\rightarrow\frac{\TT^{\{k_i\}}}{U^{3(\varepsilon-1)}}-\left(\Delta_\varepsilon\right)^{-1}\left(D_{\varepsilon}\right)^{\varepsilon-1}\left[\frac{z^2h^{\{k_i\}}_2(z)-\bar{z}^2h^{\{k_i\}}_2(\bar{z})}{z-\bar{z}}\right].
\label{eq:Tredef}
\end{align}
The effect of this is to remove the $h^{\{k_i\}}_2$-dependent contribution in the top R-symmetry channel function $A^{\{k_{i}\}}_{mm;\Delta,\ell}$ and to modify the dependence on $h^{\{k_i\}}_2$ in other channels. While \eqref{eq:Tredef} eliminates $h_2^{\{k_i\}}$ entirely in 3d, a redefinition of $h_1^{\{k_i\}}$ is needed to eliminate it in 6d. The technicalities of these $h_1^{\{k_i\}}$ redefinitions were described in Sections 6.2 and 7.3 of \cite{Dolan:2004mu} and we will briefly review their outcome case-by-case in Section \ref{reducedblocks}. 

The complete elimination of $h_2^{\{k_i\}}$is not possible in 4d. The remaining single-variable contributions are essential for canceling unphysical blocks in $A^{\{k_{i}\};\TT}_{mn}$, which is consistent with the widely-used organization of $\GG^{\{k_i\}}$ in \cite{Nirschl:2004pa}. Since $h_2^{\{k_i\}}$ can be removed in 3d and 6d and to avoid a lengthy summary of \cite{Nirschl:2004pa}, we will only consider the channel function $A^{\{k_{i}\};h_1}_{m\;n}$\footnote{The authors of
\cite{Dolan:2004mu} claim that the single-variable function $h^{\{k_i\}}_1$ can be completely removed in 3d, however we will choose to keep it explicit}. The $\mathfrak{so}(\texttt{d})_R$ channel equations take the form
\begin{align}
    &A^{\{k_{i}\};h_1}_{m\;m}=A^{\{k_{i}\};h}_{m\;m-1}=A^{\{k_{i}\};h}_{m\;m-2}=0,
    \label{eq:AE2h1to3}\\
    &A^{\{k_{i}\};h_1}_{m-1\;m-1}=\frac{1}{\mathcal{Y}_{m-1}^{k_{12},k_{34}}}U^{\varepsilon}\left(D_\varepsilon\right)^{\varepsilon-1}\left[\frac{z^2h^{\{k_{i}\}}_1(z)-\bar{z}^2h^{\{k_{i}\}}_1(\bar{z})}{z-\bar{z}}\right], 
    \label{eq:AE2h4}\\
    &A^{\{k_{i}\};h_1}_{m-1\;m-2}=U^{\varepsilon}\left(D_\varepsilon\right)^{\varepsilon-1}\Bigg[\frac{\Delta _{12}}{2 \left(\Delta _{34}-2 \varepsilon \right)}\frac{z^2h^{\{k_{i}\}}_1(z)-\bar{z}^2h^{\{k_{i}\}}_1(\bar{z})}{z-\bar{z}}\nonumber \\
    &\;\hspace{8.5cm}
    +\frac{z(z-2)h^{\{k_{i}\}}_1(z)-\bar{z}(\bar{z}-2)h^{\{k_{i}\}}_1(\bar{z})}{2(z-\bar{z})}\Bigg], 
    \label{eq:AE2h5} \\
    &A^{\{k_{i}\};h_1}_{m-2\;m-2}=U^{\varepsilon}\left(D_\varepsilon\right)^{\varepsilon-1}\Bigg[\frac{1}{4} \left(\frac{\Delta _{12}^2}{\Delta _{34}-2\varepsilon -2}-\frac{\Delta _{12}^2-1}{\Delta _{34}-2 \varepsilon -1}+1\right)\frac{z^2h^{\{k_{i}\}}_1(z)-\bar{z}^2h^{\{k_{i}\}}_1(\bar{z})}{z-\bar{z}} \nonumber \\
    &\;\hspace{6cm}+\frac{\Delta _{12}}{\Delta _{34}-2 (\varepsilon +1)}\frac{z(z-2)h^{\{k_{i}\}}_1(z)-\bar{z}(\bar{z}-2)h^{\{k_{i}\}}_1(\bar{z})}{2(z-\bar{z})}\nonumber \\
    &\;\hspace{9cm}+\frac{(1-z)h^{\{k_{i}\}}_1(z)-(1-\bar{z})h^{\{k_{i}\}}_1(\bar{z})}{z-\bar{z}}\Bigg]. 
    \label{eq:AE2h6}
    \end{align}
We point out that these appearances of $h_{1}^{\{k_i\}}$ are functionally the same as in the $\EE=1$ case in Equations \eqref{eq:AE1h1}-\eqref{eq:AE1h3}, noting that $m(\EE=2)=m(\EE=1)+1$. This is an example of how reduced correlator functions of a given type appear in the same way as we increase $\EE$.

The vanishing of the first three channels is indicative of the fact that, before absorption of $h^{\{k_i\}}_2$ (which contributed to all six channels), $h^{\{k_i\}}_1$ only encodes the three lowest dimension protected operators appearing in each superselection rule in \eqref{eq:3dsuperselect}-\eqref{eq:3dsuperselect}. Upon absorption of $h^{\{k_i\}}_2$, the redefined $h^{\{k_i\}}_1$ continues to describe twist $2\varepsilon-\Delta_{34}$ operators while the remaining operators previously captured by $h^{\{k_i\}}_2$ are packaged in $\TT^{\{k_i\}}$.

\subsection{Assembling superconformal blocks}
\label{superblockhowto}
With these ingredients, we can construct the superconformal blocks $\mathfrak{G}_\mathcal{X}^{\Delta_{12},\Delta_{34}}$ in Equation \eqref{eq:superblock} as follows. First, we decompose each channel function $A_{mn}^{k_{12},k_{34}}$ into a sum over contributions from each exchanged supermultiplet $\XX$ by writing 
\begin{align}
    A_{mn}^{k_{12},k_{34}}\left(U,V\right)=\sum_{\mathcal{X}\in (\OO_1\times \OO_2)\cap(\OO_3\times \OO_4)}A_{mn;\Delta_\XX',\ell_\XX'}^{k_{12},k_{34}}\left(U,V\right).
\end{align}
The labels $(\Delta_\XX',\ell_\XX')$ refer to quantum numbers in the highest R-symmetry channel of $\XX$, which will useful for our recursive generation of superblocks $\mathfrak{G}_\mathcal{X}^{\Delta_{12},\Delta_{34}}$. The separation in \eqref{eq:Amnsplit} and the channel equations \eqref{eq:AT1}-\eqref{eq:AE2h6} hold for each $A_{mn;\Delta_\XX,\ell_\XX}^{k_{12},k_{34}}$ individually and yield the sum of superconformal descendant primary blocks in the $\mathfrak{so}(\texttt{d})_R$ channel $[2n,2(m-n)]$, weighted by the coefficients $\mathcal{C}^{\mathcal{X},\Delta_{12},\Delta_{34}}_{\mathcal{O}_{\Delta,\ell,mn}}$.

The appearance of the reduced correlator functions $\TT^{\{k_i\}}$ and $h_i$ in each channel equation is suggestive of the fact that the $\mathfrak{so}(\texttt{d})_R$ channel equations are not independent and instead, interrelated by supersymmetry\footnote{Indeed, separately applying the bootstrap algorithm to the crossing equations of each channel function leads to numerical instabilities, as discussed for 3d $\NN=8$ theories in \cite{Chester:2014fya}.}. We note that for every supermultiplet $\XX$ in the superselection rules \eqref{eq:3dsuperselect}, \eqref{eq:4dsuperselect}, and \eqref{eq:6dsuperselect}, the $\mathfrak{so}(\texttt{d})_R$ channel with the highest value of $d_i$ (using the $[d_1,d_2]$ parameterization from the previous Subsection) is $[2m,0]$ and involves no more than one conformal block. Consider a supermultiplet $\XX$ with superconformal primary $\left(\Delta,\ell\right)$ and take the case where there is a block in this channel with quantum numbers $\left(\Delta',\ell'\right)$. 
\begin{align}
    A_{m\;m;\Delta',\ell'}^{k_{12},k_{34}}\left(z,\bar{z}\right)=&\;\frac{1}{\mathcal{Y}_{m}^{k_{12},k_{34}}}U^{2\varepsilon}\Delta_\varepsilon\left[\frac{\mathcal{T}^{\{k_i\}}_{\Delta',\ell'}\left(z,\bar{z}\right)}{U^{3(\varepsilon-1)}}\right]= U^{\frac{\Delta_{34}}{2}}\;G_{\Delta',\ell'}^{\Delta_{12},\Delta_{34}}\left(z,\bar{z}\right),
    \label{eq:topAT}
    \\
    \rightarrow \frac{\mathcal{T}^{\{k_i\}}_{\Delta',\ell'}\left(z,\bar{z}\right)}{U^{3(\varepsilon-1)}}=&\; \mathcal{Y}_{m}^{k_{12},k_{34}}\;\left(\Delta_{\varepsilon}\right)^{-1}\left[U^{\frac{\Delta_{34}}{2}-2\varepsilon}\;G_{\Delta',\ell'}^{\Delta_{12},\Delta_{34}}\left(z,\bar{z}\right)\right].
    \label{eq:reducedblockinversion}
\end{align}
In Section \ref{reducedblocks}, we will perform this inversion explicitly such to obtain a ``reduced block" $\TT^{\{k_i\}}_{\Delta,\ell}$. To derive full superblocks however, it will sufficient to substitute \eqref{eq:reducedblockinversion} into the channel equations and use recursion relations in Appendix \ref{chapter:Trecurrencerelations} to generate the full spectrum of superdescendant blocks in each channel. The coefficients $\mathcal{C}^{\mathcal{X},\Delta_{12},\Delta_{34}}_{\mathcal{O}_{\Delta,\ell,mn}}$ are read off as the overall factor multiplying each conformal block $G_{\Delta,\ell}^{\Delta_{12},\Delta_{34}}$. 

As an example, we will construct the $[2m-2,2]$ channel equation for a long superblock exchanged in $\langle \OO_{k_1}\OO_{k_2}\OO_{k_3}\OO_{k_1+k_2+k_3-4}\rangle$ in general dimensions. Long superblocks do not involve receive contributions from the single-variable functions $h^{\{k_i\}}_I$ so we will only need the channel expressions $A^{\{k_{i}\};\TT}_{mn;\Delta,\ell}$. Starting with the top R-symmetry channel equation in \eqref{eq:topAT} where the unique block in this channel has $(\Delta',\ell')=(\Delta+4,\ell)$, we can use Equation \eqref{eq:AT2} and the recurrence relation for $\frac{V-1}{U}\frac{\mathcal{T}^{\{k_i\}}}{U^{3(\varepsilon-1)}}$ in Equation \eqref{eq:Vm1rec} to find
\begin{align}
    &A^{\{k_{i}\}}_{m\;m-1;\Delta',\ell'}\left(z,\bar{z}\right)=\nonumber U^{\frac{\Delta_{34}}{2}}\Bigg(
    \\
    &\frac{(\Delta +3) (\Delta -2 \varepsilon +4)\left(\Delta _{12}-\Delta _{34}+2 \varepsilon \right)}{32 (\Delta -\varepsilon +3)}
    \nonumber\\
    &\times\frac{\left(\Delta -\Delta _{12}+\ell +4\right)\left(\Delta +\Delta _{12}+\ell +4\right) \left(\Delta +\Delta _{34}+\ell +4\right) \left(\Delta -\Delta _{34}+2 \varepsilon +\ell +2\right)}{ (\Delta -\varepsilon +4) \left(2 \varepsilon -\Delta _{34}\right) (\Delta +\ell +3) (\Delta +\ell +4)^2 (\Delta +\ell +5)}G^{\Delta_{12},\Delta_{34}}_{\Delta +5,\ell +1}\nonumber \\
    +&\frac{\left(\Delta _{12}-\Delta _{34}+2 \varepsilon \right) \left(-\Delta -\Delta _{34}+4 \varepsilon +\ell -4\right)}{2 \left(2 \varepsilon -\Delta _{34}\right) \left(-\Delta -\Delta _{34}+2 \varepsilon +\ell -2\right)}G^{\Delta_{12},\Delta_{34}}_{\Delta +3,\ell +1}\nonumber \\
    +&\frac{\Delta _{12} \left(\Delta _{12}-\Delta _{34}+2 \varepsilon \right)}{2 \left(2 \varepsilon -\Delta _{34}\right) \left(4 \varepsilon -\Delta _{34}\right)}\nonumber \\
    &\times\Bigg(\frac{\Delta _{34} \left(\Delta _{34}-6 \varepsilon +2\right) \left((\Delta +2) (\Delta -2 \varepsilon +4)+\ell ^2+2 \varepsilon  \ell \right)}{(\Delta +\ell +2) (\Delta +\ell +4) (-\Delta +2 \varepsilon +\ell -4) (-\Delta +2 \varepsilon +\ell -2)}
    \nonumber \\
    &\;\;\;\;\;\;-\frac{(\Delta -\ell+2) (\Delta -2 \varepsilon +\ell +4) (\Delta +2 \varepsilon +\ell +2) (\Delta -4 \varepsilon -\ell +4)}{(\Delta +\ell +2) (\Delta +\ell +4) (-\Delta +2 \varepsilon +\ell -4) (-\Delta +2 \varepsilon +\ell -2)}\Bigg)G^{\Delta_{12},\Delta_{34}}_{\Delta +4,\ell }\nonumber \\
    +&\;\frac{\ell  \left(\Delta _{12}-\Delta _{34}+2 \varepsilon \right) (2 \varepsilon +\ell -1) \left(\Delta +\Delta _{34}-2 \varepsilon +\ell +4\right)}{2 \left(2 \varepsilon -\Delta _{34}\right) \left(\Delta +\Delta _{34}+\ell +2\right) (\varepsilon +\ell -1) (\varepsilon +\ell )} G^{\Delta_{12},\Delta_{34}}_{\Delta +3,\ell -1}
    \nonumber \\
    +&\frac{(\Delta +3) \ell (2 \varepsilon +\ell -1) (\Delta -2 \varepsilon +4)\left(\Delta _{12}-\Delta _{34}+2 \varepsilon \right)\left(\Delta -2 \varepsilon -\ell +4+\Delta _{12}\right)}{32 \left(2 \varepsilon -\Delta _{34}\right)(\Delta -\varepsilon +3) (\Delta -\varepsilon +4) }
    \nonumber \\
    &\times\frac{\left(\Delta -2 \varepsilon -\ell +4-\Delta _{12}\right)\left(\Delta -\ell+2-\Delta _{34}\right) \left(\Delta-2 \varepsilon -\ell +4 +\Delta _{34}\right)}{ (\varepsilon +\ell -1) (\varepsilon +\ell ) (\Delta -2 \varepsilon -\ell +3) (\Delta -2 \varepsilon -\ell +4)^2 (\Delta -2 \varepsilon -\ell +5)}G^{\Delta_{12},\Delta_{34}}_{\Delta +5,\ell -1}\Bigg).
\end{align}
This second-highest channel expression already takes a complicated form and we refer the reader to the \texttt{Mathematica} file that accompanied \cite{Woolley:2026cii} for the channel calculations for $\langle\OO_2\OO_2\OO_k\OO_k\rangle$ and $\langle\OO_2\OO_3\OO_k\OO_{k+1}\rangle$. One noteworthy feature is the overall factor of $\Delta_{12}$ in front of the $(\Delta+4,\ell)$ block, which is responsible for the absence of this operator in correlators $\langle\OO_k\OO_k\OO_l\OO_l\rangle$ with the stricter Bose selection rules discussed earlier in this Section.

As described in Section \ref{E1}, superconformal blocks are defined only up to a multiplicative constant and that as a convention, we choose the constant such that the superconformal primary block coefficient is equal to one. While we did not include this factor above for brevity, to implement this convention for long superblocks we would multiply all $A^{\{k_{i}\}}_{mn;\Delta',\ell'}$ with the factor 
\begin{align}
    &\NN_{\text{long}}=\nonumber\\
    &\frac{\left(\Delta+\ell +\Delta _{34}\right) \left(\Delta+\ell +2+\Delta _{34}\right) \left(\Delta-\ell-2 \varepsilon +2+\Delta _{34}\right) \left(\Delta-\ell-2 \varepsilon  +\Delta _{34}\right)}
    {\left(\Delta-\ell -4 \varepsilon  +4+\Delta _{34}\right) \left(\Delta -4 \varepsilon -\ell +2+\Delta _{34}\right) \left(\Delta-2 \varepsilon +\ell +2+\Delta _{34}\right) \left(\Delta -2 \varepsilon +\ell +4+\Delta _{34}\right)}.
\end{align}

Care needs to be taken when applying this procedure to the protected multiplets in each SCFT. Naively carrying out our procedure using the quantum numbers appearing in Equations \eqref{eq:3dsuperselect},\eqref{eq:4dsuperselect},\eqref{eq:6dsuperselect} can lead to divergent coefficients $\mathcal{C}^{\mathcal{X},\Delta_{12},\Delta_{34}}_{\mathcal{O}_{\Delta,l,mn}}$, operators with unphysical twists, and non-unitary operators with negative block coefficients. Moreover, our ability to absorb single-variable contributions $h^{\{k_i\}}_I$ via redefinitions of $\TT^{\{k_i\}}$ varies with $\varepsilon$ and in the following Subsections, we will need to specify these contributions case-by-case. 

All of these issues are canceled by $\varepsilon$-dependent properties of conformal blocks and the correct organization of the single-variable functions $h^{\{k_i\}}_I$. For brevity, we will only briefly describe the subtleties and single-variable contributions in each case and instead, explicitly implement these procedures for all superblocks exchanged in four-point functions of the form $\langle\OO_2\OO_2\OO_k\OO_{k}\rangle$ and $\langle\OO_2\OO_3\OO_k\OO_{k+1}\rangle$ in the ancilliary \texttt{Mathematica} notebook of \cite{Woolley:2026cii}. In each case we will omit the twist $2\varepsilon-\Delta_{34}$ semi-short multiplets which lie at the unitarity bound of a long multiplet and are understood to contain conserved higher-spin currents which are only present in non-interacting theories \cite{Maldacena:2011jn}.

Correlators with $\EE>1$ will generically exchange protected low-twist supermultiplets $\XX$ which do not have a block in the $[2m,0]$ channel, such that the RHS of Equation \eqref{eq:topAT} is zero. Using properties of the Jack polynomials described in Appendix \ref{chapter:jackpolys}, one finds that the space of solutions to the equation
\begin{align}
    \Delta_\varepsilon\left[\frac{\mathcal{T}^{\{k_i\}}_{\Delta,\ell}\left(z,\bar{z}\right)}{U^{3(\varepsilon-1)}}\right]=0,
\end{align}
is spanned by restricted expansions of Jack polynomials which can only realize twist $-\Delta_{34}$ and $2\varepsilon-\Delta_{34}$. Since such operators never appear in the second and third highest channels $[2m-2,2],$ and $[2m-4,4]$, we conclude that $\mathcal{T}^{\{k_i\}}_{\Delta,\ell}$ does not encode the supermultiplet $\XX$. Instead, such multiplets are captured entirely by $h^{\{k_i\}}_1$, in direct analogy to the superblocks appearing in $\EE=1$ correlators.

\subsubsection*{6d $\NN=(2,0)$}

For 6d $\NN=(2,0)$, we will follow the example of \cite{Beem:2015aoa} by absorbing $h^{\{k_{i}\}}_2$ into $\TT^{\{k_{i}\}}$ and $h^{\{k_{i}\}}_1$. We summarize the contributions $A^{\{k_{i}\};f}_{mn;\Delta,\ell}$ that contribute to each $\mathfrak{G}_\mathcal{X}^{\Delta_{12},\Delta_{34}}$ in Table \ref{6dshortAtable}, again in terms of the parameter $p(\EE=2)=k_1+k_2-4\equiv p$. As a check, we independently derived the 6d $\NN=(2,0)$ superblocks for all multiplets in $\langle\OO_{2}\OO_{2}\OO_{k}\OO_{k}\rangle$ and $\langle\OO_{2}\OO_{3}\OO_{k}\OO_{k+1}\rangle$ using the small $z,\bar{z}$ expansion strategy introduced in \cite{Chester:2014fya} and found perfect agreement with the blocks derived from the reduced correlator organization described in this section.
\begin{table}[H]
\begin{tabular}{|l||l|l|l|l|}
\hline $\mathfrak{osp}(8^*|4)$ multiplet $\XX$& $A^{\{k_{i}\};\TT}_{mn;\;\Delta',\ell'}$ & $A^{\{k_{i}\};h_1}_{mn;\;\ell'}$  \\
\hline \hline 
$\mathcal{L}[p,0]_{\Delta\geq 2p+6+\ell,\ell}$ & $A^{\{k_{i}\};\TT}_{mn;\;\Delta+4,\ell}$ & --- \\
\hline $\mathcal{B}[p,2]_{2p+8+\ell,\ell}$ & $A^{\{k_{i}\};\TT}_{mn;\;2p+11+\ell,\ell+1}$ & --- \\
\hline $\mathcal{B}[p+2,0]_{2p+8+\ell,\ell}$ & $A^{\{k_{i}\};\TT}_{mn;\;2p+10+\ell,\ell+2}$ & $A^{\{k_{i}\};h_1}_{mn;\;2p+8+\ell,\ell+4}$  \\
\hline $\mathcal{D}[p,4]_{2p+8,0}$ & $A^{\{k_{i}\};\TT}_{mn;\;2p+10,0}$ & --- \\
\hline $\mathcal{D}[p+2,2]_{2p+8,0}$ & $A^{\{k_{i}\};\TT}_{mn;\;2p+9,1}$ & $A^{\{k_{i}\};h_1}_{mn;\;2p+7,3}$  \\
\hline $\mathcal{D}[p+4,0]_{2p+8,0}$ & $A^{\{k_{i}\};\TT}_{mn;\;2p+8,0}$ & $A^{\{k_{i}\};h_1}_{mn;\;2p+6,2}$  \\
\hline $\mathcal{D}[p,2]_{2p+4,0}$ & --- & $A^{\{k_{i}\};h_1}_{mn;\;2p+5,1}$ \\
\hline $\mathcal{D}[p+2,0]_{2p+4,0}$ & --- & $A^{\{k_{i}\};h_1}_{mn;\;2p+4,0}$  \\
\hline
$\mathcal{D}[p,0]_{2p,0}$ & --- & $\delta_{m,p}\delta_{n,p}$ \\
\hline
\end{tabular}
\caption{The contribution of different kinds of channel functions $A^{\{k_{i}\}}_{mn;\Delta',\ell'}$ to superblocks $\mathfrak{G}_\mathcal{X}^{\Delta_{12},\Delta_{34}}$ in 6d $\NN=(2,0)$ correlators $\langle\OO_{k_1}\OO_{k_2}\OO_{k_3}\OO_{k_1+k_2+k_3-4}\rangle$.}
\label{6dshortAtable}
\end{table}

\subsubsection*{4d $\NN=4$}
The $\varepsilon=1$ case is the most involved, in that plugging in the semi-short quantum numbers appearing in Equation \eqref{eq:4dsuperselect} into $A^{\{k_{i}\};\TT}_{mn;\Delta,\ell}$ will give rise to various spurious superdescendants with negative block coefficients and non-unitary values of the twist $t=\Delta-\ell$. Neither of the single-variable functions $h^{\{k_i\}}_I$ can be completely absorbed into $\TT^{\{k_i\}}$ through redefinitions like \eqref{eq:Tredef} and their contributions must be intricately tuned to cancel unphysical contributions from $A^{\{k_{i}\};\TT}_{mn}$. This case is also the most well-documented, starting with \cite{Dolan:2001tt,Dolan:2004mu,Nirschl:2004pa} and implemented in several bootstrap studies, e.g. in \cite{Beem:2013qxa,Alday:2014qfa,Beem:2016wfs,Bissi:2020jve}. For this reason and for brevity, we will not translate the formalism of \cite{Nirschl:2004pa} into our generalization of that in \cite{Dolan:2004mu} and merely state that both languages are equivalent\footnote{We refer the reader to Appendix 7.3 of \cite{Dolan:2004mu} which demonstrates this more explicitly for $\langle\OO_{2}\OO_{2}\OO_{2}\OO_{2}\rangle$.}. We will briefly outline their analogue of the reduced correlators $h^{\{k_i\}}_I$ in Subsection \ref{4dreducedblocks}. For the reader's convenience, we also include an implementation of our formulae for an arbitrary long block in $\langle\OO_{k_1}\OO_{k_2}\OO_{k_3}\OO_{k_1+k_2+k_3-4}\rangle$ in the ancilliary \texttt{Mathematica} file associated with \cite{Woolley:2026cii}. This will be useful for accessing superconformal descendant data which is harder to read off in reduced block decompositions.

\subsubsection*{3d $\NN=8$}
\label{3dsuperblocks}
When $\varepsilon=\frac{1}{2}$, the redefinition of \eqref{eq:Tredef} completely eliminates the single-variable function $h^{\{k_i\}}_2$, as described in Section 6.2.1 of \cite{Dolan:2004mu}. This transfers the contributions of certain protected multiplets to $\TT^{\{k_i\}}$. With these ingredients, we summarize the contributions $A^{\{k_{i}\};f}_{mn;\Delta,\ell}$ that contribute to each $\mathfrak{G}_\mathcal{X}^{\Delta_{12},\Delta_{34}}$ in Table \ref{3dAtable} and implement this in the ancillary \texttt{Mathematica} file accompanying \cite{Woolley:2026cii}. Upon converting between conventions, we found that all of our results exactly matched those used in the multi-correlator bootstrap study in \cite{Agmon:2019imm}, which the authors derived using the method in \cite{Chester:2014fya}\footnote{We thank Shai Chester for sharing a \texttt{Mathematica} notebook with these results.}.

\begin{table}[H]
\begin{tabular}{|l||l|l|l|l|}
\hline $\mathfrak{osp}(8|4)$ multiplet multiplet $\XX$& $A^{\{k_{i}\};\TT}_{mn;\;\Delta',\ell'}$ & $A^{\{k_{i}\};h_1}_{mn;\;\ell'}$  \\
\hline \hline 
$\left(A,0\right)^{[0,0,p,0]}_{\Delta\geq p/2+1+\ell,\ell}$ & $A^{\{k_{i}\};\TT}_{mn;\;\Delta+4,\ell}$& ---   \\
\hline $\left(A,2\right)^{[0,1,p,0]}_{p/2+2+\ell,\ell}$ & $A^{\{k_{i}\};\TT}_{mn;\;p/2+5+\ell,\ell+1}$& ---  \\
\hline
$\left(A,+\right)^{[0,0,p+2,0]}_{p/2+2+\ell,\ell}$ & $A^{\{k_{i}\};\TT}_{mn;\;p/2+4+\ell,\ell+2}$& ---  \\
\hline $\left(B,2\right)^{[0,2,p,0]}_{p/2+2,0}$ & $A^{\{k_{i}\};\TT}_{mn;\;p/2+4,0}$ & ---  \\
\hline $\left(B,2\right)^{[0,1,p+2,0]}_{p/2+2,0}$ & $A^{\{k_{i}\};\TT}_{mn;\;p/2+3,1}$ & ---   \\
\hline $\left(B,+\right)^{[0,0,p+4,0]}_{p/2+2,0}$ & $A^{\{k_{i}\};\TT}_{mn;\;p/2+2,0}$ & ---  \\
\hline $\left(B,2\right)^{[0,1,p-2,0]}_{p/2+1,0}$ & --- & $A^{\{k_{i}\};h_1}_{mn;\;p/2+2,1}$  \\
\hline $\left(B,+\right)^{[0,0,p+2,0]}_{p/2+1,0}$ & --- & $A^{\{k_{i}\};h_1}_{mn;\;p/2+1,0}$ \\
\hline 
$\left(B,+\right)^{[0,0,p,0]}_{p/2,0}$ & --- & $\delta_{m,p}\delta_{n,p}$  \\
\hline
\end{tabular}
\caption{The contribution of different kinds of channel functions $A^{\{k_{i}\}}_{mn;\Delta',\ell'}$ to superblocks $\mathfrak{G}_\mathcal{X}^{\Delta_{12},\Delta_{34}}$ in 3d $\NN=8$ correlators $\langle\OO_{k_1}\OO_{k_2}\OO_{k_3}\OO_{k_1+k_2+k_3-4}\rangle$.}
\label{3dAtable}
\end{table}

\section{Reduced superblocks}
\label{reducedblocks}
In this section, we demonstrate that for each $\varepsilon$, one can explicitly evaluate \eqref{eq:reducedblockinversion} to express the reduced block $\mathcal{T}^{\{k_i\}}_{\Delta,\ell}$ in terms of an ordinary $2\left(\varepsilon+1\right)$-dimensional bosonic block. If one can correctly assign $\mathcal{T}^{\{k_i\}}_{\Delta,\ell}$ and the single-variable reduced blocks $h^{\{k_i\}}_{1,\ell}$ defined in Equation \eqref{eq:h1at} with the multiplets appearing in $\langle \OO_{k_1}\OO_{k_2}\OO_{k_3}\OO_{k_1+k_2+k_3-4}\rangle$, one can potentially study four-point correlators $\langle \OO_{k_1}\OO_{k_2}\OO_{k_3}\OO_{k_1+k_2+k_3-4}\rangle$ in terms of a substantially simpler block expansion.

To derive a block expansion of the two-variable reduced correlator $\TT^{\{k_i\}}$, we will return to Equation \eqref{eq:reducedblockinversion} which arose from the universal highest R-symmetry channel $[2m,0]$ containing no more than one conformal block. We eschew difficulties interpreting the operator $\Delta_\varepsilon$ by expanding the conformal block $G_{\Delta,\ell}^{\Delta_{12},\Delta_{34}}$ in Jack polynomials $P^{(\varepsilon)}_{a,b}$, which are eigenfunctions of $\Delta_\varepsilon$. In particular, after absorbing the factor of $\mathcal{Y}_{m}^{k_{12},k_{34}}$ for later convenience, we have that 
\begin{align}
    \mathcal{T}^{\{k_i\}}_{\Delta,\ell}\left(U,V\right)=&\;U^{3(\varepsilon-1)}\left(\Delta_{\varepsilon}\right)^{-1}\left[U^{\frac{\Delta_{34}}{2}-2\varepsilon}\;G_{\Delta,\ell}^{\Delta_{12},\Delta_{34}}\left(U,V\right)\right]\nonumber \\
    =&\:U^{3(\varepsilon-1)}\left(\Delta_\varepsilon\right)^{-1}\left[U^{\frac{\Delta_{34}}{2}-2\varepsilon}(-1)^{\ell}\sum_{m=0}^\infty\sum_{n=0}^\infty \;r_{m,n;\Delta,\ell}^{\Delta_{12},\Delta_{34}}\;P^{(\varepsilon)}_{\frac{\Delta+\ell}{2}+m,\frac{\Delta-\ell}{2}+n}\left(z,\bar{z}\right)\right].
\end{align}
Using properties of Jack polynomials that we summarize in Appendix \ref{chapter:jackpolys} and in particular, the non-trivial relation 
\begin{align}
    &\frac{r_{m,n;\Delta,\ell}^{\Delta_{12},\Delta_{34}}}{\left(\frac{\Delta+\ell}{2}+m+\frac{\Delta_{34}}{2}-\varepsilon+1\right)_{\varepsilon-1}\left(\frac{\Delta-\ell}{2}+n+\frac{\Delta_{34}}{2}-2\varepsilon+1\right)_{\varepsilon-1}}=\nonumber \\
    &\hspace{3cm}\frac{\Gamma \left(\frac{1}{2} \left( \Delta-\ell -4 \varepsilon +\Delta _{34}+2\right)\right) \Gamma \left(\frac{1}{2} \left(\Delta+\ell -2 \varepsilon +\Delta _{34}+2\right)\right)}{\Gamma \left(\frac{1}{2} \left(\Delta+\ell +\Delta _{34}\right)\right) \Gamma \left(\frac{1}{2} \left(\Delta-\ell -2 \varepsilon +\Delta _{34}\right)\right)}\;r_{m,n;\Delta,\ell}^{\Delta_{12},\Delta_{34}-2\left(\varepsilon-1\right)},
\end{align}
obeyed by the expansion coefficients $r_{m,n;\Delta,\ell}^{\Delta_{12},\Delta_{34}}$ written explicitly in Equation \eqref{eq:rcoeff}, we find that we can express the two-variable reduced block as
\newpage
\begin{align}
    &\mathcal{T}^{\{k_i\}}_{\Delta,\ell}\left(U,V\right)=\nonumber \\
    &\frac{\Gamma \left[\frac{1}{2} \left(\Delta+\ell -2 \varepsilon +\Delta _{34}+2\right)\right]\Gamma \left[\frac{1}{2} \left( \Delta-\ell -4 \varepsilon +\Delta _{34}+2\right)\right]}{\Gamma \left[\frac{1}{2} \left(\Delta+\ell +\Delta _{34}\right)\right] \Gamma \left[\frac{1}{2} \left(\Delta-\ell-2 \varepsilon +\Delta _{34}\right)\right]}\;U^{\frac{\Delta_{34}}{2}+\varepsilon-3}\;G_{\Delta,\ell}^{\Delta_{12},\Delta_{34}-2(\varepsilon-1)}\left(U,V\right).
\label{eq:Tat}
\end{align}
This resembles the conformal block one would expect in a correlator in a kinematical configuration with $(\tilde{\Delta}_{12},\tilde{\Delta}_{34})=(\Delta_{12},\Delta_{34}-2\left(\varepsilon-1\right))$. This mirrors our result for the single-variable reduced blocks $h^{\{k_i\}}_{1,\ell}$ in Equation \eqref{eq:h1at}.

The non-trivial kernel of $\Delta_\varepsilon$ makes one question the uniqueness of the reduced block $\mathcal{T}^{\{k_i\}}_{\Delta,\ell}$. We constructed $\mathcal{T}^{\{k_i\}}_{\Delta,\ell}$ as the inhomogeneous solution to the operator Equation \eqref{eq:topAT} and any additional reduced block $\tilde{\mathcal{T}}^{\{k_i\}}_{\Delta,\ell}$ would be a homogeneous solution satisfying
\begin{align}
    \Delta_\varepsilon\left[\frac{\tilde{\mathcal{T}}^{\{k_i\}}_{\Delta,\ell}\left(z,\bar{z}\right)}{U^{3(\varepsilon-1)}}\right]=0.
\end{align}
Solutions to this equation involve the restricted Jack polynomial expansions that gave rise to $h^{\{k_i\}}_{1,\ell}(z)$ in Appendix \ref{chapter:hrecurrencerelations} and inserting these into the other channels generates unphysical twist $2\varepsilon-\Delta_{34}$ and twist $-\Delta_{34}$ blocks. Phrased differently, Section \ref{E2} and Appendices \ref{chapter:hrecurrencerelations} and \ref{chapter:Trecurrencerelations} demonstrated through recursion relations for the five remaining channel equations that the original contributions $\mathcal{T}^{\{k_i\}}_{\Delta,\ell}$ and $h^{\{k_i\}}_{1,\ell}(z)$ gives rise to the correct spectrum of conformal primaries in each channel (for each supermultiplet), so we conclude $\tilde{\mathcal{T}}^{\{k_i\}}_{\Delta,\ell}=0$ for physical four-point correlators. The idea is then that one can expand the two-variable reduced correlator $\TT^{\{k_i\}}$ in a block decomposition
\begin{align}
    \TT^{\{k_i\}}(U,V)=\sum_{\mathcal{X}\in (\OO_1\times \OO_2)\cap(\OO_3\times \OO_4)}\lambda_{k_1 k_2 \mathcal{X}}\lambda_{k_3 k_4 \mathcal{X}}\;\NN_{\XX}\TT^{\{k_i\}}_{\Delta_\XX,\ell_\XX}\left(z\right),
\end{align}
where $\NN_\XX$ is the superblock normalization constant described previously. The R-symmetry channel equations in Subsection \ref{E2Rchannels} and the recursion relations in Appendices \ref{chapter:Trecurrencerelations} and \ref{chapter:hrecurrencerelations} justify that these reduced blocks encode full superblocks and that in principle, no constraints should be lost by bootstrapping the functions $\TT^{\{k_i\}}$ and $h^{\{k_i\}}_1$. 

\subsection{6d $\NN=(2,0)$}
\label{6dreducedblocks}
When $\varepsilon=2$, the decomposition of solutions to the superconformal Ward identities for $\EE=2$ in Section \ref{DGSdecomp} takes the form
\begin{align}
    \GG^{\{k_i\}}\left(U,V;\sigma,\tau\right)=&\;U^4\Delta_{2}\left[\left(z\alpha-1\right)\left(z\bar{\alpha}-1\right)\left(\bar{z}\alpha-1\right)\left(\bar{z}\alpha-1\right)\frac{\TT^{\{k_i\}}\left(U,V\right)}{U^5}\right]\nonumber \\
    +&\;\sum_{I=1}^{2}U^{2I}\sigma^{I-1}F_{I}^{\{k_{i}\}}\left(z,\bar{z};\alpha,\bar{\alpha}\right).
    \label{eq:6dDGSdecomp}
\end{align}
According to Equation \eqref{eq:Tat}, the reduced correlator $\TT^{\{k_i\}}$ can be expanded in the reduced blocks
\begin{align}
    &\mathcal{T}^{\{k_i\}}_{\Delta,\ell}\left(U,V\right)=\frac{4}{\left(\Delta+\ell+\Delta _{34}-2\right)\left(\Delta-\ell+\Delta _{34} -6\right)}\;U^{\frac{\Delta_{34}}{2}-1}\;G_{\Delta,\ell}^{\Delta_{12},\Delta_{34}-2}\left(U,V\right).
\label{eq:Tat6d}
\end{align}
This expression generalizes the $\langle \OO_2\OO_2\OO_p\OO_p\rangle$ result in \cite{Beem:2015aoa,Alday:2020tgi} derived using a quadratic Casimir commutation relation in \cite{Dolan:2011dv}. In writing Equation \eqref{eq:6dDGSdecomp}, we eliminated $h^{\{k_i\}}_{2}$ using the redefinitions \eqref{eq:Tredef} and 
\begin{align}
    h^{\{k_i\}}_{1}(z)\rightarrow h^{\{k_i\}}_{1}(z)+f(z),
\end{align}
where $f(z)$ is chosen such that $\partial_zf(z)=-z^2\partial_zh^{\{k_i\}}_2(z)$. The remaining function $h^{\{k_i\}}_{1}$ naturally encodes the operators listed in Section \ref{DGSdecomp} that contribute to the $\WW_\mathfrak{g}$ algebra under the twist. Indeed, one could have derived the $\varepsilon=2$ single-variable reduced block
\begin{align}
    h^{\{k_i\}}_{1,\ell}(z)
    =&\;\frac{-1}{\ell +1}z^{\frac{\Delta _{34}}{2}-1}g^{\Delta_{12},\Delta_{34}-2}_{\ell+4-\Delta_{34},\ell}(z),
\label{eq:h1at6d}
\end{align}
by directly integrating the relation
\begin{align}
    \GG^{\{k_i\}}\left(z,\bar{z};\bar{z}^{-1},\bar{z}^{-1}\right)=-z^2\partial_zh^{\{k_i\}}_1(z),
\label{eq:6dtwistedG}
\end{align}
and relating it to the twisted block decomposition of $\GG^{\{k_i\}}\left(z,\bar{z};\bar{z}^{-1},\bar{z}^{-1}\right)$ shown in \cite{Woolley:2025qbd}. With these ingredients in place, we summarize the assignment of reduced blocks for each supermultiplet in Table \ref{6dreducedblocktable}.

\begin{table}[H]
\begin{tabular}{|l||l|l|l|l|}
\hline $\mathfrak{osp}(8^*|4)$ multiplet $\XX$ & $\TT^{\{k_i\}}_{\Delta',\ell'}$ & $h^{\{k_i\}}_{1,\ell'}$ & $\NN_\XX$\\
\hline \hline 
$\mathcal{L}[p,0]_{\Delta,\ell}$ & $\TT^{\{k_i\}}_{\Delta+4,\ell}$ & --- & $\frac{\left(\Delta+\ell +\Delta _{34} +2\right)\left(\Delta-\ell+\Delta _{34}-2\right)}{\left(\Delta+\ell +\Delta _{34} -2\right)\left(\Delta -\ell+\Delta _{34} -6\right)}$ \\
\hline $\mathcal{B}[p,2]_{2p+8+\ell,\ell}$ & $\TT^{\{k_i\}}_{2p+11+\ell,\ell+1}$ & --- & $\frac{2 (\ell +2) (\ell +5)}{(\ell +1) (\ell +4)}$ \\
\hline $\mathcal{B}[p+2,0]_{2p+8+\ell,\ell}$ & $\TT^{\{k_i\}}_{2p+10+\ell,\ell+2}$ & $h^{\{k_i\}}_{1,\ell+4}$ & $\frac{2 \left(4-\Delta _{34}\right) (\ell +3)}{\left(\Delta _{12}-\Delta _{34}+4\right) (\ell +1)}$ \\
\hline $\mathcal{D}[p,4]_{2p+8,0}$ & $\TT^{\{k_i\}}_{2p+10,0}$ & --- & $\frac{8}{3}$\\
\hline $\mathcal{D}[p+2,2]_{2p+8,0}$ & $\TT^{\{k_i\}}_{2p+9,1}$ & $h^{\{k_i\}}_{1,3}$ & $\frac{4 \left(4-\Delta _{34}\right)}{\Delta _{12}-\Delta _{34}+4}$ \\
\hline $\mathcal{D}[p+4,0]_{2p+8,0}$ & $\TT^{\{k_i\}}_{2p+8,0}$ & $h^{\{k_i\}}_{1,2}$ & $\frac{4 \left(8-\Delta _{34}\right) \left(6-\Delta _{34}\right)}{\left(\Delta _{12}-\Delta _{34}+4\right) \left(\Delta _{12}-\Delta _{34}+8\right)}$ \\
\hline $\mathcal{B}[p,0]_{2p+4+\ell,\ell}$ & --- & $h^{\{k_i\}}_{1,\ell+2}$ & $\frac{\ell +3}{\ell +1}$\\
\hline $\mathcal{D}[p,2]_{2p+4,0}$ & --- & $h^{\{k_i\}}_{1,1}$ & 2 \\
\hline $\mathcal{D}[p+2,0]_{2p+4,0}$ & --- & $h^{\{k_i\}}_{1,0}$ & $\frac{2 \left(4 -\Delta _{34}\right)}{\Delta _{12}-\Delta _{34}+4 }$ \\
\hline
$\mathcal{D}[p,0]_{2p,0}$ & --- & $h^{\{k_i\}}_{1,-2}$ & 1 \\
\hline
\end{tabular}
\caption{The normalized contributions of two-variable and single-variable reduced blocks to $\TT^{\{k_i\}}$ and $h^{\{k_i\}}_{1}$ in 6d $\NN=(2,0)$ extremality $\EE=2$ correlators.}
\label{6dreducedblocktable}
\end{table}

\subsubsection*{Alternative formulation}
The decomposition of $\GG^{\{k_i\}}$ in \eqref{eq:6dDGSdecomp} is not unique, in that one can clearly add and subtract terms to $\TT^{\{k_i\}}$ and $h^{\{k_i\}}_1$ which vanish upon applying the chiral algebra twist in \eqref{eq:6dtwistedG}. While the form \eqref{eq:6dDGSdecomp} is convenient for conformal block decompositions of the reduced correlators $\TT^{\{k_i\}}$ and $h^{\{k_i\}}_1$, we can make contact with holographic studies in \cite{Rastelli:2017ymc,Zhou:2017zaw,Alday:2020lbp,Alday:2020tgi,Behan:2021pzk} by writing 
\begin{align}
\mathcal{G}^{\{k_i\}}\left(U,V;\sigma,\tau\right)=\mathcal{F}^{\{k_i\}}\left(U,V;\sigma,\tau\right)+\Upsilon\circ\mathcal{H}^{\{k_i\}}\left(U,V;\sigma,\tau\right).
\label{eq:RZdecomp}
\end{align}
 The $\mathcal{F}^{\{k_i\}}$ contribution is a 6d uplift of the $\WW$-algebra correlator arising from the construction in \cite{Beem:2014kka} and can be fixed exactly, as elaborated upon in \cite{Woolley:2025qbd}. The $\Upsilon\circ\mathcal{H}^{\{k_i\}}$ contribution encodes both $\WW$-algebra and non-$\WW$-algebra data and vanishes exactly upon twisting. The differential operator $\Upsilon$ is defined in \cite{Dolan:2004mu} (with typos corrected in \cite{Rastelli:2017ymc}) to take the form\footnote{The authors of \cite{Rastelli:2017ymc} not only corrected typos in \cite{Dolan:2004mu}, but also modified the definition of $\Upsilon$ such that the reduced correlator $\TT$ differs from that in \cite{Dolan:2004mu,Beem:2015aoa} by a factor $U^5$.}
\begin{align}
\Upsilon & =\sigma^2 \mathcal{D}^{\prime} U V+\tau^2 \mathcal{D}^{\prime} U+\mathcal{D}^{\prime} V-\sigma \mathcal{D}^{\prime} V(U+1-V)-\tau \mathcal{D}^{\prime}(U+V-1)-\sigma \tau \mathcal{D}^{\prime} U(V+1-U), \nonumber \\
\mathcal{D}^{\prime} & =D_2-\frac{2}{V}\left(D_0^{+}-D_1^{+}+2 \partial_\sigma \sigma\right) \tau \partial_\tau+\frac{2}{U V}\left(-V D_1^{+}+2\left(V \partial_\sigma \sigma+\partial_\tau \tau-1\right)\right)\left(\partial_\sigma \sigma+\partial_\tau \tau\right), \nonumber \\
D_2 & =\partial_z \partial_{\bar{z}}-\frac{2}{z-\bar{z}}\left(\partial_z-\partial_{\bar{z}}\right), \quad D_0^{+}=\partial_z+\partial_{\bar{z}}, \quad D_1^{+}=z \partial_z+\bar{z} \partial_{\bar{z}}.
\label{eq:diffops}
\end{align}
The form of $\Upsilon$ implies that the function $\mathcal{H}^{\{k_i\}}$ is a polynomial in $\sigma$ and $\tau$ of degree 2 less than $\mathcal{G}^{\{k_i\}}$ and we can expand it in $U,V$-dependent reduced correlators as
\begin{align}
    \HH^{\{k_i\}}(U,V;\sigma,\tau)=\sum_{I=0}^{\EE-2}\sum_{J=0}^{\EE-2-I}U^{2I}\left(\frac{U}{V}\right)^{2J}\sigma^I\tau^J\HH^{\{k_i\}}_{I,J}\left(U,V\right).
\end{align}
These two arrangements of $\GG^{k_i}$ have different properties that are technically practical for different applications. While the reduced correlators $\TT^{k_i}$ and $h^{k_i}_1$ in \eqref{eq:6dDGSdecomp} admit reduced block decompositions, they do not individually satisfy crossing symmetry. By explicitly acting with the differential operator $\Delta_2$ in Equation \eqref{eq:6dDGSdecomp}, we use the linearly independent monomials in $\alpha,\bar{\alpha}$ to algebraically eliminate all derivatives of $\TT^{\{k_i\}}$. Then, imposing the chiral algebra crossing equation on Equation \eqref{eq:6dtwistedG} eliminates the remaining derivatives of $h^{\{k_i\}}_1$, yielding the reduced $1\leftrightarrow3$ crossing equation
\begin{align}
    \TT^{k_1k_2k_3k_4}\left(U,V\right)-&\frac{U^4}{V^4}\TT^{k_3k_2k_1k_4}\left(V,U\right)=\nonumber\\
    &-U^3\left(\frac{h^{k_1k_2k_3k_4}_1(z)-h^{k_1k_2k_3k_4}_1(\bar{z})}{\left(z-\bar{z}\right)^3}-\frac{U}{V}\frac{h^{k_3k_2k_1k_4}_1(1-z)-h^{k_3k_2k_1k_4}_1(1-\bar{z})}{\left(z-\bar{z}\right)^3}\right).
\label{eq:6dreducedcrossing}
\end{align}
By contrast, the terms $\FF^{\{k_i\}}$
and $\HH^{\{k_i\}}$ individually satisfy their own crossing equations. For $\FF^{\{k_i\}}$ this follows from the crossing symmetry of the underlying $\WW$-algebra correlator, while we can use the crossing properties of the differential operator $\Upsilon$ derived in \cite{Rastelli:2017ymc} to deduce that for general $\EE$,
\begin{align}
\HH^{k_1k_2k_3k_4}_{I,J}\left(U,V\right)=\HH^{k_2k_1k_3k_4}_{J,I}\left(\frac{U}{V},\frac{1}{V}\right)=\left(\frac{U}{V}\right)^4\HH^{k_3k_2k_1k_4}_{I,\EE-2-I-J}\left(V,U\right).
\label{eq:6dHcross}
\end{align}
These relations may help in determining reduced blocks for $\EE>2$. 

Another benefit of the decomposition in \eqref{eq:RZdecomp} is its simplification of holographic calculations. It was observed in \cite{Rastelli:2017ymc} that with this organization, the Mellin transformation of $\FF^{\{k_i\}}$ can be discarded while reduced correlator functions $\HH^{\{k_i\}}_{I,J}$ can be transformed into a relatively simple reduced Mellin amplitude in the examples $\langle\OO_k\OO_k\OO_k\OO_k\rangle$ for $k=2,3,4$ at $O\left(c_\mathfrak{g}^{-1}\right)$. In a similar vein, the author of \cite{Zhou:2017zaw} derived a formula for the reduced Mellin amplitude at $O\left(c_\mathfrak{g}^{-1}\right)$ for the $\EE=2$ correlators $\langle\OO_{k_1}\OO_{k_2}\OO_{k_3}\OO_{k_1+k_2+k_3-4}\rangle$ studied in this work.

It can prove useful to study a combination of these decompositions, as was done for example in an analytic bootstrap computation in \cite{Alday:2020tgi}. By noting that the action of $\Delta_2$ and $\Upsilon$ on $\sigma,\tau$-independent functions is related by
\begin{align}
    U^{4}\Delta_2\left[\left(z\alpha-1\right)\left(z\bar{\alpha}-1\right)\left(\bar{z}\alpha-1\right)\left(\bar{z}\alpha-1\right)\frac{\TT^{\{k_i\}}(U,V)}{U^5}\right]=\Upsilon\circ \TT^{\{k_i\}}(U,V),
\end{align} 
we can bridge these formulations by solving the equation
\begin{align}
    \Upsilon\circ\HH^{\{k_i\}}(z,\bar z;\alpha,\bar\alpha)=&\;F^{\{k_i\}}(z,\bar z;\alpha,\bar\alpha)+\Upsilon\circ\mathcal{T}^{\{k_i\}}(z,\bar z)-\mathcal{F}^{\{k_i\}}(z,\bar z;\alpha,\bar\alpha)\nonumber \\
    \equiv&\;\Upsilon\circ\left[U^3\frac{h^{\{k_i\}}(z)-h^{\{k_i\}}(\bar{z})}{\left(z-\bar{z}\right)^3}+\mathcal{T}^{\{k_i\}}(z,\bar z)+f^{\{k_i\}}(z,\bar z)\right],
\label{eq:6ddecompconvert}
\end{align}
for difference function $f^{\{k_i\}}$. The functions $\mathcal{F}^{\{k_i\}}$ (and consequently $f^{\{k_i\}}$) are determined by a $\WW$-algebra calculation, as described in \cite{Woolley:2025qbd}. In $\langle\OO_2\OO_k\OO_2\OO_k\rangle$ for example, we find
\begin{align}
    \FF^{2k2k}\left(U,V;\sigma,\tau\right)=&\;U^4\sigma^2 +\delta _{2k} \left(1+\frac{U^4}{V^4}\tau ^2 \right)+\frac{2 k}{c_\mathfrak{g}} \left(\frac{(k-1)U^2}{V^2}\tau+\frac{U^4}{V^2}\sigma\tau+U^2\sigma \right),\\f^{2k2k}\left(U,V\right)=&\;\delta _{2,k}\frac{U^2 \left(U^2+V^2\right) }{V^2 \left(U^2-2 U (V+1)+(V-1)^2\right)}\nonumber \\
+&\;\frac{U^4}{U^2-2 U (V+1)+(V-1)^2}+\frac{1}{c_\mathfrak{g}}\frac{2 k U^3 (k+U+V-1)}{V \left(U^2-2 U (V+1)+(V-1)^2\right)},
\end{align}
where $c_\mathfrak{g}$ is the central charge of a 6d (2,0) theory of type $\mathfrak{g}$.

\subsection{4d $\NN=4$}
\label{4dreducedblocks}
When $\varepsilon=1$, the operators $\Delta_{\varepsilon}$ and $D_\varepsilon$ become factors of 1 and the recurrence relations in Appendix \ref{chapter:Trecurrencerelations} reduce to multiplicative recurrence relations obeyed by 4d conformal blocks. The decomposition of four-point functions $\GG^{\{k_i\}}$ in \eqref{eq:DGSdecompE2} has the form
\begin{align}
    &\GG^{\{k_i\}}\left(U,V;\sigma,\tau\right)=\left(z\alpha-1\right)\left(z\bar{\alpha}-1\right)\left(\bar{z}\alpha-1\right)\left(\bar{z}\bar{\alpha}-1\right)\TT^{\{k_i\}}\left(U,V\right)\nonumber \\
    &\hspace{8cm}+\sum_{I=1}^{2}U^{I}\sigma^{I-1}F_{I}^{\{k_{i}\}}\left(z,\bar{z};\alpha,\bar{\alpha}\right),
    \label{eq:4dDGSdecomp}
\end{align}
where $\TT^{\{k_i\}}$ can be expanded in the simplest example of  Equation \eqref{eq:Tat}, namely
\begin{align}
    &\mathcal{T}^{\{k_i\}}_{\Delta,\ell}\left(U,V\right)=U^{\frac{\Delta_{34}}{2}-2}\;G_{\Delta,\ell}^{\Delta_{12},\Delta_{34}}\left(U,V\right).
\label{eq:Tat4d}
\end{align}
This is the same reduced block as that originally derived in \cite{Dolan:2001tt}. As described in \cite{Dolan:2004mu}, we make contact with the results in \cite{Dolan:2001tt} using the redefinition of $\TT^{\{k_i\}}$ in \eqref{eq:Tredef}, the choice 
\begin{align}
    h^{\{k_i\}}_{2,\ell}(z)=&\; \frac{1}{z} h^{\{k_i\}}_{1,\ell-1}(z),
\end{align}
and the redefinition
\begin{align}
    h^{\{k_i\}}_1(z)\rightarrow&\; h^{\{k_i\}}_1(z)-zh^{\{k_i\}}_2(z).
\end{align}
As reviewed in \cite{Bissi:2020jve}, these allow us to re-express the sum over $h^{\{k_i\}}_I$ contributions into 
\begin{align}
    &\FF^{\{k_i\}}_{\hat{f}}(z,\bar{z};\alpha,\bar{\alpha})\equiv\sum_{I=1}^{2}U^{I}\sigma^{I-1}F_{I}^{\{k_{i}\}}\left(z,\bar{z};\alpha,\bar{\alpha}\right)=-k\nonumber \\
    &+\frac{\left(\bar{\alpha}z-1\right)\left(\alpha\bar{z}-1\right)\left(f^{\{k_i\}}\left(z,\alpha\right)+f^{\{k_i\}}\left(\bar{z},\bar{\alpha}\right)\right)-\left(\bar{\alpha}z-1\right)\left(\alpha\bar{z}-1\right)\left(f^{\{k_i\}}\left(z,\alpha\right)+f^{\{k_i\}}\left(\bar{z},\bar{\alpha}\right)\right)}{\left(z-\bar{z}\right)\left(\alpha-\bar{\alpha}\right)},
\end{align}
where the constant $k=f^{\{k_i\}}\left(z,\frac{1}{z}\right)$. The functions $f^{\{k_i\}}\left(z,\alpha\right)$ have the form\footnote{The functions $f^{\{k_i\}}\left(z,\alpha\right)$ have nothing to do with $f^{\{k_i\}}(z,\bar{z})$ appearing in the 6d context of \eqref{eq:6ddecompconvert}.}
\begin{align}
    f^{\{k_i\}}\left(z,\alpha\right)=k+\left(\alpha-\frac{1}{z}\right)\hat{f}^{\{k_i\}}\left(z,\alpha\right),
\end{align}
in terms of $\hat{f}\left(z,\alpha\right)$ which has the decomposition
\begin{align}
    &\hat{f}^{\{k_i\}}\left(z,\alpha\right)
    =\sum_{n=0}^{1}\sum_{\ell\geq-n}^\infty b_{n,\ell}\;P_n^{\left(a,b\right)}\left(2\alpha-1\right)z^{2}h^{\{k_i\}}_{1,\ell}(z).
\end{align}
The $P_n^{\left(a,b\right)}$ are Jacobi polynomials with $\left(a,b\right)=\left(\frac{|k_{12}-k_{34}|}{2},\frac{|k_{23}-k_{14}|}{2}\right)$ and $b_{n,\ell}$ are related to the OPE coefficients $\lambda_{k_1 k_2 \mathcal{X}}\lambda_{k_3 k_4 \mathcal{X}}$. The appearance of these functions is related to the chiral algebra subsector alluded to at the end of Subsection \ref{DGSdecomp}. In particular, the survival of an R-symmetry cross ratio $\alpha$ reflects the fact that 4d $\NN=4$ theories have small $\NN=4$ super-$\WW$-algebras as their chiral algebras. Finally, the reduced $1\leftrightarrow3$ crossing equation is
\begin{align}
&\TT^{k_1k_2k_3k_4}\left(U,V\right)-\frac{U^2}{V^2}\TT^{k_3k_2k_1k_4}\left(V,U\right)=-\frac{1}{\left(z\alpha-1\right)\left(z\bar{\alpha}-1\right)\left(\bar{z}\alpha-1\right)\left(\bar{z}\bar{\alpha}-1\right)}\nonumber\\
&\times\left(\FF^{k_1k_2k_3k_4}_{\hat{f}}\left(U,V;\sigma,\tau\right)-\frac{U^2}{V^2}\tau^2\;\FF^{k_3k_2k_1k_4}_{\hat{f}}\left(V,U;\frac{\sigma}{\tau},\frac{1}{\tau}\right)\right).
\label{eq:4dreducedcrossing}
\end{align}
\subsection{3d $\NN=8$}
\label{3dreducedblocks}
Finally, when $\varepsilon=\frac{1}{2}$ we have 
\begin{align}
    \GG^{\{k_i\}}\left(U,V;\sigma,\tau\right)=&\;U\Delta_{\frac{1}{2}}\left[\left(z\alpha-1\right)\left(z\bar{\alpha}-1\right)\left(\bar{z}\alpha-1\right)\left(\bar{z}\bar{\alpha}-1\right)\frac{\TT^{\{k_i\}}\left(U,V\right)}{U^{\frac{1}{2}}}\right]\nonumber \\
    +&\;U^{\frac{1}{2}}\left(D_\varepsilon\right)^{\varepsilon-1}\left[\frac{(z \alpha-1)(z \bar{\alpha}-1)h^{\{k_{i}\}}_1(z)-(\bar{z} \alpha-1)(\bar{z} \bar{\alpha}-1)h^{\{k_{i}\}}_1(\bar{z})}{z-\bar{z}}\right].
    \label{eq:DGSdecomp3d}
\end{align}
The most surprising instance of Equation \eqref{eq:Tat} is when $\varepsilon=\frac{1}{2}$ where despite $\Delta_{\frac{1}{2}}$ being a non-local operator, we derived that $\TT^{\{k_i\}}$ can be decomposed in reduced blocks of the explicit form
\begin{align}
    &\mathcal{T}^{\{k_i\}}_{\Delta,\ell}\left(U,V\right)=\nonumber \\
    &\frac{\Gamma \left[\frac{1}{2} \left( \Delta-\ell -2 +\Delta _{34}+2\right)\right] \Gamma \left[\frac{1}{2} \left(\Delta+\ell -1 +\Delta _{34}+2\right)\right]}
    {\Gamma \left[\frac{1}{2} \left(\Delta+\ell +\Delta _{34}\right)\right] \Gamma \left[\frac{1}{2} \left(\Delta-\ell-1 +\Delta _{34}\right)\right]}\;U^{\frac{\Delta_{34}-5}{2}}\;G_{\Delta,\ell}^{\Delta_{12},\Delta_{34}+1}\left(U,V\right).
\label{eq:Tat3d}
\end{align}
According to Appendix \ref{chapter:hrecurrencerelations}, the single-variable reduced correlator has a decomposition in terms of 
\begin{align}
    h^{\{k_i\}}_{1,\ell}(z)
    =&\;(-1)^{\frac{3}{2}}\frac{ \Gamma \left[\ell+1\right]}{\Gamma\left[\frac{1}{2}\right] \Gamma\left[\ell+\frac{1}{2}\right]}z^{\frac{\Delta _{34}-5}{2}}g^{\Delta_{12},\Delta_{34}+1}_{\ell+1-\Delta_{34},\ell}(z).
\end{align}
When studying this single-variable reduced block decomposition, we run into an apparent contradiction. Recall that by the construction described near the end of Subsection \ref{DGSdecomp}, the twist $(z,\bar{z};\alpha,\bar{\alpha})\rightarrow(\bar{z},\bar{z};\alpha,\bar{z}^{-1})$ causes the $\TT^{\{k_i\}}$ contribution to vanish identically while the remaining $h^{\{k_i\}}_I$ functions encode a correlation function in the resulting 1d topological sector derived in \cite{Chester:2014mea}. If one performs the redefinition of $\TT^{\{k_i\}}$ in \eqref{eq:Tat}, one finds that when $\varepsilon=\frac{1}{2}$, the function $h^{\{k_i\}}_2$ is completely eliminated. This is unlike in 4d and 6d, where one additionally needed to redefine $h^{\{k_i\}}_1$.
The paradox is that there will generically be BPS multiplets $\left(B,+\right)^{[0,0,p+4,0]}_{p/2+2,0}$, $\left(B,2\right)^{[0,1,p+2,0]}_{p/2+2,0}$, and $\left(B,2\right)^{[0,2,p,0]}_{p/2+2,0}$ that should be captured by $h^{\{k_i\}}_2$, but now seem to be completely encoded by $\TT^{k_i}$. Unlike in 4d and 6d, the generation of superblocks using $A^{\{k_{i}\};\TT}_{mn;\;\Delta',\ell'}$ in 3d does not result in $2\varepsilon-\Delta_{34}$ operators that require cancellation by $h^{\{k_i\}}_{1,\ell}$, so it would appear that these multiplets are no longer encoded in the single-variable sector. This puzzle exacerbated by the claim in \cite{Dolan:2004mu} that one can also absorb $h^{\{k_i\}}_1$ into $\TT^{k_i}$, leaving no single-variable reduced correlators to produce the 1d sector upon twisting. For example, this makes it unclear how to re-derive the sum rules for 1d OPE coefficients as was done in \cite{Chester:2014mea}, but now using the formalism of \cite{Dolan:2004mu} in the twisted limit.

Postponing a resolution of this contradiction to further work, we tabulate our organization of 3d $\NN=8$ reduced blocks using the same organization as Section \ref{3dsuperblocks} in Table \ref{3dreducedblocktable}. In particular, we use $\TT^{\{k_i\}}_{\Delta,\ell}$ to describe long and semi-short multiplets and by keeping $h^{\{k_i\}}_1$ explicit, we obtain reduced superblocks for the three lowest-twist BPS operators. We emphasize that this organization gives the correct results for full superblocks. The aforementioned puzzle stems from the lack of $h^{\{k_i\}}_{1,\ell}$ contributions to $\left(B,+\right)^{[0,0,p+4,0]}_{p/2+2,0}$, $\left(B,2\right)^{[0,1,p+2,0]}_{p/2+2,0}$, and $\left(B,2\right)^{[0,2,p,0]}_{p/2+2,0}$.

\begin{table}[H]
\begin{tabular}{|l||l|l|l|l|}
\hline $\mathfrak{osp}(8|4)$ multiplet $\XX$ & $\TT^{\{k_i\}}_{\Delta',\ell'}$ & $h^{\{k_i\}}_{1,\ell'}$ & $\NN_\XX$\\
\hline \hline 
$\left(A,0\right)^{[0,0,p,0]}_{\Delta\geq p/2+1+\ell,\ell}$ & $\TT^{\{k_i\}}_{\Delta+4,\ell}$ & ---   & $\frac{\left(\Delta+\ell+\Delta_{34}\right) \left(\Delta+\ell +\Delta _{34} +2\right)\left(\Delta-\ell +\Delta _{34} +1\right) \left(\Delta-\ell +\Delta _{34} -1\right)}
{\left(\Delta+\ell+\Delta _{34} +1\right) \left(\Delta+\ell +\Delta _{34} +3\right)\left(\Delta -\ell+\Delta _{34} +2\right) \left(\Delta-\ell  +\Delta _{34}\right)}$ \\
\hline $\left(A,2\right)^{[0,1,p,0]}_{p/2+2+\ell,\ell}$ & $\TT^{\{k_i\}}_{p/2+5+\ell,\ell+1}$& ---  & $\frac{(\ell +2) (2 \ell +1)}{2 (\ell +1) (2 \ell +5)}$\\
\hline
$\left(A,+\right)^{[0,0,p+2,0]}_{p/2+2+\ell,\ell}$ & $\TT^{\{k_i\}}_{p/2+4+\ell,\ell+2}$& ---  & $\frac{\left(1-\Delta _{34}\right) (2 \ell +1) (2 \ell +3)}{2 \left(\Delta _{12}-\Delta _{34}+1\right) (\ell +1) (\ell +2)}$\\
\hline $\left(B,2\right)^{[0,2,p,0]}_{p/2+2,0}$ & $\TT^{\{k_{i}\}}_{p/2+4,0}$ & ---  & $\frac{1}{3}$\\
\hline $\left(B,2\right)^{[0,1,p+2,0]}_{p/2+2,0}$ & $\TT^{\{k_{i}\}}_{p/2+3,1}$ & ---   & $\frac{1-\Delta _{34}}{\Delta _{12}-\Delta _{34}+1}$\\
\hline $\left(B,+\right)^{[0,0,p+4,0]}_{p/2+2,0}$ & $\TT^{\{k_{i}\}}_{p/2+2,0}$ & ---  & $\frac{2 \left(\Delta _{34}-2\right) \left(2 \Delta _{34}-3\right)}{\left(\Delta _{12}-\Delta _{34}+1\right) \left(\Delta _{12}-\Delta _{34}+2\right)}$\\
\hline
$\left(A,+\right)^{[0,0,p,0]}_{p/2+\ell,\ell}$ & --- & $h^{\{k_{i}\}}_{1,\ell+2}$  & $\frac{(2 \ell +1) (2 \ell +3)}{4 (\ell +1) (\ell +2)}$\\
\hline $\left(B,2\right)^{[0,1,p-2,0]}_{p/2+1,0}$ & --- & $h^{\{k_{i}\}}_{1,1}$ & $\frac{1}{2}$\\
\hline $\left(B,+\right)^{[0,0,p+2,0]}_{p/2+1,0}$ & --- & $h^{\{k_{i}\}}_{1,0}$ & $\frac{2(1- \Delta _{34})}{\Delta _{12}-\Delta _{34}+1}$\\
\hline 
$\left(B,+\right)^{[0,0,p,0]}_{p/2,0}$ & --- & $h^{\{k_i\}}_{1,-2}$  & 1\\
\hline
\end{tabular}
\caption{The normalized contributions of two-variable and single-variable reduced blocks to $\TT^{\{k_i\}}$ and $h^{\{k_i\}}_{1}$ in 3d $\NN=8$ extremality $\EE=2$ correlators.}
\label{3dreducedblocktable}
\end{table}

Another important conceptual concern is that even with explicit reduced blocks $\mathcal{T}^{\{k_i\}}_{\Delta,\ell}$ and $h^{\{k_i\}}_{1;\ell}$, actually implementing these blocks in a crossing problem in analogy to Equations \eqref{eq:6dreducedcrossing} and \eqref{eq:4dreducedcrossing} will lead to ambiguities stemming from the operator $\Delta_{\frac{1}{2}}$. In particular, starting from the full crossing equations in \eqref{eq:12cross}-\eqref{eq:23cross}, one can see that when expressed in terms of \eqref{eq:DGSdecompE2}, one relates a $D_{\frac{1}{2}}$-exact contribution to another that is exact with respect to the crossed form of $D_{\frac{1}{2}}$. The non-trivial kernel of this operator makes such an expression ambiguous. The analogous issue was addressed in a 6d $\NN=(1,0)$ crossing equation in Appendix C of \cite{Chang:2017xmr}, where the R-symmetry in half-maximal supersymmetry is not constraining enough to be able to algebraically eliminate the derivatives in $D_2$. The authors found that the freedom required one to include an additional $z,\bar{z}$-dependent term in the reduced crossing equation\footnote{We note that this constant was forced to vanish in an analytically-known solution to crossing, namely 6d Generalized Free Field Theory (GFF).}. What makes the situation worse in 3d is that our formal definition of $\Delta_{\frac{1}{2}}$ is in terms of the functional space spanned by Jack polynomials, which do not obey simple relations under crossing. Unlike for integer $\varepsilon\geq1$ where $D_{\varepsilon}$ is a well-defined operator which is invariant under $1\leftrightarrow3$ crossing, it is unclear how $D_{\frac{1}{2}}$ and its crossed form may be related.

\chapter{Reduced blocks in half-maximally supersymmetric CFTs}
\label{chapter:halfmax}

\section{Overview}
\label{introRBhMS} 

 We have arranged this Chapter as follows. In Section \ref{setup3}, we review a class of mixed four-point functions of 1/2-BPS operators and the superconformal Ward identity they obey. We describe the superconformal block decomposition that the Ward identity implies and generalize another method of satisfying the superconformal Ward identity put forth in \cite{Dolan:2004mu}. In Section \ref{E23} we relate these two formulations through a system of three $\mathfrak{su}(2)_R$ channel equations relating superblocks to combinations of the operator $\Delta_\varepsilon$ acting on the reduced correlators $b^{\{k_i\}}$ and $f^{\{k_i\}}$.  We demonstrate how these operator equations can be solved in terms of reduced block constituents of $b^{\{k_i\}}_0$ and $f^{\{k_i\}}$, which involve conformal blocks with shifted external kinematics. Finally, we define our conformal block conventions in Appendix \ref{chapter:superblockconventions} and recall relevant properties of Jack polynomials in Appendix \ref{chapter:jackpolys}. Several additional technicalities concerning Jack polynomials and conformal block recursion relations appeared in the appendices of \cite{Woolley:2026cii} and we will often refer the reader to that work for brevity.

\section{Four-point functions of 1/2-BPS operators}
\label{setup3}
In this section, we define the class of four-point functions we will consider, set conventions, and write down the crossing equations obeyed by these mixed correlators. We describe the superconformal Ward identity and two important decompositions of its solutions, namely an expansion in superblocks and the reduced correlator decomposition of \cite{Dolan:2004mu}. We also summarize the OPE superselection rules and resulting supermultiplets exchanged in our four-point functions, adopting the notation of \cite{Chang:2017xmr,Baume:2019aid}.

\subsection{Kinematics and crossing equations}
We will be concerned with four-point functions of 1/2-BPS superconformal primaries $\phi_k$ of the so-called $\DD[k]$ multiplets, which are isospin $\frac{k}{2}$ symmetric, traceless representations of the $\mathfrak{su}(2)_R$ factor of the R-symmetry group with protected conformal dimension $\Delta=\varepsilon k$\footnote{By labeling $\mathfrak{su}(2)_R$ irreps with $k=2J_R$ for half-integral $J_R$, we follow the conventions of \cite{Chang:2017xmr,Baume:2019aid} while drawing analogies with the maximally supersymmetric setup in \cite{Woolley:2026cii}.}. We will eschew index clutter by contracting $\phi_{\alpha_1\dots \alpha_k}(x)$ with $SU(2)_R$ polarization spinors $y^\alpha$\footnote{We point out that SCFTs with eight supercharges can admit additional R-symmetry factors (when $d<5$), as well as global symmetries. These will not play a role in this Chapter so we suppress their associated indices.}:
\begin{align}
    \phi_k(x,y)\equiv \phi_{\alpha_1\dots \alpha_k}(x)y^{\alpha_1}\cdots y^{\alpha_k}.
\end{align}
Superconformal symmetry then allow us to factorize four-point functions of 1/2-BPS operators into a kinematic factor and a dynamical function $\mathcal{G}^{k_1k_2k_3k_4}$ by writing
\begin{align}
    \langle \phi_{k_1}(x_1,y_1)\phi_{k_2}(x_2,y_2)\phi_{k_3}(x_3,y_3)\phi_{k_4}(x_4,y_4) \rangle =&\; \nonumber \\
    \left(\frac{y_{12}}{x^{2\varepsilon}_{12}}\right)^{\frac{k_1+k_2}{2}}
    \left(\frac{y_{34}}{x^{2\varepsilon}_{34}}\right)^{\frac{k_3+k_4}{2}}
    \left(\frac{y_{14}\,x_{24}^{2\varepsilon}}{y_{24}\,x_{14}^{2\varepsilon}}\right)^{\frac{k_{12}}{2}}&\;
    \left(\frac{y_{12}y_{34}}{y_{14}y_{24}}\right)^{\frac{k_{34}}{2}}
    \left(\frac{x_{14}^{2\varepsilon}x_{24}^{2\varepsilon}}{x_{12}^{2\varepsilon}x_{34}^{2\varepsilon}}\right)^{\frac{k_{34}}{2}}\mathcal{G}^{k_1k_2k_3k_4}(U,V;\alpha),
\label{eq:full4pt3}
\end{align}
 where we consider operator orderings with $k_1,k_2,k_3\leq k_4$ and we define $x_{ij}=x_i-x_j$, $y_{ij}=\epsilon_{\alpha\beta}y_i^{\beta}y_j^{\alpha}$, and $k_{ij}=k_i-k_j$. The dynamical function $\mathcal{G}^{k_1k_2k_3k_4}$ depends on conformal cross-ratios $U$ and $V$ and the $\mathfrak{su}(2)_R$ cross-ratio $\alpha$ defined by\footnote{Recall that the $\mathfrak{su}(2)_R$ spinor identity $y_{14}y_{23}-y_{13}y_{24}+y_{12}y_{34}=0$ implies that we can only construct a single independent R-symmetry cross-ratio.}
 \begin{align}
    \alpha=\frac{y_{13}y_{24}}{y_{12}y_{34}}.
\end{align}
This organization implies that $\mathcal{G}^{k_1k_2k_3k_4}$ is a polynomial in $\alpha$ of degree $\EE$, where the extremality $\EE$ is an integer obeying $k_i\geq\EE\geq0$ which quantifies the complexity of the $\mathfrak{su}(2)_R$ representations exchanged in $\GG^{\{k_i\}}$. Permuting the operators $\phi_{k_i}(x_i,y_i)$ in  full correlator \eqref{eq:full4pt3} imposes crossing relations between different channels, namely
\begin{align}
\mathcal{G}^{k_1k_2k_3k_4}(U,V;\alpha)=&\;\mathcal{G}^{k_2k_1k_3k_4}\left(\frac{U}{V},\frac{1}{V};1-\alpha\right)
\label{eq:crossing12}\\
=&\;\left(\frac{U^{\varepsilon}}{V^\varepsilon}(1-\alpha)\right)^{\frac{k_1+k_2+k_3-k_4}{2}}\mathcal{G}^{k_3k_2k_1k_4}\left(V,U;\frac{\alpha}{\alpha-1}\right)
\label{eq:crossing13}\\
=&\;\left(U^\varepsilon\alpha\right)^{\frac{k_1+k_2+k_3-k_4}{2}}\mathcal{G}^{k_1k_3k_2k_4}\left(\frac{1}{U},\frac{V}{U};\frac{1}{\alpha}\right).
\label{eq:crossing23}
\end{align}
As usual, the condition derived by swapping $1\leftrightarrow2$ is manifestly satisfied term-by-term in the block expansions appearing below, while the remaining $1\leftrightarrow3$ and $2\leftrightarrow3$ crossing relations imply non-trivial constraints on four-point functions.

\subsection{Superconformal Ward identity, superblocks, and representation theory}
The bosonic subalgebra of the superconformal algebra allows us to decompose four-point correlators $\mathcal{G}^{k_1k_2k_3k_4}\equiv \mathcal{G}^{\{k_i\}}$ in a basis of exchanged irreducible representations (irreps) of the R-symmetry algebra $\mathfrak{su}(2)_R$. Taking $k_1\leq k_2$, the allowed $\mathfrak{su}(2)_R$ irrep exchanges in the OPE $\phi_{k_1}\times \phi_{k_2}$ are given by 
\begin{align}
    [k_1]\otimes [k_2]=&\;\bigoplus_{m=\frac{k_2-k_1}{2}}^{\frac{k_1+k_2}{2}} [2m].
    \label{eq:so3tp}
\end{align}
Focusing on the $s$-channel, the admissible $\mathfrak{su}(2)_R$ 
irreps exchanged in $\mathcal{G}^{\{k_i\}}$ are captured by $([k_1]\otimes [k_2])\cap([k_3]\otimes [k_4])$. To avoid unnecessarily many conditional expressions and without loss of generality, we will restrict to the class of configurations with $k_4=k_1+k_2+k_3-2\EE$ where the extremality $\EE$ is an integer obeying $k_i\geq\EE\geq0$ which quantifies the complexity of the $\mathfrak{su}(2)_R$ representations exchanged in $\GG^{\{k_i\}}$. We do not impose any ordering among $k_1,k_2,k_3$ and these configurations are sufficient to consider all of the channels appearing in the crossing equations \eqref{eq:crossing12}-\eqref{eq:crossing23}. Temporarily specializing to $k_1\leq k_2$ again, we can decompose $\mathcal{G}^{\{k_i\}}$ into channels labeled by these irreps by writing 
\begin{align}
    \mathcal{G}^{\{k_i\}}(U,V;\alpha)=\sum_{m=\frac{k_1+k_2}{2}-\EE}^{\frac{k_1+k_2}{2}}\; P_{m-\frac{\kappa_t+\kappa_u}{4}}^{\left(\frac{\kappa_t}{2},\frac{\kappa_u}{2}\right)}\left(2\alpha-1\right)
    A_{2m}^{\{k_i\}}(U,V).
\label{eq:Adecomp3}
\end{align}
where $P^{(a,b)}_{m}$ are Jacobi polynomials\footnote{Note that we normalize our Jacobi polynomials such that $P_m^{(a,b)}(1)=1$.} of degree $m$ in $\alpha$ that encode the exchange of $\mathfrak{su}(2)_R$ irreps with isospin $m$ and we define $\kappa_t=\left|k_{12}-k_{34}\right|$ and $\kappa_u=\left|k_{23}-k_{14}\right|$. We can then take the $s$-channel OPEs $\phi_{k_1}\times \phi_{k_2}$ and $\phi_{k_3}\times \phi_{k_4}$ and expand the R-symmetry channel functions $A_{2m}^{\{k_{i}\}}$ in the $2(\varepsilon+1)$-dimensional bosonic conformal blocks $G_{\Delta,\ell}^{\Delta_{12},\Delta_{34}}$ defined in Appendix \ref{chapter:superblockconventions} by writing
\begin{align}
    A_{2m}^{\{k_{i}\}}(U,V)=U^{\frac{\Delta_{34}}{2}}\sum_{\Delta,\ell}\lambda_{k_1k_2\mathcal{O}_{\Delta,\ell,2m}}\lambda_{k_3k_4\mathcal{O}_{\Delta,\ell,2m}}G_{\Delta,\ell}^{\Delta_{12},\Delta_{34}}(U,V).
\label{eq:Ablockdecomp3}
\end{align}
The fermionic generators of each superconformal algebra in $d=2(\varepsilon+1)$ dimensions imposes additional constraints which are captured by the superconformal Ward identity \cite{Dolan:2004mu}
\begin{align}
    \left(z\partial_z-\varepsilon\alpha\partial_\alpha\right)\mathcal{G}^{\{k_i\}}\left(z,\bar z;\alpha\right)\bigg|_{\alpha\rightarrow z^{-1}}=0,
\label{eq:scwi3}
\end{align}
and likewise for $z\rightarrow\bar{z}$, where $U=z \bar{z}$ and $V=(1-z)(1- \bar{z})$. This allow us to repackage $\mathcal{G}^{\{k_i\}}$ into an expansion in superblocks $\mathfrak{G}_\mathcal{X}^{\Delta_{12},\Delta_{34}}$, which individually satisfy \eqref{eq:scwi3}. We can write  
\begin{align}
\mathcal{G}^{\{k_i\}}(U,V;\alpha)=\sum_{\mathcal{X}\in (\phi_{k_1}\times \phi_{k_2})\cap(\phi_{k_3}\times \phi_{k_4})}\lambda_{k_1 k_2 \mathcal{X}}\lambda_{k_3 k_4 \mathcal{X}}\;\mathfrak{G}_\mathcal{X}^{\Delta_{12},\Delta_{34}}(U,V;\alpha),
\label{eq:superblockdecomp3}
\end{align}
where for $k_1\leq k_2$, superblocks take the form
\begin{align}
    \mathfrak{G}_\mathcal{X}^{\Delta_{12},\Delta_{34}}(U,V;\alpha)=&\;\sum_{m=\frac{k_1+k_2}{2}-\EE}^{\frac{k_1+k_2}{2}}\; P_{m-\frac{\kappa_t+\kappa_u}{4}}^{\left(\frac{\kappa_t}{2},\frac{\kappa_u}{2}\right)}\left(2\alpha-1\right)\sum_{\mathcal{O}\in\mathcal{X}} \mathcal{C}^{\mathcal{X},\Delta_{12},\Delta_{34}}_{\mathcal{O}_{\Delta,\ell,2m}}\;U^{\frac{\Delta_{34}}{2}}\;G_{\Delta,\ell}^{\Delta_{12},\Delta_{34}}(U,V)\nonumber \\
    \equiv&\;\sum_{m=\frac{k_1+k_2}{2}-\EE}^{\frac{k_1+k_2}{2}}\; P_{m-\frac{\kappa_t+\kappa_u}{4}}^{\left(\frac{\kappa_t}{2},\frac{\kappa_u}{2}\right)}\left(2\alpha-1\right)A_{2m;\Delta',\ell'}^{\{k_i\}}\left(U,V\right),
\label{eq:superblock3}
\end{align}
where we defined $A_{2m;\Delta',\ell'}^{\{k_i\}}$ to be the channel contribution coming from the supermultiplet $\XX$, labelled by its (unique) primary $(\Delta',\ell')$ transforming in the highest $\mathfrak{su}(2)_R$ irrep. In this organization, supersymmetry has identified all products of three-point coefficients of superdescendent primaries $\mathcal{O}_{\Delta,\ell,2m}$ in a supermultiplet to be proportional to those of the superconformal primary, which we also denote $\mathcal{X}$. The proportionality constants $\mathcal{C}^{\mathcal{X},\Delta_{12},\Delta_{34}}_{\mathcal{O}_{\Delta,\ell,2m}}=\frac{\lambda_{k_1 k_2 \mathcal{O}_{\Delta,\ell,2m}}\lambda_{k_3 k_4 \mathcal{O}_{\Delta,\ell,2m}}}{\lambda_{k_1 k_2 \mathcal{X}}\lambda_{k_3 k_4 \mathcal{X}}}$ weight different primaries in a supermultiplet. All such coefficients (and therefore the structure of all superblocks) for any $\XX$ have been determined for four-point correlators in configurations with $k_1\leq k_2\leq k_3\leq k_4$ in \cite{Baume:2019aid}.

The superconformal multiplets $\mathcal{X}$ that can appear in the OPE $\phi_{k_1}\times \phi_{k_2}$ are dictated by the selection rules for 1/2-BPS operators in half-maximally supersymmetric CFTs determined e.g. in \cite{Ferrara:2001uj,Chang:2017xmr,Baume:2019aid}. We will follow the example of \cite{Chang:2017xmr,Baume:2019aid} and denote superconformal representations in 6d language, where superconformal multiplets are organized in the following families
\begin{align}
    \LL[2J_R]_{\Delta,\ell}:\hspace{1cm}\Delta>&\;2\varepsilon J_R+\ell+\mu\\
    \AA[2J_R]_{\Delta,\ell}:\hspace{1cm}\Delta=&\;2\varepsilon J_R+\ell+4\varepsilon-2\\
    \BB[2J_R]_{\Delta,\ell}:\hspace{1cm}\Delta=&\;2\varepsilon J_R+\ell+2\varepsilon\\
    \CC[2J_R]_{\Delta,\ell}:\hspace{1cm}\Delta=&\;2\varepsilon J_R+2\\
    \DD[2J_R]_{\Delta,\ell}:\hspace{1cm}\Delta=&\;2\varepsilon J_R
\end{align}
where $\varepsilon=\frac{d-2}{2}$ and the unprotected $\LL$-type multiplets are defined in terms of 
\begin{align}
    \mu=\begin{cases}
        4\varepsilon-2&\;\text{for}\hspace{1cm}4\leq d\leq6,
        \\
        2\varepsilon\hspace{1cm}&\;\text{for}\hspace{1cm}2< d\leq4.
    \end{cases}
\end{align}
\noindent
Taking $k_1\leq k_2$, we can express the superselection rules in this language by writing \cite{Baume:2019aid}
\begin{align}
    \mathcal{D}[k_1]_{\varepsilon k_1,0}\otimes\mathcal{D}[k_2]_{\varepsilon k_2,0}=&\; \bigoplus_{m=\frac{k_2-k_1}{2}}^{\frac{k_1+k_2}{2}}\mathcal{D}[2m]_{2\varepsilon m,0} \nonumber \\
    \oplus&\;\bigoplus_{m=\frac{k_2-k_1}{2}}^{\frac{k_1+k_2-2}{2}}\bigoplus_{\ell=0}^{\infty}\mathcal{B}[2m]_{\varepsilon (2m+2)+\ell,\ell} 
    \label{eq:superselect}
    \\ \oplus&\;\bigoplus_{m=\frac{k_2-k_1}{2}}^{\frac{k_1+k_2-4}{2}}\bigoplus_{\ell=0}^{\infty}\bigoplus_{\Delta}\mathcal{L}[2m]_{\Delta>2\varepsilon m+\ell+\mu,\ell}. \nonumber
\end{align}
We see that $\AA$-type and $\CC$-type multiplets are incompatible with the superconformal Ward identity and do not contribute to four-point functions of $\DD$-type operators \cite{Ferrara:2001uj,Chang:2017xmr}. Moreover, the superselection rule \eqref{eq:superselect} only describes what is allowed by superconformal symmetry and additional principles may remove operators from this list. For instance, when $k_1=k_2$, Bose symmetry dictates that irreps $[2a]$ must have even/odd $\ell$ for even/odd $a$ (corresponding to a symmetric/antisymmetric $\mathfrak{su}(2)_R$ irrep).

\subsection{Dolan, Gallot, and Sokatchev's solution to the Ward identity}
\label{DGSdecomp3}
The authors of \cite{Dolan:2004mu} proposed another formulation of solutions to the superconformal Ward identity \eqref{eq:scwi3} for four-point correlators $\langle\phi_k\phi_k\phi_k\phi_k\rangle$ in all SCFTs with R-symmetry algebra $\mathfrak{su}(2)_R$. They demonstrate that the superconformal Ward identity is satisfied by a sum of two-variable functions $b^{\{k_i\}}_{I}$ and a single-variable function $f^{\{k_i\}}$, acted on by differential operators. Beside the extremality $\EE$, the superconformal Ward identities are insensitive to the kinematical configurations of the four-point correlators $\GG^{\{k_i\}}$ they constrain, allowing us to generalize their result by writing
\begin{align}
    \GG^{\{k_i\}}\left(U,V;\alpha\right)=&\;
    \sum_{I=0}^{\EE-2}U^{\varepsilon(I+2)}\alpha^I\Delta_{\varepsilon}\left[\left(z\alpha-1\right)\left(\bar{z}\alpha-1\right)b^{\{k_i\}}_{I}\left(U,V\right)\right]\nonumber\\
    +&\;U^\varepsilon\left(D_\varepsilon\right)^{\varepsilon-1}\left[\frac{(z \alpha-1)f^{\{k_{i}\}}(z)-(\bar{z} \alpha-1)f^{\{k_{i}\}}(\bar{z})}{z-\bar{z}}\right],
    \label{eq:DGSdecomphalfsusy}
\end{align}
in terms of the operators $\Delta_{f}$ and $D_{\varepsilon}$ defined in Equations \eqref{eq:Deltaepsilon} and \eqref{eq:Depsilon}. 

\section{Reduced blocks}
\label{E23}
In this section, we specialize to four-point correlators $\langle\phi_{k_1}\phi_{k_2}\phi_{k_3}\phi_{k_1+k_2+k_3-4}\rangle$ with extremality $\EE=2$. We will outline the representation theory of these correlators and relate the superblock and reduced correlator decompositions in Equations \eqref{eq:superblockdecomp3} and \eqref{eq:DGSdecomphalfsusy} via R-symmetry channel equations. We solve these equations by presenting block expansions of the reduced correlator functions $b^{\{k_i\}}$ and $f^{\{k_i\}}$ in terms of an ordinary $2\left(\varepsilon+1\right)$-dimensional bosonic blocks and global $SL(2,\mathbb{R})$ blocks for each $\varepsilon$. Finally, we associate $b^{\{k_i\}}_{\Delta,\ell}$ and the single-variable reduced blocks $f^{\{k_i\}}_{\ell}$ with the multiplets appearing in $\langle \phi_{k_1}\phi_{k_2}\phi_{k_3}\phi_{k_1+k_2+k_3-4}\rangle$.

\subsection{$\frak{su}(2)_R$ channel equations}
\label{E2Rchannels3}

The tensor products in \eqref{eq:so3tp} demonstrate that correlators in this configuration will exchange three $\mathfrak{su}(2)_R$ irreps. We define the combinations
\begin{align}
    m\left(\EE\right)=\frac{1}{2}\min\left(k_1+k_2,k_3+k_4\right), \hspace{1cm}
p\left(\EE\right)=\min\left(k_1+k_2,k_3+k_4\right)-2\EE,
    \label{eq:mpE}
\end{align}
which will repeatedly appear in various quantum numbers. For our $\EE=2$ configuration, we will abbreviate $p(\EE=2)=k_1+k_2-4\equiv p$, and the exchanged irreps are listed as
\begin{align}
    ([k_1]\otimes [k_2])\cap([k_3]\otimes [k_4])=
    &\;[p]\oplus[p+2]\oplus[p+4],
    \label{eq:sodtpE23}
\end{align}
where the irreps $[p]$ and $[p+4]$ have the opposite parity to $[p+2]$. This distinction will be important for configurations where one or more of the OPEs involve operators with identical dimension, in which case Bose symmetry restricts the parity of exchanged Lorentz irreps. In the configuration $\langle\phi_{k_1}\phi_{k_2}\phi_{k_3}\phi_{k_1+k_2+k_3-4}\rangle$, this only comes into effect when $k_1=k_2=2$. 

When $\EE=2$, the decomposition in Equation \eqref{eq:DGSdecomphalfsusy} involves one two-variable reduced correlator $b^{\{k_i\}}_{0}\equiv b^{\{k_i\}}$ and one single-variable reduced correlator $f^{\{k_i\}}$:
\begin{align}
    \GG^{\{k_i\}}\left(U,V;\alpha\right)=&\;
    U^{2\varepsilon}\Delta_{\varepsilon}\left[\left(z\alpha-1\right)\left(\bar{z}\alpha-1\right)b^{\{k_i\}}\left(U,V\right)\right]\nonumber\\
    +&\;U^\varepsilon\left(D_\varepsilon\right)^{\varepsilon-1}\left[\frac{(z \alpha-1)f^{\{k_i\}}(z)-(\bar{z} \alpha-1)f^{\{k_i\}}(\bar{z})}{z-\bar{z}}\right],
    \label{eq:DGSdecompE23}
\end{align}
We determine how $b^{\{k_i\}}$ and $f^{\{k_i\}}$ contribute to each channel by comparing Equations \eqref{eq:Adecomp3} and \eqref{eq:DGSdecompE23}. In terms of $m(\EE)=\frac{k_1+k_2}{2}\equiv m$ and suppressing dependency on $U,V$, we find 
\begin{align}
    A^{\{k_{i}\}}_{2m}=&\;\frac{1}{\mathcal{Y}_{2m}^{\{k_i\}}}U^{2\varepsilon}\Delta_\varepsilon\left[Ub^{\{k_i\}}\right], 
    \label{eq:A1}\\
    A^{\{k_{i}\}}_{2m-2}=&\;\frac{1}{\mathcal{Y}_{2m-2}^{\{k_i\}}}U^{2\varepsilon}\Delta_\varepsilon\left[\left(
    \frac{\Delta _{12}}{\Delta _{34}-4 \varepsilon }
    +\frac{V-1}{U}\right)Ub^{\{k_i\}}\right]+\frac{1}{\mathcal{Y}_{2m-2}^{\{k_i\}}}U^{\varepsilon}\left(D_\varepsilon\right)^{\varepsilon-1}\left[\frac{zf^{\{k_i\}}(z)-\bar{z}f^{\{k_i\}}(\bar{z})}{z-\bar{z}}\right], 
    \label{eq:A2}\\
    A^{\{k_{i}\}}_{2m-4}=&\;U^{2\varepsilon}\Delta_\varepsilon\left[\left(\frac{\left(\Delta _{12}-\Delta _{34}+2\varepsilon\right) \left(\Delta _{12}+\Delta _{34}-2\varepsilon\right)}{4 \left(\Delta _{34}-2 \varepsilon\right) \left(\Delta_{34}-3 \varepsilon\right)}
    +\frac{\Delta _{12}}{2 \left(\Delta _{34}-2 \varepsilon\right)}\frac{V-1}{U}+\frac{V+1}{2U}
    \right)Ub^{\{k_i\}}\right]\nonumber\\
    +&\;U^{\varepsilon}\left(D_\varepsilon\right)^{\varepsilon-1}\Bigg[\frac{\Delta _{12}}{2 \left(\Delta _{34}-2 \varepsilon \right)}\frac{zf^{\{k_i\}}(z)-\bar{z}f^{\{k_i\}}(\bar{z})}{z-\bar{z}}
    +\frac{(z-2)f^{\{k_i\}}(z)-(\bar{z}-2)f^{\{k_i\}}(\bar{z})}{2(z-\bar{z})}\Bigg],
    \label{eq:A3}
    \end{align}
Upon expanding $\GG^{\{k_i\}}$ in the reduced correlator basis proposed by \cite{Dolan:2004mu} and comparing with an expansion in $\mathfrak{su}(2)_R$ harmonic polynomials $P_m^{(a,b)}$, these channel equations have the same functional dependence one the two-variable reduced correlator $b^{\{k_i\}}$ as the top three channel equations appearing in the maximally-supersymmetric case in \cite{Woolley:2026cii}. We organized each $A^{\{k_{i}\}}_{2m}$ into sums of the operator combinations 
\begin{align}
    \left\{\Delta_\varepsilon,\Delta_\varepsilon\frac{V-1}{U},\Delta_\varepsilon\frac{V+1}{2U}\right\}\hspace{0.5cm}\text{and}\hspace{0.5cm}
    \left\{\left(D_\varepsilon\right)^{\varepsilon-1}\frac{z}{z-\bar{z}},\left(D_\varepsilon\right)^{\varepsilon-1}\frac{z-2}{2(z-\bar{z})}\right\}
\label{eq:recuringredients3}
\end{align}
acting on $Ub^{\{k_{i}\}}$ and $f^{\{k_i\}}$ in anticipation of the fact that for appropriate ``reduced block" functions $b^{\{k_{i}\}}_{\XX}$ and $f^{\{k_i\}}_{\XX}$, each expression generates the correct linear combination of $2(\varepsilon+1)$-dimensional conformal blocks to realize the superconformal blocks computed in \cite{Baume:2019aid}.

\subsection{Reduced blocks}
\label{reducedblocks3}
Given the channel equations \eqref{eq:A1}-\eqref{eq:A3}, we wish to solve them for ``reduced block" contributions to $b^{\{k_i\}}$ and $f^{\{k_i\}}$ that satisfy this system of equations for each supermultiplet $\XX$. First, we note that each $\XX$ contains a unique conformal primary transforming in the supermultiplet's highest $\mathfrak{su}(2)_R$ irrep. The resulting R-symmetry channel equation relates this conformal block to a reduced block contribution from $b^{\{k_i\}}$ or $f^{\{k_i\}}$ by the action of differential operators. We avoid difficulties in interpreting the operator $\Delta_\varepsilon$ by expanding the conformal block in Jack polynomials, which are eigenfunctions of $\Delta_\varepsilon$. To this end, we decompose the channel functions into sums of supermultiplet contributions by writing
\begin{align}
    A_{2m}^{\{k_{i}\}}\left(U,V\right)=\sum_{\mathcal{X}\in (\phi_1\times \phi_2)\cap(\phi_3\times \phi_4)}\lambda_{k_1 k_2 \mathcal{X}}\lambda_{k_3 k_4 \mathcal{X}}\;A_{2m;\Delta_\XX',\ell_\XX'}^{\{k_{i}\}}\left(U,V\right).
\end{align}
To interpret the sum over $\XX$, we use the superselection rule in \eqref{eq:superselect} to determine that correlators $\langle \phi_{k_1}\phi_{k_2}\phi_{k_3}\phi_{k_1+k_2+k_3-4}\rangle$ will exchange the supermultiplets 
\begin{align}
    \mathcal{D}[p]_{\varepsilon p,0},\;\mathcal{D}[p+2]_{\varepsilon(p+2),0},\;\mathcal{D}[p+4]_{\varepsilon(p+4),0},\;\mathcal{B}[p]_{\varepsilon (p+2)+\ell,\ell},\;\mathcal{B}[p+2]_{\varepsilon (p+4)+\ell,\ell},\;\mathcal{L}[p]_{\Delta,\ell}, 
\label{eq:E2superselect}
\end{align}
again in terms of $p=k_1+k_2-4$. We further decompose these channel functions into reduced correlator contributions
\begin{align}
    A_{2m;\Delta_\XX',\ell_\XX'}^{\{k_{i}\}}\left(U,V\right)=A_{2m;\Delta_\XX',\ell_\XX'}^{\{k_{i}\};b}\left(U,V\right)+A_{2m;\Delta_\XX',\ell_\XX'}^{\{k_{i}\};f}\left(U,V\right).
\label{eq:Amsplit}
\end{align}
The strategy is now to identify the appearance of reduced correlator functions in the highest $\mathfrak{su}(2)_R$ channel with a unique conformal primary $\left(\Delta_\XX',\ell_\XX'\right)$\footnote{The primes in these quantum numbers serve to remind the reader that aside from $\DD$-type multiplets, these conformal primaries will not coincide with the superconformal primary.}, which depends on a given supermultiplet $\XX$. Given \eqref{eq:E2superselect}, we consider the expressions
\begin{align}
    A^{\{k_{i}\};b}_{2m;\Delta_\XX',\ell_\XX'}=&\;\frac{1}{\mathcal{Y}_{2m}^{\{k_i\}}}U^{2\varepsilon}\Delta_\varepsilon\left[Ub^{\{k_{i}\}}_\XX\right]=\mathcal{C}^{\mathcal{X},\Delta_{12},\Delta_{34}}_{\mathcal{O}_{\Delta_\XX',\ell_\XX',2m}}\;U^{\frac{\Delta_{34}}{2}}\;G^{\Delta_{12},\Delta_{34}}_{\Delta_\XX',\ell_\XX'} 
    \label{eq:bopeq}\\ &\;\hspace{1cm}\text{for} \hspace{1cm} \XX\in\left\{\mathcal{D}[p+4]_{\varepsilon(p+4),0},\;\mathcal{B}[p+2]_{\varepsilon (p+4)+\ell,\ell},\;\mathcal{L}[p]_{\Delta,\ell} \right\}, \nonumber \\
    \text{and separately}\hspace{1cm}&\;\nonumber \\
    A^{\{k_{i}\};f}_{2m-2;\Delta_\XX',\ell_\XX'}=&\;\frac{1}{\mathcal{Y}_{2m-2}^{\{k_i\}}}U^{\varepsilon}\left(D_\varepsilon\right)^{\varepsilon-1}\left[\frac{zf_\XX^{\{k_i\}}(z)-\bar{z}f_\XX^{\{k_i\}}(\bar{z})}{z-\bar{z}}\right]=\mathcal{C}^{\mathcal{X},\Delta_{12},\Delta_{34}}_{\mathcal{O}_{\Delta_\XX',\ell_\XX',2m-2}}\;U^{\frac{\Delta_{34}}{2}}\;G^{\Delta_{12},\Delta_{34}}_{\Delta_\XX',\ell_\XX'}
    \nonumber \\ &\;\hspace{1cm}\text{for} \hspace{1cm} \XX\in\left\{\mathcal{D}[p+2]_{\varepsilon(p+2),0},\;\mathcal{B}[p]_{\varepsilon (p+2)+\ell,\ell}\right\}.
\end{align}
Using similar manipulations to those in Section \ref{reducedblocks3}, we invert these expressions to deduce that the functions $b^{\{k_i\}}$ and $f^{\{k_i\}}$ admit expansions in the reduced blocks
\begin{align}
    b^{\{k_i\}}_{\Delta,\ell}(U,V)=&\;\frac{\Gamma \left[\frac{\Delta+\ell+\Delta_{34}-2(\varepsilon-1)}{2}\right]\Gamma \left[\frac{\Delta-\ell+\Delta_{34}-2(2\varepsilon-1)}{2}\right]}{\Gamma\left[\frac{\Delta+\ell+\Delta_{34}}{2}\right] \Gamma \left[\frac{\Delta -\ell+\Delta _{34}-2 \varepsilon }{2}\right]}\;U^{\frac{\Delta_{34}}{2}-2\varepsilon-1}\;G_{\Delta,\ell}^{\Delta_{12},\Delta_{34}-2(\varepsilon-1)}\left(U,V\right),
    \label{eq:breducedblock}\\
    f^{\{k_i\}}_{\ell}(z)=&\;(-1)^{\varepsilon+1}\frac{\Gamma \left[\ell+1\right]}{\Gamma [\varepsilon] \Gamma\left[\ell+\varepsilon\right]}z^{\frac{\Delta _{34}}{2}+\varepsilon-2}g^{\Delta_{12},\Delta_{34}-2(\varepsilon-1)}_{2\varepsilon-\Delta_{34}+\ell,\ell}(z),
\end{align}
where $G^{\Delta_{12},\Delta_{34}}_{\Delta,\ell}$ are $2(\varepsilon+1)$-dimensional bosonic blocks and $g^{\Delta_{12},\Delta_{34}}_{\Delta,\ell}$ denote the global $SL(2,\mathbb{R})$ blocks defined in Equation \eqref{eq:sl2Rblock}\footnote{The factors of $(-1)^{\varepsilon}$ appearing in $f^{\{k_i\}}_{\ell}$ follow from Jack polynomial identities in \cite{Dolan:2004mu}. They are part of the formal definition of the reduced blocks and do not violate unitarity, e.g. by affecting the reality of the OPE coefficients they multiply.}. With these ingredients in place, one expresses each reduced correlator as the sum
\begin{align}
    b^{\{k_i\}}(U,V)=&\;\sum_{\mathcal{X}\in (\phi_{k_1}\times \phi_{k_2})\cap(\phi_{k_3}\times \phi_{k_4})}\lambda_{k_1 k_2 \mathcal{X}}\lambda_{k_3 k_4 \mathcal{X}}\;\NN_{\XX}\;b^{\{k_i\}}_{\Delta_\XX,\ell_\XX}\left(z\right), \\
f^{\{k_{i}\}}(z)=&\;\sum_{\mathcal{X}\in (\phi_{k_1}\times \phi_{k_2})\cap(\phi_{k_3}\times \phi_{k_4})}\lambda_{k_1 k_2 \mathcal{X}}\lambda_{k_3 k_4 \mathcal{X}}\;\NN_\XX\;f^{\{k_{i}\}}_{\ell_\XX}\left(z\right).
\end{align}
The superconformal Ward identity only determines superblocks up to an overall normalization, which we denote by $\NN_\XX$. We will choose $\NN_\XX$ such that the superconformal primary block has unit coefficient. All that remains is to associate reduced blocks with supermultiplets $\XX$ appearing in \eqref{eq:E2superselect}, as we summarize in Table \ref{reducedblocktable}. The recursion relations in the appendices of \cite{Woolley:2026cii} demonstrate that upon insertion in the channel equations \eqref{eq:A1}-\eqref{eq:A3}, these reduced blocks generate the full superblocks computed in \cite{Baume:2019aid}\footnote{The superblocks and the normalization coefficient $\NN_\XX$ are convention-dependent. We use the same conventions as in \cite{Woolley:2026cii}.} so that in principle, no constraints are lost by bootstrapping the functions $b^{\{k_i\}}$ and $f^{\{k_i\}}$. 

\begin{table}[H]
\begin{tabular}{|l||l|l|l|l|}
\hline Supermultiplet $\XX$ & $b^{\{k_i\}}_{\Delta,\ell}(U,V)$ & $f^{\{k_i\}}_{\ell}(z)$ & $\NN_\XX$\\
\hline \hline 
$\mathcal{L}[p]_{\Delta,\ell}$ & $b^{\{k_i\}}_{\Delta+2,\ell}$ & --- & $\frac{\left(\Delta+\ell +\Delta _{34}\right) \left(\Delta-\ell+\Delta _{34}-2 \varepsilon \right)}{\left(\Delta+\ell +\Delta _{34}-2 \varepsilon+2\right)\left(\Delta-\ell+\Delta _{34}-4 \varepsilon+2\right)}$ \\
\hline $\mathcal{B}[p+2]_{\varepsilon (p+4)+\ell,\ell}$ & $b^{\{k_i\}}_{\varepsilon (p+4)+\ell+1,\ell+1}$ & --- & $\frac{2 \left(2 \varepsilon -\Delta _{34}\right)}{\left(\Delta _{12}-\Delta _{34}+2 \varepsilon \right)}\frac{\ell+\varepsilon}{\ell+1}$ \\
\hline $\mathcal{B}[p]_{\varepsilon (p+2)+\ell,\ell}$ & --- & $f^{\{k_i\}}_{\ell+1}$ & $\frac{\ell+\varepsilon}{\ell+1}$ \\
\hline $\mathcal{D}[p+4]_{\varepsilon(p+4),0}$ & $b^{\{k_i\}}_{\varepsilon (p+4),0}$ & --- & $\frac{4 \left(3 \varepsilon -\Delta _{34}\right) \left(4 \varepsilon -\Delta _{34}\right)}{\left(\Delta _{12}-\Delta _{34}+2 \varepsilon \right) \left(\Delta _{12}-\Delta _{34}+4 \varepsilon \right)}$\\
\hline $\mathcal{D}[p+2]_{\varepsilon(p+2),0}$ & --- & $f^{\{k_i\}}_{0}$ & $\frac{2 \left(2 \varepsilon -\Delta _{34}\right)}{\Delta _{12}-\Delta _{34}+2 \varepsilon }$ \\
\hline $\mathcal{D}[p]_{\varepsilon p,0}$ & --- & $(-1)^{\varepsilon+1}z^{-1}$ & 1 \\
\hline
\end{tabular}
\caption{The organization of normalized reduced blocks in extremality $\EE=2$ correlators.}
\label{reducedblocktable}
\end{table}

The non-trivial kernel of $\Delta_\varepsilon$ necessitates the consideration of uniqueness of the reduced block $b^{\{k_i\}}_{\Delta,\ell}$, which was derived as the inhomogeneous solution to the operator equation \eqref{eq:bopeq}. Any additional reduced block $\tilde{b}^{\{k_i\}}_{\Delta,\ell}$ would be a homogeneous solution satisfying
\begin{align}
    \Delta_\varepsilon\left[U \tilde{b}^{\{k_i\}}_{\Delta,\ell}\left(U,V\right)\right]=0.
\end{align}
Solutions to this equation involve the restricted Jack polynomial expansions that are used to define $f^{\{k_i\}}_{\ell}$ and inserting these into the other channels generates unphysical twist $t=\Delta-\ell=2\varepsilon-\Delta_{34}$ and $t=-\Delta_{34}$ blocks, leading us to conclude that $\tilde{b}^{\{k_i\}}_{\Delta,\ell}=0$ for physical four-point correlators. 

The organization of reduced blocks in Table \ref{reducedblocktable} assigns the single-variable blocks to supermultiplets containing twist $t=\Delta-\ell=2\varepsilon-\Delta_{34}$ and $t=-\Delta_{34}$ operators. The derivation in \cite{Dolan:2004mu} shows that the term involving $f^{\{k_i\}}$ in \eqref{eq:DGSdecomphalfsusy} resembles the solution to the Ward identity for next-to-extremal correlators and indeed, $\EE=1$ correlators are comprised of operators with twists $t=2\varepsilon-\Delta_{34},-\Delta_{34}$. In $d=4$ $\NN=2$ SCFTs, this single-variable function is intimately tied to the chiral algebra subsector discovered in \cite{Beem:2013sza}, however we emphasize that even without such a subsector in SCFTs with $\varepsilon\neq1$, the single-variable function plays a crucial role. We also point out that unlike in the maximally superconformal cases with $\varepsilon=1,2$, the single-variable functions are not manifestly determinable using crossing symmetry alone (unless $\varepsilon=1$). The existence of just a single R-symmetry cross-ratio restricts us from devising twists that isolate holomorphic constraints on $f^{\{k_i\}}$ and moreover, the operator $\Delta_\varepsilon$ makes the formulation of reduced crossing relations delicate, as we will discuss in Chapter \ref{chapter:outlook}.

\chapter{The $\mathcal{W}$-algebra bootstrap of 6d $\mathcal{N}=(2,0)$ theories}
\label{chapter:Walgebra}

\section{Overview}
\label{introWalg}

We will organize this Chapter as follows. In Section \ref{OPEselectionrules}, we adopt the same conventions for correlation functions as in Chapter \ref{chapter:RBMS} and describe the consequences of $\mathfrak{osp}(8^*|4)$ selection rules and physical considerations on OPE of certain 1/2-BPS operators.
\par
In Section \ref{6dWalgebraconjecture}, we demonstrate the twist that reduces the superconformal Ward identities to a holomorphicity constraint on the twisted correlator $\FF^{k_1k_2k_3k_4}$. We list the 6d operators that survive this procedure and explicitly twist an arbitrary mixed correlator superblock decomposition, presenting useful technical results along the way. The result is a global $SL(2,\mathbb{R})$ block decomposition involving 6d CFT data that can be directly compared with that of a chiral algebra. We briefly describe an ambiguity in such a comparison, known as the filtration problem.
\par
In Section \ref{Wg}, we elaborate on the particular $\WW_\mathfrak{g}$ algebras that were conjectured in \cite{Beem:2014kka} to be associated with 6d (2,0) theories of type $\mathfrak{g}$. We outline the VOA bootstrap method needed to compute OPE data beyond the universal Virasoro sector and demonstrate how both 6d (2,0) $\WW_\mathfrak{g}$ algebras of type $A_{N-1}$ and $D_N$ arise naturally from a particular parameter choice of the truncations of $\WW_{1+\infty}$. Our discussion of $\WW_{D_N}$ includes the explicit CFT datum $C^4_{44}(D_N)$ and Pfaffian operator that, via the 6d (2,0) theory, will encode quantum properties of $N$ M5 branes on a $\mathbb{Z}_2$ orbifold.
\par
In Section \ref{6ddata}, we use the holomorphic bootstrap method of \cite{Headrick:2015gba} to reformulate $\WW_\mathfrak{g}$ algebra four-point correlators into closed-form expressions involving minimal low-lying data. We compare this with our twisted 6d superblock expansion and extract 6d CFT data. Our data suggests generalizations of the conformal Regge trajectories discussed in \cite{Lemos:2021azv} and we use it to make predictions for trajectories in $\langle S_3S_3S_pS_p\rangle$.
\par
In Section \ref{Mtheory}, we make contact with 6d (2,0) theories' holographic relation to M-theory. After describing perturbative supergraviton scattering in M-theory on $\mathbb{R}^{11}$, we recall how compactification on $AdS_7\times S^4/\mathbb{Z}_\mathfrak{o}$ recasts this EFT expansion in terms of the 6d (2,0) central charge $c_\mathfrak{g}$. With this, we demonstrate the consistency of the large-$c_\mathfrak{g}$ expansion of all $\WW_\mathfrak{g}$ type 6d data with protected higher-derivative terms in the effective action on $AdS_7$.
\par
Several technical results are relegated to Appendices and others appeared in the ancillary \texttt{Mathematica} file accompanying the arXiv submission of \cite{Woolley:2025qbd}. Our conventions for 6d superblocks are reviewed in Appendix \ref{chapter:superblockconventions}, while Appendix \ref{chapter:VOAbootstrapconstraints} includes all of the VOA bootstrap relations needed in the main text, plus results for the exceptional 6d (2,0) theories of type $\mathfrak{g}=E_6,E_7,E_8$, obtained from the Jacobi identites $(W_iW_jW_k)$ for low $i,j,k>2$, as explained in Section \ref{Wg}. The ancillary \texttt{Mathematica} file associated with \cite{Woolley:2025qbd} presented all twisted correlators $\FF^{k_1k_2k_3k_4}$ up to $\{k_i\}=4$, the 6d data we computed therefrom, and more VOA bootstrap relations.

\section{Selection rules and the OPE in 6d}
\label{OPEselectionrules}
We will again be concerned with four-point functions of 1/2-BPS superconformal primary operators $S_k$. We will use the same conventions as those in Section \ref{maxsusysetup}, now specializing to $\varepsilon=2$ and to a particular family of 1/2-BPS operators we will call $S_k$, as described in the following. These are $\mathfrak{so}(6)$ scalars with $\Delta=2k$ and transform in the $[k,0]$ of $\mathfrak{so}(5)_R$, where $k\in\mathbb{N}$. The operator $S_1$ is the free scalar accounting for the center of mass degree of freedom of the M5 branes and decouples from the interacting theories we will study. The lowest dimension 1/2-BPS scalar in interacting theories is $S_2$, which is the superconformal primary of the stress tensor multiplet with $\Delta=4$. Unlike $S_k$ for $k>2$, $S_2$ exists universally in all local 6d (2,0) theories. In this work, we will consider mixed four-point functions involving $S_k$ with $2\leq k\leq 4$, although $S_3$ will be absent from $D_{N>3}$ theories. We can treat $S_k$ as a rank-$k$ traceless symmetric product of the $[1,0]$ of $\mathfrak{so}(5)_R$, which we denote by $S_{I_1\dots I_k}(x)$, where $I_i=1,\dots 5$. The operators $S_k$ are superconformal primaries of the 1/2-BPS supermultiplets $\mathcal{D}[k,0]$. As described in Section \ref{maxsusyreptheory}, such representations have the following tensor product
\begin{align}
    \mathcal{D}[k_1,0]\otimes\mathcal{D}[k_2,0]=& \;\;\;\;\bigoplus_{i=0}^{k_1}\bigoplus_{\substack{j=0}}^{k_1-i}\mathcal{D}[k_1+k_2-2(i+j),2j] \nonumber \\
    &\;\oplus\bigoplus_{i=1}^{k_1}\bigoplus_{\substack{j=0}}^{k_1-i}\bigoplus_{\ell=0}^{\infty}\mathcal{B}[k_1+k_2-2(i+j),2j]_\ell 
    \label{eq:select}
    \\ &\;\oplus\bigoplus_{i=2}^{k_1}\bigoplus_{\substack{j=0}}^{k_1-i}\bigoplus_{\ell=0}^{\infty}\bigoplus_{\Delta>6+\ell+2(k_1+k_2-2i)}^{\infty}\mathcal{L}[k_1+k_2-2(i+j),2j]_{\Delta,\ell}. \nonumber
\end{align}
where we assumed $k_1\leq k_2$.
\par
A superconformal multiplet $\mathcal{X}[d_1,d_2]_{\Delta,\ell}$ is defined to have a superconformal primary that transforms in the $[d_1,d_2]$ of $\mathfrak{so}(5)_R$ R-symmetry and in the rank-$\ell$ traceless symmetric irrep $[0,\ell,0]$ of the Lorentz algebra $\mathfrak{su}(4)$. The letter $\mathcal{X}$ specifies which shortening condition (or lack thereof) that the superconformal primary obeys. The shortening conditions of supermultiplets appearing in \eqref{eq:select} are\footnote{See \cite{Buican:2016hpb,Cordova:2016emh} for a more complete treatment of 6d $\mathcal{N}=(2,0)$ superconformal representation theory.}
\begin{align}
    &\mathcal{D}[p,q]\hspace{-3cm} &:\hspace{2.5cm}\Delta=&\;2(p+q),\nonumber \\
    &\mathcal{B}[p,q]_{\ell}\hspace{-3cm} &:\hspace{2.5cm} \Delta=&\;2(p+q)+4+\ell,
\label{eq:unitarity}
\\
    &\mathcal{L}[p,q]_{\Delta,\ell}\hspace{-3cm} &:\hspace{2.5cm} \Delta>&\;2(p+q)+6+\ell.\nonumber
\end{align}
\par
While selection rules enumerate all of the exchanged supermultiplets allowed by representation theory, additional considerations will constrain what appears in the physical OPE. For example, when $k_1=k_2$, Bose symmetry dictates that $\mathfrak{so}(5)_R$ irreps $[2a,2b]$ must have even/odd $\ell$ for even/odd $b$ (corresponding to a symmetric/antisymmetric irrep). The case $k_1=k_2$ would also nominally give rise to $\mathcal{B}[0,0]_{\ell}$ exchanges, however these are higher-spin conserved currents which do not exist in interacting theories \cite{Maldacena:2011jn}. The $S_k\times S_k$ self-OPE will always include the stress tensor superprimary $S_2\in\mathcal{D}[2,0]$. In terms of the $c$-coefficient of the canonically normalized stress tensor two-point function
\begin{align}
    \langle T_{\mu\nu}(x)T_{\rho\sigma}(0)\rangle = c \frac{84}{\pi^6}\frac{\mathcal{I}_{\mu\nu\rho\sigma}(x)}{|x|^{12}},
\end{align}
the $S_2$ exchanged in a correlator $\langle S_{k_1}S_{k_1}S_{k_2}S_{k_2}\rangle$ yields the three-point coefficient product
\begin{align}
\lambda_{k_1k_1\mathcal{D}[2,0]}\lambda_{k_2k_2\mathcal{D}[2,0]}=\frac{k_1k_2}{c},
\end{align}
which follows from the free theory with $c=1$. In this normalization, the $c$-coefficients of known the (2,0) theories labeled by $\mathfrak{g}\in\{A_{N-1},D_N,E_{6},E_{7},E_{8}\}$ are given by \cite{Beem:2014kka}
\begin{align}
    c_\mathfrak{g}=4d_\mathfrak{g} h_\mathfrak{g}^{\vee}+r_\mathfrak{g},
\end{align}
where $d_\mathfrak{g}, h_\mathfrak{g}^{\vee}$, and $r_\mathfrak{g}$ are the dimension, dual Coxeter number, and rank of $\mathfrak{g}$, respectively. For brevity, we while often suppress the $\mathfrak{g}$ subscript when $\mathfrak{g}$ is implied by the context.
\par
Representation theory also does not specify which explicit operators play the role of a given superprimary $\mathcal{X}[d_1,d_2]_{\Delta,\ell}$. For instance, operators $S_k$ are merely examples of superconformal primaries of the 1/2-BPS multiplets $\mathcal{D}[k,0]$ and we can also construct 1/2-BPS superprimaries out of linear combinations of normal-ordered products (i.e. multi-traces\footnote{Lacking a Lagrangian or even a conventional gauge theoretic interpretation, calling 6d (2,0) operators ``single-trace" or ``multi-trace" is an abuse of notation that we will continue in this work.}) of $S_k$. Lacking an $S_1$ operator, the superprimaries $\mathcal{D}[2,0]$ and $\mathcal{D}[3,0]$ appearing in this work are unambiguously $S_2$ and $S_3$. However, $\mathcal{D}[4,0]$ can be an admixture of $S_4$ and the $[4,0]$ projection of $:S_2 S_2:$. While we will not consider correlators involving external composite operators, they are necessarily exchanged in the OPE of any 1/2-BPS operators $S_i\times S_j$ and therefore play a role in every correlator we consider. Additional considerations are needed to specify the single- and multi-trace superprimaries appearing in a given OPE. 

One such set of considerations come from holography, wherein single-trace and multi-trace realizations of $\mathcal{D}[k,0]$ can be partially distinguished by their appearance in a large-$c_\mathfrak{g}$ expansion. For instance, when $S_{k_1}\times S_{k_2}$ exchanges a multiplet $\mathcal{D}[p,0]$ with $p<k_1+k_2$, the leading contribution to the three-point coefficient $\lambda_{k_1k_2\mathcal{D}[p,0]}$ is $O(c^{1/2})$ and comes from the single-trace contribution $S_{p}$. On the other hand, finiteness of the effective action on the $AdS_7$ dual requires that the exchanged $\mathcal{D}[k_1+k_2,0]$ has no single-trace contribution, as argued in \cite{Rastelli:2017udc,Rastelli:2017ymc} and reviewed in \cite{Chester:2025wti}. The latter extremal 3-point coefficient $\lambda_{k_1k_2\mathcal{D}[k_1+k_2,0]}$ is $O(1)$, stemming from its $:S_{k_1}S_{k_2}:$ double-trace contribution that survives in the generalized free field (GFF) limit $c\rightarrow\infty$.

Additional considerations include that, just as we excluded the exchange of $\mathcal{B}[0,0]_\ell$ multiplets with superprimary $:S_1\partial^\ell S_1:$, we also discard any other multi-trace operators involving $S_1$ in interacting theories. This will generically rule out certain low-lying $\mathcal{D}$ and $\mathcal{B}$ multiplets from \eqref{eq:select}. 
 Finally, we note that 6d (2,0) theories of type $D_N$ do not contain any $\mathcal{D}[k,0]$ with odd $k$ except the Pfaffian operator $P_N$ which is the superconformal primary of $\mathcal{D}[N,0]$, where $N$ can be odd. We will see in Section \ref{Wg} that the known OPEs of the corresponding $\mathcal{W}$-algebras will independently support all of the above statements. As an example of these ideas in practice, consider the superselection rule for $S_2\times S_3$:
\begin{align}
    \mathcal{D}[2,0]\otimes\mathcal{D}[3,0]=&\; \text{\textcolor{red}{$\underbrace{\cancel{\mathcal{D}[1,0]}}_{S_1}$}}
    \oplus\underbrace{\mathcal{D}[3,0]}_{S_3}
    \oplus\text{\textcolor{red}{$\underbrace{\cancel{\mathcal{D}[1,2]}}_{:S_1S_2:|_{[1,2]}}$}}
    \oplus\underbrace{\mathcal{D}[5,0]}_{:S_2S_3:|_{[5,0]}}
    \oplus\underbrace{\mathcal{D}[3,2]}_{:S_2S_3:|_{[3,2]}}
    \oplus\underbrace{\mathcal{D}[1,4]}_{:S_2S_3:|_{[1,4]}}\nonumber \\
    &\;\oplus\bigoplus_{\ell=0,1,2,...}^{\infty}\left(\text{\textcolor{red}{$\underbrace{\cancel{\mathcal{B}[1,0]_\ell}}_{:S_1\partial^\ell S_3:|_{[1,0]}}$}}
    \oplus\underbrace{\mathcal{B}[3,0]_\ell}_{:S_2\partial^\ell S_3:|_{[3,0]}}
    \oplus\underbrace{\mathcal{B}[1,2]_\ell}_{:S_2\partial^\ell S_3:|_{[1,2]}}\right) \\ &\;\oplus\bigoplus_{\ell=0,1,2,...}^{\infty}\bigoplus_{\Delta>8+\ell}^{\infty}\;\;\;\mathcal{L}[1,0]_{\Delta,\ell}. \nonumber
\end{align}
As discussed above, we removed $S_1$ and composite operators thereof. We also exclude $S_5$ and identify $\mathcal{D}[p_1,p_2]$ with $p_1+p_2=5$ with different projections of $:S_2S_3:$ and identify the semi-short operators $\mathcal{B}[p_1,p_2]_\ell$ with $p_1+p_2=3$ as projections of $:S_2\partial^\ell S_3:$. The $\mathcal{L}[1,0]_{\Delta,\ell}$ multiplets are unprotected and therefore have no general structure \textit{a priori}. At large $c$, the leading contributions involve double-trace operators of the schematic form $:S_p\partial^\ell\Box^{n}S_{p+1}:|_{[1,0]}$. At fixed bare twist $t^{(0)}=4p+2+2n\geq10$, there is mixing between $\left\lfloor\frac{t^{(0)}-6}{4}\right\rfloor$ such degenerate operators.

\section{The 6d/$\mathcal{W}$-algebra conjecture}
\label{6dWalgebraconjecture}
\subsection{The chiral algebra twist}
\label{chiraltwist}
As described in Chapter \ref{chapter:RBMS}, correlating space-time and R-symmetry cross-ratios with the twist $\alpha=\bar{\alpha}=\bar{z}^{-1}$, the superconformal Ward identity reduces to 
\begin{align}
\partial_{\bar{z}}\mathcal{G}^{k_1k_2k_3k_4}\left(z,\bar z;\bar{z}^{-1},\bar{z}^{-1}\right)=0,
\label{eq:twistscwi}
\end{align}
implying that this ``twisted correlator" is a meromorphic function $\mathcal{G}^{k_1k_2k_3k_4}\left(z,\bar z;\bar{z}^{-1},\bar{z}^{-1}\right)\equiv\mathcal{F}^{k_1k_2k_3k_4}(z)$. This motivates the decomposition of full solutions to \eqref{eq:scwi} into
\begin{align}
    \mathcal{G}^{k_1k_2k_3k_4}\left(z,\bar z;\alpha,\bar \alpha\right)=\mathcal{F}^{k_1k_2k_3k_4}\left(z,\bar z;\alpha,\bar \alpha\right)+\Upsilon\circ\mathcal{H}^{k_1k_2k_3k_4}\left(z,\bar z;\alpha,\bar \alpha\right),
\label{eq:Gscwidecomp}
\end{align}
with inhomogeneous part $\mathcal{F}^{k_1k_2k_3k_4}(z,\bar z;\alpha,\bar \alpha)$ and a homogeneous part $\Upsilon\circ\mathcal{H}^{k_1k_2k_3k_4}(z,\bar z;\alpha,\bar \alpha)$ that vanishes identically upon twisting. The twist $\alpha=\bar{\alpha}=\bar{z}^{-1}$ can be applied to the full correlator \eqref{eq:full4pt} by first restricting operators to lie on a fixed $\mathbb{R}^2\in\mathbb{R}^6$ with complex coordinates $z,\bar{z}$, i.e. taking $x_i=(\frac{1}{2}\left(z_i+\bar{z}_i\right),\frac{1}{2i}\left(z_i-\bar{z}_i\right),\mathbf{0})$. The twist is then implemented by further correlating the R-symmetry polarizations with plane coordinates such that $t_{ij}=\bar{z}_{ij}^2$. As described in \cite{Beem:2014kka}, this procedure is a reduction $\rho$ of the full 6d $\mathcal{N}=(2,0)$ operator algebra to the cohomology of a certain nilpotent supercharge $\mathbf{Q}$. Among the list of 6d operators we consider in \eqref{eq:unitarity}, the only operators that survive this reduction are found in the supermultiplets
\begin{align}
    \mathcal{D}[p,0],\hspace{1cm}\mathcal{D}[p,2],\hspace{1cm}\mathcal{B}[p,0]_{\ell}.
\label{eq:twistmultiplets}
\end{align}
In particular, only a subset of the BPS $\mathcal{D}$ and semi-short $\mathcal{B}$ supermultiplets will play a role, while unprotected $\mathcal{L}$ supermultiplets do not survive. Taking $k_1\leq k_2$ again, this restricts the selection rules in \eqref{eq:select} to 
\begin{align}
    \mathcal{D}[k_1,0]\otimes\mathcal{D}[k_2,0]\Big|_{\rho}=& \;\;\;\;\bigoplus_{i=0}^{k_1}\mathcal{D}[k_1+k_2-2i,0]\Big|_{\rho} \oplus\bigoplus_{i=0}^{k_1}\mathcal{D}[k_1+k_2-2i-2,2]\Big|_{\rho} \nonumber \\
    & \;\oplus\bigoplus_{i=1}^{k_1}\bigoplus_{\ell=0}^{\infty}\mathcal{B}[k_1+k_2-2i,0]_\ell\Big|_{\rho},
\label{eq:selecttwist}
\end{align}
 where we additionally apply the physical selection rules described in Section \ref{OPEselectionrules} as appropriate. The  reduction $\rho$ maps conformal multiplets in $\mathfrak{osp}(8^*|4)$ representations to global $\mathfrak{sl}(2,\mathbb{R})$ representations $v_{\Delta,\ell}$. For the operators we consider, the reduction maps \cite{Beem:2014kka}
\begin{align}
    \rho\;\;\;:\;\;\;\mathcal{D}[p,0]\mapsto v_{2p,0},\hspace{1cm}\mathcal{D}[p,2]\mapsto v_{2p+5,1},\hspace{1cm}\mathcal{B}[p,0]_{\ell}\mapsto v_{2p+6+\ell,\ell+2}.
\label{eq:rhomap}
\end{align}
We can see this explicitly at the level of individual 6d $\mathcal{N}=(2,0)$ superblocks in \eqref{eq:superblock}. In this construction, only $\mathbf{Q}$-closed operators emerge as meromorphic operators in the anticipated chiral algebra. The twist was such that any dependence on the anti-holomorphic cross-ratio $\bar{\chi}=\frac{\bar{z}_{12}\bar{z}_{34}}{\bar{z}_{13}\bar{z}_{24}}$ is $\mathbf{Q}$-exact and therefore does not contribute to the cohomological reduction $\rho$. 
Indeed, the superblocks associated with \eqref{eq:twistmultiplets} reduce to
\begin{align}
    \mathfrak{G}_{\mathcal{D}[p,0]}^{\Delta_{12},\Delta_{34}}\left(\chi,\bar{\chi};\bar{\chi}^{-1},\bar{\chi}^{-1}\right)=&\;\mathcal{Y}_{\frac{p}{2}\frac{p}{2}}^{k_{12},k_{34}}\;g_{2p,0}^{\Delta_{12},\Delta_{34}}(\chi), \nonumber \\
    \mathfrak{G}_{\mathcal{D}[p,2]}^{\Delta_{12},\Delta_{34}}\left(\chi,\bar{\chi};\bar{\chi}^{-1},\bar{\chi}^{-1}\right)=&\;\mathcal{Y}_{\frac{p}{2}+1\frac{p}{2}+1}^{k_{12},k_{34}}\;\mathcal{C}^{\mathcal{D}[p,2],\Delta_{12},\Delta_{34}}_{\mathcal{O}_{2p+5,1,\frac{p}{2}+1\frac{p}{2}+1}}\;g_{2p+5,1}^{\Delta_{12},\Delta_{34}}(\chi), \label{eq:superblocktwist}
    \\
    \mathfrak{G}_{\mathcal{B}[p,0]_\ell}^{\Delta_{12},\Delta_{34}}\left(\chi,\bar{\chi};\bar{\chi}^{-1},\bar{\chi}^{-1}\right)=&\;\mathcal{Y}_{\frac{p}{2}+1\frac{p}{2}+1}^{k_{12},k_{34}}\; \mathcal{C}^{\mathcal{B}[p,0]_\ell,\Delta_{12},\Delta_{34}}_{\mathcal{O}_{2p+6+\ell,\ell+2,\frac{p}{2}+1\frac{p}{2}+1}}\;g_{2p+6+\ell,\ell+2}^{\Delta_{12},\Delta_{34}}(\chi). \nonumber
\end{align}
We see that in this limit, the 6d blocks reduce to global $SL(2,\mathbb{R})$ blocks defined in Appendix \ref{chapter:superblockconventions} which represent exchanged conformal multiplets with a quasi-primary of holomorphic conformal weight $h=\frac{\Delta+\ell}{2}$. The factors $\mathcal{Y}_{m}^{k_{12},k_{34}}$ are the leading coefficients in the small-$\bar{\chi}$ expansion of the $Y_{mn}^{a,b}(\sigma,\tau)$ polynomials:
\begin{align}
    \lim_{\bar{\chi}\rightarrow0}Y_{\frac{p}{2}\frac{p}{2}}^{\frac{|k_{12}-k_{34}|}{2},\frac{|k_{23}-k_{14}|}{2}}\left(\bar{\chi}^{-2},\left(1-\bar{\chi}^{-1}\right)^2\right)=&\;\bar{\chi}^{-2p}\left(\mathcal{Y}_{\frac{p}{2}}^{k_{12},k_{34}}+O\left(\bar{\chi}^{-1}\right)\right).
\end{align} 
The $\bar{\chi}$-dependence in $G^{\Delta_{12},\Delta_{34}}_{\Delta,\ell}$ then precisely cancel the negative powers of $\bar{\chi}$ to give the result \eqref{eq:superblocktwist} and the constant $\mathcal{Y}_{\frac{p}{2}}^{k_{12},k_{34}}$ was defined in \eqref{eq:Rgluing}. The coefficients $\mathcal{C}^{\mathcal{X},\Delta_{12},\Delta_{34}}_{\mathcal{O}_{\Delta,\ell,mn}}$ can be obtained from the results in Chapter \ref{chapter:RBMS} or using the strategy in \cite{Chester:2014fya,Agmon:2017xes,Alday:2020tgi}. The only such coefficient appearing in $\langle S_pS_pS_qS_q\rangle$ obeys 
\begin{align}
    \mathcal{C}^{\mathcal{B}[n,0]_\ell,0,0}_{\mathcal{O}_{2n+6+\ell,\ell+2,\frac{n}{2}+1\frac{n}{2}+1}}=\frac{n+2}{4(n+1)}\frac{\ell+3}{\ell+1},
\end{align}
while we find that 
\begin{align}
    \mathcal{C}^{\mathcal{D}[n,2],4-2n,4-2n}_{\mathcal{O}_{2n+5,1,\frac{n}{2}+1\frac{n}{2}+1}}=&\;-\mathcal{C}^{\mathcal{D}[n,2],2n-4,4-2n}_{\mathcal{O}_{2n+5,1,\frac{n}{2}+1\frac{n}{2}+1}}=\frac{4 n}{(n+1) (n+2)}, \\
    \mathcal{C}^{\mathcal{B}[n,0]_\ell,4-2n,4-2n}_{\mathcal{O}_{2n+6+\ell,\ell+2,\frac{n}{2}+1\frac{n}{2}+1}}=&\;(-1)^\ell\mathcal{C}^{\mathcal{B}[n,0]_\ell,2n-4,4-2n}_{\mathcal{O}_{2n+6+\ell,\ell+2,\frac{n}{2}+1\frac{n}{2}+1}}=\frac{2 n}{(n+1) (n+2)}\frac{\ell+3}{\ell+1}, 
\end{align}
which are useful e.g. for studying $\langle S_2S_pS_2S_p\rangle$. In $\langle S_3S_3S_2S_4\rangle$ and $\langle S_2S_4S_4S_4\rangle$ we need 
\begin{align}
    \mathcal{C}^{\mathcal{B}[2,0]_\ell,-4,0}_{\mathcal{O}_{10+\ell,\ell+2,2\;2}}=\mathcal{C}^{\mathcal{B}[2,0]_\ell,0,-4}_{\mathcal{O}_{10+\ell,\ell+2,2\;2}}= \frac{1}{2}\frac{\ell+3}{\ell+1},\\
    \mathcal{C}^{\mathcal{B}[4,0]_\ell,-4,0}_{\mathcal{O}_{14+\ell,\ell+2,3\;3}}=\mathcal{C}^{\mathcal{B}[4,0]_\ell,0,-4}_{\mathcal{O}_{14+\ell,\ell+2,3\;3}}= \frac{2}{5}\frac{\ell+3}{\ell+1},
\end{align}
which concludes the list of such coefficients used in this work. So the chiral algebra twist devolves the 6d superblock expansion \eqref{eq:superblockdecomp} into the $SL(2,\mathbb{R})$ block expansion
\newpage
\begin{align}
\mathcal{F}^{k_1k_2k_3k_4}(\chi)= \delta_{k_1k_2}\delta_{k_3k_4}&\;+\sum_{p}\lambda_{k_1 k_2 \mathcal{D}[p,0]}\lambda_{k_3 k_4 \mathcal{D}[p,0]}\;\mathcal{Y}_{\frac{p}{2}}^{k_{12},k_{34}}\;g_{2p,0}^{\Delta_{12},\Delta_{34}}(\chi) \nonumber \\
&\;+\sum_{p}\lambda_{k_1 k_2 \mathcal{D}[p,2]}\lambda_{k_3 k_4 \mathcal{D}[p,2]}\;\mathcal{Y}_{\frac{p}{2}+1}^{k_{12},k_{34}}\;\mathcal{C}^{\mathcal{D}[p,2],\Delta_{12},\Delta_{34}}_{\mathcal{O}_{2p+5,1,\frac{p}{2}+1\frac{p}{2}+1}}\;g_{2p+5,1}^{\Delta_{12},\Delta_{34}}(\chi)
 \nonumber \\
&\;+\sum_{p}\sum_{\ell}\lambda_{k_1 k_2 \mathcal{B}[p,0]_\ell}\lambda_{k_3 k_4 \mathcal{B}[p,0]_\ell}\;\mathcal{Y}_{\frac{p}{2}+1}^{k_{12},k_{34}} \;\mathcal{C}^{\mathcal{B}[p,0]_\ell,\Delta_{12},\Delta_{34}}_{\mathcal{O}_{2p+6+\ell,\ell+2,\frac{p}{2}+1\frac{p}{2}+1}}\;g_{2p+6+\ell,\ell+2}^{\Delta_{12},\Delta_{34}}(\chi),
\label{eq:superblockdecomptwist}
\end{align}
where the $p$ sums include all supermultiplets $\mathcal{X}\in \left(\mathcal{D}[k_1,0]\times \mathcal{D}[k_2,0]\right)\big|_{\rho}\cap\left(\mathcal{D}[k_3,0]\times\mathcal{D}[k_4,0]\right)\big|_{\rho}$ as allowed by \eqref{eq:selecttwist}. This is an invitation to interpret 6d data $\lambda_{k_1 k_2 \mathcal{X}}\lambda_{k_3 k_4 \mathcal{X}}$ in terms of an auxiliary (and inevitably more tractable) 2d meromorphic CFT with four-point function
\begin{align}
    \mathcal{F}^{k_1k_2k_3k_4}(\chi)=\sum_{\mathcal{O},\mathcal{O}'}C_{k_1k_2}^{\mathcal{O}}G_{\mathcal{O}\mathcal{O}'}C_{k_3k_4}^{\mathcal{O}'}\;g_{\Delta_\OO,\ell_\OO}^{\Delta_{12},\Delta_{34}}(\chi).
\label{eq:2dblockdecomp}
\end{align}
\par
We briefly stop to point out an important coarsening that occurs when passing from \eqref{eq:superblockdecomp} to \eqref{eq:superblockdecomptwist} using the reduction \eqref{eq:rhomap}. While 6d superconformal multiplets and their corresponding superblocks depend on two quantum numbers $(\Delta,\ell)$, the $\mathfrak{sl}(2,\mathbb{R})$ representations and the global blocks in the reduction only depend on the combination $h=\frac{\Delta+\ell}{2}$\footnote{The fundamental issue, called the filtration problem, is that while 6d $\mathbf{Q}$-exact operators are labeled by $\mathfrak{so}(6)$ Lorentz quantum numbers $[c_1=0,c_2,c_3]$, $\mathfrak{so}(5)_R$ Dynkin labels $[d_1,d_2=0]$, and a scaling dimension fixed by $\Delta=2d_1+c_2+\frac{c_3}{2}$ \cite{Beem:2014kka}, the twisted translations used to define the cohomology violate the Cartan of an $\mathfrak{su}(2)$ subalgebra of $\mathfrak{so}(5)_R$, meaning that the reduction $\rho$ only preserves the quantum number $h=\frac{2d_1+c_2+\frac{c_3}{2}}{2}$. The 6d operators appearing in this work obey $c_3=0$ and we write $c_2=\ell$.}\footnote{The analogous ambiguity occurs in the 4d $\NN=2$ chiral algebra construction of \cite{Beem:2013sza}. It was observed in \cite{Beem:2017ooy} that $\mathfrak{su}(2)_R$ is violated in a sign-definite way, providing an organizational principle called $R$ filtration. Proposed derivations of this filtration and the related Macdonald refinement of the Schur limit of the 4d $\NN=2$ superconformal index from a purely VOA perspective have been made in e.g. \cite{Bonetti:2018fqz,Beem:2019tfp,Beem:2019snk,Beem:2024fom,Song:2016yfd,Xie:2019zlb}.}. This makes an explicit mapping between 6d operators and 2d quasi-primaries ambiguous and additional principles, such as crossing symmetry and the 6d OPE considerations in Section \ref{OPEselectionrules}, are needed to correctly deduce 6d CFT data from this reduction. In Section \ref{6ddataextraction} we will describe the practical obstacle that this poses when extracting 6d three-point coefficients $\lambda_{k_1 k_2 \mathcal{X}}\lambda_{k_3 k_4 \mathcal{X}}$, as well as the strategy we use to mostly overcome this.
\par
In the following section, we will elaborate on the particular chiral algebras that \cite{Beem:2014kka} conjectured are associated to 6d (2,0) theories of type $\mathfrak{g}$. This will provide the theory-specific input needed to interpret the spectrum of exchanged quasi-primaries $\OO$ and evaluate 6d CFT data $\lambda_{k_1 k_2 \mathcal{X}}\lambda_{k_3 k_4 \mathcal{X}}$.

\section{$\mathcal{W}$-algebras of type $\mathfrak{g}$}
\label{Wg}
Given the dearth of intuition for interacting 6d (2,0) theories, the authors of \cite{Beem:2014kka} needed to interpret their corresponding chiral algebras using minimal physical input. Their only postulate was the widely-believed folk theorem that the ring of 1/2-BPS operators in a (2,0) theory of type $\mathfrak{g}$ is freely-generated by a set of elements in one-to-one correspondence with the Casimir invariants of $\mathfrak{g}$. The $\mathfrak{so}(5)_R$ highest-weight states that form this 1/2-BPS ring are precisely those that yield the $v_{2p,0}$ quasi-primaries in Equations \eqref{eq:rhomap} and \eqref{eq:superblocktwist}. 
It was argued that these quasi-primaries are the complete set of generators of the chiral algebra. These spectral considerations led \cite{Beem:2014kka} to conjecture that for a 6d $\mathcal{N}=(2,0)$ theory of type $\mathfrak{g}$, the meromorphic CFT obtained by the cohomological reduction $\rho$ is a quantum $\mathcal{W}_\mathfrak{g}$ algebra with central charge
\begin{align}
    c_{2d}(\mathfrak{g})=c_\mathfrak{g}=4d_\mathfrak{g} h_\mathfrak{g}^{\vee}+r_\mathfrak{g}.
\label{eq:6d2dc}
\end{align}
where the proportionality factor $c_{2d}(\mathfrak{g})/c_\mathfrak{g}$ is fixed by the abelian (2,0) theory and its reduction to a $\mathfrak{u}(1)$ affine current algebra.
By $\WW_\mathfrak{g}$, we mean a $\WW$-algebra obtained via quantum Drinfel'd-Sokolov reduction of an affine Kac-Moody algebra $\hat{\mathfrak{g}}$\footnote{There are other ways to arrive at $\WW_\mathfrak{g}$, e.g. the coset construction, as described pedagogically in \cite{Watts:1996iz,Campoleoni:2024ced}.}. Loosely speaking, this procedure takes $\hat{\mathfrak{g}}$ and imposes constraints on its generators with a BRST procedure. The OPEs of the fields in the resulting BRST cohomology close on the algebra $\WW_\mathfrak{g}$. 
\par
For our purposes, it will be sufficient to view $\WW_\mathfrak{g}$ as a higher-spin extension of the Virasoro algebra. In particular, we start with the weight-2 Virasoro generator $T$ and add $r_\mathfrak{g}-1$ additional generators $W_{k_i}$ with conformal weights $\{k_i\}$ corresponding to degrees of the Casimir invariants of $\mathfrak{g}$. We will work in a basis where the additional generating currents $\{W_{k_i}\}$ are Virasoro primaries with respect to $T$\footnote{There are other bases for $\WW$-algebra generators such as the ``quadratic basis", which bounds the non-linearity of the operator algebra to be quadratic. While less natural from a 6d perspective, the quadratic basis proposes closed-form expressions for generic OPE coefficients, e.g. for $\mathfrak{g}=A_{N-1}$ in \cite{Prochazka:2014gqa}.}. Almost all quantum Drinfel'd Sokolov reductions $\WW_\mathfrak{g}$ are known to be subalgebras of truncations of a larger algebra $\WW_{1+\infty}[\lambda]$\footnote{This is not known for $F_4$, which does not affect the study of the ADE-classified 6d (2,0) theories.}, which additionally contains a spin-1 generator $W_1$ and depends on a central charge $c$ and a parameter $\lambda$ which are specified upon truncation, up to triality symmetry \cite{Prochazka:2019yrm}. In this sense, $\WW_{1+\infty}[\lambda]$ interpolates between every $\WW_\mathfrak{g}$ algebra relevant to our study and we can always obtain $\WW_\mathfrak{g}$ by a certain truncation of $\WW_{1+\infty}[\lambda]$. This allows us to follow \cite{Prochazka:2014gqa,Prochazka:2019yrm} and use triality and universality properties of $\WW_{1+\infty}[\lambda]$ to parameterize candidate 6d (2,0) $\WW_\mathfrak{g}$ algebras. 

$\WW_\mathfrak{g}$ symmetry has appeared in other 6d $\NN=(2,0)$ theoretical contexts, the most famous of which being the AGT correspondence \cite{Gaiotto:2009we, Alday:2009aq,Wyllard:2009hg}, where a 6d (2,0) theory of type $\mathfrak{g}$ is compactified on a complex curve $\CC$ and its remaining four non-compact directions are subjected to an $\Omega_{\epsilon_1,\epsilon_2}$ deformation. The correspondence relates the partition function of the resulting theory to correlators in a Toda theory exhibiting $\WW_\mathfrak{g}$ symmetry and a central charge that matches \eqref{eq:6d2dc} when $\epsilon_1=\epsilon_2$. Further evidence that the $\WW$-algebra conjecture of \cite{Beem:2014kka} is compatible with this structure includes \cite{Cordova:2016cmu}, which derives the aforementioned Toda theory via a dimensional reduction of the (2,0) theory on $S^4$ as well as \cite{Bobev:2020vhe}, which provides an alternative derivation of the $\WW_\mathfrak{g}$ algebra discussed in this work using an $\Omega_{\epsilon_1,\epsilon_2}$ deformation of the holomorphic topological twist of the (2,0) theory.

In the following subsections, we will briefly review the VOA bootstrap, before elucidating the $\WW$-algebras conjecturally related to (2,0) theories of type $\mathfrak{g}$\footnote{Shortly after this work was released, two papers \cite{Gaberdiel:2025eaf,Bonetti:2025kan} appeared, which analyzed the super $\WW$-algebras that arise in the chiral algebra reduction of 4d $\NN=4$ SCFTs using similar VOA bootstrap techniques.}. In Appendix \ref{chapter:VOAbootstrapconstraints}, we list the explicit $\WW_{A_{N-1}}$ and $\WW_{D_{N}}$ structure constant relations appearing in the correlators studied in this work\footnote{These relations match those appearing in \cite{Prochazka:2014gqa,Prochazka:2019yrm}, however our results for $\WW_N$ are without the normalization or orthogonality conventions of \cite{Prochazka:2014gqa}, some of which are awkward from a 6d perspective.}. In addition, we present associativity relations for some low-lying structure constants in the $\WW$-algebras of exceptional type $E_6,E_7,E_8$.

\subsection{VOA bootstrap generalities}
Given a list of generating fields $\{W_i\}$, one proposes an operator algebra by writing down ans{\"a}tze for the OPEs between each generator, i.e. the set of Laurent series
\begin{align}
    W_i(z)W_j(0)\sim \sum_{\alpha=-\infty}^{h_i+h_j}\frac{\{W_iW_j\}_{\alpha}(0)}{z^\alpha}.
\label{eq:voaOPE}
\end{align}
Such ans{\"a}tze are completely determined by the structure constants $C_{ij}^k$ appearing in the singular parts $\{W_iW_j\}_{\alpha>0}$ of this expression. The first regular term $\{W_iW_j\}_{0}$ is the normal-ordered product of $W_i$ and $W_j$ and one obtains quasi-primary and Virasoro primary projections of any term $\{W_iW_j\}_\alpha$ by taking appropriate subtractions. Following the conventions of \cite{Prochazka:2014gqa,Prochazka:2019yrm}, we refer to the Virasoro primary involving the normal-ordered product $:\OO_1\OO_{2}\cdots\OO_{m}:$ with $n$ derivatives as $[\OO_1\OO_{2}\cdots\OO_{m}]^{(n)}$. We refer the reader to \cite{Prochazka:2014gqa} and Appendix A of \cite{Bonetti:2018fqz} for further review of VOA OPEs and useful formulae.
\par
The crucial point is that not just any set of structure constants $\{C_{ij}^{k}\}$ will yield a consistent chiral algebra. The structure constants are constrained by the associativity of the VOA which in terms of the OPE \eqref{eq:voaOPE}, is set of Jacobi identities
\begin{align}
    \left\{W_i\left\{W_jW_k\right\}_\alpha\right\}_\beta-\left\{W_j\left\{W_iW_k\right\}_\beta\right\}_\alpha=\sum_{\gamma>0}\binom{\beta-1}{\gamma-1}\left\{\left\{W_iW_j\right\}_\gamma W_k\right\}_{\alpha+\beta-\gamma},
\end{align}
which we will collectively refer to as $\left(W_iW_jW_k\right)$. We can solve associativity constraints and  carry out various other OPE calculations seamlessly using the \texttt{Mathematica} package \texttt{OPEdefs} and its extension \texttt{OPEconf} introduced in \cite{Thielemans:1991uw,Thielemans:1994er}. While the $SL(2,\mathbb{R})$ global blocks in \eqref{eq:superblockdecomptwist} suggest that twisted 6d operators are most naturally thought of in terms of quasi-primaries, it is most efficient to express OPE ans{\"a}tze \eqref{eq:voaOPE} in terms of Virasoro primaries. The \texttt{MakeOPEP} command automatically computes coefficients of all normal-ordered products involving $T$ as determined by Virasoro symmetry. \texttt{OPEQPPole} can then be used to extract quasi-primary contributions to a given $\{W_iW_j\}_{\alpha}$.
\par
Our 6d normalization conventions mean that the meromorphic stress tensor obtained by twisting $S_2$ is rescaled compared to the canonically normalized Virasoro generator $T$ encoded in \texttt{OPEdefs}, i.e. 
\begin{align}
    S_2(x,t)\big|_\rho\equiv\hat{T}(\chi)=\sqrt{\frac{2}{c}}\;T(\chi).
\end{align}
Our 6d conventions also imply that generators $W_{k_i}$ are unit-normalized, i.e. $C_{ij}^0=\delta_{ij}$. However, the VOA bootstrap results presented in Appendix \ref{chapter:VOAbootstrapconstraints} and the ancillary \texttt{Mathematica} file of \cite{Woolley:2025qbd} will keep field normalizations and shift freedom unfixed for reference.

Finally, we note that the weight-1 current in $\WW_{1+N}$ can always be factored out and we will therefore consider neither $W_1$ nor normal-ordered products thereof in our OPE ans{\"a}tze. This is the VOA version of the statement that the 6d superconformal primary $S_1$ of $\DD[1,0]$ decouples from the spectrum of operators in interacting (2,0) theories. Put differently, the map $\rho$ in \eqref{eq:rhomap} shows that any $\DD[1,0]$ operator is necessarily captured by the chiral algebra and its redundancy in the $\WW$-algebra is consistent with its exclusion from the 6d selection rules in Section \ref{OPEselectionrules}.

\subsection{$\mathcal{W}_{A_{N-1}}=\mathcal{W}_N$}
The most widely studied family of $\WW_\mathfrak{g}$ algebras are the $\WW_N$ algebras associated with $\mathfrak{g}=A_{N-1}$. These are generated by the currents
\begin{align}
    \{T,W_3,W_{4},\dots,W_{N}\}. \nonumber
\end{align}
With this spectrum, we write ans{\"a}tze for all of the OPEs $W_i\times W_j$ for $i+j\leq10$, which are summarized in Equations (39) and (46) of \cite{Prochazka:2014gqa}. We use \texttt{OPEconf} to solve the associativity conditions $(W_iW_jW_k)$ for $i+j+k\leq12$ to find the relations presented in Appendix \ref{section:VOAbootstrapconstraintsA} and the ancillary \texttt{Mathematica} file associated with \cite{Woolley:2025qbd}. Upon rescaling generators and their normal-ordered composites to match our 6d conventions, we notice that each relation depends only on two parameters: the central charge $c$ and the squared structure constant $\left(C^4_{33}\right)^2$. In fact, it was proven in \cite{Linshaw:2017tvv} that all higher OPEs $W_i\times W_j$ continue to be determined by these parameters and that the family of $\WW_\infty$ algebras (of which $\WW_N$ are quotients) can be parametrized by $c$ and $\left(C^4_{33}\right)^2$.
\par
The authors of \cite{Gaberdiel:2012ku} analyzed the minimal representations of $\WW_N$ to fix the $c$-dependence of the parameter $\left(C^4_{33}\right)^2$ for any $\WW_N$ truncation of $\WW_\infty[\lambda=N]$. The resulting relation between $N$, $c$, and $\left(C^4_{33}\right)^2$ is cubic in $N$, revealing a triality symmetry under which 3 different values of $N$ at fixed $c$ can give rise to the same algebra. This motivates the parameterization of $\mathcal{W}_N$ algebras introduced in \cite{Prochazka:2014gqa}, in terms of three roots $\lambda_i$:
\begin{align}
    0=&\;\lambda_1\lambda_2+\lambda_1\lambda_3+\lambda_2\lambda_3, \nonumber \\
    c=&\;(\lambda_1-1)(\lambda_2-1)(\lambda_3-1),\\
    \frac{\left(C^4_{33}\right)^2C^0_{44}}{\left(C^0_{33}\right)^2}=&\;\frac{144}{c(5c+22)}\frac{\left(c+2\right)\left(\lambda_1-3\right)\left(\lambda_2-3\right)\left(\lambda_3-3\right)}{\left(\lambda_1-2\right)\left(\lambda_2-2\right)\left(\lambda_3-2\right)}. \nonumber
\end{align}
We realize the central charge relation \eqref{eq:6d2dc} by choosing $(\lambda_1,\lambda_2,\lambda_3)=(-2N,-2N,N)$, i.e.\footnote{The fixed $N$-dependence of $c$ in 6d (2,0) theories reduces the triality symmetry of $\WW_N$ to the duality $\WW_N[c]\simeq\WW_{-2N}[c]$ for fixed $c$.}
\begin{align}
c_{2d}(A_{N-1})=4N^3-3N-1=c_{A_{N-1}}.
\end{align}
In our 6d normalization conventions, we then have
\begin{align}
\left(C_{33}^4\right)^2=\frac{144}{c(5c+22)}\frac{\left(c+2\right)\left(N-3\right)\left(c\left(N+3\right)+2\left(4N+3\right)\left(N-1\right)\right)}{\left(N-2\right)\left(c\left(N+2\right)+\left(3N+2\right)\left(N-1\right)\right)}.
\label{eq:C334A}
\end{align}
It will be useful to express certain correlators in terms of $C^4_{44}$ for comparison with $D_N$ theory results, so from Appendix \ref{section:VOAbootstrapconstraintsA} we quote that
\begin{align}
    C_{44}^4(A_{N-1})=&\;\frac{3 (c+3) C_{33}^4 }{(c+2)}-\frac{288 (c+10)}{c (5 c+22) C_{33}^4}.
\label{eq:C444A}
\end{align}

\subsection{$\mathcal{W}_{D_{N}}$}
The $\WW_{D_{N}}$ algebras should be generated by currents with weights labeled by the orders of Casimir invariants of $D_N$, so we write
\begin{align}
    \{T,W_4,W_6,\dots,W_{2N-2},p_N\}. \nonumber
\end{align}
We can again encode this spectrum and the OPE ans{\"a}tze into \texttt{OPEconf} and solve the associativity conditions. We will first ignore the $p_N$ generator and only consider the sector involving generators $\{T,W_{i}\}$, which only have even spin. The relevant structure constant relations are listed in Appendix \ref{section:VOAbootstrapconstraintsD}. It will be useful to view the $\{T,W_{i}\}$ sector as a truncation of the even-spin $\WW_\infty^\text{e}$ algebras that arise e.g. in even spin minimal holography \cite{Candu:2012ne}. Upon fixing rescaling and shift symmetries we again find that all structure constant relations can be expressed in terms of $c$ and a parameter we can choose to be $(C_{44}^4)^2$. Analogously to $\WW_N$, it was proven in \cite{Kanade:2018qut} that $\WW_\infty^\text{e}$ algebras exist in a two-parameter family, and so the operator algebra of the $\{T,W_{i}\}$ sector will depend only on $c$ and $(C_{44}^4)^2$ for any $N$.
\par
To compute the $c$-dependence of $(C_{44}^4)^2$, the authors of \cite{Candu:2012ne} studied the three minimal representations $\phi_{a}$ of $\WW_\infty^\text{e}$, each with weight $h_a$ and OPE ans{\"a}tze
\begin{align}
W_4\times \phi_{a} =&\;C_{4a}^{a} \phi_{a}, \nonumber \\
W_6\times \phi_{a}=&\;C_{6a}^{a}\phi_{a}+C_{6a}^{[4a]^{(0)}}[W_4\phi_{a}]^{(0)}+C_{6a}^{[4a]^{(1)}}[W_4\phi_{a}]^{(1)}.
\label{eq:PfaffianOPE}
\end{align}
The $\left(W_4W_4\phi_{a}\right)$ Jacobi identities give that
\begin{align}
C_{4a}^{a} =\frac{-\left(h_a \left(c h_a+c+3 h_a^2-7 h_a+2\right) \left(2 c h_a+c+16 h_a^2-10 h_a\right)\right)}{12 \left(2 c^2 h_a^2-2 c^2 h_a-9 c^2+36 c h_a^3-147 c h_a^2+120 c h_a-6 c+24 h_a^3+10 h_a^2-28 h_a\right)}C_{44}^4,
\label{eq:C4aa}
\end{align}
while the $\left(W_4W_6\phi_{a}\right)$ Jacobi identities fix the form of $(C_{44}^4)^2/C_{44}^0$ in terms of $c$ and $h_a$. 
\par
This minimal representation analysis holds for any truncation of $\WW_\infty^\text{e}$, such as $\mathcal{W}_{B_{N}}$ or $\mathcal{W}_{C_{N}}$. We specialize our discussion to $\mathcal{W}_{D_{N}}$ by identifying the minimal representation $\phi_3$ with the generator $p_N$, causing $p_N$ to inherit the OPE data in \eqref{eq:PfaffianOPE} and \eqref{eq:C4aa} \cite{Candu:2012ne,Prochazka:2019yrm}. Although the generator $p_N$ of (potentially odd) weight $h_3=N$ excludes $\mathcal{W}_{D_{N}}$ from being a truncation of $\WW_\infty^\text{e}$, it can be embedded in $\WW_{1+\infty}$. This means that $\mathcal{W}_{D_{N}}$ inherits the same triality symmetry as $\WW_N$, motivating the parameterization introduced in \cite{Prochazka:2019yrm} which expresses the central charge in terms of roots $\lambda_i$ as 
\begin{align}
    c=-\frac{\left(\lambda_1+2\lambda_2\left(\lambda_1+1\right)\right)\left(\lambda_2+2\lambda_1\left(\lambda_2+1\right)\right)}{\lambda_1+\lambda_2}.
\end{align}
Taking the same choice of roots $(\lambda_1,\lambda_2,\lambda_3)=(-2N,-2N,N)$, we find
\begin{align}
c_{2d}(D_{N})=16N^3-24N^2+9N=c_{D_{N}},
\label{eq:2dcD}
\end{align}
which is exactly the conjectured relationship \eqref{eq:6d2dc} for $\mathfrak{g}=D_{N}$. 
In our 6d normalizations, $\left(W_4W_6\phi_{a}\right)\leftrightarrow\left(W_4W_6p_N\right)$ then gives us that
\begin{align}
&C_{44}^4\left(D_N\right)^2=\frac{144}{c(5c+22)}\nonumber\\
&\;\;\;\;\;\times\frac{\left(c^2 (2 (N-1) N-9)+3 c (N (N (12 N-49)+40)-2)+2 N (N (12 N+5)-14)\right)^2}{\left((c-7) N+c+3 N^2+2\right) (c (N-2) (2 N-3)+N (4 N-5)) (2 c N+c+2 N (8 N-5))}.
\label{eq:C444D}
\end{align}
We point out that the $p_N$ generator is expected from a 6d perspective, in that it is the twisted version of the Pfaffian superconformal primary $P_N$ of the $\mathcal{D}[N,0]$ supermultiplet that is expected in the SCFT dual to the M-theory orbifold $AdS_7\times S^4/\mathbb{Z}_2$ \cite{Witten:1998xy,Aharony:1998rm}.

\subsection{Accidental isomorphisms}
Isomorphisms between the $A_{N-1}$ and $D_N$ algebras for low $N$ imply that their associated 6d (2,0) theories should coincide. As a basic consistency check, we can see this working at the level of the $\WW$-algebras constructed above.
\\\\
\noindent
\underline{$D_1\simeq\mathfrak{u}(1)$:}\\
The algebra $\WW_{D_1}$ is generated only by the Pfaffian operator $p_1$ of weight 1, making it isomorphic to the $\mathfrak{u}(1)$ affine current algebra obtained by twisting the abelian (2,0) theory.
\\\\
\noindent
\underline{$D_2\simeq A_1\times A_1$:}\\ 
Here, the central charge relation \eqref{eq:6d2dc} gives
\begin{align}
    c_{D_2}=&\;50=c_{A_1,1}+c_{A_1,2}.
\end{align}
In the primary basis, the $\WW_{D_2}$ algebra is generated by a Virasoro generator $T_{D_2}$ and Pfaffian primary $p_2$. On the other hand, $\WW_{A_1\times A_1}$ is generated by two decoupled Virasoro generators $T_{A_1,1}$ and $T_{A_1,2}$. We reconcile these pictures by identifying $T_{D_2}=T_{A_1,1}+T_{A_1,2}$ and $p_2=T_{A_1,1}-T_{A_1,2}$. A short OPE calculation then shows that $p_2$ is a primary with respect to $T_{D_2}$, thanks to the condition that $c_{A_1,1}=c_{A_1,2}$.
\\\\
\noindent
\underline{$D_3\simeq A_3$:}\\ 
In this case, the Pfaffian operator $p_3$ is isomorphic to the $W_3$ current of $\mathcal{W}_4$ while $W_4$ plays the same role in both algebras. Indeed, using the central charge relation \eqref{eq:6d2dc}
\begin{align}
    c_{D_3}=&\;243=c_{A_3}, 
\end{align}
while the OPE data \eqref{eq:C334A}, \eqref{eq:C4aa}, \eqref{eq:WArelations}, \eqref{eq:C444A}, and \eqref{eq:C444D} give
\begin{align}
    C^{p_3}_{4p_3}(D_3)^2=&\;\frac{11858}{166995}=C^{3}_{34}(A_3)^2,  \\
    C^4_{44}\left(D_3\right)^2=&\;\frac{2341448}{204568875}=C^4_{44}\left(A_3\right)^2. \nonumber 
\end{align}
\par
Incidentally, the correlators studied in this work exhaust every possible four-point function of strong generators in these low-rank theories. The explicit form of the twisted correlators $\FF^{k_1k_2k_3k_4}$ in the ancilliary \texttt{Mathematica} file of \cite{Woolley:2025qbd} demonstrates the equivalence of each pair of isomorphic twisted theories.

\section{6d (2,0) CFT data from the holomorphic bootstrap}
\label{6ddata}
Having identified a twisted subsector of 6d (2,0) operators with a $\mathcal{W}_\mathfrak{g}$ algebra, we can study twisted 6d correlators $\mathcal{F}^{k_1k_2k_3k_4}(\chi)$ using the power of meromorphic CFT. In particular, we wish to compute the OPE coefficients $\lambda_{k_1 k_2 \mathcal{X}}\lambda_{k_3 k_4 \mathcal{X}}$ for the supermultiplets $\mathcal{X}\in\{\mathcal{D}[p,0],\mathcal{D}[p,2],\mathcal{B}[p,0]_{\ell}\}$ that survive the reduction $\rho$. We will do this by comparing the twisted block decomposition \eqref{eq:superblockdecomptwist} with a closed-form expression for $\mathcal{F}^{k_1k_2k_3k_4}(\chi)$ obtained using the holomorphic bootstrap method of \cite{Headrick:2015gba}.
\subsection{Holomorphic bootstrap}
\label{merobootstrap}
Following the ``holomorphic bootstrap" method of \cite{Headrick:2015gba}, we can use crossing symmetry and the observation that the only singularities of $\mathcal{F}^{k_1k_2k_3k_4}(\chi)$ in the complex $\chi$-plane  are at $\chi=0,1,\infty$, to obtain closed-form expressions for $\mathcal{F}^{k_1k_2k_3k_4}(\chi)$. In particular, for four-point functions of chiral quasi-primaries of weight $h_i=k_i$, we have that 
\begin{align}
\mathcal{F}^{k_1k_2k_3k_4}(\chi)=G_{k_1k_2}G_{k_3k_4}+\sum_{n=1}^{k_1+k_4}\alpha_{n,\{k_i\}}\chi^n+\sum_{n=1}^{k_2+k_3}\beta_{n,\{k_i\}}\left(\left(1-\chi\right)^{-n}-1\right).
\label{eq:closedformchiralcorrelator}
\end{align}
The coefficients $\alpha_{n,\{k_i\}}$ and $\beta_{n,\{k_i\}}$ are determined by the singular behavior at $\chi=\infty$ and $\chi=1$, which are accessed by crossing relations to the $1\leftrightarrow4$ and $2\leftrightarrow4$ permutations, respectively. Explicitly, we have 
\begin{align}
     \alpha_{n,\{k_i\}}=&\; (-1)^\Sigma\sum_{h=0}^{k_1+k_4-n}\sum_{\mathcal{O}(h),\mathcal{O}'(h)}C_{k_4k_2}^{\mathcal{O}}C_{k_3k_1}^{\mathcal{O}'}G_{\mathcal{O}\mathcal{O}'}\frac{\left(h-k_{42}\right)_{k_1+k_4-h-n}\left(h-k_{13}\right)_{k_1+k_4-h-n}}{\left(k_1+k_4-h-n\right)!\left(2h\right)_{k_1+k_4-h-n}}, 
\end{align}
\begin{align}
    \beta_{n,\{k_i\}}=&\; \nonumber \\ (-1)^\Sigma&\;\sum_{h=0}^{k_2+k_3-n}\sum_{\mathcal{O}(h),\mathcal{O}'(h)}C_{k_1k_4}^{\mathcal{O}}C_{k_3k_2}^{\mathcal{O}'}G_{\mathcal{O}\mathcal{O}'}
    \sum_{l=0}^{k_2+k_3-h-n}\frac{\left(h-k_{14}\right)_{l}\left(h-k_{23}\right)_{l}\left(-k_3-k_4\right)_{k_2+k_3-h-n-l}}{\left(k_2+k_3-h-n-l\right)!(l)!\left(2h\right)_{l}},
\end{align}
where $\Sigma=k_1+k_2+k_3+k_4$. It is understood in these expressions that we sum over all possible pairs of exchanged quasi-primaries $\mathcal{O},\mathcal{O}'$ appearing in the two OPEs, where both quasi-primaries have equal weight $h$, as in the $SL(2,\mathbb{R})$ block decomposition of a chiral algebra four-point function in \eqref{eq:2dblockdecomp}. It will be impractical to diagonalize our basis of quasi-primaries and $G_{\mathcal{O}\mathcal{O}'}$ capture possibly off-diagonal two-point function coefficients. While not especially illuminating, the formulae for $\alpha_{n,\{k_i\}},\beta_{n,\{k_i\}}$ demonstrate that meromorphicity and crossing symmetry constrain $\mathcal{F}^{k_1k_2k_3k_4}(\chi)$ to depend only on a finite number of low-lying OPE coefficient products $C_{ij}^{\mathcal{O}}G_{\mathcal{O}\mathcal{O}'}C_{kl}^{\mathcal{O}'}$ appearing in the block decomposition \eqref{eq:2dblockdecomp}.
Our summary has thus far applied to a generic meromorphic CFT and theory-dependent input is needed to specify the spectrum of exchanged quasi-primaries and the OPE coefficients. We will henceforth specialize to the case of 
$\mathcal{W}_\mathfrak{g}$, where we normalize strong generators $W_i,W_j$ such that $G_{ij}=\delta_{ij}$.
\par
Although crossing symmetry was used to write \eqref{eq:closedformchiralcorrelator}, the expression \eqref{eq:closedformchiralcorrelator} does not manifestly solve the crossing equations. Upon twisting, the 6d crossing relations \eqref{eq:12cross},\eqref{eq:13cross}, and \eqref{eq:23cross} reduce to 
\begin{align}
\mathcal{F}^{k_1k_2k_3k_4}(\chi)=\;&\frac{1}{\left(1-\chi\right)^{k_3-k_4}}\mathcal{F}^{k_2k_1k_3k_4}\left(\frac{\chi}{\chi-1}\right), 
\label{eq:chiralcrossingu}
\\
=\;&\frac{\chi^{k_1+k_2}}{(1-\chi)^{k_2+k_3}}\mathcal{F}^{k_3k_2k_1k_4}\left(1-\chi\right).
\label{eq:chiralcrossingt}
\end{align} 
Demanding that $\mathcal{F}^{k_1k_2k_3k_4}(\chi)$ satisfies \eqref{eq:chiralcrossingu} and \eqref{eq:chiralcrossingt} imposes non-trivial constraints on the structure constants $C_{ij}^{\mathcal{O}}$ appearing in $\alpha_{n,\{k_i\}},\beta_{n,\{k_i\}}$ for $\{k_i\}$ and its $1\leftrightarrow4$ and $2\leftrightarrow4$ crossed configurations. These constraints will turn out to be the same as those derived using the VOA bootstrap. As a consistency check for our methodology, we conducted this crossing analysis for all of the correlators in this work and obtained the same constraints on the $\mathcal{W}$-algebra structure constants as those computed using \texttt{OPEconf} and recorded in Appendix \ref{chapter:VOAbootstrapconstraints}. The upshot is that every twisted correlator can be expressed in terms of only $c(\mathfrak{g})$ and either $C_{33}^4$ or $C_{44}^4(\mathfrak{g})$. For example, we have
\begin{align}
    \FF^{22pp}(\chi)=&\;1+\delta _{2p}\left(\frac{1}{(1-\chi )^4}+1\right) \chi ^4 +\frac{2 p \chi ^2 (\chi  (p \chi -2)+2)}{c (\chi -1)^2}, \nonumber \\
    \FF^{2p2p}(\chi)=&\;\delta _{2p}\frac{\chi ^{p-2}(2 (\chi -1) \chi  ((\chi -1) \chi +2)+1)}{(\chi -1)^4}+\frac{\chi ^p \left(c (\chi -1)^2 \chi ^2+2 p^2+4 p (\chi -1) \chi \right)}{c (\chi -1)^2}, \nonumber \\
    \FF^{2334}(\chi)=&\;\frac{\sqrt{2} \chi ^3 (\chi  (3 \chi -2)+3)}{ (\chi -1)^2} \frac{C_{33}^4}{\sqrt{c}}, \nonumber \\ 
    \FF^{2444}(\chi)=&\;\frac{4 \sqrt{2} \chi ^4 ((\chi -1) \chi +1)}{(\chi -1)^4}\frac{ C_{44}^4}{\sqrt{c}},\nonumber \\
    \FF^{3344}(\chi)=&\;1-\frac{12 (\chi  (5 \chi +2)-2) \chi ^2}{c (\chi -1)^2}\nonumber \\
    &\;+\frac{\chi ^4  \left(3 (c+2) \chi ^4-8 (c+2) \chi ^3+(17 c+43) \chi ^2-18 (c+3) \chi +9 (c+3)\right)}{3(\chi -1)^4}\frac{\left(C^4_{33}\right)^2}{c+2}.
\label{eq:twistedFexamples}
\end{align}
We have computed all $\FF^{k_1k_2k_3k_4}(\chi)$ up to and including $\{k_i\}=4$ and displayed them explicitly in the ancilliary \texttt{Mathematica} file accompanying \cite{Woolley:2025qbd}. We point out that the authors of \cite{Behan:2021pzk} use a similar bootstrap procedure to write down a closed-form expression for $\FF^{k_1k_2k_3k_4}(\chi)$ to leading order in $c^{-1}$. The authors of \cite{Rastelli:2017ymc} previously wrote down formulae for $\FF^{kkkk}(\chi)$ up to $k=4$ to leading order in $c^{-1}$, which match our results. An immediate consequence is that we can uplift the 2d correlator $\mathcal{F}^{k_1k_2k_3k_4}(\chi)$ to the 6d inhomogeneous correlator $\hat{\mathcal{F}}^{k_1k_2k_3k_4}\left(U,V;\sigma,\tau\right)$. The latter is constrained to be a polynomial of degree $\{k_i\}$ in $\sigma,\tau$ (times $\tau^\delta$), to satisfy the crossing relations \eqref{eq:23cross} and \eqref{eq:13cross}, and to reduce to $\mathcal{F}^{k_1k_2k_3k_4}(\chi)$ upon twisting. We can apply these constraints to the examples in \eqref{eq:twistedFexamples} to find\footnote{Note that our expression for $\mathcal{F}^{22pp}\left(U,V;\sigma,\tau\right)$ corrects a typo in Equation (2.17) of \cite{Alday:2020tgi}.}
\begin{align}
   \hat{\mathcal{F}}^{22pp}\left(U,V;\sigma,\tau\right)=&\;1+\delta _{2p} \left(\sigma ^2 U^4+\frac{\tau ^2 U^4}{V^4}\right)+\frac{2 p}{c} \left(\frac{(p-1) \sigma  \tau  U^4}{V^2}+\sigma  U^2+\frac{\tau  U^2}{V^2}\right),\nonumber  \\
   \hat{\mathcal{F}}^{2p2p}\left(U,V;\sigma,\tau\right)=&\;U^{p-2}\left(\sigma ^2 U^4+\delta _{2p} \left(1+\frac{\tau ^2 U^4}{V^4}\right)+\frac{2 p}{c} \left(\frac{(p-1) \tau  U^2}{V^2}+\frac{\sigma  \tau  U^4}{V^2}+\sigma  U^2\right)\right),\nonumber \\
   \hat{\mathcal{F}}^{2334}\left(U,V;\sigma,\tau\right)=&\; \frac{C_{33}^4 }{\sqrt{c}}\left(\frac{2 \sqrt{2} \sigma  \tau  U^5}{V^2}+\sqrt{2} \sigma  U^3+\frac{2 \sqrt{2} \tau  U^3}{V^2}\right), \nonumber \\ 
   \hat{\mathcal{F}}^{2444}\left(U,V;\sigma,\tau\right)=&\; \frac{C_{44}^4}{\sqrt{c}} \left(\frac{2 \sqrt{2} \sigma  \tau  U^4}{V^2}+\frac{2 \sqrt{2} \tau ^2 U^4}{V^4}+\frac{2 \sqrt{2} \sigma  \tau ^2 U^6}{V^4}\right), \nonumber \\ 
\hat{\mathcal{F}}^{3344}\left(U,V;\sigma,\tau\right)=&\; 1+\frac{12}{c}\left(\sigma  U^2+\frac{\tau  U^2}{ V^2}-6\frac{\sigma\tau U^4}{V^2}\right)\nonumber \\&\;+\frac{\left(C_{33}^4\right)^2}{3}\left(\sigma ^2 U^4+\frac{\tau ^2 U^4}{V^4}+\frac{2 \sigma  \tau ^2 U^6}{ V^4}+\frac{2 \sigma ^2 \tau  U^6}{V^2}
   \right)+\frac{(7 c+23) \left(C_{33}^4\right)^2}{3 (c+2)} \frac{\sigma  \tau  U^4}{V^2},
\end{align}
where the hats are a reminder to reinstate the factor $U^{k_{34}}$ to obtain the $\mathcal{F}^{k_1k_2k_3k_4}\left(U,V;\sigma,\tau\right)$ contribution to $\mathcal{G}^{k_1k_2k_3k_4}\left(U,V;\sigma,\tau\right)$. The uplift and decomposition in \eqref{eq:Gscwidecomp} are not unique and one can always ``improve" $\mathcal{F}^{k_1k_2k_3k_4}\left(U,V;\sigma,\tau\right)$, e.g. to organize $\mathcal{G}^{k_1k_2k_3k_4}\left(U,V;\sigma,\tau\right)$ in a reduced superblock expansion as done for $\langle S_2S_2S_pS_p\rangle$ in \cite{Alday:2020tgi}.

Before we proceed, it is instructive to contrast the relative utility of the chiral algebra and protected correlator $\FF^{k_1k_2k_3k_4}$ in 6d (2,0) theories with their analogues in 4d $\NN=4$ super Yang-Mills SCFT, where the chiral algebra is a certain non-unitary super $\WW$-algebra \cite{Beem:2013sza}. Four-point correlators of 1/2-BPS superprimaries in 4d $\NN=4$ theories obey analogous superconformal Ward identities and can be decomposed as in \eqref{eq:Gscwidecomp}, where the operator $\Upsilon^{(4d)}$ becomes a multiplicative factor and $\FF_{(4d)}^{k_1k_2k_3k_4}$ again encodes the holomorphic remainder after the twist. While $\FF_{(4d)}^{k_1k_2k_3k_4}$ can be determined using the underlying chiral algebra, the non-renormalization theorems of \cite{Dolan:2001tt} dictate that one may just as well determine this contribution using Wick contractions in the free theory where $g_\text{YM}=0$\footnote{See \cite{Alday:2014qfa, Beem:2016wfs, Bissi:2020jve} for explicit results of both methods for $\FF_{(4d)}^{2222},\FF_{(4d)}^{2233},\FF_{(4d)}^{2323},$ and $\FF_{(4d)}^{3333}$.}. Constraints from the 4d $\NN=4$ chiral algebra twist become indispensable, however, when considering higher-point functions \cite{Goncalves:2025jcg,VilasBoas:2025vvw}, as well as four-point correlators involving external 1/4-BPS superprimaries \cite{Bissi:2024tqf}. 

Unlike 4d $\NN=4$ super Yang-Mills theory, 6d $\NN=(2,0)$ theories lack a coupling parameter or a conventional free field limit with which one can fix $\FF^{k_1k_2k_3k_4}$ and so the $\WW$-algebra conjecture provides the only known principle for determining this contribution. From a holographic viewpoint, the 4d $\NN=4$ chiral algebra is agnostic to the 't Hooft coupling $\lambda^2=g_\text{YM}^2N$ and therefore does not encode stringy corrections to supergravity in the type IIB dual on $AdS_5\times S^5$. By contrast, 6d $\NN=(2,0)$ $\WW$-algebra data has an infinite expansion in non-trivial powers of $c_{6d}^{-1}$, which we will interpret holographically in Section \ref{Mtheory} as describing protected M-theory higher-derivative corrections to supergravity on $AdS_7\times S^4/\mathbb{Z}_\mathfrak{o}$.

\subsection{Extracting 6d CFT data}
\label{6ddataextraction}
Equipped with a closed-form expression for $\mathcal{F}^{k_1k_2k_3k_4}(\chi)$ in \eqref{eq:closedformchiralcorrelator}, we can simply compare this with the twisted 6d block expansion \eqref{eq:superblockdecomptwist} in a small-$\chi$ expansion to obtain 6d data $\lambda_{k_1 k_2 \mathcal{X}}\lambda_{k_3 k_4 \mathcal{X}}$ in terms of minimal $\WW_\mathfrak{g}$ data. 

An immediate issue is the filtration ambiguity explained at the end of Section \ref{chiraltwist}. At the level of determining $\lambda_{k_1 k_2 \mathcal{X}}\lambda_{k_3 k_4 \mathcal{X}}$, the basic problem is that there are as many, if not more ways of building quasi-primaries of fixed $h=\frac{\Delta+\ell}{2}$ from $W_{i}$, as there are 6d twisted superconformal multiplets allowed by the selection rules \eqref{eq:selecttwist}. Moreover, 6d supermultiplets that would normally be distinguishable by a twist parameter $\bar{h}=\frac{\Delta-\ell}{2}$ become degenerate when only parameterized by $h$. For example, the 6d superprimary $\DD[6,0]$ and the $\mathbf{Q}$-exact superdescendant $(\Delta,\ell)=(10,2)$ of $\BB[2,0]_0$ both have $h=6$ and can \textit{a priori} correspond to any of the 2d operators $W_6, \hat{\OO}_{6,T''T}, \hat{\OO}_{6,T'W_3}, \hat{\OO}_{6,TW_4}, \hat{\OO}_{6,W_3W_3}, \hat{\OO}_{6,TTT}$. To partially resolve this ambiguity, we use a combination of 2d crossing symmetry, $\WW$-algebra OPEs, and 6d selection rules to map operators between 2d and 6d:
\begin{itemize}
    \item \underline{$W_6$:} The conjecture of \cite{Beem:2014kka} associates the $S_6$ realization of $\DD[6,0]$ to $W_6$, by construction. Explicit $\WW$-algebra OPEs computed with \texttt{OPEdefs} show that $W_6$ is only exchanged in $\langle S_{4}S_{4}S_{4}S_{4}\rangle|_\rho=\langle W_{4}W_{4}W_{4}W_{4}\rangle$, so that $\DD[6,0]$ superprimaries appearing in lower-rank correlators are associated with composite quasi-primaries.
    \item \underline{$\hat{\OO}_{6,T''T}$:} We will see that comparing $\langle S_{2}S_{2}S_{p}S_{p}\rangle|_\rho$ with an $SL(2,\mathbb{R})$ block expansion written in terms of $\WW$-algebra data fixes $\hat{\OO}_{\ell+4,T^{(\ell+2)}T}$ to be realized by $\BB[2,0]_\ell$.
    \item \underline{$\hat{\OO}_{6,T'W_3}$:} $\WW_N$ generators obey a $\mathbb{Z}_2$ symmetry $W_i\rightarrow(-1)^iW_i$ that prevents $\hat{\OO}_{6,T'W_3}$ from being exchanged in any $S_i\times S_j|_\rho=W_i\times W_j$ OPE that admits $\DD[6,0]$ or $\BB[2,0]_0$. $\langle S_{2}S_{3}S_{2}S_{3}\rangle$ will show that $\hat{\OO}_{6,T'W_3}$ is associated to a superdescendant of $\DD[3,2]$.
    \item \underline{$\hat{\OO}_{6,TW_4}, \hat{\OO}_{6,W_3W_3}, \hat{\OO}_{6,TTT}$:} The relation $\BB[2,0]_\ell|_\rho\sim\hat{\OO}_{\ell+4,T^{(\ell+2)}T}$ implies that $\hat{\OO}_{6,TW_4}, \hat{\OO}_{6,W_3W_3}$, and $\hat{\OO}_{6,TTT}$ can only be associated with $\DD[6,0]$.
    \end{itemize}
In Appendix \ref{chapter:orthonormalbasis}, we explicitly construct bases of quasi-primaries that are consistent with these 6d considerations up to $h=7$. Having elaborated on this example, we emphasize that the goal of this section is to compute 6d CFT data for use in the numerical conformal bootstrap. Provided we can find explicit expressions for individual $\lambda_{k_1 k_2 \mathcal{X}}\lambda_{k_3 k_4 \mathcal{X}}$, the standard bootstrap algorithm would not benefit from a more refined 6d/2d operator map.

Applying our small-$\chi$ expansion matching strategy to $\FF^{k_1k_2k_3k_4}$ up to $\{k_i\}=4$ will generate a series of sum rules relating 6d data and $\WW$-algebra parameters. To disentangle these sum rules and find expressions for individual $\lambda_{k_1 k_2 \mathcal{X}}\lambda_{k_3 k_4 \mathcal{X}}$, we begin by studying low-rank correlators where certain multiplets $\mathcal{X}$ appear in isolation. Having fixed these expressions, we move on to higher-rank correlators and use our previous formulae to fix higher data, as we will demonstrate below. This method necessarily computes data case-by-case and we have confirmed the formulae for $\lambda_{k_1 k_2 \mathcal{B}[p,0]_\ell}\lambda_{k_3 k_4 \mathcal{B}[p,0]_\ell}$ reported below for at least 100 values of $\ell$\footnote{This exceeds the range of exchanged spins included in the numerical implementations of the analogous multi-correlator bootstrap for 3d $\mathcal{N}=8$ theories \cite{Agmon:2019imm} and 4d $\NN=4$ theories \cite{Bissi:2020jve}.}\footnote{It would be nice to reproduce these results using the Lorentzian inversion formula. This would require explicitly computing every superblock appearing in each $\langle S_{k_1}S_{k_2}S_{k_3}S_{k_4}\rangle$ and applying the inversion formula of \cite{Caron-Huot:2017vep}. Alternatively, one could derive reduced superblocks and compute this data using the modified inversion formula of \cite{Lemos:2021azv}.}. Some expressions for $\lambda_{k_1 k_2 \mathcal{B}[p,0]_\ell}\lambda_{k_3 k_4 \mathcal{B}[p,0]_\ell}$ are unwieldy and unilluminating so we relegate them to the ancillary \texttt{Mathematica} notebook that appeared with \cite{Woolley:2025qbd}.\\\\
\noindent
\underline{$\langle S_2S_2S_pS_p\rangle$:}\\
We begin with the data appearing in $\langle S_2S_2S_pS_p\rangle$, where we find that:
\begin{align}
    &\;\lambda_{22\mathcal{D}[2,0]}\lambda_{pp\mathcal{D}[2,0]}=\frac{2p}{c},\hspace{2cm}\lambda_{22\mathcal{D}[4,0]}\lambda_{pp\mathcal{D}[4,0]}=\frac{1}{3}\delta _{2,p}+\frac{p (10p+2)}{30 c}, \nonumber \\
    &\;\lambda_{22\mathcal{B}[2,0]_\ell}\lambda_{pp\mathcal{B}[2,0]_\ell}=\nonumber\\
    &\;\delta_{2p}\frac{\sqrt{\pi }  (\ell+1) (\ell+4) (\ell+5) \Gamma [\ell+9]}{2^{2(\ell+6)}9 \Gamma \left[\ell+\frac{11}{2}\right]}+\frac{1}{c}\frac{\sqrt{\pi } (\ell+1) (\ell+4) (\ell+5) p ((\ell+4) (\ell+7) p+2) \Gamma [\ell+3]}{2^{2 \ell+9} \Gamma \left[\ell+\frac{11}{2}\right]}. 
\label{eq:data22pp}
\end{align}
As mentioned above, comparing $SL(2,\mathbb{R})$ block expansions of $\FF^{22pp}$ in terms of 6d and $\WW$-algebra data uniquely associates $\DD[4,0]|_\rho\sim\hat{\OO}_{4,TT}$\footnote{We choose a basis in which $\hat{\OO}_{4,TT}$ is orthogonal to $W_4$ so that $\DD[4,0]$ never realizes $W_4$ in $\FF^{22pp}$.} and $\BB[2,0]_\ell|_\rho\sim\hat{\OO}_{\ell+4,T^{(\ell+2)}T}$\footnote{Recall that we have set to zero all $\BB[0,0]_\ell|_\rho\sim\hat{\OO}_{4+\ell,W_1^{(\ell+2)}W_1}$ contributions to $\FF_{ppqq}$, as we are uninterested in decoupled free sectors.}. Higher-rank correlators $\FF^{ppqq}$ will also exchange this tower of $\hat{\OO}_{\ell+4,T^{(\ell+2)}T}$ quasi-primaries and we can fix all the associated $\BB[2,0]_\ell$ contributions with the expression
\begin{align}
    \lambda_{pp\mathcal{B}[2,0]_\ell}\lambda_{qq\mathcal{B}[2,0]_\ell}=\frac{\left(\lambda_{22\mathcal{B}[2,0]_\ell}\lambda_{pp\mathcal{B}[2,0]_\ell}\right)\left(\lambda_{22\mathcal{B}[2,0]_\ell}\lambda_{qq\mathcal{B}[2,0]_\ell}\right)}{{\lambda_{22\mathcal{B}[2,0]_\ell}\lambda_{22\mathcal{B}[2,0]_\ell}}}.
\label{eq:datappqqB20}
\end{align}
\newpage
\noindent
\underline{$\langle S_2S_pS_2S_p\rangle$:}\\
We find
\begin{align}
    &\;\lambda_{2p\mathcal{D}[p,0]}^2=\frac{2p}{c},\hspace{3cm}\lambda_{2p\mathcal{D}[p+2,0]}^2=\frac{2}{(p+1)(p+2)}\left(\delta_{2p}+1+\frac{1}{c}\frac{2 p (8 p-5)}{2 p+1}\right), \nonumber \\
    &\;\lambda_{2p\mathcal{D}[p,2]}^2=\frac{2}{(p+1)(p+2)}\left(p+1+\frac{1}{c}\left(p-2\right)\left(3p-1\right)\right). 
\label{eq:data2p2p}
\end{align}
We could not deduce a complete formula for the coefficients $\lambda_{2p\mathcal{B}[p,0]_\ell}$ for even and odd $\ell$, however we include our results for $2\leq p\leq 10$ in the \texttt{Mathematica} file attached to \cite{Woolley:2025qbd}. The form of our R-symmetry polynomials $Y^{a,b}_{mn}(\sigma,\tau)$ and the transformation property of OPE coefficients of two scalars and a spin-$\ell$ operator imply that $s$- and $u$-channel data obey 
\begin{align}
    \lambda_{k_1k_2\mathcal{O}_{\Delta,\ell,mn}}\lambda_{k_3k_4\mathcal{O}_{\Delta,\ell,mn}}=(-1)^\ell\lambda_{k_2k_1\mathcal{O}_{\Delta,\ell,mn}}\lambda_{k_3k_4\mathcal{O}_{\Delta,\ell,mn}},
\end{align}
and we will not separately write out data obtainable by this relation.

$SL(2,\mathbb{R})$ block expansions of $\FF^{2p2p}$ associate $\DD[p+2,0]|_\rho\sim\hat{\OO}_{2+p,TW_p}$, $\DD[p,2]|_\rho\sim\hat{\OO}_{p+3,T'W_p}$, and $\BB[p,0]_\ell|_\rho\sim\hat{\OO}_{\ell+p+2,T^{(\ell+2)}W_p}$. Higher-rank correlators $\FF^{pqpq}$ will also exchange this tower of $\hat{\OO}_{\ell+p+2,T^{(\ell+2)}W_p}$ quasi-primaries and we can fix all the associated $\BB[p,0]_\ell$ contributions with appropriate ratios involving $ \lambda_{2p\mathcal{B}[p,0]_\ell}\lambda_{pq\mathcal{B}[p,0]_\ell}$ and $ \lambda_{2p\mathcal{B}[p,0]_\ell}^2$.
\\\\
\noindent
\underline{$\langle S_3S_3S_3S_3\rangle$:}\\
Moving beyond the Virasoro sector, in $\FF_{3333}$ we find
\begin{align}
    &\;\lambda_{33\mathcal{D}[2,0]}^2=\frac{9}{c},\hspace{2cm}
    \lambda_{33\mathcal{D}[4,0]}^2=\frac{1}{6} \left(C_{33}^4\right)^2+\frac{768}{5 c (5 c+22)}, \nonumber \\
    &\;\lambda_{33\mathcal{D}[6,0]}^2=\frac{1}{10}+\frac{971}{308 c}+\frac{1}{90} \left(C_{33}^4\right)^2-\frac{3}{10} \lambda_{3,3,\mathcal{B}[2,0]_0}^2-\frac{128}{55 (5 c+22)}.
\label{eq:data3333}
\end{align}
The correlator $\FF_{3333}$ contains data involving two families of semi-short operators: $\BB[2,0]_\ell$ and $\BB[4,0]_\ell$. Following our strategy, we determine the first using \eqref{eq:datappqqB20}, leaving us with the isolated expression for $\lambda_{33\mathcal{B}[4,0]_\ell}^2$ shown in the ancillary \texttt{Mathematica} file associated with \cite{Woolley:2025qbd}.
\\\\
\noindent
\underline{$\langle S_2S_3S_3S_4\rangle$:}\\
We find
\begin{align}
    &\;\lambda_{23\mathcal{D}[3,0]}\lambda_{34\mathcal{D}[3,0]}=\frac{\sqrt{2}C_{33}^4}{\sqrt{c}},\nonumber \\ 
    &\;\lambda_{23\mathcal{D}[5,0]}\lambda_{34\mathcal{D}[5,0]}=\frac{13 \sqrt{2} C_{33}^4}{35 \sqrt{c}},\hspace{1cm}\lambda_{23\mathcal{D}[3,2]}\lambda_{34\mathcal{D}[3,2]}=\frac{\sqrt{2} C_{33}^4}{5 \sqrt{c}}.
\end{align}
The correlator $\FF_{2334}$ only involves the $\BB[3,0]_\ell$ semi-short operators, allowing us to obtain the expressions for $\lambda_{23\mathcal{B}[3,0]_\ell}\lambda_{34\mathcal{B}[3,0]_\ell}$ with even and odd $\ell$ shown in the ancillary \texttt{Mathematica} file that appeared with \cite{Woolley:2025qbd}.
\\\\
\noindent
\underline{$\langle S_3S_3S_2S_4\rangle$:}\\
We find
\begin{align}
    &\;\lambda_{33\mathcal{D}[4,0]}\lambda_{24\mathcal{D}[4,0]}=\frac{2 \sqrt{2} C_{33}^4}{\sqrt{c}},\hspace{2cm}
    \lambda_{33\mathcal{D}[6,0]}\lambda_{24\mathcal{D}[6,0]}=\frac{11 \sqrt{2} C_{33}^4}{15 \sqrt{c}},\nonumber \\
    &\;\lambda_{33\mathcal{B}[4,0]_\ell}\lambda_{24\mathcal{B}[4,0]_\ell}=\frac{\sqrt{\pi }  (\ell+1) (\ell (\ell+15)+48) \Gamma [\ell+10]}{2^{2 \ell+15}(\ell+3) \Gamma \left[\ell+\frac{15}{2}\right]}\frac{\sqrt{2} C_{33}^4}{\sqrt{c}}.
\end{align}
\\
\noindent
\underline{$\langle S_2S_4S_4S_4\rangle$:}\\
We find
\begin{align}
    &\;\lambda_{24\mathcal{D}[4,0]}\lambda_{44\mathcal{D}[4,0]}=\frac{2 \sqrt{2} C_{44}^4}{\sqrt{c}},\hspace{2cm}
    \lambda_{24\mathcal{D}[6,0]}\lambda_{44\mathcal{D}[6,0]}=\frac{14 \sqrt{2} C_{44}^4}{15 \sqrt{c}},\nonumber \\
    &\;\lambda_{24\mathcal{B}[4,0]_\ell}\lambda_{44\mathcal{B}[4,0]_\ell}=\frac{\sqrt{\pi} (\ell+1) (\ell (\ell+15)+47) \Gamma [\ell+10]}{2^{2 \ell+13}3 (\ell+3) \Gamma \left[\ell+\frac{15}{2}\right]}\frac{\sqrt{2} C_{44}^4}{\sqrt{c}}.
\end{align}
\newpage
\noindent
\underline{$\langle S_3S_3S_4S_4\rangle$:}\\
We find
\begin{align}
    &\;\lambda_{33\mathcal{D}[2,0]}\lambda_{44\mathcal{D}[2,0]}=\frac{12}{c},\hspace{2cm}
    \lambda_{33\mathcal{D}[4,0]}\lambda_{44\mathcal{D}[4,0]}=\frac{(c+3) \left(C_{33}^4\right)^2}{2 (c+2)}-\frac{48}{5 c}, \nonumber \\
    &\;\lambda_{33\mathcal{D}[6,0]}\lambda_{44\mathcal{D}[6,0]}=\frac{(5 c+11) \left(C_{33}^4\right)^2}{30 (c+2)}-\frac{23}{35 c}-\frac{3}{10} \lambda _{33\mathcal{B}[2,0]_0} \lambda _{44\mathcal{B}[2,0]_0}.
\end{align}
As with $\FF^{3333}$, the correlator $\FF_{3344}$ contains data involving $\BB[2,0]_\ell$ and $\BB[4,0]_\ell$ and we use \eqref{eq:datappqqB20} to isolate the expression for $\lambda_{33\mathcal{B}[4,0]_\ell}\lambda_{44\mathcal{B}[4,0]_\ell}$ shown in the ancillary \texttt{Mathematica} file associated with \cite{Woolley:2025qbd}.
\\\\
\noindent
\underline{$\langle S_3S_4S_3S_4\rangle$:}\\
We find
\begin{align}
    &\;\lambda_{34\mathcal{D}[3,0]}^2=\frac{1}{3}\left(C_{33}^4\right)^2,\hspace{1.5cm}
    \lambda_{34\mathcal{D}[5,0]}^2=\frac{(25 c+71) \left(C_{33}^4\right)^2}{70 (c+2)}-\frac{6}{c},\hspace{1.5cm}\lambda_{34\mathcal{D}[3,2]}^2=\frac{\left(C_{33}^4\right)^2}{5 (c+2)}, \nonumber \\
    &\;\lambda_{34\mathcal{D}[7,0]}^2=\frac{1}{35}+\frac{276}{385 c}+\frac{(457 c+1121) \left(C_{33}^4\right)^2}{6930 (c+2)}-\frac{9}{35} \lambda_{34\mathcal{B}[3,0]_0}^2,\nonumber \\
    &\;\lambda_{34\mathcal{D}[5,2]}^2=\frac{6}{35}+\frac{78}{35 c}-\frac{(13 c+17) \left(C_{33}^4\right)^2}{455 (c+2)}-\frac{3}{10} \lambda_{34\mathcal{B}[3,0]_1}^2.
\end{align}
The correlator $\FF_{3434}$ contains data involving $\BB[3,0]_\ell$ and $\BB[5,0]_\ell$. Following our strategy, we determine the first using results from $\FF_{2323}$ and $\FF_{2334}$ by writing
\begin{align}
    \lambda_{34\mathcal{B}[3,0]_\ell}^2=\frac{\left(\lambda_{23\mathcal{B}[3,0]_\ell}\lambda_{34\mathcal{B}[3,0]_\ell}\right)^2}{{\lambda_{23\mathcal{B}[3,0]_\ell}\lambda_{23\mathcal{B}[3,0]_\ell}}},
\end{align}
and find expressions for $\lambda_{34\mathcal{B}[5,0]_\ell}^2$ shown in the ancillary \texttt{Mathematica} file associated with \cite{Woolley:2025qbd}.
\newpage
\noindent
\underline{$\langle S_4S_4S_4S_4\rangle$:}\\
We find
\begin{align}
    &\;\lambda_{44\mathcal{D}[2,0]}^2=\frac{16}{c},\hspace{2cm}
    \lambda_{44\mathcal{D}[4,0]}^2=\frac{1}{6} \left(C_{44}^4\right)^2+\frac{2352}{5 c (5 c+22)}, \nonumber \\
    &\;\lambda_{44\mathcal{D}[6,0]}^2=\frac{24 (882-5 c)}{(5 c+22) (70 c+29)}+\frac{7968}{c (5 c+22) (70 c+29)}+\frac{1}{9} \left(C_{44}^4\right)^2,\nonumber \\
    &\;\lambda_{44\mathcal{D}[8,0]}^2=\frac{1}{35}+\frac{1948}{363 c}+\frac{493 \left(C_{44}^4\right)^2}{20020}-\frac{124236}{7865 (5 c+22)}-\frac{1}{21} \lambda_{44\mathcal{B}[2,0]_2}^2-\frac{9}{35} \lambda _{44\mathcal{B}[4,0]_0}^2.
\end{align}
The correlator $\FF^{4444}$ contains data involving three families of semi-short operators: $\BB[2,0]_\ell$, $\BB[4,0]_\ell$, and $\BB[6,0]_\ell$. While can fix $\BB[2,0]_\ell$ data using \eqref{eq:datappqqB20}, we were unable to fix the $\BB[4,0]_\ell$ contribution to yield an isolated expression for $\lambda _{44\mathcal{B}[6,0]_\ell}^2$. In particular, our previous strategy would suggest two inequivalent contributions to $\lambda _{44\mathcal{B}[4,0]_\ell}^2$ obtained from the pairs $\FF^{2444}$ and $\FF^{2424}$, as well as $\FF^{3344}$ and $\FF^{3333}$. We would write
\begin{align}
    \lambda _{44\mathcal{B}[4,0]_\ell}^2 \supset&\; \frac{1}{\mathcal{Y}_{3}^{0,0}\mathcal{C}^{\mathcal{B}[4,0]_\ell,0,0}_{\mathcal{O}_{14+\ell,\ell+2,3\;3}}}
    \frac{\left(\mathcal{Y}_{3}^{-2,0}\mathcal{C}^{\mathcal{B}[4,0]_\ell,-4,0}_{\mathcal{O}_{14+\ell,\ell+2,3\;3}}\right)^2}{\mathcal{Y}_{3}^{-2,-2}\mathcal{C}^{\mathcal{B}[4,0]_\ell,-4,-4}_{\mathcal{O}_{14+\ell,\ell+2,3\;3}}}
    \frac{(\lambda_{24\mathcal{B}[4,0]_\ell}\lambda_{44\mathcal{B}[4,0]_\ell})^2}{\lambda_{24\mathcal{B}[4,0]_\ell}\lambda_{24\mathcal{B}[4,0]_\ell}},
    \label{eq:B40extract2444}\\
    \lambda _{44\mathcal{B}[4,0]_\ell}^2 \supset&\;\frac{(\lambda_{33\mathcal{B}[4,0]_\ell}\lambda_{44\mathcal{B}[4,0]_\ell})^2}{\lambda_{33\mathcal{B}[4,0]_\ell}\lambda_{33\mathcal{B}[4,0]_\ell}},
    \label{eq:B40extract3344}
\end{align}
where the additional factors are needed to convert between kinematical configurations. We were unable to devise an argument for how these two contributions should be correctly weighted, nor if they capture the full $\lambda _{44\mathcal{B}[4,0]_\ell}^2$\footnote{In theories of type $D_{N>3}$, the only possible contribution from lower-rank correlators is given by \eqref{eq:B40extract2444}.}. This inability distinguish $\lambda _{44\mathcal{B}[4,0]_\ell}^2$ from $\lambda _{44\mathcal{B}[6,0]_{\ell-2}}^2$ is a manifestation of the aforementioned filtration problem and we require an additional principle to separate this sum rule. We offer the following preliminary comments:
\begin{itemize}
    \item $SL(2,\mathbb{R})$ block expansions of lower-rank correlators associate $\BB[4,0]_\ell$ with a combination of $\hat{\OO}_{8+\ell,T^{(\ell+2)}W_4}$, $\hat{\OO}_{8+\ell,W_3^{(\ell+2)}W_3}$, and $\hat{\OO}_{8+\ell,T^{(\ell+2)}TT}$. In a large-$c_\mathfrak{g}$ expansion, $\hat{\OO}_{8+\ell,T^{(\ell+2)}W_4}$ and $\hat{\OO}_{8+\ell,W_3^{(\ell+2)}W_3}$ will contribute to $\lambda _{44\mathcal{B}[4,0]_\ell}^2$ at $O\left(c_{\mathfrak{g}}^{-2}\right)$ with $c_\mathfrak{g}$-dependence stemming from $C^4_{44}(\mathfrak{g})$. By contrast, the triple-trace Virasoro operator $\hat{\OO}_{8+\ell,T^{\ell+2}TT}$ will contribute at $O\left(c_{\mathfrak{g}}^{-3}\right)$ and be independent of $C^4_{44}(\mathfrak{g})$.
    \item The leading contribution to $\FF_{4444}$ in a large-$c_\mathfrak{g}$ expansion is $O(1)$ and comes from the identity and the reduction of the $:S_4\partial^\ell S_4:$ operator. These GFF contributions are captured by $\DD[0,0]$, $\DD[8,0]$, and $\BB[6,0]_\ell$ and we can unambiguously associate any $O(1)$ contribution to the $\lambda _{44\mathcal{B}[4,0]_\ell+2}^2$, $\lambda _{44\mathcal{B}[6,0]_{\ell}}^2$ sum rule with $\lambda _{44\mathcal{B}[6,0]_{\ell}}^2$.
    \item If one conjectures that $\mathcal{B}[6,0]_{\ell}$ in $\FF^{4444}$ is solely associated with the operator $\hat{\OO}_{10+\ell,W_4^{(\ell+2)}W_4}$, one can compare $SL(2,\mathbb{R})$ block expansions to find the correct linear combination of $\WW$-algebra data $C^\OO_{44}G_{\OO\OO'}C^{\OO'}_{44}$ for $\OO=\hat{\OO}_{10+\ell,T^{(\ell+4)}W_4},\hat{\OO}_{10+\ell,W_3^{(\ell+4)}W_3}, \hat{\OO}_{10+\ell,T^{(\ell+4)}TT}$ to evaluate the $\mathcal{B}[4,0]_{\ell+2}$ contribution. While one might benefit from a convenient basis of primaries like the one used for quasi-primaries involving $T^{n}$ in \cite{Heckman:2024erd}, it is computationally expensive to generate enough norms and coefficients using \texttt{OPEdefs} to extrapolate a general $\ell$-dependent pattern. 
\end{itemize}
We conclude by emphasizing that these sum rules are sufficient to solve the twisted multi-correlator problem involving all $\FF^{k_1k_2k_3k_4}(\chi)$ up to $\{k_i\}=4$.

\subsection{Regge trajectories}
The authors of \cite{Lemos:2021azv} explored the interplay between $\mathcal{N}=(2,0)$ supersymmetry and analyticity in spin \cite{Caron-Huot:2017vep}  to organize CFT data appearing in $\langle S_2S_2S_2S_2\rangle$ into conformal Regge trajectories. Given the collection of CFT data we computed in the previous section, it will be interesting to confirm that the data appearing in more complicated correlators continues to be compatible with this structure. As a first step, we observe that the $\langle S_2S_2S_pS_p\rangle$ data in \eqref{eq:data22pp} are related along Regge trajectories for even $\ell$:
\begin{align}
    \lambda_{22\mathcal{D}[2,0]}\lambda_{pp\mathcal{D}[2,0]}=&\;\lim_{\ell\rightarrow-4}\left[\frac{\mathcal{Y}_{2}^{0,0}}{\mathcal{Y}_{1}^{0,0}}\;\mathcal{C}^{\mathcal{B}[2,0]_\ell,0,0}_{\mathcal{O}_{10+\ell,\ell+2,2\;2}}\;\lambda_{22\mathcal{B}[2,0]_\ell}\lambda_{pp\mathcal{B}[2,0]_\ell}\right], \label{eq:d20limit}\\
    \lambda_{22\mathcal{D}[4,0]}\lambda_{pp\mathcal{D}[4,0]}=&\;\lim_{\ell\rightarrow-2}\left[\mathcal{C}^{\mathcal{B}[2,0]_\ell,0,0}_{\mathcal{O}_{10+\ell,\ell+2,2\;2}}\;\lambda_{22\mathcal{B}[2,0]_\ell}\lambda_{pp\mathcal{B}[2,0]_\ell}\right], \label{eq:d40limit}
\end{align}
where the additional factors are needed to correctly relate conformal block coefficients, as can be seen in \eqref{eq:superblockdecomptwist}. For the $\langle S_2S_pS_2S_p\rangle$ data we computed with $2< p\leq 10$, we find 
\begin{align}
    \lambda_{2p\mathcal{D}[p,0]}^2=&\;\lim_{\ell\rightarrow-4}\left[\;\frac{\mathcal{Y}_{\frac{p}{2}+1}^{2-p,2-p}}{\mathcal{Y}_{\frac{p}{2}}^{2-p,2-p}}\;\mathcal{C}^{\mathcal{B}[p,0]_\ell,2(2-p),2(2-p)}_{\mathcal{O}_{2p+6+\ell,\ell+2,\frac{p}{2}+1\frac{p}{2}+1}}\;\lambda_{2p\mathcal{B}[p,0]_{\ell_\text{even}}}^2\right], \\
    \lambda_{2p\mathcal{D}[p+2,0]}^2=&\;\lim_{\ell\rightarrow-2}\left[\;\mathcal{C}^{\mathcal{B}[p,0]_\ell,2(2-p),2(2-p)}_{\mathcal{O}_{2p+6+\ell,\ell+2,\frac{p}{2}+1\frac{p}{2}+1}}\;\lambda_{2p\mathcal{B}[p,0]_{\ell_\text{even}}}^2\right], \\
    \lambda_{2p\mathcal{D}[p,2]}^2=&\;\lim_{\ell\rightarrow-1}\left[\;\frac{\mathcal{C}^{\mathcal{B}[p,0]_\ell,2(2-p),2(2-p)}_{\mathcal{O}_{2p+6+\ell,\ell+2,\frac{p}{2}+1\frac{p}{2}+1}}}{\mathcal{C}^{\mathcal{D}[p,2],2(2-p),2(2-p)}_{\mathcal{O}_{2p+5,1,\frac{p}{2}+1\frac{p}{2}+1}}}\;\lambda_{2p\mathcal{B}[p,0]_{\ell_\text{odd}}}^2\right].
\end{align}
The separate relations involving even and odd $\ell$ are consistent with the results in \cite{Caron-Huot:2017vep}, wherein even and odd spin data are organized in two independent analytic functions. This separation persists for data $\lambda_{k_1k_2\mathcal{B}[p,0]_l}\lambda_{k_3k_4\mathcal{B}[p,0]_l}$ in more complicated mixed correlators, whereby data associated with 1/4-BPS $\DD[p,2]$ operators lie at $\ell=-1$ limits of $\BB[p,0]_{\ell_\text{odd}}$ data. 
In the correlators $\langle S_3S_3S_pS_q\rangle$, we find relations like 
\begin{align}
    \lambda_{33\mathcal{D}[2,0]}\lambda_{pp\mathcal{D}[2,0]}=&\;\lim_{\ell\rightarrow-4}\left[\frac{\mathcal{Y}_{2}^{0,0}}{\mathcal{Y}_{1}^{0,0}}\;\mathcal{C}^{\mathcal{B}[2,0]_\ell,0,0}_{\mathcal{O}_{10+\ell,\ell+2,2\;2}}\;\lambda_{33\mathcal{B}[2,0]_\ell}\lambda_{pp\mathcal{B}[2,0]_\ell}\right],
    \\
    \lambda_{33\mathcal{D}[4,0]}\lambda_{pq\mathcal{D}[4,0]}=&\;\delta_{pq}\lim_{\ell\rightarrow-2}\left[\mathcal{C}^{\mathcal{B}[2,0]_\ell,0,0}_{\mathcal{O}_{10+\ell,\ell+2,2\;2}}\;\lambda_{33\mathcal{B}[2,0]_\ell}\lambda_{pp\mathcal{B}[2,0]_\ell}\right]\nonumber \\
    &\;\hspace{2cm}+\lim_{\ell\rightarrow-4}\left[\frac{\mathcal{Y}_{3}^{0,p-q}}{\mathcal{Y}_{2}^{0,p-q}}\;\mathcal{C}^{\mathcal{B}[4,0]_\ell,0,2(p-q)}_{\mathcal{O}_{14+\ell,\ell+2,3\;3}}\;\lambda_{33\mathcal{B}[4,0]_\ell}\lambda_{pq\mathcal{B}[4,0]_\ell}\right], \\
    \lambda_{33\mathcal{D}[6,0]}\lambda_{pq\mathcal{D}[6,0]}=&\;\lim_{\ell\rightarrow-2}\left[\mathcal{C}^{\mathcal{B}[4,0]_\ell,0,2(p-q)}_{\mathcal{O}_{14+\ell,\ell+2,3\;3}}\;\lambda_{33\mathcal{B}[4,0]_\ell}\lambda_{pq\mathcal{B}[4,0]_\ell}\right].\;
\end{align}
Finally, the data appearing in $\langle S_4S_4S_4S_4\rangle$ obeys
\begin{align}
    \lambda_{44\mathcal{D}[2,0]}^2=&\;\lim_{\ell\rightarrow-4}\left[\frac{\mathcal{Y}_{2}^{0,0}}{\mathcal{Y}_{1}^{0,0}}\;\mathcal{C}^{\mathcal{B}[2,0]_\ell,0,0}_{\mathcal{O}_{10+\ell,\ell+2,2\;2}}\;\lambda_{44\mathcal{B}[2,0]_\ell}^2\right], \\
    \lambda_{44\mathcal{D}[4,0]}^2=&\;\lim_{\ell\rightarrow-2}\left[\mathcal{C}^{\mathcal{B}[2,0]_\ell,0,0}_{\mathcal{O}_{10+\ell,\ell+2,2\;2}}\;\lambda_{44\mathcal{B}[2,0]_\ell}^2\right]+\lim_{\ell\rightarrow-4}\left[\frac{\mathcal{Y}_{3}^{0,0}}{\mathcal{Y}_{2}^{0,0}}\;\mathcal{C}^{\mathcal{B}[4,0]_\ell,0,0}_{\mathcal{O}_{14+\ell,\ell+2,3\;3}}\;\lambda_{44\mathcal{B}[4,0]_\ell}^2\right], \label{eq:44D40Regge} \\
    \lambda_{44\mathcal{D}[6,0]}^2=&\;\lim_{\ell\rightarrow-2}\left[\mathcal{C}^{\mathcal{B}[4,0]_\ell,0,0}_{\mathcal{O}_{14+\ell,\ell+2,3\;3}}\;\lambda_{44\mathcal{B}[4,0]_\ell}^2\right]+\lim_{\ell\rightarrow-4}\left[\frac{\mathcal{Y}_{4}^{0,0}}{\mathcal{Y}_{3}^{0,0}}\;\mathcal{C}^{\mathcal{B}[6,0]_\ell,0,0}_{\mathcal{O}_{18+\ell,\ell+2,4\;4}}\;\lambda_{44\mathcal{B}[6,0]_\ell}^2\right] ,
    \label{eq:44D60Regge}
    \\
    \lambda_{44\mathcal{D}[8,0]}^2=&\;\lim_{\ell\rightarrow-2}\left[\mathcal{C}^{\mathcal{B}[6,0]_\ell,0,0}_{\mathcal{O}_{18+\ell,\ell+2,4\;4}}\;\lambda_{44\mathcal{B}[6,0]_\ell}^2\right].\;
\end{align}
which holds even with our partial result for $\lambda_{44\BB[4,0]_\ell}^2$\footnote{In particular, the sum rule relating $\lambda_{44\BB[6,0]_\ell}^2$ and $\lambda_{44\BB[4,0]_{\ell+2}}^2$ causes \eqref{eq:44D60Regge} to be satisfied automatically, regardless of the value of $\lambda_{44\BB[4,0]_{\ell}}^2$. The identity \eqref{eq:44D40Regge} holds when $\lim_{\ell\rightarrow-4}\left[\lambda_{44\BB[4,0]_{\ell}}^2\right]=\frac{1}{2}\left(C^4_{44}\right)^2$, which is true for both double-trace contributions in \eqref{eq:B40extract2444} and \eqref{eq:B40extract3344}.}. While we will not list every relation here, we have confirmed that the data of every $\DD[p,q]$ superprimary in our work can be found as a linear combination of  negative $\ell$ limits of semi-short $\BB[p,0]_\ell$ data. 
\par
These relations stem from analyticity in spin of the underlying $\mathcal{W}$-algebra\footnote{Importantly, the map $\rho$ in \eqref{eq:rhomap} associates a 6d operator with spin $\ell_{6d}$ with a 2d chiral operator with spin $\ell_{2d}=\ell_{6d}+6$. This means that even when we take a 6d negative spin continuation down to $\ell_{6d}=-4$, we still remain within $\ell_{2d}>1$ which was range of validity of the analyticity in spin proposed in \cite{Caron-Huot:2017vep}.}. $\mathcal{N}=(2,0)$ supersymmetry will require us to be more careful in studying analyticity in spin in 6d. It was demonstrated in \cite{Lemos:2021azv} that supersymmetry softens the Regge behavior of the four-point function $\mathcal{G}_{2222}$.
The R-symmetry channel functions $A_{mn}^{k_{12},k_{34}}$ in \eqref{eq:Ablockdecomp}, encoding $\mathfrak{so}(5)_R$ representations with Dynkin label $[2n,2(m-n)]$, displayed Regge behavior such that according to \cite{Caron-Huot:2017vep}, they can be analytically continued down to spin $J>1-m-n$\footnote{While we observe this pattern in Equation (3.1) of \cite{Lemos:2021azv}, we certainly do not claim it will be true for $A_{mn}^{k_{12},k_{34}}$ functions in a general correlator $\mathcal{G}^{k_1k_2k_3k_4}$.}\footnote{ Due to the organization by the authors of \cite{Lemos:2021azv} of $\mathcal{G}_{2222}$ into reduced superblocks, we need to introduce an effective spin label $J(\mathcal{X})$, where $J(\mathcal{L}[0,0])=\ell$ and $J(\mathcal{B}[2,0])=\ell+2$.}. 

A crucial point is that the Regge trajectory for a superconformal primary is accompanied by trajectories for all of the superdescendant conformal primaries. Naively extrapolating superdescendant trajectories to the (possibly negative) bound $J>1-m-n$ can give rise to spurious blocks and mismatched block coefficients. Such issues were resolved in \cite{Lemos:2021azv} for $\langle S_2S_2S_2S_2\rangle$ using an interplay between superdescendant trajectories of \textit{a priori} unrelated supermultiplets. For example, taking \eqref{eq:d20limit} for $p=2$ and analytically continuing the full superblock $\mathfrak{G}_{\mathcal{B}[2,0]_\ell}^{0,0}$ to $\ell=-4\leftrightarrow J=-2$ gives rise to numerous spurious blocks not appearing in $\mathfrak{G}_{\mathcal{D}[2,0]}^{0,0}$. Certain negative-$\ell$ blocks are accounted for using the 6d block identities in Equation \eqref{eq:negativel}. However, spurious blocks were only fully canceled by the conjecture that the $\mathcal{D}[2,0]$ supermultiplet is obtained be a linear combination of the $\ell\rightarrow-4$ continuation of $\mathcal{B}[2,0]_\ell$ and the $(\Delta,\ell)\rightarrow(2,-2)$ continuation of the unprotected $\mathcal{L}[0,0]_{\Delta,\ell}$ multiplet. In our conventions, the statement of \cite{Lemos:2021azv} is that
\begin{align}
    \lambda_{22 \mathcal{D}[2,0]}^2\mathfrak{G}_{\mathcal{D}[2,0]}^{0,0}=\lim_{\ell\rightarrow-4}\left[\frac{\mathcal{Y}_{22}^{0,0}}{\mathcal{Y}_{11}^{0,0}}\;\mathcal{C}^{\mathcal{B}[2,0]_\ell,0,0}_{\mathcal{O}_{10+\ell,\ell+2,2\;2}}\lambda_{22 \mathcal{B}[2,0]_{\ell}}^2\;\mathfrak{G}_{\mathcal{B}[2,0]_{\ell}}^{0,0}\right]-2\lambda_{22 \mathcal{D}[2,0]}^2\lim_{\substack{\Delta\rightarrow\;2\\\ell\rightarrow\;-2}}\left[\mathfrak{G}_{\mathcal{L}[0,0]_{\Delta,\ell}}^{0,0}\right].
\end{align}
In principle, this conjectures the following dynamical constraint on the unprotected datum $\lambda_{22\mathcal{L}[0,0]_{\Delta,\ell}}^2$:
\begin{align}
    \lim_{\substack{\Delta\rightarrow\;2\\\ell\rightarrow\;-2}}\left[\lambda_{22\mathcal{L}[0,0]_{\Delta,\ell}}^2\right]=-2\lambda_{22\DD[2,0]}^2=-\frac{8}{c}.
\end{align}
Another issue they considered arose from \eqref{eq:d40limit} for $p=2$, where they found
\begin{align}
    \lambda_{22 \mathcal{D}[4,0]}^2\mathfrak{G}_{\mathcal{D}[4,0]}^{0,0}=\lim_{\ell\rightarrow-2}\left[\mathcal{C}^{\mathcal{B}[2,0]_\ell,0,0}_{\mathcal{O}_{10+\ell,\ell+2,2\;2}}\lambda_{22 \mathcal{B}[2,0]_{\ell}}^2\;\mathfrak{G}_{\mathcal{B}[2,0]_{\ell}}^{0,0}\right]-\left(\text{spurious blocks}\right).
\label{eq:d40resolution}
\end{align}
The spurious blocks in this limit amount to a $(\Delta,\ell)=(8,0)$ block in the $[0,0]$ R-symmetry channel, as well as $(7,-1)$ and $(9,-1)$ blocks in the $[0,2]$ channel, none of which appear in $\mathfrak{G}_{\mathcal{D}[4,0]}^{0,0}$. It was noted that the limit $\ell=-2\leftrightarrow J=0$ falls outside of the domain of analyticity in spin for the channels $[0,0]$ and $[0,2]$ and the authors suggested that we can accept this non-analyticity and ignore any spurious blocks\footnote{\cite{Lemos:2021azv} alternatively proposed that an unprotected $\mathcal{L}$ multiplet with $(\Delta,\ell)=(4,-4)$ could cancel these spurious blocks. We were unable to achieve this with $\mathcal{L}[0,0]_{4,-4}$ without introducing several other unwanted blocks and will therefore not pursue this resolution.}.
\par
While we have not endeavored to compute the full set of superblocks $\mathfrak{G}_\mathcal{X}^{\Delta_{12},\Delta_{34}}$ needed to analyze Regge trajectories of all correlators studied in this work, the superblocks presented in the ancillary \texttt{Mathematica} file of \cite{Alday:2020tgi} are sufficient to study the $\langle S_3S_3S_pS_p\rangle$ cases explicitly. Consider the analytic continuation to $\mathcal{D}[4,0]$ in these more complicated correlators. In $\langle S_3S_3S_3S_3\rangle$, the datum $\lambda_{33\mathcal{D}[4,0]}^2$ in \eqref{eq:data3333} splits neatly into single-trace and double-trace pieces. We find that these pieces are separately the limits of two different semi-short multiplets:
\begin{align}
    \lambda_{33\mathcal{D}[4,0]}^2\big|_{:S_2S_2:}=&\;\frac{768}{5 c (5 c+22)}=\lim_{\ell\rightarrow-2}\left[\mathcal{C}^{\mathcal{B}[2,0]_\ell,0,0}_{\mathcal{O}_{10+\ell,\ell+2,2\;2}}\;\lambda_{33\mathcal{B}[2,0]_\ell}^2\right], \\
    \lambda_{33\mathcal{D}[4,0]}^2\big|_{S_4}=&\;\frac{1}{6} \left(C_{33}^4\right)^2=\lim_{\ell\rightarrow-4}\left[\frac{\mathcal{Y}_{3}^{0,0}}{\mathcal{Y}_{2}^{0,0}}\;\mathcal{C}^{\mathcal{B}[4,0]_\ell,0,0}_{\mathcal{O}_{14+\ell,\ell+2,3\;3}}\;\lambda_{33\mathcal{B}[4,0]_\ell}^2\right].
\end{align}
The $:S_2S_2:$ contribution is the same kind that appears in $\langle S_2S_2S_2S_2\rangle$ and can be treated analogously to \eqref{eq:d40resolution}, i.e.
\begin{align}
    \frac{768}{5 c (5 c+22)}\mathfrak{G}_{\mathcal{D}[4,0]}^{0,0}=\lim_{\ell\rightarrow-2}\left[\mathcal{C}^{\mathcal{B}[2,0]_\ell,0,0}_{\mathcal{O}_{10+\ell,\ell+2,2\;2}}\lambda_{33 \mathcal{B}[2,0]_{\ell}}^2\;\mathfrak{G}_{\mathcal{B}[2,0]_{\ell}}^{0,0}\right]-\left(\text{spurious blocks}\right).
\end{align}
The $S_4$ contribution is a novelty of studying the $S_3\times S_3$ OPE and requires a different resolution. Indeed, we find that we achieve the same cancellation of (most) spurious blocks with the combination
\begin{align}
    \frac{1}{6} \left(C_{33}^4\right)^2\mathfrak{G}_{\mathcal{D}[4,0]}^{0,0}=\lim_{\ell\rightarrow-4}\left[\frac{\mathcal{Y}_{3}^{0,0}}{\mathcal{Y}_{2}^{0,0}}\;\mathcal{C}^{\mathcal{B}[4,0]_\ell,0,0}_{\mathcal{O}_{14+\ell,\ell+2,3\;3}}\lambda_{33 \mathcal{B}[4,0]_{\ell}}^2\;\mathfrak{G}_{\mathcal{B}[4,0]_{\ell}}^{0,0}\right]
    &\;-\frac{1}{2} \left(C_{33}^4\right)^2\lim_{\substack{\Delta\rightarrow\;6\\\ell\rightarrow\;-2}}\left[\mathfrak{G}_{\mathcal{L}[2,0]_{\Delta,\ell}}^{0,0}\right] \nonumber \\&\;- \left(\text{spurious blocks}\right),
\label{eq:33D40blockRegge}
\end{align}
where now the unprotected $\mathcal{L}[2,0]_{\Delta,\ell}$ multiplet is needed to cancel unwanted operators and we have the constraint that 
\begin{align}
    \lim_{\substack{\Delta\rightarrow\;6\\\ell\rightarrow\;-2}}\lambda_{33\LL[2,0]_{\Delta,\ell}}^2=-3\lambda_{33\mathcal{D}[4,0]}^2\big|_{S_4}=-\frac{1}{2}\left(C_{33}^4\right)^2.
\end{align}
With this combination, we are left with precisely $\mathfrak{G}_{\mathcal{D}[4,0]}^{0,0}$ plus the same set of spurious blocks with identical coefficients in the $[0,0]$ and $[0,2]$ channels as in \eqref{eq:d40resolution}. To argue that we can again ignore these spurious blocks would require knowledge of the Regge behavior of $\langle S_3S_3S_3S_3\rangle$\footnote{While it is plausible that the $\langle S_3S_3S_3S_3\rangle$ channel functions $A_{m n}^{0,0}$ continue to exhibit analyticity in spin for $J>1-m-n$ for the cases $m+n\leq4$ that appeared in $\langle S_2S_2S_2S_2\rangle$, the new superblocks arising in $\DD[3,0]\times\DD[3,0]$ may modify this. To conduct the analogous study as in \cite{Lemos:2021azv}, we would need to analyze the three reduced correlator functions $a_{0,0}(z,\bar{z})$, $a_{1,0}(z,\bar{z})$, and $a_{0,1}(z,\bar{z})$ that arise in $\langle S_3S_3S_3S_3\rangle$ \cite{Dolan:2004mu} and their behavior on the second sheet around the branch cut starting at  $\bar{z}=1$. The (unknown) reduced block decomposition of $a_{i,j}(z,\bar{z})$ would yield $J(\BB[4,0]_\ell)$ and hence, the extent to which we can neglect certain spurious blocks that appear when considering negative-$\ell$ limits to $\DD[4,0]$ and $\DD[6,0]$ in \eqref{eq:33D40blockRegge} and \eqref{eq:33D60blockRegge}.\label{footnote3333reducedblock}}. We postpone further speculation and note that the superblocks in $\langle S_3S_3S_3S_3\rangle$ are sufficient to make the analogous observation for $\langle S_3S_3S_pS_p\rangle$. When $p=4$ for instance,
\begin{align}
    \lambda_{33\mathcal{D}[4,0]}\lambda_{44\mathcal{D}[4,0]}\big|_{:S_2S_2:}=&\;\frac{1344}{5 c (5 c+22)}=\lim_{\ell\rightarrow-2}\left[\mathcal{C}^{\mathcal{B}[2,0]_\ell,0,0}_{\mathcal{O}_{10+\ell,\ell+2,2\;2}}\;\lambda_{33\mathcal{B}[2,0]_\ell}\lambda_{44\mathcal{B}[2,0]_\ell}\right], \nonumber \\
    \lambda_{33\mathcal{D}[4,0]}\lambda_{44\mathcal{D}[4,0]}\big|_{S_4}=&\;\frac{(c+3) \left(C_{33}^4\right)^2}{2 (c+2)}-\frac{48 (c+10)}{c (5 c+22)}=\lim_{\ell\rightarrow-4}\left[\frac{\mathcal{Y}_{3}^{0,0}}{\mathcal{Y}_{2}^{0,0}}\;\mathcal{C}^{\mathcal{B}[4,0]_\ell,0,0}_{\mathcal{O}_{14+\ell,\ell+2,3\;3}}\;\lambda_{33\mathcal{B}[4,0]_\ell}\lambda_{44\mathcal{B}[4,0]_\ell}\right].
\end{align}
Then similarly we have 
\begin{align}
\frac{1344}{5 c (5 c+22)}\mathfrak{G}_{\mathcal{D}[4,0]}^{0,0}=\lim_{\ell\rightarrow-2}\left[\mathcal{C}^{\mathcal{B}[2,0]_\ell,0,0}_{\mathcal{O}_{10+\ell,\ell+2,2\;2}}\lambda_{33 \mathcal{B}[2,0]_{\ell}}\lambda_{44 \mathcal{B}[2,0]_{\ell}}\;\mathfrak{G}_{\mathcal{B}[2,0]_{\ell}}^{0,0}\right]-\left(\text{spurious blocks}\right),
\end{align}
and
\begin{align}
    \left(\frac{(c+3) \left(C_{33}^4\right)^2}{2 (c+2)}-\frac{48 (c+10)}{c (5 c+22)}\right)\mathfrak{G}_{\mathcal{D}[4,0]}^{0,0}=&\;\lim_{\ell\rightarrow-4}\left[\frac{\mathcal{Y}_{3}^{0,0}}{\mathcal{Y}_{2}^{0,0}}\;\mathcal{C}^{\mathcal{B}[4,0]_\ell,0,0}_{\mathcal{O}_{14+\ell,\ell+2,3\;3}}\lambda_{33 \mathcal{B}[4,0]_{\ell}}\lambda_{44 \mathcal{B}[4,0]_{\ell}}\;\mathfrak{G}_{\mathcal{B}[4,0]_{\ell}}^{0,0}\right] \nonumber \\
    &\;-3\left(\frac{(c+3) \left(C_{33}^4\right)^2}{2 (c+2)}-\frac{48 (c+10)}{c (5 c+22)}\right)\lim_{\substack{\Delta\rightarrow\;6\\\ell\rightarrow\;-2}}\left[\mathfrak{G}_{\mathcal{L}[2,0]_{\Delta,\ell}}^{0,0}\right] \nonumber \\ &\;- \left(\text{spurious blocks}\right),
\end{align}
which would give the constraint that 
\begin{align}
    \lim_{\substack{\Delta\rightarrow\;6\\\ell\rightarrow\;-2}}\lambda_{33\LL[2,0]_{\Delta,\ell}}\lambda_{44\LL[2,0]_{\Delta,\ell}}=-3\lambda_{33\mathcal{D}[4,0]}\lambda_{44\mathcal{D}[4,0]}\big|_{S_4}=-3\left(\frac{(c+3) \left(C_{33}^4\right)^2}{2 (c+2)}-\frac{48 (c+10)}{c (5 c+22)}\right).
\end{align}
The $\DD[6,0]$ contribution to $\langle S_3S_3S_pS_p\rangle$ involves $:S_3S_3:$ and other multi-traces\footnote{In particular, when $p=3$ we only have $:S_3S_3:$ while for $p>3$ we have a linear combination of $:S_3 S_3:$, $:S_2 S_4:$, and $:S_2 S_2S_2:$.} and obeys
\begin{align}
    \lambda_{33\mathcal{D}[6,0]}\lambda_{pp\mathcal{D}[6,0]}\mathfrak{G}_{\DD[6,0]}^{0,0}=&\;\lim_{\ell\rightarrow-2}\left[\mathcal{C}^{\mathcal{B}[4,0]_\ell,0,0}_{\mathcal{O}_{14+\ell,\ell+2,3\;3}}\;\lambda_{33\mathcal{B}[4,0]_\ell}\lambda_{pp\mathcal{B}[4,0]_\ell}\mathfrak{G}_{\BB[4,0]_\ell}^{0,0}\right]\;-\text{(spurious blocks)},
\label{eq:33D60blockRegge}
\end{align}
where the spurious blocks are $\ell=-1$ blocks in the $[0,2]$ and $[2,2]$ channels and a $\Delta=12$ scalar in the $[0,4]$ channel. This is analogous to the situation with the $:S_2S_2:$ superprimary of $\DD[4,0]$ in $\langle S_2S_2S_pS_p\rangle$. Again, whether or not we can neglect these spurious blocks and attribute them to a breakdown of analyticity in spin will depend on the Regge behavior of $\GG_{33pp}$ and the effective spin label $J(\BB[4,0]_\ell)$, i.e. how $\BB[4,0]_\ell$ blocks are organized in the reduced superblock decomposition of $\langle S_3S_3S_pS_p\rangle$ alluded to in Footnote \ref{footnote3333reducedblock}. Considering this discussion and the relation \eqref{eq:44D60Regge}, in $\langle S_4S_4S_pS_p\rangle$ we might expect an additional relation involving $\BB[6,0]_{-4}$ and $\LL[4,0]_{10,-2}$ which would capture the single-trace $S_6$ exchange that only appears in $S_4\times S_4$ and beyond. We postpone further discussion and alternative resolutions to the spurious block problems to a more comprehensive study of $\langle S_3S_3S_pS_p\rangle$ and $\langle S_4S_4S_pS_p\rangle$ in future work.

\section{Consistency with perturbative M-theory}
\label{Mtheory}
6d (2,0) theories of type $\mathfrak{g}=A_{N-1}$ were conjectured to be holographically dual to M-theory on $AdS_7\times S^4$ in one of the earliest examples of the AdS/CFT correspondence \cite{Maldacena:1997re}. The duality was extended to relate (2,0) theories of type $\mathfrak{g}=D_{N}$ to the M-theory orbifold $AdS_7\times S^4/\mathbb{Z}_2$ in \cite{Aharony:1998rm, Witten:1998xy}. It will be convenient to collectively refer to these M-theory duals as $AdS_7\times S_4/\mathbb{Z}_\mathfrak{o}$, where the ``orbifold factor" $\mathfrak{o}$ equals 1 for $\mathfrak{g}=A_{N-1}$ and 2 for $\mathfrak{g}=D_{N}$. 
\par
It has been a long-standing goal in holography to constrain the full S-matrix of supergravitons in $D$-dimensional string or M-theory on $\mathbb{R}^D$ using CFT$_d$ correlators, their duality to scattering on $AdS_{d+1}\times \MM_{D-d-1}$, and an appropriate $D$-dimensional flat space limit thereof  \cite{Polchinski:1999ry,Susskind:1998vk,Giddings:1999jq,Penedones:2010ue,Fitzpatrick:2011jn,Fitzpatrick:2011hu}. This program has been initiated for M-theory on $\mathbb{R}^{11}$ from the perspective of 3d $\NN=8$ ABJM theory in \cite{Chester:2018aca,Binder:2018yvd,Binder:2019mpb,Alday:2020dtb,Alday:2021ymb,Alday:2022rly,Chester:2023qwo,Chester:2024bij} and for 6d $(2,0)$ theory in \cite{Chester:2018dga,Alday:2020tgi,Alday:2020dtb,Alday:2020lbp}. 
The M-theory supergraviton S-matrix $\AA$ can be organized in small-momentum expansion in terms of the 11d Planck length $\ell_{11}$ as 
\newpage
\begin{align}
\AA(s,t)=\ell_{11}^9\AA_{R}\big(1&\;+\ell_{11}^{6}f_{R^4}+\text{\textcolor{red}{$\cancel{\ell_{11}^{8}f_{D^2R^4}}$}}+\ell_{11}^9f_{R|R}+\text{\textcolor{red}{$\cancel{\ell_{11}^{10}f_{D^4R^4}}$}}+\ell_{11}^{12}f_{D^6R^4}\nonumber \\&\;+\ell_{11}^{14}f_{D^8R^4}+\ell_{11}^{15}f_{R|R^4}+\ell_{11}^{16}f_{D^{10}R^4}+\ell_{11}^{18}\left(f_{R|R|R}+f_{D^{12}R^4}\right)+\dots\big),
\label{eq:Mtheoryamplitude}
\end{align}
where $R$ denotes contributions from 11d supergravity, $f_{\OO}=\frac{\AA_{\OO}}{\AA_{R}}$ are polynomials in the 11d Mandelstam variables $s,t$ with \textit{a priori} unfixed coefficients, and the expressions ``$\OO_1|\dots|\OO_{n+1}$" denote an $n$-loop diagram with vertices $\OO_i$. Among these terms, only the tree-level higher-derivative terms up to $D^6R^4$ are believed to be protected by supersymmetry and known via duality to type II string theory. Further, the $D^2R^4$ term is redundant while $D^4R^4$ can be shown to vanish via string theory. As a proof of concept of this M-theory bootstrap, \cite{Chester:2018dga} used the $A_{N-1}$ theory and its reduction to $\WW_N$ to demonstrate consistency between M-theory EFT and CFT data appearing in $\langle S_{k}S_{k}S_{k}S_{k}\rangle$ and exactly recovered the $R^4$ term from $\langle S_{3}S_{3}S_{3}S_{3}\rangle$. The authors of \cite{Alday:2020tgi} also recovered 1-loop terms involving $R$ and $R^4$ vertices using the analytic bootstrap\footnote{By contrast, more progress can made be from the ABJM (i.e. M2 brane) perspective thanks to its Lagrangian formulation \cite{Aharony:2008ug}. Using constraints from supersymmetric localization, \cite{Chester:2018aca} and \cite{Binder:2018yvd} recovered the $R^4$ and (lack of a) $D^4R^4$ term, while \cite{Chester:2024bij} numerically recovers the $D^6R^4$ term and offers a prediction for the unprotected $D^8R^4$ term. The authors of \cite{Alday:2022rly} recovered 1-loop terms involving $R$ and $R^4$ vertices using the analytic bootstrap, fixing contact terms using localization.}. In this section, we will demonstrate that the conjecture of \cite{Beem:2014kka} continues to be consistent with M-theory EFT expectations for any four-point correlator $\langle S_{k_1}S_{k_2}S_{k_3}S_{k_4}\rangle$ in 6d (2,0) theories of type $\mathfrak{g}=A_{N-1},D_N$.
\par
Compactification on $AdS_7\times S^4/\mathbb{Z}_\mathfrak{o}$ introduces powers of $L_{S^4}=\frac{1}{2}L_{AdS_7}$ into our expansion parameter, which we wish to recast in terms holographic 6d (2,0) theory quantities. The holographic dictionary \cite{Maldacena:1997re} and the anomaly arguments of \cite{Intriligator:2000eq} identify 
\begin{align}
    \left(\frac{L_{AdS_7}}{\ell_{11}}\right)^9=16\mathfrak{o}c_\mathfrak{g}+O\left(c_\mathfrak{g}^{0}\right).
\end{align}
The author of \cite{Intriligator:2000eq} demonstrated that at large $N$, the central charge $c_\mathfrak{g}$ can itself be organized in terms of $\mathfrak{o}$ as\footnote{$O(N^2)$ terms are absent in $A_{N-1}$ theories, however holography allowed the $O(N^1)$ term to be computed from $R^4$ corrections in \cite{Tseytlin:2000sf} and the $O(N^0)$ term from 1-loop 11d supergravity calculations in \cite{Beccaria:2014qea,Mansfield:2003bg}.} 
\begin{align}
c_\mathfrak{g}=\left(2\mathfrak{o}\right)^{2}N^3+O(N^2),
\label{eq:orbifoldc}
\end{align}
allowing us to arrange our perturbative M-theory expansion \eqref{eq:Mtheoryamplitude} in terms of $c_\mathfrak{g}$ and $\mathfrak{o}$\footnote{This is analogous to the situation in ABJM theory, i.e. the 3d $\NN=8$ $U(N)_k\times U(N)_{-k}$ Chern-Simons theory which, for fixed $k=1,2$, is the worldvolume theory of M2 branes on a $\mathbb{C}^4/\mathbb{Z}_k$ singularity. At large $N$ this is dual to $AdS_4\times S^7/\mathbb{Z}_k$ and the dictionary and sphere free energy computations give \cite{Chester:2018aca}
\begin{align}
    \left(\frac{L_{AdS_4}}{\ell_{11}}\right)^9=\frac{3\pi}{2^{11}}k 
 c_{N,k}+O( c_{N,k}^0), \hspace{2cm}  c_{N,k}=\frac{2^6}{3\pi}(2k)^{1/2}N^{3/2}+O(k^{-1/2}N^{1/2}).
\end{align}}.
Compactification and holography allow us to recast the 11d supergraviton amplitude \eqref{eq:Mtheoryamplitude} into the 6d (2,0) correlator $\mathcal{G}^{k_1k_2k_3k_4}\equiv\GG_{\{k_i\}}$, which we expand as
\begin{align}
    \GG_{\{k_i\}}=\GG_{\{k_i\}}^{\text{(GFF)}}
    +\frac{1}{c_\mathfrak{g}}\GG_{\{k_i\}}^{(R)}
    +\frac{1}{\mathfrak{o}^{2/3}c_\mathfrak{g}^{5/3}}\GG_{\{k_i\}}^{(R^4)}
    +\frac{1}{\mathfrak{o}^{4/3}c_\mathfrak{g}^{7/3}}\GG_{\{k_i\}}^{(D^6R^4)}
    &\;+\sum_{n=8}^\infty\frac{1}{\mathfrak{o}^{\frac{2n+6}{9}}c_\mathfrak{g}^{\frac{2n+15}{9}}}\GG_{\{k_i\}}^{(D^{2n}R^4)}
    \nonumber \\&\;
    + \sum_{\substack{\{l\}}}\frac{F_{\{l\},\mathfrak{o}}}{c_\mathfrak{g}^{\#_{\{l\}}}}\GG_{\{k_i\}}^{(\text{loops}_{\{l\}})}.
\end{align}
The first line contains the generalized free field contribution and tree-level contributions from supergravity and the higher-derivative corrections $D^{2n}R^4$ with $n\neq1,2$ allowed by M-theory. The second line contains all loop corrections constructed from the vertices in the first line, where the exponent $\#_{\{l\}}$ can be determined by dimensional analysis. In analogy to the ABJM discussion in \cite{Chester:2024bij}, integrating out the $S^4/\mathbb{Z}_\mathfrak{o}$ yields a factor $\text{Vol}(S^4/\mathbb{Z}_\mathfrak{o})\sim\mathfrak{o}^{-1}$ in the $AdS_7$ effective action which cancels the $\mathfrak{o}$-dependence in the supergravity terms and staggers the power-law $\mathfrak{o}$-dependence in the remaining tree-level higher-derivative terms $D^{2n}R^4$. The loop terms require a sum over Kaluza-Klein modes on $S^4/\mathbb{Z}_\mathfrak{o}$ and therefore have a more complicated $\mathfrak{o}$-dependence encoded in $F_{\{l\},\mathfrak{o}}$.
\par
The authors of \cite{Chester:2018dga} argued that CFT data associated with $\WW$-algebra type multiplets $\XX$ appearing in \eqref{eq:twistmultiplets} should only encode properties of the protected terms in M-theory, i.e. $R$, $R^4$, and $D^6R^4$. Their  data should therefore truncate to include just
\begin{align}
    \lambda_{k_1k_2\XX} \lambda_{k_3k_4\XX}=\lambda_{k_1k_2\XX}^{\text{(GFF)}} \lambda_{k_3k_4\XX}^{\text{(GFF)}}
    +\frac{1}{c_\mathfrak{g}}\lambda_{k_1k_2\XX}^{(R)} \lambda_{k_3k_4\XX}^{(R)}
    &\;+\frac{1}{\mathfrak{o}^{2/3}c_\mathfrak{g}^{5/3}}\lambda_{k_1k_2\XX}^{(R^4)} \lambda_{k_3k_4\XX}^{(R^4)}
    +\frac{1}{\mathfrak{o}^{4/3}c_\mathfrak{g}^{7/3}}\lambda_{k_1k_2\XX}^{(D^6R^4)} \lambda_{k_3k_4\XX}^{(D^6R^4)}\nonumber 
    \\&\;+ \sum_{\substack{i,j,k\\i+j+k>1}}\frac{F_{i,j,k,\mathfrak{o}}}{c_\mathfrak{g}^{i+\frac{5}{3}j+\frac{7}{3}k}}\lambda_{k_1k_2\XX}^{(\text{loops}_{i,j,k})} \lambda_{k_3k_4\XX}^{(\text{loops}_{i,j,k})},
\label{eq:Wdatascaling}
\end{align}
where the last term is a sum over contributions from ($i+j+k-1$)-loop diagrams involving $i$, $j$, and $k$  vertices of type $R$, $R^4$, and $D^6R^4$, respectively.
\par
The first check of our $\WW$-algebra results is at $O(c_{\mathfrak{g}}^{-1})$, where 11d supergravity calculations provide an independent expression for $\lambda_{k_1k_2\mathcal{D}[p,0]}^{(R)} \lambda_{k_3k_4\mathcal{D}[p,0]}^{(R)}$ for $p<k_i+k_j$. Recall from Section \ref{OPEselectionrules} that these non-extremal couplings are dual to cubic couplings of single-particle states in supergravity. As summarized in \cite{Alday:2020dtb}, we have that
\begin{align}
    \frac{1}{c_\mathfrak{g}}\lambda_{k_1k_2\mathcal{D}[p,0]}^{(R)} \lambda_{k_3k_4\mathcal{D}[p,0]}^{(R)} =\left(\mathcal{Y}_{\frac{p}{2}\frac{p}{2}}^{k_{12},k_{34}}\right)^{-1}g_{k_1k_2p}\;g_{k_3k_4p}.
\label{eq:11dsugraOPE}
\end{align}
where $\mathcal{Y}_{\frac{p}{2}\frac{p}{2}}^{k_{12},k_{34}}$ was defined in \eqref{eq:Rgluing}. The quantities $g_{k_ik_jp}$ are cubic couplings between Kaluza-Klein scalars $\phi_{k_i}$ in the $AdS_7$ effective action. They were computed in \cite{Bastianelli:1999en,Corrado:1999pi} for $AdS_7\times S^4$, which using \eqref{eq:orbifoldc} implies that for $AdS_7\times S^4/\mathbb{Z}_\mathfrak{o}$ we have
\begin{align}
    g_{k_1k_2k_3}=\frac{2^{k_1+k_2+k_3-1}}{\left(\pi^3 c_\mathfrak{g}\right)^\frac{1}{2}}\Gamma\left[\frac{k_1+k_2+k_3}{2}\right]\frac{\Gamma\left[\frac{k_2+k_3-k_1+1}{2}\right]\Gamma\left[\frac{k_3+k_1-k_2+1}{2}\right]\Gamma\left[\frac{k_1+k_2-k_3+1}{2}\right]}{\sqrt{\Gamma\left[2k_1-1\right]\Gamma\left[2k_2-1\right]\Gamma\left[2k_3-1\right]}},
\end{align}
Our results for all (non-extremal) $\lambda_{k_1k_2\mathcal{D}[p,0]} \lambda_{k_3k_4\mathcal{D}[p,0]}$ in both $A_{N-1}$ and $D_N$ theories up to $\{k_i\}=4$ match \eqref{eq:11dsugraOPE} exactly. This agreement was demonstrated in \cite{Beem:2014kka} for $\mathfrak{g}=A_{N-1}$ for any $\lambda_{k_1k_2\mathcal{D}[p,0]}^{(R)}$ using a closed-form expression for $\WW_N$ structure constants at large $N$ derived from \cite{Campoleoni:2011hg}. We are unaware of analogous results for truncations of $\WW_\infty^\text{e}$ which we need for a general matching when $\mathfrak{g}=D_{N}$.
\par
To move beyond 11d supergravity contributions, we need to study the non-trivial $c_{\mathfrak{g}}^{-1}$ expansion in the structure constants of $\WW_\mathfrak{g}$. As a result of the VOA bootstrap analysis, we only need to study the expansion of $C^4_{44}(\mathfrak{g})^2$. By expressing \eqref{eq:C444A} and \eqref{eq:C444D} in terms of $c_\mathfrak{g}$, we have the large-$c_\mathfrak{g}$ expansion\footnote{We note that at higher orders in $1/c_D$, the $C^4_{44}(D_{N})^2$ expansion develops complex factors (cubic roots of unity) which depend on the choice of root $N(c_{D})$ chosen when inverting \eqref{eq:2dcD}. The quantity $C^4_{44}(D_{N})^2$ is manifestly real and the complex factors are artifacts of expanding \eqref{eq:C444D} in large $c_D$ instead of $N$. With these considerations, one can unambiguously extract the real coefficient of any desired order in $1/c_D$.}
\begin{align}
    C^4_{44}(\mathfrak{g})^2=&\;\frac{1}{ c_\mathfrak{g}}\frac{144}{5}-\frac{1}{\mathfrak{o}^{2/3}c_\mathfrak{g}^{5/3}}2^\frac{1}{3}1080+\frac{1}{\mathfrak{o}^{4/3}c_\mathfrak{g}^{7/3}}2^{\frac{2}{3}}1080+ \sum_{\substack{i,j,k\\i+j+k>1}}\frac{F_{i,j,k,\mathfrak{o}}}{c_\mathfrak{g}^{i+\frac{5}{3}j+\frac{7}{3}k}}\left(C^{4\;\;(\text{loops}_{i,j,k})}_{44}\right)^2.
\label{eq:C444largec}
\end{align}
This is precisely the structure \eqref{eq:Wdatascaling} that we expect from M-theory arguments. In particular, there are no $\mathfrak{o}^{-8/9}c_\mathfrak{g}^{-17/9}$ 
 or $\mathfrak{o}^{-10/9}c_\mathfrak{g}^{-19/9}$ terms, consistent with absence of $D^2R^4$ and $D^4R^4$ terms in M-theory EFT. In addition, the $A_{N-1}$ and $D_N$ theory values differ by orbifold factors in the expected way, which was not obvious from the constructions of $\WW_{N}$ and $\WW_{D_N}$ in Section \ref{Wg}. Finally, the $c_\mathfrak{g}^{-(2n+7)/9}$ terms with $n>7$ do not have power-law scalings in $\mathfrak{o}$, so we associate them with loops built from $R$, $R^4$, and $D^6R^4$ vertices, as opposed to unprotected tree-level $D^{2m}R^4$ vertices with $m\geq8$ which are not expected to be captured by $\WW_\mathfrak{g}$. Some correlators depend instead on the combinations $(C^4_{33})^2$, $c_A^{-1/2}C^4_{33}$ , or $c_\mathfrak{g}^{-1/2}C^4_{44}(\mathfrak{g})$ and one can check that these combinations exhibit the same $c_{\mathfrak{g}}^{-1}$ expansion structure as \eqref{eq:C444largec}.
\par
The discussion in Section \ref{merobootstrap} implied that every twisted correlator $\FF^{k_1k_2k_3k_4}$ for any $\{k_i\}$ can be expressed in terms of just $c_\mathfrak{g}$ and $C^4_{44}(\mathfrak{g})$, so all CFT data in this protected subsector will inherit the scaling \eqref{eq:Wdatascaling}, other than for $\langle S_2S_2S_pS_p\rangle$ and its crossed channels where data is $c_{\mathfrak{g}}^{-1}$-exact. In particular, semi-short coefficients $\lambda_{k_1k_2\mathcal{B}[p,0]_\ell} \lambda_{k_3k_4\mathcal{B}[p,0]_\ell}$ receives  $R^4$ and $D^6R^4$ higher-derivative corrections. This comes in contrast to the computation of other unknown coefficients and anomalous dimensions in \cite{Alday:2020tgi,Heslop:2017sco,Abl:2019jhh}, where long $\lambda_{22\LL[0,0]_{\Delta,\ell}}^2$ data only receives $R^4$ corrections for $\ell=0$ and semi-short $\lambda_{22\BB[0,2]_{\ell}}^2$ data receive no $R^4$ correction at all. Similarly, semi-short data in the ABJM theory does not receive $R^4$ corrections \cite{Chester:2018aca,Chester:2024bij}. These restrictions come from the strategy proposed by \cite{Heemskerk:2009pn}, wherein unknown CFT data is determined exactly by demanding crossing symmetry on a truncated superconformal block expansion order-by-order in $c^{-1}$. By virtue of VOA associativity, the $\WW_\mathfrak{g}$ algebra sector of 6d (2,0) theories satisfies crossing symmetry automatically at every order in $c_\mathfrak{g}^{-1}$ and all data in this sector is corrected by $R^4$, $D^6R^4$, and loops thereof thanks to their dependence on $C^4_{44}(\mathfrak{g})$.
\par
By incorporating the second family of holographic 6d (2,0) theories, i.e. those of type $D_N$, our results complete a non-trivial consistency check between the 6d (2,0)/$\WW$-algebra conjecture, holography, and the protected structures in perturbative M-theory.

\chapter{Outlook}
\label{chapter:outlook}

In this final Chapter, we highlight future directions and ongoing work pertaining to the two broad research strands in this thesis, namely reduced blocks in Section \ref{section:RBconc} and superconformal bootstrap of the 6d $\NN=(2,0)$ theories in \ref{section:Walgebraconc}

\section{Reduced blocks}
\label{section:RBconc}
The result of Chapters \ref{chapter:RBMS} and \ref{chapter:halfmax} was to compute the reduced superblocks for four-point functions $\langle\OO_{k_1}\OO_{k_2}\OO_{k_3}\OO_{k_1+k_2+k_3-4}\rangle$ of 1/2-BPS operators $\OO_{k}$ in the maximally and half-maximally supersymmetric CFTs in $d=3,4,5,6$. These reduced blocks package all operators in a supermultiplet into functions involving (at most) a single $2(\varepsilon+1)$-dimensional conformal block and a global $SL(2,\mathbb{R})$ block. 

The availability of reduced superblocks presents an obvious simplification when studying next-to-next-to-extremal correlators in the numerical and analytic superconformal bootstrap. In the maximally supersymmetric case for instance, the relaxation of the Bose selection rule in $\langle\OO_{k_1}\OO_{k_2}\OO_{k_3}\OO_{k_1+k_2+k_3-4}\rangle$ for $k_1\neq k_2$ implies that a long superblock will generically contain 74 bosonic blocks. Reduced superblocks repackage all of this information in a single block defined in Equation \eqref{eq:Tat}. This is especially useful when dealing with the convoluted form of bosonic blocks in 6d as well as in 3d, where blocks are not known in closed-form and must be approximated. With this, reduced blocks streamline numerical and analytic bootstrap studies in 6d and, assuming one can unambiguously formulate a reduced crossing equation for $\varepsilon=\frac{1}{2}$, in 3d.

\subsection{Higher extremality}

This thesis dealt with reduced blocks at next-to-next-to-extremality and it would obviously be desirable to extend these results to more complicated correlators, in analogy to what is known in 4d. The derivation of reduced blocks for $\EE>2$ is considerably more challenging, assuming the setup of \cite{Dolan:2004mu} and this work. This is a consequence of the proliferation of two-variable reduced correlator functions and the way they appear in the $\frac{1}{2}(\EE+1)(\EE+2)$ channel equations. 

As an exercise, we will focus on the maximally-supersymmetric SCFTs and examine the $\EE=3$ correlator $\langle\OO_{k_1}\OO_{k_2}\OO_{k_3}\OO_{k_1+k_2+k_3-6}\rangle$ where each $k_i\geq3$. According to the organization in \eqref{eq:DGSdecomp}, these correlators will have three undetermined functions $\TT^{\{k_i\}}_{0,0}$, $\TT^{\{k_i\}}_{1,0}$, and $\TT^{\{k_i\}}_{0,1}$ which appear in the ten $\mathfrak{so}(\texttt{d})_R$ equations. In terms of $m(\EE=3)=\frac{k_1+k_2}{2}\equiv m$, the four new channel equations take the form\footnote{We organized these equations in terms of the ingredients in \eqref{eq:recuringredients}. While this basis was useful in $\EE=2$, the following equations do not make it clear when terms vanish due to $\Delta_{12}=0$, which implies the parity of the blocks they encode. There is presumably a preferable basis which makes such features manifest.}
\begin{align}
    A^{\{k_{i}\};\TT}_{m\;m}=&\;\frac{1}{\mathcal{Y}_{m}^{k_{12},k_{34}}}U^{3\varepsilon}\Delta_\varepsilon\left[\frac{\mathcal{T}_{1,0}^{\{k_i\}}}{U^{3(\varepsilon-1)}}\right]+\frac{1}{\mathcal{Y}_{m}^{k_{12},k_{34}}}\frac{U^{3\varepsilon}}{V^\varepsilon}\Delta_\varepsilon\left[\frac{\mathcal{T}_{0,1}^{\{k_i\}}}{U^{3(\varepsilon-1)}}\right], 
    \label{eq:AE3T1}\\
    A^{\{k_{i}\};\TT}_{m\;m-1}=&\;\frac{1}{\mathcal{Y}_{m-1}^{k_{12},k_{34}}}U^{3\varepsilon}\Delta_\varepsilon\left[\left(
    \frac{3 \Delta _{12}+\Delta _{34}-6 \varepsilon }{2 \left(\Delta _{34}-6 \varepsilon\right)}+\frac{V-1}{U}\right)\frac{\mathcal{T}_{1,0}^{\{k_i\}}}{U^{3(\varepsilon-1)}}\right]\nonumber\\
    +&\;\frac{1}{\mathcal{Y}_{m-1}^{k_{12},k_{34}}}\frac{U^{3\varepsilon}}{V^\varepsilon}\Delta_\varepsilon\left[\left(
    \frac{3 \Delta _{12}-\Delta _{34}+6 \varepsilon }{2 \left(\Delta _{34}-6 \varepsilon\right)}
    +\frac{V-1}{U}\right)\frac{\mathcal{T}_{0,1}^{\{k_i\}}}{U^{3(\varepsilon-1)}}\right], 
    \label{eq:AE3T2}\\
    A^{\{k_{i}\};\TT}_{m\;m-2}=&\;\frac{1}{\mathcal{Y}_{m-2}^{k_{12},k_{34}}}U^{3\varepsilon}\Delta_\varepsilon\Bigg[\Bigg(\frac{\left(\Delta _{12}+\Delta _{34}-4 \varepsilon \right) \left(3 \Delta _{12}-\Delta _{34}+2 \varepsilon \right)}{4 \left(\Delta _{34} -4 \varepsilon\right) \left(\Delta _{34}-5 \varepsilon\right)}\nonumber\\
    &\;\hspace{4cm}+\frac{2 \Delta _{12}+\Delta _{34}-4 \varepsilon }{2 \left(\Delta _{34}-4 \varepsilon\right)}\frac{V-1}{U}+\frac{V+1}{2U}
    \Bigg)\frac{\mathcal{T}_{1,0}^{\{k_i\}}}{U^{3(\varepsilon-1)}}\Bigg]\nonumber \\
    +&\;\frac{1}{\mathcal{Y}_{m-2}^{k_{12},k_{34}}}\frac{U^{3\varepsilon}}{V^\varepsilon}\Delta_\varepsilon\Bigg[\Bigg(\frac{\left(\Delta _{12}-\Delta _{34}+4 \varepsilon \right)\left(3 \Delta _{12}+\Delta _{34}-2 \varepsilon \right) }{4 \left(\Delta _{34} -4 \varepsilon\right) \left(\Delta _{34}-5 \varepsilon\right)}\nonumber\\
    &\;\hspace{4cm}+\frac{2 \Delta _{12}-\Delta _{34}+4 \varepsilon }{2 \left(\Delta _{34}-4 \varepsilon\right)}\frac{V-1}{U}+\frac{V+1}{2U}
    \Bigg)\frac{\mathcal{T}_{0,1}^{\{k_i\}}}{U^{3(\varepsilon-1)}}\Bigg],
    \label{eq:AE3T3}\\
    A^{\{k_{i}\};\TT}_{m\;m-3}=&\;U^{3\varepsilon}\Delta_\varepsilon\Bigg[\Bigg(\frac{\left(2 \varepsilon-\Delta _{12}-\Delta _{34}\right)\left(\Delta _{12}-\Delta _{34}+2 \varepsilon \right)\left(\Delta _{12}+\Delta _{34}-4 \varepsilon \right)}{8 \left(2 \varepsilon -\Delta _{34}\right) \left(3 \varepsilon -\Delta _{34}\right) \left(4 \varepsilon -\Delta _{34}\right)}\nonumber\\
    &\;\hspace{2cm}+\frac{\left(\Delta _{12}-\varepsilon \right) \left(\Delta _{12}+\Delta _{34}-2 \varepsilon \right)}{4 \left(2 \varepsilon -\Delta _{34}\right) \left(3 \varepsilon -\Delta _{34}\right)}\frac{V-1}{U}+\frac{\Delta _{12}+\Delta _{34}-2 \varepsilon }{2 \left(\Delta _{34}-2 \varepsilon\right)}\frac{V+1}{2U}
    \Bigg)\frac{\mathcal{T}_{1,0}^{\{k_i\}}}{U^{3(\varepsilon-1)}}\Bigg]\nonumber \\
    +&\;\frac{U^{3\varepsilon}}{V^\varepsilon}\Delta_\varepsilon\Bigg[\Bigg(\frac{\left(2 \varepsilon-\Delta _{12}-\Delta _{34}\right) \left(\Delta _{12}-\Delta _{34}+2 \varepsilon \right) \left(\Delta _{12}-\Delta _{34}+4 \varepsilon \right)}{8 \left(2 \varepsilon -\Delta _{34}\right) \left(3 \varepsilon -\Delta _{34}\right) \left(4 \varepsilon -\Delta _{34}\right)}\nonumber\\
    &\;\hspace{2cm}+\frac{\left(\Delta _{12}+\varepsilon \right) \left(\Delta _{12}-\Delta _{34}+2 \varepsilon \right)}{4 \left(2 \varepsilon -\Delta _{34}\right) \left(3 \varepsilon -\Delta _{34}\right)}\frac{V-1}{U}+\frac{\Delta _{12}-\Delta _{34}+2 \varepsilon }{2 \left(\Delta _{34}-2 \varepsilon\right)}\frac{V+1}{2U}
    \Bigg)\frac{\mathcal{T}_{0,1}^{\{k_i\}}}{U^{3(\varepsilon-1)}}\Bigg].
    \label{eq:AE3T4}
\end{align}
While $\TT^{\{k_i\}}_{1,0}$, and $\TT^{\{k_i\}}_{0,1}$ also contribute to the lowest six channels which we have omitted here, the $\TT^{\{k_i\}}_{0,0}$ contributions will remain the same as in the $\EE=2$ cases \eqref{eq:AT1}-\eqref{eq:AT6}. To derive reduced block decompositions of $\TT^{\{k_i\}}_{1,0}$, and $\TT^{\{k_i\}}_{0,1}$ in analogy to Section \ref{reducedblocks}, one would need to devise a way to invert $A^{\{k_{i}\};\TT}_{mm}$ in terms of the (at most) single conformal primary it encodes. If such reduced blocks exist, their form will be constrained by the following observations:
\begin{itemize}
    \item The reduced correlators are interrelated under crossing symmetry. Consider $1\leftrightarrow2$ crossing using the relation 
    \begin{align}
        \Delta_\varepsilon\big|_{(U,V)\rightarrow\left(\frac{U}{V},\frac{1}{V}\right)}=V^{2\varepsilon}\Delta_\varepsilon V^{-\varepsilon-1},
    \end{align}
    in \cite{Dolan:2004mu}. While $\TT^{k_1k_2k_3k_4}_{0,0}$ maps to its crossed form as in $\EE=2$, we have that
    \begin{align}
        \mathcal{T}_{1,0;\Delta,\ell}^{k_1k_2k_3k_4}(U,V)=\mathcal{T}_{0,1;\Delta,\ell}^{k_2k_1k_3k_4}\left(\frac{U}{V},\frac{1}{V}\right).
    \label{eq:T10TO1cross}
    \end{align}
    Assuming reduced blocks for $\TT^{\{k_i\}}_{1,0}$, and $\TT^{\{k_i\}}_{0,1}$ involve a combination of ordinary conformal blocks (which obey a simple relation under $1\leftrightarrow2$ crossing), this relation halves the number of reduced blocks one needs to determine. We saw similar identities for the $\HH^{\{k_i\}}_{I,J}$ reduced correlators in 6d in Subsection \ref{6dreducedblocks}.
    \item Superconformal representation theory dictates that among the new multiplets appearing at $\EE=3$, one long multiplet and one semi-short multiplet will not have a block in the $[2m,0]$ channel, so the reduced blocks for these multiplets must satisfy
    \begin{align}
\Delta_\varepsilon\left[\frac{\mathcal{T}_{1,0;\Delta,\ell}^{\{k_i\}}(U,V)}{U^{3(\varepsilon-1)}}\right]=-\frac{1}{V^\varepsilon}\Delta_\varepsilon\left[\frac{\mathcal{T}_{0,1;\Delta,\ell}^{\{k_i\}}(U,V)}{U^{3(\varepsilon-1)}}\right].
\label{eq:E3constraint}
    \end{align}
    Such multiplets instead have a single block in the second highest $[2(m-1),2]$ channel, which simplifies due to Equation \eqref{eq:E3constraint}.
    \item Finally, we notice that 
    \begin{align}
        \sum_{n=m}^{m-3}A^{\{k_{i}\};\TT}_{mn;\Delta,\ell}=U^{3\varepsilon}\Delta_\varepsilon\left[\frac{V}{U}\frac{\mathcal{T}_{1,0;\Delta,\ell}^{\{k_i\}}}{U^{3(\varepsilon-1)}}\right],
        \label{eq:channelsum}
    \end{align}
    which is equal to a complicated combination of blocks. When $\Delta_{12}=0$, one can similarly isolate $\mathcal{T}_{0,1;\Delta,\ell}^{\{k_i\}}$ through a sum over $(-1)^{m-n}A^{\{k_{i}\};\TT}_{mn;\Delta,\ell}$.  
\end{itemize}
Using these observations for the configuration $\langle\OO_{3}\OO_{3}\OO_{3}\OO_{3}\rangle$, one could in principle extract $\mathcal{T}_{1,0;\Delta,\ell}^{3333}$ by inverting \eqref{eq:channelsum} as we did in \eqref{eq:Tat} and then deduce $\mathcal{T}_{0,1;\Delta,\ell}^{3333}$ using \eqref{eq:T10TO1cross}. We hope to find a more transparent presentation of these reduced blocks however. In closing, we point out that $\EE=3$ correlators will also contain a single-variable reduced correlator $h^{\{k_i\}}_3$ which contributes to all 10 channels and other than in 4d (and possibly 3d), can be absorbed into $\TT^{\{k_i\}}_{1,0}$, $\TT^{\{k_i\}}_{0,1}$, and $h^{\{k_i\}}_1$.

For more general $\EE$, we observe that the way in which the $\EE-2$ additional two-variable reduced correlator functions appear in the channel equations shows that they are no longer clearly associated with the new multiplets appearing at higher extremality. In the half-maximally supersymmetric case for instance, \cite{Baume:2019aid} showed that superconformal blocks decompose into a maximum of five $\mathfrak{su}(2)_R$ representations. Correlators with $\EE>4$ will always involve functions $b^{\{k_i\}}_I$ that appear in more than five $\mathfrak{su}(2)_R$ channels, meaning that they are either not clearly associated with particular supermultiplets or that their reduced blocks are intricately tuned to cancel in the remaining channels. The latter cancellations are not possible given the simple reduced blocks we displayed in Equation \eqref{eq:breducedblock}. 

All these issues suggest that the reduced correlator decompositions in \cite{Dolan:2004mu} are not appropriate for extremalities $\EE>2$. The authors additionally wrote down basis-independent solutions to the Ward identity, however these are not obviously the most general solutions. In particular, it is unclear if the differential operators in Equations (5.38) and (6.92) of \cite{Dolan:2004mu} are unique\footnote{We thank Francesco Aprile for discussions on this point.}. It will be important to understand the space of such operators at each extremality and whether there exists a preferable set of operators for extracting a block decomposition of the resulting reduced correlator. The superJack polynomial formalism of \cite{Aprile:2021pwd} presents a convenient way to test the compatibility of putative differential operators with the superconformal Ward identities.

\subsection{Reduced crossing equations}

Another important open problem involves the imposition of the crossing equations \eqref{eq:12cross}-\eqref{eq:23cross} and \eqref{eq:crossing12}-\eqref{eq:crossing23} as constraints on the reduced correlators themselves. In the maximally supersymmetric examples in 4d and 6d, where $\Delta_\varepsilon$ is a local differential operator, it is always possible to algebraically eliminate derivatives and formulate unambiguous reduced crossing equations. It is not obvious whether the same can be achieved in 3d $\NN=8$ theories and it is important to understand this for implementations of the reduced blocks in the numerical bootstrap.

In the half-maximally supersymmetric context, the existence of just a single R-symmetry cross-ratio $\alpha$ renders it impossible to algebraically eliminate the action of $\Delta_\varepsilon$, even when it is a well-defined differential operator in integer $\varepsilon>0$. While this is no issue in 4d where $\Delta_1=1$, care needed to be taken in the 6d study of $\langle\phi_2\phi_2\phi_2\phi_2\rangle$ in \cite{Chang:2017xmr}, where the most general reduced crossing equation turned out to be inhomogeneous, i.e. it included an additional $z,\bar{z}$-dependent term\footnote{This term was forced to vanish in the case of 6d generalized free field theory.}. The situation is more severe in odd dimensions, where $\Delta_{\varepsilon}$ is only formally defined by its action on the functional space spanned by Jack polynomials. To make progress in this direction for general $\varepsilon$, it will be useful to note that under the three crossing manipulations, the operator $\Delta_{\varepsilon}$ obeys
\begin{align}
    \Delta_\varepsilon\Bigg|_{\substack{U\rightarrow\frac{U}{V}\\V\rightarrow\frac{1}{V}}}=V^{2\varepsilon}\Delta_\varepsilon V^{-\varepsilon-1},\hspace{1.5cm}\Delta_\varepsilon\Bigg|_{\substack{U\rightarrow V\\V\rightarrow U}}=\Delta_\varepsilon \left(\frac{U}{V}\right)^{1-\varepsilon},\hspace{1.5cm}\Delta_\varepsilon\Bigg|_{\substack{U\rightarrow\frac{1}{U}\\V\rightarrow\frac{V}{U}}}=U^{2\varepsilon}\Delta_\varepsilon U^{-2\varepsilon}.
\end{align} 

\subsection{Other directions}

The reduced blocks presented in this work can be compared with the reduced correlators derived in Mellin space in \cite{Chester:2025jxg} for half-maximally supersymmetric CFTs in $3\leq d\leq 6$ using a strategy introduced in \cite{Virally:2025nnl} which encodes the Mellin space analogue of $\Delta_\varepsilon$. The authors of \cite{Chester:2025jxg} derived reduced exchange diagrams (which are in one-to-one correspondence with conformal blocks in position space) for almost all supermultiplets appearing in $\langle\phi_{2}\phi_{2}\phi_{k}\phi_{k}\rangle$ and $\langle\phi_{2}\phi_{k}\phi_{2}\phi_{k}\rangle$. The exceptions were in 3d where reduced exchange diagrams for $\DD[2]$ in $\langle\phi_{2}\phi_{2}\phi_{k}\phi_{k}\rangle$ and $\DD[k]$ in $\langle\phi_{2}\phi_{k}\phi_{2}\phi_{k}\rangle$ were not found. The authors attributed this to their definition of the associated superblocks in position space as negative spin limits of certain long blocks, following \cite{Chang:2017xmr}. Our organization in Table \ref{reducedblocktable} encodes these multiplets (named $\DD[p+2]$ in our conventions) using the single-variable reduced blocks which circumvent negative spin limits. It would be nice to understand this reformulation in Mellin space.

A final direction is to better understand the behavior of the reduced correlator decompositions in \eqref{eq:DGSdecomp} and \eqref{eq:DGSdecomphalfsusy} under the 3d $\NN\geq4$ twist of \cite{Chester:2014mea}, in which case 3d four-point correlators should devolve into correlators in theories of topological quantum mechanics. Neither the two-variable nor the one-variable reduced correlators appear to fully encode the $\DD$-type operators which survive in this limit, and we expect that one needs to carefully treat the limit $z\rightarrow\bar{z}$ and $\bar{\alpha}\rightarrow\bar{z}^{-1}$ in the differential operator $\Delta_{\frac{1}{2}}$ to extract a topological reduced correlator. A better understanding of this should enable one to reproduce the 1d sum rules for OPE coefficients that appeared in \cite{Chang:2019dzt,Chester:2014mea,Behan:2021pzk}, but now using reduced correlators.

\section{6d $\NN=(2,0)$ superconformal bootstrap}
\label{section:Walgebraconc}
The main result of Chapter \ref{chapter:Walgebra} was to extract explicit formulae for 6d (2,0) CFT data $\lambda_{k_1k_2\XX}\lambda_{k_3k_4\XX}$ from the conjectured correspondence to $\WW_\mathfrak{g}$ algebras. Along the way, we outlined technicalities involving the superblocks of mixed correlators in (2,0) theories and their chiral algebra twist. We also elucidated finite-$N$ aspects of 6d (2,0) $\WW_\mathfrak{g}$ algebras beyond the Virasoro algebra, including $\WW_{D_N}$, which have not previously appeared in the 6d (2,0) literature. Using our explicit 6d data, we commented on generalizations of the Regge trajectory discussion in \cite{Lemos:2021azv} for the correlators $\langle S_3S_3S_pS_p\rangle$. Finally, we demonstrated the consistency of the $\WW_\mathfrak{g}$ algebra conjecture for $\mathfrak{g}=A_{N-1},D_N$ with protected higher-derivative corrections in M-theory.
\par
The most obvious future direction is to use our CFT data in a numerical multi-correlator bootstrap program analogous to the studies of 3d $\mathcal{N}=8$ theories in \cite{Agmon:2019imm} and 4d $\NN=4$ theories in \cite{Bissi:2020jve}. This could involve either comparing bounds on $\WW$-algebra data with our explicit formulae or inputting these formulae to obtain sharper bounds on data not captured by the $\WW$-algebra. If one pursued the former strategy and the exact data saturated the numerical bounds, one could use the extremal functional method of \cite{El-Showk:2012vjm} to extract the spectrum and approximations of OPE coefficients for all remaining CFT data. It would also be nice to devise a way to impose the Regge trajectory constraints that relate certain protected single-trace $\DD$ data to negative spin limits of unprotected $\LL$ data.
\par
Another direction is to examine correlators involving a more general class of 1/2-BPS operators than the ``strong generator" operators $S_k$ considered in Chapter \ref{chapter:Walgebra}. A natural generalization would be to consider 1/2-BPS composite operators, in analogy to pursuits in 4d $\NN=4$ theory \cite{Aprile:2026uxe,Aprile:2025hlt,Aprile:2024lwy,Bissi:2024tqf}. Lacking a Lagrangian, the only \textit{a priori} way to define composite operators in the 6d (2,0) theories is via the underlying $\WW$-algebra, where one constructs quasi-primary operators involving normally-ordered products of the generating currents. Correctly interpreting 2d quasi-primaries in terms of 6d superconformal representation theory requires a so-called R-filtration principle, which we use in Appendix \ref{chapter:orthonormalbasis} to organize 2d operators up to holomorphic weight $h=7$. Given a basis of 1/2-BPS operators in 6d, there are additional consistency conditions arising from holography, whereby only one 1/2-BPS operator at fixed $\Delta$ should give rise to a single-particle state in $AdS_7\times S^4/\mathbb{Z}_\mathfrak{o}$. The $n$-particle interpretation of each operator will leave imprints on the large $c_\mathfrak{g}$ scaling of holographic correlators and particularly sharp statements can be made about next-to-extremal correlators, which should vanish exactly unless external operators have multi-particle interpretations. With these considerations under control, analytic bootstrap calculations can be simplified in next-to-next-to-extremal correlators using the reduced blocks of Chapter \ref{chapter:RBMS}.

Beyond the conformal bootstrap, it would be interesting to understand how the holographic dual of $\WW$-algebras arises from a top-down construction in 11d supergravity and more ambitiously, M-theory. The result should match the bottom-up picture given by minimal model holography and its even-spin counterpart \cite{Ahn:2011pv,Gaberdiel:2012uj,Gaberdiel:2012ku,Candu:2012ne}, where $\mathcal{W}_N$ and $\mathcal{W}_{D_N}$ appear naturally as boundary duals. A top-down supergravity derivation would involve a localization procedure using the cohomology of a certain Killing spinor, i.e. the bulk realization of the supercharge $\mathbf{Q}$. The analogous question was addressed in the duality between 4d $\mathcal{N}=4$ SCFTs and type IIB string theory on $AdS_5\times S^5$ in \cite{Bonetti:2016nma} where as a proof of concept, the authors performed this localization on a simplified setup involving 5d super Yang-Mills on a non-dynamical $AdS_5$ background. A more recent top-down approach was provided by twisted holography, where the authors of \cite{Costello:2018zrm} conjectured that the chiral algebra sector of holography between 4d $\NN=4$ SCFTs and type IIB strings on $AdS_5\times S^5$ is realized by a holographic construction in B-model topological string theory. Neither a convenient bulk toy model analogous to the one considered in \cite{Bonetti:2016nma}, nor any practical notion of ``topological M-theory" are available for deriving a twisted sector of M-theory on $AdS_7\times S^4/\mathbb{Z}_\mathfrak{o}$ dual to 6d (2,0) $\WW$-algebras. Thus, the first step in this direction will likely require a full 11d supergravity localization computation.
\begin{appendices}

\chapter{Superconformal block conventions}
\label{chapter:superblockconventions}
In this Appendix, we define our conventions for the $\mathfrak{so}(d+1,1)$ conformal blocks $G^{\Delta_{12},\Delta_{34}}_{\Delta,\ell}$ and $\mathfrak{so}(\texttt{d})_R$ R-symmetry polynomials $Y_{mn}^{a,b}$ that appear throughout the main text. Conformal blocks encode the contribution of a conformal primary and all conformal descendants and can be defined as solutions to the $\mathfrak{so}(d+1,1)$ conformal quadratic Casimir equation \cite{Dolan:2003hv}. Suppressing the dependence on $\varepsilon$, the conformal Casimir equation takes the form
\begin{align}
    \hat{\CC}^{\Delta_{12},\Delta_{34}}\;G^{\Delta_{12},\Delta_{34}}_{\Delta,\ell}(z,\bar{z})=c_{\Delta,\ell}\;G^{\Delta_{12},\Delta_{34}}_{\Delta,\ell}(z,\bar{z}),
\label{eq:Casimireq}
\end{align}
in terms of the quadratic conformal Casimir operator
\begin{align}
    \hat{\CC}^{\Delta_{12},\Delta_{34}}=D_z+D_{\bar{z}}+2\varepsilon\frac{z \bar{z}}{z-\bar{z}}\left(\left(1-z\right)\partial_z-\left(1-\bar{z}\right)\partial_{\bar{z}}\right),
\end{align}
where we define\footnote{Note that the operator $D_z$ is not to be confused with the operator $D_\varepsilon$ defined in \eqref{eq:Depsilon}.}
\begin{align}
    D_z=z^2\partial_{z}\left(1-z\right)\partial_z+\frac{\Delta_{12}-\Delta_{34}}{2}z^2\partial_z+\frac{\Delta_{12}\Delta_{34}}{4}z.
\end{align}
The Casimir operator has eigenvalues
\begin{align}
    c_{\Delta,\ell}=\frac{1}{2}\left(\ell\left(\ell+2\varepsilon\right)+\Delta\left(\Delta-2\varepsilon-2\right)\right),
\end{align}
which are independent of $\Delta_{ij}$. Analytic solutions to the conformal Casimir equation can be found in even dimensions, such as for when $d=4,6$ in \cite{Dolan:2000ut,Dolan:2003hv}. When $d=4$, we have that 
\begin{align}
&\;G_{\Delta, \ell}^{\Delta_{12}, \Delta_{34}}(z, \bar{z})= \nonumber \\
&\;\frac{(z \bar{z})^{\frac{\Delta-\ell}{2}}}{z-\bar{z}}\left((-z)^{\ell} z\;{ }_2 F_1\left(\frac{\Delta+\ell-\Delta_{12}}{2}, \frac{\Delta+\ell+\Delta_{34}}{2}, \Delta+\ell; z\right)\right. \nonumber \\
&\;\hspace{2cm}\times\left.{}_2 F_1\left(\frac{\Delta-\ell-2-\Delta_{12}}{2}, \frac{\Delta-\ell-2+\Delta_{34}}{2}, \Delta-\ell-2; \bar{z}\right)-(z \leftrightarrow \bar{z})\right).
\end{align}
In $d=6$, we have that 
\begin{align}
&G_{\Delta, \ell}^{\Delta_{12}, \Delta_{34}}(z, \bar{z})= \nonumber \\
&\mathcal{F}_{0,0}-\frac{(\ell+3)}{\ell+1} \mathcal{F}_{-1,1}+\frac{2(\Delta-4) \Delta_{12} \Delta_{34}(\ell+3)}{(\Delta+\ell)(\Delta+\ell-2)(\Delta-\ell-4)(\Delta-\ell-6)} \mathcal{F}_{0,1} \nonumber \\
&+\frac{(\Delta-4)(\ell+3)\left(\Delta-\Delta_{12}-\ell-4\right)\left(\Delta+\Delta_{12}-\ell-4\right)\left(\Delta+\Delta_{34}-\ell-4\right)\left(\Delta-\Delta_{34}-\ell-4\right)}{16(\Delta-2)(\ell+1)(\Delta-\ell-5)(\Delta-\ell-4)^2(\Delta-\ell-3)} \mathcal{F}_{0,2} \nonumber \\
&-\frac{(\Delta-4)\left(\Delta-\Delta_{12}+\ell\right)\left(\Delta+\Delta_{12}+\ell\right)\left(\Delta+\Delta_{34}+\ell\right)\left(\Delta-\Delta_{34}+\ell\right)}{16(\Delta-2)(\Delta+\ell-1)(\Delta+\ell)^2(\Delta+\ell+1)} \mathcal{F}_{1,1},
\end{align}
\noindent
in terms of 
\begin{align}
&\mathcal{F}_{m,n}(z, \bar{z}) = \nonumber \\
&\frac{(z \bar{z})^{\frac{\Delta-\ell}{2}}}{(z-\bar{z})^3}\left((-z)^{\ell} z^{m+3} \bar{z}^n{ }_2 F_1\left(\frac{\Delta+\ell-\Delta_{12}}{2}+m, \frac{\Delta+\ell+\Delta_{34}}{2}+m, \Delta+\ell+2 m ; z\right)\right. \nonumber \\
&\hspace{1.5cm}\times\left.{}_2 F_1\left(\frac{\Delta-\ell-\Delta_{12}}{2}-3+n, \frac{\Delta-\ell+\Delta_{34}}{2}-3+n, \Delta-\ell-6+2 n ; \bar{z}\right)-(z \leftrightarrow \bar{z})\right).
\end{align}
These conventions were chosen such that for any $\varepsilon$, the leading small $z,\bar{z}$ behavior is
\begin{align}
    G_{\Delta, \ell}^{\Delta_{12}, \Delta_{34}}(z, \bar{z})\sim(-1)^\ell z^{\frac{\Delta-\ell}{2}}\bar{z}^{\frac{\Delta+\ell}{2}}\hspace{1cm}\text{for }z\ll\bar{z}\ll1.
\end{align}
Analytic formulae for conformal blocks in odd dimensions are not known, although in Appendix \ref{chapter:jackpolys} we will express conformal blocks in general dimensions $d=2(\varepsilon+1)$ in infinite expansions of two-variable symmetric functions known as Jack polynomials\footnote{We note that the author of \cite{Song:2025avg} presented a 3d conformal block in terms of fractional derivatives acting on a product of $_4F_3$ hypergeometric functions, though we will not use this result here.}. It is also useful to point out that the Casimir equation \eqref{eq:Casimireq} implies relations between conformal blocks $G_{\Delta, \ell}^{\Delta_{12}, \Delta_{34}}$ and $G_{\Delta, 2\varepsilon-\ell}^{\Delta_{12}, \Delta_{34}}$. This is useful for our construction of superconformal blocks in Subsection \ref{superblockhowto}, where we will run into conformal blocks with negative spin $\ell$. We use that in our conventions,
\begin{align}
    &G^{\Delta_{12}, \Delta_{34}}_{\Delta,-\varepsilon}(U,V)=0,\hspace{1cm}G^{\Delta_{12}, \Delta_{34}}_{\Delta,-\ell}(U,V)=(-1)^{2 \varepsilon }
    \frac{\Gamma (\ell -2 \varepsilon +1) \Gamma (\varepsilon-\ell+1)}{\Gamma (1-\ell ) \Gamma (\ell -\varepsilon +1)}G^{\Delta_{12}, \Delta_{34}}_{\Delta,\ell-2\varepsilon}(U,V).
\label{eq:negativel}
\end{align}
\par
The harmonic functions $Y_{mn}^{a,b}$ are the analogue of conformal blocks for the compact R-symmetry algebra $\mathfrak{so}(\texttt{d})_R$ and can be computed using the scheme described in \cite{Nirschl:2004pa,Alday:2020dtb}. Explicitly, $Y_{mn}^{a,b}(\sigma,\tau)$ are polynomials 
\begin{align}
Y_{mn}^{a,b}(\sigma,\tau)=\sum_{i=0}^{m}\sum_{j=0}^{m-i}c_{i,j}\sigma^i\tau^j,
\end{align}
where we solve for the coefficients $c_{i,j}$ using the $SO(\text{\texttt{d}})$ Casimir eigenfunction equation
\begin{align}
    L^2Y_{mn}^{a,b}(\sigma,\tau)=-2C^{a,b}_{mn}Y_{mn}^{a,b}(\sigma,\tau),
\end{align}
with quadratic Casimir operator\footnote{We correct a typo in the definition of $L^2$ in \cite{Alday:2020dtb} as compared with \cite{Nirschl:2004pa}.}
\begin{align}
    L^2=2\mathcal{D}_\text{\texttt{d}}^{a,b}-(a+b)(a+b+\text{\texttt{d}}-2),
\end{align}
in terms of operators
\begin{align}
    \mathcal{D}_\text{\texttt{d}}^{a,b}=&\;\mathcal{D}_\text{\texttt{d}}+(1-\sigma-\tau)(a\partial_\tau+b\partial_\sigma)-2a\sigma\partial_\sigma-2b\tau\partial_\tau,  \\
    \mathcal{D}_\text{\texttt{d}}=&\;(1-\sigma-\tau)(\partial_\sigma\sigma\partial_\sigma+\partial_\tau\tau\partial_\tau)-4\sigma\tau\partial_\sigma\partial_\tau-(\text{\texttt{d}}-2)(\sigma\partial_\sigma+\tau\partial_\tau),
\end{align}
and eigenvalues
\begin{align}
    C_{mn}^{a,b}=\left(m+\frac{a+b}{2}\right)\left(m+\frac{a+b}{2}+\text{\texttt{d}}-3\right)+\left(n+\frac{a+b}{2}\right)\left(n+\frac{a+b}{2}+1\right).
\end{align}
We normalize $Y_{mn}^{a,b}(\sigma,\tau)$ such that the $\sigma^m$ term has coefficient $c_{m,0}=1$. For consistency with crossing symmetry, we must normalize solutions corresponding to $1\leftrightarrow2$ crossed channels such that the $\tau^m$ term has coefficient $c_{0,m}=1$.

\chapter{Jack polynomials}
\label{chapter:jackpolys}
Jack polynomials $P^{(\varepsilon)}_{a,b}$ form a useful basis for expanding symmetric 2-variable functions, such as conformal blocks and the reduced correlators in the main text. They can be defined in terms of Gegenbauer polynomials as
\begin{align}
    P^{(\varepsilon)}_{a,b}(z,\bar{z})=\frac{(a-b)!}{\left(2\varepsilon\right)_{a-b}}\left(z \bar{z}\right)^{\frac{1}{2}\left(a+b\right)}C^{(\varepsilon)}_{a-b}\left(\frac{z+\bar{z}}{2\left(z \bar{z}\right)^{1/2}}\right),
\end{align}
and satisfy an orthogonality condition given by
\begin{align}
    \int^{1}_{-1}C_m^{(\varepsilon)}(x)C_n^{(\varepsilon)}(x)\left(1-x^2\right)^{\varepsilon-\frac{1}{2}}dx=\delta_{m,n}\frac{2^{1-2\varepsilon}\pi\Gamma\left[m+2\varepsilon\right]}{m!(m+\varepsilon)\Gamma\left[\varepsilon\right]^2}.
\end{align}
For $d=4,6$, Jack polynomials can be written explicitly as
\begin{align}
    P^{\left(1\right)}_{a,b}(z,\bar{z})=&\; \frac{1}{\left(a-b+1\right)\left(z-\bar{z}\right)}\left(z^{a+1}\bar{z}^{b}-z^{b}\bar{z}^{a+1}\right),\\
    P^{(2)}_{a,b}(z,\bar{z})=&\;\frac{6}{\left(a-b+2\right)\left(z-\bar{z}\right)^3}\left(\frac{z^{a+3}\bar{z}^{b}-z^b\bar{z}^{a+3}}{a-b+3}-\frac{z^{a+2}\bar{z}^{b+1}-z^{b+1}\bar{z}^{a+2}}{a-b+1}\right).
\end{align}
It will be useful to note several identities for Jack polynomials with any $\varepsilon$ when multiplied by powers of $U=z \bar{z}$ and $V=(1-z)(1-\bar{z})$. Using that
\begin{align}
    U^fP^{(\varepsilon)}_{a,b}=&\;P^{(\varepsilon)}_{a+f,b+f},\\
    (z+\bar z)P^{(\varepsilon)}_{a,b}=&\;\frac{a-b+2\varepsilon}{a-b+\varepsilon}P^{(\varepsilon)}_{a+1,b}+\frac{a-b}{a-b+\varepsilon}P^{(\varepsilon)}_{a,b+1},
\end{align}
we find that
\begin{align}
    V P^{(\varepsilon)}_{a,b}=&\;P^{(\varepsilon)}_{a+1,b+1}-\frac{a-b+2\varepsilon}{a-b+\varepsilon}P^{(\varepsilon)}_{a+1,b}-\frac{a-b}{a-b+\varepsilon}P^{(\varepsilon)}_{a,b+1}+P_{a,b}, \\
    V^2P^{(\varepsilon)}_{a,b}=&\;P^{(\varepsilon)}_{a+2,b+2}+\left(\frac{2 (a-b)}{a-b+\varepsilon }-4\right) P^{(\varepsilon)}_{a+2,b+1}+\frac{2 (b-a) }{a-b+\varepsilon }P^{(\varepsilon)}_{a+1,b+2}\nonumber \\
    +&\;\frac{(a-b+2 \varepsilon ) (a-b+2 \varepsilon +1) }{(a-b+\varepsilon ) (a-b+\varepsilon +1)}P^{(\varepsilon)}_{a+2,b}+\frac{(a-b) (a-b-1) }{(a-b+\varepsilon -1) (a-b+\varepsilon )}P^{(\varepsilon)}_{a,b+2}\nonumber \\
    +&\;\frac{2 \left(4 \varepsilon  (a-b)+2 (a-b)^2 +\varepsilon ^2+\varepsilon -2\right) }{(a-b+\varepsilon -1) (a-b+\varepsilon +1)}P^{(\varepsilon)}_{a+1,b+1}\nonumber \\
    +&\;\left(\frac{2 (a-b)}{a-b+\varepsilon }-4\right) P^{(\varepsilon)}_{a+1,b}+\frac{2 (b-a) }{a-b+\varepsilon }P^{(\varepsilon)}_{a,b+1}+P^{(\varepsilon)}_{a,b}.
\end{align}
We can write more generally that 
\begin{align}
    V^{f}P^{(\varepsilon)}_{a,b}=&\sum_{i=0}^f\sum_{j=0}^f \VV^{f,i,j}_{a-b}P^{(\varepsilon)}_{a+i,b+j},
\end{align}
where in 4d we found that for $f\geq0$,
\begin{align}
    \VV^{f,i,j}_{\beta}=(-1)^{i+j}\binom{f}{i}\binom{f}{j}\frac{\beta+1+i-j}{\beta+1},
\end{align}
while in 6d,
\begin{align}
    \VV^{f,i,j}_{\beta}=(-1)^{i+j}\binom{f}{i}\binom{f}{j}\frac{\left((\beta+4+i-j)\beta+3+i-3j+\frac{2ij}{f}\right)\left(\beta+2+i-j\right)}{\left(\beta+1\right)\left(\beta+2\right)\left(\beta+3\right)}.
\end{align}
As discussed in the main text, conformal blocks in $d=2(1+\varepsilon)$ dimensions can be expressed in the expansion
\begin{align}
    G^{\Delta_{12},\Delta_{34}}_{\Delta,\ell}(z,\bar{z})=(-1)^{\ell}\sum_{m=0}^\infty\sum_{n=0}^\infty \;r_{m,n;\Delta,\ell}^{\Delta_{12},\Delta_{34}}\;P^{(\varepsilon)}_{\frac{\Delta+\ell}{2}+m,\frac{\Delta-\ell}{2}+n}(z,\bar{z}).
\label{eq:Gjackpoly}
\end{align}
The action of the conformal quadratic Casimir operator $\hat{\CC}^{\Delta_{12},\Delta_{34}}$ on Jack polynomials
\begin{align}
    \hat{\CC}^{\Delta_{12},\Delta_{34}}\;P^{(\varepsilon)}_{a,b}=&\;\left(a(a-1)+b(b-1-2\varepsilon)\right)P^{(\varepsilon)}_{a,b}\nonumber \\
    -&\;\frac{a-b+2\varepsilon}{a-b+\varepsilon}\left(a-\frac{\Delta_{12}}{2}\right)\left(a+\frac{\Delta_{34}}{2}\right)P^{(\varepsilon)}_{a+1,b}\nonumber \\
    -&\;\frac{a-b}{a-b+\varepsilon}\left(b-\frac{\Delta_{12}}{2}-\varepsilon\right)\left(b+\frac{\Delta_{34}}{2}-\varepsilon\right)P^{(\varepsilon)}_{a,b+1}, 
\end{align}
\noindent
implies that the expansion coefficients $r_{m,n;\Delta,\ell}^{\Delta_{12},\Delta_{34}}$ satisfy
\begin{align}
    &\left(m\left(\Delta+\ell+m-1\right)+n\left(\Delta-\ell+n-1-2\varepsilon\right)\right)r^{\Delta_{12},\Delta_{34}}_{m,n;\Delta,\ell}=\nonumber \\
    &\;\;\;\;\;\;\;\;\frac{\ell+m-n-1+2\varepsilon}{\ell+m-n-1+\varepsilon}\left(\frac{\Delta+\ell-\Delta_{12}}{2}+m-1\right)\left(\frac{\Delta+\ell+\Delta_{34}}{2}+m-1\right)r^{\Delta_{12},\Delta_{34}}_{m-1,n;\Delta,\ell}\nonumber \\
    &\;\;\;\;+\frac{\ell+m-n+1}{\ell+m-n+1+\varepsilon}\left(\frac{\Delta-\ell-\Delta_{12}}{2}+n-1-\varepsilon\right)\left(\frac{\Delta-\ell+\Delta_{34}}{2}+n-1-\varepsilon\right)r^{\Delta_{12},\Delta_{34}}_{m,n-1;\Delta,\ell}.
\end{align}
This recursion relation was solved in \cite{Dolan:2003hv} so that the coefficients take the form\footnote{In this expression, we corrected some apparent typos in \cite{Dolan:2003hv} and checked using \texttt{Mathematica} that this form reproduces the other results appearing in that work. In practice, one needs to regularize the ${}_4F_3$ to obtain sensible answers for specific $\varepsilon$ and integer $\ell$.}
\begin{align}
    r^{\Delta_{12},\Delta_{34}}_{m,n;\Delta,\ell}=&\;\left(\frac{\Delta+\ell-\Delta_{12}}{2} \right)_m \left(\frac{\Delta+\ell +\Delta_{34}}{2}\right)_m \left(\frac{\Delta-\ell -\Delta_{12}-2 \varepsilon}{2}\right)_n \left(\frac{\Delta-\ell +\Delta_{34}-2 \varepsilon}{2}\right)_n\nonumber \\
    \times&\;\frac{(2 \varepsilon )_\ell}{(\varepsilon )_\ell}\frac{(\varepsilon +\ell+m-n) }{(\varepsilon +\ell+m)}
    \frac{ (\varepsilon +1-\Delta )_\ell (\ell+m)! (2 \varepsilon )_{\ell+m-n}}{ m! n! (2 \varepsilon +1-\Delta )_\ell  (\ell+m-n)! (\Delta+\ell )_m (\varepsilon )_{\ell+m} (\Delta-\ell -\varepsilon )_n}\nonumber \\
    \times&\;\, _4F_3\left(
    \begin{matrix}
        \varepsilon, -\ell-m+n,-\ell, \Delta -1\\
        2 \varepsilon, -\ell-m, -\ell+n+\Delta -\varepsilon
    \end{matrix}
;1\right).
\label{eq:rcoeff}
\end{align}
Jack polynomials also have the useful property that they are eigenfunctions of the operator $\Delta_\varepsilon$, satisfying 
\begin{align}
    \Delta_f P^{(\varepsilon)}_{a,b}=(a+\varepsilon+1)_{f-1}(b+1)_{f-1}P^{(\varepsilon)}_{a,b}.
\label{eq:eigenjackpoly}
\end{align}
We used these properties to re-derive and generalize the recurrence relations for conformal blocks in Appendix \ref{chapter:Trecurrencerelations}, as well as to compute the reduced block $\mathcal{T}^{\{k_i\}}_{\Delta,\ell}$ in Equation \eqref{eq:Tat}.

\chapter{Recurrence relations for one-variable reduced blocks and $\left(D_{\varepsilon}\right)^{\varepsilon-1}$}
\label{chapter:hrecurrencerelations}
In this Appendix, we describe the way in which the contributions of certain protected supermultiplets to correlators $\langle\OO_{k_1}\OO_{k_2}\OO_{k_3}\OO_{k_1+k_2+k_3-2\EE}\rangle$ are encoded by the single-variable reduced correlators $h^{\{k_i\}}_1$. We will demonstrate how we can use the particularly simple form of the highest $\mathfrak{so}(\texttt{d})_R$ channel equation to generate (a subset of) the superdescendant primary content of the rest of the supermultiplet. Some of the formulae in this section are long-winded and we include all of them in the ancillary \texttt{Mathematica} notebook attached to our arXiv submission.

An important simplification in the Jack polynomial expansions of conformal blocks occurs for certain low integer twists, such as those appearing in the superblocks associated with certain protected supermultiplets. For twists $t=\Delta-\ell=2\varepsilon-\Delta_{34}$, the Jack polynomial expansion coefficients $r^{\Delta_{12},\Delta_{34}}_{m,n;\Delta,\ell}$ develop a factor of $\delta_{n,0}$, which collapses the expansion in \eqref{eq:Gjackpoly} to the single sum
\begin{align}
    G^{\Delta_{12},\Delta_{34}}_{\ell+2\varepsilon-\Delta_{34}+\alpha,\ell+\alpha}(z,\bar{z})=U^{\varepsilon-\frac{\Delta_{34}}{2}}(-1)^{\ell+\alpha}\sum_{m=0}^\infty \;\tilde{r}_{m;\ell+2\varepsilon-\Delta_{34}+\alpha,\ell+\alpha}^{\Delta_{12},\Delta_{34}}\;P^{(\varepsilon)}_{\ell+\alpha+m,0}(z,\bar{z}),
\label{eq:restrictedGjackpolyalpha}
\end{align}
with the restricted expansion coefficients
\begin{align}
    \tilde{r}_{m;\ell+2\varepsilon-\Delta_{34}+\alpha,\ell+\alpha}^{\Delta_{12},\Delta_{34}}=&\;
    \frac{(2 \varepsilon)_{\ell+\alpha}}{(\varepsilon )_{\ell+\alpha}}
    \frac{\left(\Delta _{34}-\ell -\alpha -\varepsilon+1\right)_{\ell+\alpha}}{\left(\Delta _{34}-\ell -\alpha+1\right)_{\ell +\alpha }}\nonumber \\
    \times&\;
    \frac{(2 \varepsilon )_{m+\ell+\alpha}}{(\varepsilon )_{m+\ell+\alpha}}
    \frac{(\ell +\alpha +\varepsilon )_m  \left(\ell +\alpha +\varepsilon -\frac{\Delta _{12}}{2}-\frac{\Delta _{34}}{2}\right)_m}{m!\left(2 \left(\ell +\alpha +\varepsilon-\frac{\Delta _{34}}{2}\right)\right)_m}\nonumber\\
    \times&\;\, _3F_2\left(
    \begin{matrix}
    \varepsilon, -\ell-\alpha, \ell +\alpha +2 \varepsilon -\Delta _{34}-1\\
    2 \varepsilon ,\varepsilon -\Delta _{34}
    \end{matrix};1\right).
\label{eq:restrictedcoeff}
\end{align}
This simplification is useful for manipulating the $h^{\{k_{i}\}}_{1}$ functions appearing throughout the main text. As described in Section \ref{E1}, we can decompose $h^{\{k_{i}\}}_{1}$ into ``blocks" that account for its contribution to each supermultiplet $\XX$ by writing
\begin{align}
    h^{\{k_{i}\}}_1(z)=\sum_{\mathcal{X}\in (\OO_1\times \OO_2)\cap(\OO_3\times \OO_4)}\lambda_{k_1 k_2 \mathcal{X}}\lambda_{k_3 k_4 \mathcal{X}}\;\NN_\XX\;h^{\{k_{i}\}}_{1,\ell_\XX}\left(z\right).
\end{align}
where the label $\ell_\XX$ is related to the quantum numbers of the superconformal primary of $\XX$ and $\NN_\XX$ is a superblock normalization constant. 

The selection rules in Equations \eqref{eq:3dsuperselect}-\eqref{eq:6dsuperselect} demonstrate that extremality-$\EE$ correlators of the form $\langle\OO_{k_1}\OO_{k_2}\OO_{k_3}\OO_{k_1+k_2+k_3-2\EE}\rangle$ exchange protected semi-short multiplets defined by superconformal primaries with quantum numbers $\left(\Delta,\ell\right)=\left(\ell+2\varepsilon-\Delta_{34},\ell\right)$, where we abbreviated $\Delta_{12}=\varepsilon k_{12}$ and $\Delta_{34}=\varepsilon\left(2\EE-k_{1}-k_2\right)$. These supermultiplets contain a single conformal block in the highest $\mathfrak{so}(\texttt{d})_R$ representation $\left[k_1+k_2-2\EE,0\right]$ with quantum numbers $\left(\Delta',\ell'\right)=\left(\Delta+2,\ell+2\right)$. This is seen in the $\mathfrak{so}(\texttt{d})_R$ channel equation $A^{\{k_{i}\};\XX;h_1}_{\tilde{m}\;\tilde{m};\Delta',\ell'}$ where we abbreviated the quantity $\tilde{m}\left(\EE\right)=\frac{k_1+k_2-2\EE}{2}$, which has the universal single-variable contribution 
\begin{align}
    A^{\{k_{i}\};\XX;h_1}_{\tilde{m}\;\tilde{m};\Delta',\ell'}=&\;\frac{1}{\mathcal{Y}_{\tilde{m}\;\tilde{m}}^{k_{12},k_{34}}}U^{\varepsilon}\left(D_\varepsilon\right)^{\varepsilon-1}\left[\frac{z^2h^{\{k_{i}\}}_{1,\ell'}(z)-\bar{z}^2h^{\{k_{i}\}}_{1,\ell'}(\bar{z})}{z-\bar{z}}\right]=\mathcal{C}^{\mathcal{X},\Delta_{12},\Delta_{34}}_{\mathcal{O}_{\Delta',\ell',\tilde{m}\;\tilde{m}}}\;U^{\frac{\Delta_{34}}{2}}\;G^{\Delta_{12},\Delta_{34}}_{\Delta',\ell'}.
\label{eq:topAh1}
\end{align}
With the observation in \cite{Dolan:2004mu} that
\begin{align}
    P^{(\varepsilon)}_{m,0}(z,\bar{z})=\frac{(-1)^{\varepsilon+1}\Gamma\left[m+1\right]}{\left(2\varepsilon\right)_{m}\Gamma\left[\varepsilon\right]^2}\left(D_\varepsilon\right)^{\varepsilon-1}\left[\frac{z^{m+2\varepsilon-1}-\bar{z}^{m+2\varepsilon-1}}{z-\bar{z}}\right],
\end{align}
we can use Equations \eqref{eq:restrictedcoeff} and \eqref{eq:topAh1} to determine that the contribution of protected multipets with superconformal primary $\left(\Delta,\ell\right)=\left(\ell+2\varepsilon-\Delta_{34},\ell\right)$ is encoded by the single-variable reduced block $h^{\{k_i\}}_{1,\ell+2}$ where we have defined
\begin{align}
    &\;h^{\{k_i\}}_{1,\ell}(z)
    =(-1)^{\varepsilon+1}\frac{ \Gamma \left[\ell+1\right]}{\Gamma [\varepsilon] \Gamma\left[\ell+\varepsilon\right]}z^{\frac{\Delta _{34}}{2}+\varepsilon-3}g^{\Delta_{12},\Delta_{34}-2(\varepsilon-1)}_{\ell+2\varepsilon-\Delta_{34},\ell}(z),
\label{eq:h1at}
\end{align}
with $g^{\Delta_{12},\Delta_{34}}_{\Delta,\ell}$ being the global $SL(2,\mathbb{R})$ block 
\begin{align}
    g_{\Delta,\ell}^{\Delta_{12},\Delta_{34}}(z)=(-1)^\ell z^{\frac{\Delta+\ell}{2}}{ }_2 F_1\left(\frac{\Delta+\ell}{2}-\frac{\Delta_{12}}{2},\frac{\Delta+\ell}{2}+\frac{\Delta_{34}}{2},\Delta+\ell,z\right).
\label{eq:sl2Rblock}
\end{align}
As a convention, we have left out the factors of $\mathcal{Y}_{\tilde{m}}^{k_{12},k_{34}}$ and $\mathcal{C}^{\mathcal{X},\Delta_{12},\Delta_{34}}_{\mathcal{O}_{\Delta',\ell',\tilde{m}\;\tilde{m}}}$ appearing in Equation \eqref{eq:topAh1} for later convenience. The reduced block $h^{\{k_i\}}_{1,\ell}$ resembles the global $SL(2,\mathbb{R})$ block found in a chiral algebra correlator with $\left(\tilde{\Delta}_{12},\tilde{\Delta}_{34}\right)=\left(\Delta_{12},\Delta_{34}-2\left(\varepsilon-1\right)\right)$. While this is natural given the chiral algebras obtainable by twists of 4d $\NN=4$ and 6d $\NN=(2,0)$ SCFTs, the analogous twist in 3d $\NN=8$ SCFTs produces a 1d topological quantum mechanics theory with no chiral algebra interpretation.

The interdependence of R-symmetry channels is made apparent by the appearance of $h^{\{k_i\}}_{1,\ell}$ in the other channels \eqref{eq:AE1h2} and \eqref{eq:AE1h3}. To determine the spectrum of conformal primaries that $h^{\{k_i\}}_{1,\ell}$ generates in these equations, we need to compute the other two combinations in \eqref{eq:hrecuringredients}. Using the definition
\begin{align}
    U^{\varepsilon-\frac{\Delta_{34}}{2}}\left(D_\varepsilon\right)^{\varepsilon-1}\left[\frac{z^2h^{\{k_{i}\}}_{1,\ell'}(z)-\bar{z}^2h^{\{k_{i}\}}_{1,\ell'}(\bar{z})}{z-\bar{z}}\right]=G^{\Delta_{12},\Delta_{34}}_{\Delta',\ell'},
\end{align}
we can examine $\frac{z(z-2)}{2}h^{\{k_i\}}_{1,\ell'}(z)$ and $(1-z)h^{\{k_i\}}_{1,\ell'}(z)$ to find that
\begin{align}
    &U^{\varepsilon-\frac{\Delta_{34}}{2}}\left(D_\varepsilon\right)^{\varepsilon-1}\left[\frac{z(z-2)h^{\{k_{i}\}}_{1,\ell'}(z)-\bar{z}(\bar{z}-2)h^{\{k_{i}\}}_{1,\ell'}(\bar{z})}{2(z-\bar{z})}\right]=\nonumber\\
   &\frac{\ell +2}{\varepsilon +\ell +1}G^{\Delta_{12},\Delta_{34}}_{\Delta'-1,\ell'-1}
   +\frac{\Delta _{12} \left(2 \varepsilon -2-\Delta _{34}\right)}{2 \left(2 (\varepsilon +\ell +1)-\Delta _{34}\right) \left(2 (\varepsilon +\ell +2)-\Delta _{34}\right)}G^{\Delta_{12},\Delta_{34}}_{\Delta',\ell'}\nonumber\\
    +&
    \frac{(\varepsilon +\ell +2) \left(2 \varepsilon +\ell +1-\Delta_{34}\right) \left(2 (\varepsilon +\ell +2)-\Delta _{12}-\Delta _{34}\right) \left(\Delta _{12}-\Delta _{34}+2 (\varepsilon +\ell +2)\right)}{4 \left(2 \varepsilon +2 \ell +3-\Delta _{34}\right) \left(2 \varepsilon +2 \ell +5-\Delta _{34}\right) \left(2 (\varepsilon +\ell +2)-\Delta _{34}\right){}^2}G^{\Delta_{12},\Delta_{34}}_{\Delta'+1,\ell'+1},\\
    &U^{\varepsilon-\frac{\Delta_{34}}{2}}\left(D_\varepsilon\right)^{\varepsilon-1}\left[\frac{(1-z)h^{\{k_{i}\}}_{1,\ell'}(z)-(1-\bar{z})h^{\{k_{i}\}}_{1,\ell'}(\bar{z})}{z-\bar{z}}\right]=\nonumber\\
    &\frac{(\ell +1) (\ell +2)}{(\varepsilon +\ell ) (\varepsilon +\ell +1)}G^{\Delta_{12},\Delta_{34}}_{\Delta'-2,\ell'-2}
    +\frac{\Delta _{12}\left(2 \varepsilon -2-\Delta _{34}\right)(\ell +2)}{(\varepsilon +\ell +1) \left(2 (\varepsilon +\ell )-\Delta _{34}\right) \left(2 (\varepsilon +\ell +2)-\Delta _{34}\right)}G^{\Delta_{12},\Delta_{34}}_{\Delta'-1,\ell'-1}\nonumber \\
    -&\;\frac{1}{8} \Bigg(\frac{2 \Delta _{12}^2 (\ell +2)^2}{2 (\varepsilon +\ell +1)-\Delta _{34}}-\frac{2 \Delta _{12}^2 (\ell +3)^2}{2 (\varepsilon +\ell +2)-\Delta _{34}}+\frac{\left(\Delta _{12}^2-1\right) (\ell +3) (\ell +4)}{2 \varepsilon +2 \ell +5-\Delta _{34}}+2\nonumber \\
    &\hspace{9cm}+\frac{\left(\Delta _{12}^2-1\right) (\ell +1) (\ell +2)}{\left(\Delta _{34}-2 \varepsilon -2 \ell -1\right)}\Bigg)G^{\Delta_{12},\Delta_{34}}_{\Delta',\ell'}\nonumber \\
    +&\;\frac{\Delta _{12} \left(2 \varepsilon -2-\Delta _{34}\right)\left(2 \varepsilon +\ell +1-\Delta _{34}\right)(\varepsilon +\ell +2)}{4 \left(2 \varepsilon +2 \ell +3-\Delta _{34}\right) \left(2 \varepsilon +2 \ell +5-\Delta _{34}\right)}\nonumber \\
    &\times\frac{\left(2 (\varepsilon +\ell +2)-\Delta _{12}-\Delta _{34}\right) \left(2 (\varepsilon +\ell +2)+\Delta _{12}-\Delta _{34}\right)}{ \left(2 (\varepsilon +\ell +1)-\Delta _{34}\right) \left(2 (\varepsilon +\ell +3)-\Delta _{34}\right) \left(\Delta _{34}-2 (\varepsilon +\ell +2)\right){}^2}G^{\Delta_{12},\Delta_{34}}_{\Delta'+1,\ell'+1}\nonumber \\
    +&\;\frac{(\varepsilon +\ell +2) (\varepsilon +\ell +3) \left(2 \varepsilon +\ell +1-\Delta _{34}\right) \left(2 \varepsilon +\ell +2-\Delta _{34}\right)\left(2 (\varepsilon +\ell +2)-\Delta _{12}-\Delta _{34}\right) }{16 \left(2 \varepsilon +2 \ell +3-\Delta _{34}\right) \left(2 \varepsilon +2 \ell +5-\Delta _{34}\right)^2}\nonumber \\
    &\times
    \frac{\left(2 (\varepsilon +\ell +3)-\Delta _{12}-\Delta _{34}\right)\left(2 (\varepsilon +\ell +2)+\Delta _{12}-\Delta _{34}\right) \left(2 (\varepsilon +\ell +3)+\Delta _{12}-\Delta _{34}\right)}{ \left(2 \varepsilon +2 \ell +7-\Delta _{34}\right) \left(2 (\varepsilon +\ell +2)-\Delta _{34}\right)^2 \left(2 (\varepsilon +\ell +3)-\Delta _{34}\right)^2}G^{\Delta_{12},\Delta_{34}}_{\Delta'+2,\ell'+2}.
\end{align}
These expressions are used in the main text to generate (or cancel) twist $t=2\varepsilon-\Delta_{34}$ blocks in the superblocks derived in Sections \ref{E1} and \ref{E2}. We will see that $h_{1,\ell}^{\{k_i\}}$ is needed in all protected supermultiplets that give rise to twist $2\varepsilon-\Delta_{34}$ operators, i.e. beyond just the supermultipet with superconformal primary $\left(\Delta,\ell\right)=\left(\ell+2\varepsilon-\Delta_{34},\ell\right)$ discussed previously. As our terminology has suggested, the function $h_{1,\ell}^{\{k_i\}}$ will define the single-variable reduced blocks in Section \ref{reducedblocks}.

\chapter{Recurrence relations for two-variable reduced blocks and $\Delta_{\varepsilon}$}
\label{chapter:Trecurrencerelations}
Here, we generalize the recurrence relations involving bosonic conformal blocks in $d=2(\varepsilon+1)$ dimensions and the operator $\Delta_{\varepsilon}$ to the $\EE=2$ kinematical configuration $\langle\OO_{k_1}\OO_{k_2}\OO_{k_3}\OO_{k_1+k_2+k_3-4}\rangle$. These relations will allow us to use the appearance of the two-variable reduced correlator $\TT^{\{k_i\}}_{0,0}$ in Equations \eqref{eq:AT1}-\eqref{eq:AT6} to generate the full spectrum of conformal primaries from a single, simple channel equation in \eqref{eq:AT1}. The formulae in this section are very long-winded and we include all of them in the ancillary \texttt{Mathematica} notebook attached to our arXiv submission.

The main generalization compared with earlier studies in \cite{Dolan:2004mu,Chester:2014fya} is the more complicated spectrum stemming from the relaxation of the Bose selection rule for the OPE of scalars with unequal dimension. The kinematical factors prefactors that contribute to the superdescendant weighting factors $\mathcal{C}^{\mathcal{X},\Delta_{12},\Delta_{34}}_{\mathcal{O}_{\Delta,\ell,mn}}$ also develop $\Delta_{ij}=\varepsilon k_{ij}$ dependences which complicate them substantially.
Along the way, we correct typos that appeared in both \cite{Dolan:2004mu} and \cite{Chester:2014fya}. In analogy to these earlier works, it will be convenient to define
\begin{align}
    F_{r,s}\left(U,V\right)=&\; D\left(\Delta,\ell,r,s\right)\;G_{\Delta+r+s,\ell+r-s}^{\Delta_{12},\Delta_{34}}\left(U,V\right),
\end{align}
where we leave the dependence on $\varepsilon$ implicit and we define
\begin{align}
    D\left(\Delta,\ell,r,s\right)=B^{\text{sgn}(r)}_{\frac{\Delta+\ell}{2},r}\;B^{\text{sgn}(s)}_{\frac{\Delta-\ell}{2},s}\;A_{\ell+1,-\frac{1}{2}\left(\text{sgn}\left(r-s\right)-1\right)\left(r-s\right)}\;A_{2-\Delta,-\frac{1}{2}\left(\text{sgn}\left(r+s\right)+1\right)\left(r+s\right)},
\end{align}
in terms of 
\begin{align}
    A_{\lambda,t}=&\;\frac{\left(\lambda+\varepsilon\right)_t\left(\lambda+\varepsilon-1\right)_t}{\left(\lambda\right)_t\left(\lambda+2\varepsilon-1\right)_t}, \\
    B^+_{\lambda,t}=&\;\frac{\left(\lambda-\frac{\Delta _{12}}{2}\right)_t \left(\lambda+\frac{\Delta _{12}}{2}\right)_t \left(\lambda+\frac{\Delta _{34}}{2}\right)_t \left(\lambda+\varepsilon -\frac{\Delta _{34}}{2}-1\right)_t}{(\lambda)_t{}^2 \left(\lambda+\frac{1}{2}\right)_t\left(\lambda-\frac{1}{2}\right)_t},\\
    B^0_{\lambda,t}=&\; 16^{-t} \frac{(\lambda)_t (\lambda+\varepsilon -1)_t}{\left(\lambda+\frac{1}{2}\right)_t\left(\lambda-\frac{1}{2}\right)_t },\\
    B^{-}_{\lambda,t}=&\;\frac{\left(\lambda+\frac{\Delta _{34}}{2}\right)_t}{\left(\lambda-\varepsilon +\frac{\Delta _{34}}{2}+1\right)_t}.
\end{align}
We will suppress dependencies on $U$ and $V$ in the following. To generate blocks in the second and third highest channels in \eqref{eq:AT2} and \eqref{eq:AT3}, we derived that
\begin{align}
    U^{2\varepsilon-\frac{\Delta_{34}}{2}}\;\Delta_\varepsilon\;\frac{V-1}{U}\;\Delta_\varepsilon^{-1}\;U^{-2\varepsilon+\frac{\Delta_{34}}{2}}G_{\Delta,\ell}^{\Delta_{12},\Delta_{34}}=&\;F_{0,-1}+F_{-1,0}+F_{1,0}+F_{0,1}\nonumber \\
    +&\;\alpha_{\Delta,\ell}^{\frac{V-1}{U}}F_{0,0}, \label{eq:Vm1rec}\\
    U^{2\varepsilon-\frac{\Delta_{34}}{2}}\;\Delta_\varepsilon\;\frac{V+1}{2U}\;\Delta_\varepsilon^{-1}\;U^{-2\varepsilon+\frac{\Delta_{34}}{2}}G_{\Delta,\ell}^{\Delta_{12},\Delta_{34}}=&\;F_{-1,-1}+F_{-1,1}+F_{1,-1}+F_{1,1}\nonumber \\
    +&\;\Delta_{12}\left(\varepsilon-1-\frac{\Delta_{34}}{2}\right)\AA_{\Delta+\ell-\varepsilon}\;\left(F_{0,-1}+F_{0,1}\right)\nonumber\\
    +&\;\Delta_{12}\left(\varepsilon-1-\frac{\Delta_{34}}{2}\right)\AA_{\Delta-\ell-3\varepsilon}\;\left(F_{-1,0}+F_{1,0}\right)\nonumber\\
    +&\;\alpha_{\Delta,\ell}^{\frac{V+1}{2U}}\;F_{0,0}.
\end{align}
\noindent
To generate blocks in the remaining channels in \eqref{eq:AT4}-\eqref{eq:AT6}, we found more intricately that
\newpage
\begin{align}
    U^{2\varepsilon-\frac{\Delta_{34}}{2}}\;\Delta_\varepsilon\;\frac{\left(V-1\right)^2}{U^2}\;\Delta_\varepsilon^{-1}\;U^{-2\varepsilon+\frac{\Delta_{34}}{2}}G_{\Delta,\ell}^{\Delta_{12},\Delta_{34}}=&\;F_{0,-2}+F_{-2,0}+F_{0,2}+F_{2,0}\nonumber \\
    +&\;2\left(1-\varepsilon\left(\varepsilon-1\right)\AA_{\ell+1}\right)\left(F_{-1,-1}+F_{1,1}\right)\nonumber\\
    +&\;2\left(1-\varepsilon\left(\varepsilon-1\right)\AA_{2-\Delta}\right)\left(F_{-1,1}+F_{1,-1}\right)\nonumber\\
    +&\;\beta^{\frac{(V-1)^2}{U^2}}_{\Delta,\ell}\;F_{0,-1}+\beta^{\frac{(V-1)^2}{U^2}}_{\Delta,-\ell-2\varepsilon}\;F_{-1,0}\nonumber\\
    +&\;\beta^{\frac{(V-1)^2}{U^2}}_{2\varepsilon+2-\Delta,\ell}\;F_{1,0}+\beta^{\frac{(V-1)^2}{U^2}}_{2\varepsilon+2-\Delta,-\ell-2\varepsilon}\;F_{0,1}\nonumber\\
    +&\;\alpha_{\Delta,\ell}^{\frac{(V-1)^2}{U^2}}F_{0,0},\\
    U^{2\varepsilon-\frac{\Delta_{34}}{2}}\;\Delta_\varepsilon\;\frac{V^2-1}{2U^2}\;\Delta_\varepsilon^{-1}\;U^{-2\varepsilon+\frac{\Delta_{34}}{2}}G_{\Delta,\ell}^{\Delta_{12},\Delta_{34}}=&\;F_{-2,-1}
    +F_{-1,-2}+F_{-2,1}
    +F_{1,-2}\nonumber \\
    +&\;
    F_{2,-1}
    +F_{-1,2}
    +F_{2,1}
    +F_{1,2}\nonumber \\
    +&\;\Delta_{12}\left(\varepsilon-1-\frac{\Delta_{34}}{2}\right)\AA_{\Delta+\ell-\varepsilon}\left(F_{0,-2}+F_{0,2}\right)\nonumber\\
    +&\;\Delta_{12}\left(\varepsilon-1-\frac{\Delta_{34}}{2}\right)\AA_{\Delta-\ell-3\varepsilon}\left(F_{-2,0}+F_{2,0}\right)\nonumber\\
    +&\;\Delta_{12}\left(\varepsilon-1-\frac{\Delta_{34}}{2}\right)\left(c_{\Delta,\ell}\;F_{-1,-1}+c_{2+\Delta,\ell}\;F_{1,1}\right)\nonumber\\
    +&\;\Delta_{12}\left(\varepsilon-1-\frac{\Delta_{34}}{2}\right)\left(c_{3-\ell,1-\Delta}\;F_{-1,1}+c_{1-\ell,1-\Delta}\;F_{1,-1}\right)\nonumber\\
    +&\;\beta_{\Delta,\ell}^{\frac{V^2-1}{2U^2}}F_{0,-1}+\beta_{\Delta,-\ell-2\varepsilon}^{\frac{V^2-1}{2U^2}}F_{-1,0}\nonumber\\
    +&\;\beta_{2\varepsilon+2-\Delta,\ell}^{\frac{V^2-1}{2U^2}}F_{1,0}+\beta_{2\varepsilon+2-\Delta,-\ell-2\varepsilon}^{\frac{V^2-1}{2U^2}}F_{0,1}\nonumber\\
    +&\;\alpha_{\Delta,\ell}^{\frac{V^2-1}{2U^2}}F_{0,0}, 
\end{align}
\newpage
\begin{align}
    U^{2\varepsilon-\frac{\Delta_{34}}{2}}\;\Delta_\varepsilon\;\frac{\left(V+1\right)^2}{4U^2}\;\Delta_\varepsilon^{-1}\;U^{-2\varepsilon+\frac{\Delta_{34}}{2}}G_{\Delta,\ell}^{\Delta_{12},\Delta_{34}}=&\;
    F_{-2,-2}+F_{-2,2}+F_{2,-2}+F_{2,2}\nonumber \\
    +&\;2\Delta_{12}\left(\varepsilon-1-\frac{\Delta_{34}}{2}\right)
    \BB_{\Delta+\ell-\varepsilon-2}\left(F_{-1,-2}+F_{-1,2}\right)\nonumber\\
    +&\;2\Delta_{12}\left(\varepsilon-1-\frac{\Delta_{34}}{2}\right)
    \BB_{\Delta-\ell-3\varepsilon-2}\left(F_{-2,-1}+F_{2,-1}\right)\nonumber \\
    +&\;2\Delta_{12}\left(\varepsilon-1-\frac{\Delta_{34}}{2}\right)
    \BB_{\Delta+\ell-\varepsilon}\left(F_{1,-2}+F_{1,2}\right)\nonumber \\
    +&\;2\Delta_{12}\left(\varepsilon-1-\frac{\Delta_{34}}{2}\right)
    \BB_{\Delta-\ell-3\varepsilon}\left(F_{-2,1}+F_{2,1}\right)\nonumber \\    +&\;d_{\Delta,\ell}\left(F_{0,-2}+F_{0,2}\right)+d_{2\varepsilon+2-\Delta,\ell}\left(F_{-2,0}+F_{2,0}\right)\nonumber \\
    +&\;e_{\Delta,\ell}F_{-1,-1}+e_{\Delta+2,\ell}F_{1,1}\nonumber\\
    +&\;e_{1-\ell,1-\Delta}F_{1,-1}+e_{3-\ell,1-\Delta}F_{-1,1}\nonumber\\
    +&\;\beta^{\frac{\left(V+1\right)^2}{4U^2}}_{\Delta,\ell}F_{0,-1}+\beta^{\frac{\left(V+1\right)^2}{4U^2}}_{\Delta,-\ell-2\varepsilon}F_{-1,0}\nonumber\\
    +&\;\beta^{\frac{\left(V+1\right)^2}{4U^2}}_{2\varepsilon+2-\Delta,\ell}F_{1,0}+\beta^{\frac{\left(V+1\right)^2}{4U^2}}_{2\varepsilon+2-\Delta,-\ell-2\varepsilon}F_{0,1}\nonumber\\
    +&\;\alpha_{\Delta,\ell}^{\frac{(V+1)^2}{4U^2}}F_{0,0}.
\end{align}
The recursion relations above are written in terms of several quantities that we define in the following.
\begin{align}
    \AA_{\lambda}=&\;\frac{1}{\left(\lambda+\varepsilon\right)\left(\lambda+\varepsilon-2\right)},\hspace{1cm}\BB_{\lambda}=\frac{1}{\left(\lambda+\varepsilon+2\right)\left(\lambda+\varepsilon-2\right)}, \\
    %
    %
    %
    c_{\Delta,\ell}=&\;-\AA_{\Delta+\ell-\varepsilon}\nonumber\\
    \times&\;\left(\frac{(\ell-1) \ell (\Delta +l)}{(\Delta +\ell-4) (\ell+\varepsilon -1)}+\frac{2 (\Delta -1) \ell}{\Delta -\ell-2 \varepsilon }+\frac{2 (\Delta -4) (\ell+1) (\Delta +l)}{(\Delta +\ell-4) (-\Delta +\ell+2 \varepsilon +4)}-\frac{(\ell+1) (\ell+2)}{\ell+\varepsilon +1}\right),
\end{align}
\newpage
\begin{align}
    d_{\Delta,\ell}=&\;\frac{1}{4}
    +\frac{\Delta _{12} \left(\varepsilon -1-\frac{\Delta _{34}}{2}\right) \left(\Delta-\Delta _{12}+\ell-2\right) \left(\Delta+\Delta _{34}+\ell-2 \varepsilon \right)}{2 (\Delta+\ell-4) (\Delta+\ell-2) (\Delta+\ell)}\nonumber\\
    -&\;\frac{\left(\Delta-\Delta _{12}+\ell-4\right) \left(\Delta-\Delta _{12}+\ell-2\right) \left(\Delta+\Delta _{34}+\ell-2 \varepsilon -2\right) \left(\Delta+\Delta _{34}+\ell-2 \varepsilon \right)}{32 (\Delta+\ell-4) (\Delta+\ell-3)}\nonumber \\
    +&\;\frac{\left(\Delta-\Delta _{12}+\ell\right) \left(\Delta-\Delta _{12}+\ell+2\right) \left(\Delta+\Delta _{34}+\ell-2 \varepsilon +2\right) \left(\Delta+\ell-2 \varepsilon +4+\Delta _{34}\right)}{32 (\Delta+\ell) (\Delta+\ell+1)}\nonumber \\
    -&\;\frac{\left(\Delta+\ell-\Delta _{12}\right) \left(\Delta+\ell-2 \varepsilon +2+\Delta _{34}\right)}{4 (\Delta+\ell)},\\
    e_{\Delta,\ell}=&\;\frac{\left(\Delta -\Delta _{12}+\ell \right) \left(\Delta -\Delta _{12}-2 \varepsilon -\ell \right) \left(\Delta +\Delta _{34}-2 \varepsilon +\ell +2\right) \left(\Delta +\Delta _{34}-4 \varepsilon -\ell +2\right)}{16 (\Delta -\varepsilon ) (\Delta +\ell ) (\varepsilon +\ell -1) (\varepsilon +\ell +1) (\Delta -2 \varepsilon -\ell )}\nonumber \\
    \times&\; \left(\Delta  \left(\varepsilon +\ell ^2+2 \varepsilon  \ell -1\right)-\varepsilon  \left(\ell ^2+2 \varepsilon  (\ell +1)-2\right)\right) \nonumber\\
    -&\;\frac{\left(\Delta -\Delta _{12}+\ell -4\right)  \left(\Delta -\Delta _{12}-2 \varepsilon -\ell -4\right) \left(\Delta +\Delta _{34}-4 \varepsilon -\ell -2\right) \left(\Delta +\Delta _{34}-2 \varepsilon +\ell -2\right)}{16 (\Delta -\varepsilon -4) (\Delta +\ell -4) (\varepsilon +\ell -1) (\varepsilon +\ell +1) (\Delta -2 \varepsilon -\ell -4)}\nonumber \\
    \times&\; \left((\varepsilon -1) (\Delta -2 (\varepsilon +2))+\ell ^2 (\Delta -\varepsilon -4)+2 \varepsilon  \ell  (\Delta -\varepsilon -4)\right) \nonumber \\ 
    +&\;\frac{2 \varepsilon ^2+\varepsilon +3 \ell ^2+6 \varepsilon  \ell -3}{2 (\varepsilon +\ell -1) (\varepsilon +\ell +1)}
    +\frac{\ell  (2 \varepsilon +\ell -1) \left(-\Delta +\Delta _{12}+2 \varepsilon +\ell \right) \left(-\Delta -\Delta _{34}+4 \varepsilon +\ell -2\right)}{4 (\varepsilon +\ell -1) (\varepsilon +\ell ) (-\Delta +2 \varepsilon +\ell )}\nonumber \\
    +&\;\frac{\Delta _{12} \ell  \left(-\Delta _{34}+2 \varepsilon -2\right) \left(\Delta -\Delta _{12}+\ell -4\right) (2 \varepsilon +\ell -1) \left(\Delta +\Delta _{34}-2 \varepsilon +\ell -2\right)}{4 (\Delta +\ell -4) (\varepsilon +\ell -1) (\varepsilon +\ell ) (-\Delta +2 \varepsilon +\ell ) (-\Delta +2 \varepsilon +\ell +4)}\nonumber\\
    -&\;\frac{(\ell +1) \left(\Delta -\Delta _{12}+\ell \right) (2 \varepsilon +\ell ) \left(\Delta +\Delta _{34}-2 \varepsilon +\ell +2\right)}{4 (\Delta +\ell ) (\varepsilon +\ell ) (\varepsilon +\ell +1)}\nonumber\\
    -&\;\frac{\Delta _{12} (\ell +1) \left(-\Delta _{34}+2 \varepsilon -2\right) (2 \varepsilon +\ell ) \left(-\Delta +\Delta _{12}+2 \varepsilon +\ell +4\right) \left(-\Delta -\Delta _{34}+4 \varepsilon +\ell +2\right)}{4 (\Delta +\ell -4) (\Delta +\ell ) (\varepsilon +\ell ) (\varepsilon +\ell +1) (-\Delta +2 \varepsilon +\ell +4)}.
\end{align}
The functions $\alpha^{x}_{\Delta,\ell}$, and $\beta^{x}_{\Delta,\ell}$ depend on $\Delta, \ell, \varepsilon$, and $\Delta_{ij}$. These expressions are complicated and not illuminating so we relegate them to the ancilliary \texttt{Mathematica} notebook that accompanied \cite{Woolley:2026cii}. Some simple examples are
\begin{align}
    \alpha^{\frac{V-1}{U}}_{\Delta,\ell}=&\; 2\AA_{\Delta+\ell-\varepsilon}\;\AA_{\Delta-\ell-3\varepsilon}\;\Delta_{12}\left(\varepsilon-1-\frac{\Delta_{34}}{2}\right)\left(\left(\Delta+\ell\right)\left(\Delta+\ell-2\varepsilon\right)-2\left(\ell+1\right)\left(\Delta-2\varepsilon\right)\right),\\
    \beta^{\frac{(V-1)^2}{U^2}}_{\Delta,\ell}=&\;4\AA_{\Delta+\ell-\varepsilon}\;\BB_{\Delta-\ell-3\varepsilon-2}\;\Delta_{12}\left(\varepsilon-1-\frac{\Delta_{34}}{2}\right)\left(\Delta\left(\Delta-3\right)+\ell\left(\ell+1\right)-2\varepsilon  \left(\Delta-\ell-3\right)\right).
\end{align}
We point out that the functions $\alpha^{\frac{V-1}{U}}_{\Delta,\ell}$, $\beta^{\frac{(V-1)^2}{U^2}}_{\Delta,\ell}$, $c_{\Delta,\ell}$, $\alpha^{\frac{V^2-1}{2U^2}}_{\Delta,\ell}$, and $\beta^{\frac{(V+1)^2}{4U^2}}_{\Delta,\ell}$ vanish when $\Delta_{ij}=0$. When $\Delta_{ij}=0$, we also note that the functions $\alpha^{\frac{\left(V-1\right)^2}{U^2}}_{\Delta,\ell},\beta^{\frac{V^2-1}{2U^2}}_{\Delta,\ell}, e_{\Delta,\ell}$ and $\alpha^{\frac{\left(V+1\right)^2}{4U^2}}_{\Delta,\ell}$ reduce to the functions $C_{\Delta,\ell}$, $a_{\Delta,\ell}$, $e_{\Delta,\ell}$, and $D^{\left(\varepsilon\right)}_{\Delta,\ell}$ defined in \cite{Chester:2014fya}, respectively, and that we have
\begin{align}
    d_{\Delta,\ell}\big|_{\Delta_{ij}=0}=\frac{1}{8}\left(1-\left(2\varepsilon-1\right)\left(2\varepsilon-3\right)\BB_{\ell+\varepsilon+1-\Delta}\right).
\end{align}

As described in Section \ref{superblockhowto}, these recurrence relations will be used to determine the spectrum of superdescendant primaries $\mathcal{O}_{\Delta,\ell,mn}$ and the associated block coefficients $\mathcal{C}^{\mathcal{X},\Delta_{12},\Delta_{34}}_{\mathcal{O}_{\Delta,\ell,mn}}$ appearing in the channel functions in \eqref{eq:superblock}. Furthermore, they prove our ability to use the reduced superblocks $\TT^{\{k_i\}}_{0,0}$ to generate full superblocks of various multiplets in \eqref{eq:6dsuperselect}-\eqref{eq:3dsuperselect}.

\chapter{6d $\NN=(2,0)$ superconformal multiplets in $\EE=2$ correlators}
\label{chapter:6dsupermultipletsinE2}
In this Appendix, we elaborate on the spectrum of conformal primaries in the superconformal multiplets exchanged in $\EE=2$ correlators $\langle\OO_{k_1}\OO_{k_2}\OO_{k_3}\OO_{k_4=k_1+k_2+k_3-4}\rangle$ in 6d $\NN=(2,0)$ SCFTs. As discussed in the main text, in terms of $p=\min(k_1+k_2,k_3+k_4)-4$, the $\mathfrak{so}(5)_R$ tensor product \eqref{eq:so5tp} restricts the exchanged irreps to be
\begin{align}
    \left([k_1,0]\otimes [k_2,0]\right)\cap\left([k_3,0]\otimes [k_4,0]\right)=
    &\;[p,0]\oplus[p+2,0]\oplus[p,2]\oplus[p+4,0]\oplus[p+2,2]\oplus[p,4].
    \label{eq:so5tpE2}
\end{align}
The selection rules \eqref{eq:6dsuperselect} then dictate that such $\EE=2$ correlators exchange the multiplets
\begin{align}
    (\DD[k_1,0]_{2k_1,0}\;\otimes &\;\DD[k_2,0]_{2k_2,0})\cap\left(\DD[k_3,0]_{2k_3,0}\;\otimes \;\DD[k_4,0]_{2k_4,0}\right)=\nonumber\\
    &\;\DD[p,0]_{2p,0}\oplus\DD[p+2,0]_{2p+4,0}\oplus\DD[p,2]_{2p+4,0}\nonumber \\
    \oplus&\;\DD[p+4,0]_{2p+8,0}\oplus\DD[p+2,2]_{2p+8,0}\oplus\DD[p,4]_{2p+8,0}\nonumber \\
    \oplus&\;\BB[p,0]_{2p+4+\ell,\ell}\oplus\BB[p+2,0]_{2p+8+\ell,\ell}\oplus\BB[p,2]_{2p+8+\ell,\ell}\nonumber \\
    \oplus&\;\LL[p,0]_{\Delta,\ell}.
\label{eq:6dE2superselect}
\end{align}
Below, we tabulate for each of the supermultiplets in Equation \eqref{eq:6dE2superselect} the allowed superdescendant primaries with quantum numbers $(\Delta',\ell')$ in each $\mathfrak{so}(5)_R$ irrep\footnote{As noted in \cite{Buican:2016hpb}, the shortening conditions for $\BB[p,0]_{2p+4+\ell,\ell}$ are enhanced when $p=0$ and we treat this case separately in Table \ref{B00}.}. We calculated this using the \texttt{Python} implementation of the Racah-Speiser algorithm in Appendix B of \cite{Hayling:2020mbp}. Each row corresponds to an irrep in \eqref{eq:so5tpE2} and the columns are organized by dimension. 

We emphasize that Tables \ref{Dp0}-\ref{Lp0} list the spectrum of conformal primaries allowed by superconformal symmetry and that additional symmetries and physical considerations may set these contributions to zero. For instance, entries written in \textcolor{red}{red} correspond to operators that are forbidden by Bose symmetry in correlators with $\Delta_{ij}=0$. An extreme example is that since the scalar superconformal primaries of $\DD[p,2]$ supermultiplets are forbidden when $\Delta_{ij}=0$, all of their superdescendants are also excluded. Another refinement is that, despite the various possible $\BB[p,0]_{2p+4+\ell,\ell}$ superdescendants tabulated in Table \ref{Bp0}, extremality $\EE=1$ correlators $\langle\OO_{k_1}\OO_{k_2}\OO_{k_3}\OO_{k_1+k_2+k_3-2}\rangle$ only exchange operators with twist $t\leq4-\Delta_{34}$, as is seen explicitly in Section \ref{E1}.
\begin{table}[H]
\begin{tabular}{|l||c|c|c|c|c|c|c|c|c|}
\hline $\DD[p,0]_{2p,0}$: & \multicolumn{9}{|c|}{dimension $\Delta=2p$} \\
\hline $\mathfrak{s o}(5)_R$ irrep & $\Delta$ & $\Delta+1$ & $\Delta+2$ & $\Delta+3$ & $\Delta+4$ & $\Delta+5$ & $\Delta+6$ & $\Delta+7$ & $\Delta+8$ \\
\hline \hline $[p+4,0]$ & --- & --- & --- & --- & --- & --- & --- & --- & --- \\
\hline $[p+2,2]$ & --- & --- & --- & --- & --- & --- & --- & --- & --- \\
\hline $[p,4]$ & --- & --- & --- & --- & --- & --- & --- & --- & --- \\
\hline $[p+2,0]$ & --- & --- & --- & --- & --- & --- & --- & --- & --- \\
\hline $[p,2]$ & --- & --- & --- & --- & --- & --- & --- & --- & --- \\
\hline $[p,0]$ & 0 & --- & --- & --- & --- & --- & --- & --- & --- \\
\hline
\end{tabular}
\caption{All possible conformal primaries in $\DD[p,0]_{2p,0}$ multiplets exchanged in $\EE=2$ correlators $\langle\OO_{k_1}\OO_{k_2}\OO_{k_3}\OO_{k_1+k_2+k_3-4}\rangle$.}
\label{Dp0}
\end{table}
\begin{table}[H]
\begin{tabular}{|l||c|c|c|c|c|c|c|c|c|}
\hline $\DD[p+2,0]_{2p+4,0}$: & \multicolumn{9}{|c|}{dimension $\Delta=2p+4$} \\
\hline $\mathfrak{s o}(5)_R$ irrep & $\Delta$ & $\Delta+1$ & $\Delta+2$ & $\Delta+3$ & $\Delta+4$ & $\Delta+5$ & $\Delta+6$ & $\Delta+7$ & $\Delta+8$ \\
\hline \hline $[p+4,0]$ & --- & --- & --- & --- & --- & --- & --- & --- & --- \\
\hline $[p+2,2]$ & --- & --- & --- & --- & --- & --- & --- & --- & --- \\
\hline $[p,4]$ & --- & --- & --- & --- & --- & --- & --- & --- & --- \\
\hline $[p+2,0]$ & 0 & --- & --- & --- & --- & --- & --- & --- & --- \\
\hline $[p,2]$ & --- & 1 & --- & --- & --- & --- & --- & --- & --- \\
\hline $[p,0]$ & --- & --- & 2 & --- & --- & --- & --- & --- & --- \\
\hline
\end{tabular}
\caption{All possible conformal primaries in $\DD[p+2,0]_{2p+4,0}$ multiplets exchanged in $\EE=2$ correlators $\langle\OO_{k_1}\OO_{k_2}\OO_{k_3}\OO_{k_1+k_2+k_3-4}\rangle$.}
\label{Dp20}
\end{table}
\begin{table}[!h]
\begin{tabular}{|l||c|c|c|c|c|c|c|c|c|}
\hline $\DD[p,2]_{2p+4,0}$: & \multicolumn{9}{|c|}{dimension $\Delta=2p+4$} \\
\hline $\mathfrak{s o}(5)_R$ irrep & $\Delta$ & $\Delta+1$ & $\Delta+2$ & $\Delta+3$ & $\Delta+4$ & $\Delta+5$ & $\Delta+6$ & $\Delta+7$ & $\Delta+8$ \\
\hline \hline $[p+4,0]$ & --- & --- & --- & --- & --- & --- & --- & --- & --- \\
\hline $[p+2,2]$ & --- & --- & --- & --- & --- & --- & --- & --- & --- \\
\hline $[p,4]$ & --- & --- & --- & --- & --- & --- & --- & --- & --- \\
\hline $[p+2,0]$ & --- & \textcolor{red}{1} & --- & --- & --- & --- & --- & --- & --- \\
\hline $[p,2]$ & \textcolor{red}{0} & \textcolor{red}{1} & \textcolor{red}{0}, & --- & --- & --- & --- & --- & --- \\
               &  &  & \textcolor{red}{2} & &  &  &  &  &  \\
\hline $[p,0]$ & --- & \textcolor{red}{1} & \textcolor{red}{2} & \textcolor{red}{1}, & --- & --- & --- & --- & --- \\
               &  &  &  & \textcolor{red}{3} &  &  &  &  &  \\
\hline
\end{tabular}
\caption{All possible conformal primaries in $\DD[p,2]_{2p+4,0}$ multiplets exchanged in $\EE=2$ correlators $\langle\OO_{k_1}\OO_{k_2}\OO_{k_3}\OO_{k_1+k_2+k_3-4}\rangle$.}
\label{Dp2}
\end{table}
\begin{table}[H]
\begin{tabular}{|l||c|c|c|c|c|c|c|c|c|}
\hline $\DD[p+4,0]_{2p+8,0}$: & \multicolumn{9}{|c|}{dimension $\Delta=2p+8$} \\
\hline $\mathfrak{s o}(5)_R$ irrep & $\Delta$ & $\Delta+1$ & $\Delta+2$ & $\Delta+3$ & $\Delta+4$ & $\Delta+5$ & $\Delta+6$ & $\Delta+7$ & $\Delta+8$ \\
\hline 
\hline $[p+4,0]$ & 0 & --- & --- & --- & --- & --- & --- & --- & --- \\
\hline $[p+2,2]$  & ---  & 1 & --- & --- & --- & --- & --- & --- & --- \\
\hline $[p,4]$    & --- & --- &  0  & --- & --- & --- & --- & --- & --- \\
\hline $[p+2,0]$  & --- & --- &  2  & --- & --- & --- & --- & --- & --- \\
\hline $[p,2]$    & --- & --- & --- &  1  & --- & --- & --- & --- & --- \\
\hline $[p,0]$    & --- & --- & --- & --- &  0  & --- & --- & --- & --- \\
\hline
\end{tabular}
\caption{All possible conformal primaries in $\DD[p+4,0]_{2p+8,0}$ multiplets exchanged in $\EE=2$ correlators $\langle\OO_{k_1}\OO_{k_2}\OO_{k_3}\OO_{k_1+k_2+k_3-4}\rangle$.}
\label{Dp40}
\end{table}
\begin{table}[H]
\begin{tabular}{|l||c|c|c|c|c|c|c|c|c|}
\hline $\DD[p+2,2]_{2p+8,0}$: & \multicolumn{9}{|c|}{dimension $\Delta=2p+8$} \\
\hline $\mathfrak{s o}(5)_R$ irrep & $\Delta$ & $\Delta+1$ & $\Delta+2$ & $\Delta+3$ & $\Delta+4$ & $\Delta+5$ & $\Delta+6$ & $\Delta+7$ & $\Delta+8$ \\
\hline \hline $[p+4,0]$ & --- &  \textcolor{red}{1}  & --- & --- & --- & --- & --- & --- & --- \\
\hline $[p+2,2]$ &  \textcolor{red}{0}  &  \textcolor{red}{1}  &  \textcolor{red}{0}, & --- & --- & --- & --- & --- & --- \\
                 &     &     &  \textcolor{red}{2}  &     &     &     &     &     &     \\
\hline $[p,4]$   & --- &  \textcolor{red}{1}  &  \textcolor{red}{0}  &  \textcolor{red}{1}  & --- & --- & --- & --- & --- \\
\hline $[p+2,0]$ & --- &  \textcolor{red}{1}  &  \textcolor{red}{2}  &  \textcolor{red}{1}, & --- & --- & --- & --- & --- \\
                 &     &     &     &  \textcolor{red}{3}  &     &     &     &     &     \\
\hline $[p,2]$ & --- & --- &  \textcolor{red}{0}, &  \textcolor{red}{1}  &  \textcolor{red}{0}, & --- & --- & --- & --- \\
               &     &     &  \textcolor{red}{2}  &     &  \textcolor{red}{2}  &     &     &     &     \\
\hline $[p,0]$ & --- & --- & --- &  \textcolor{red}{1}  &  \textcolor{red}{0}  & \textcolor{red}{1}  & --- & --- & --- \\
\hline
\end{tabular}
\caption{All possible conformal primaries in $\DD[p+2,2]_{2p+8,0}$ multiplets exchanged in $\EE=2$ correlators $\langle\OO_{k_1}\OO_{k_2}\OO_{k_3}\OO_{k_1+k_2+k_3-4}\rangle$. Note that when $k_1=k_2$, these entire supermultiplets are absent due to the Bose selection rule discussed in the main text.}
\label{Dp22}
\end{table}
\begin{table}[H]
\begin{tabular}{|l||c|c|c|c|c|c|c|c|c|}
\hline $\DD[p,4]_{2p+8,0}$: & \multicolumn{9}{|c|}{dimension $\Delta=2p+8$} \\
\hline $\mathfrak{s o}(5)_R$ irrep & $\Delta$ & $\Delta+1$ & $\Delta+2$ & $\Delta+3$ & $\Delta+4$ & $\Delta+5$ & $\Delta+6$ & $\Delta+7$ & $\Delta+8$ \\
\hline \hline $[p+4,0]$ & --- & --- & 0 & --- & --- & --- & --- & --- & --- \\
\hline $[p+2,2]$ & --- & 1 & \textcolor{red}{0} & 1 & --- & --- & --- & --- & --- \\
\hline $[p,4]$   & 0 & \textcolor{red}{1} & 0, & \textcolor{red}{1} & 0 & --- & --- & --- & --- \\
                 &   &   & 2  &   &   &     &     &     &     \\
\hline $[p+2,0]$ & --- & --- & 0, & \textcolor{red}{1} & 2 & --- & --- & --- & --- \\
                 &     &     & 2  &   &   &     &     &     &     \\
\hline $[p,2]$ & --- &  1  & \textcolor{red}{0}, & 1, & \textcolor{red}{0}, & 1 & --- & --- & --- \\
               &     &     & \textcolor{red}{2} & 3 & \textcolor{red}{2}  &   &     &     &     \\
\hline $[p,0]$ & --- & --- &  0  & \textcolor{red}{1} & 0, & \textcolor{red}{1} & 0 & --- & --- \\
               &     &     &     &   & 2 &   &   &     &     \\
\hline
\end{tabular}
\caption{All possible conformal primaries in $\DD[p,4]_{2p+8,0}$ multiplets exchanged in $\EE=2$ correlators $\langle\OO_{k_1}\OO_{k_2}\OO_{k_3}\OO_{k_1+k_2+k_3-4}\rangle$.}
\label{Dp4}
\end{table}
\begin{table}[H]
\begin{tabular}{|l||c|c|c|c|c|c|c|c|c|}
\hline $\BB[0,0]_{4+\ell,\ell}$: & \multicolumn{9}{|c|}{dimension $\Delta=4+\ell$} \\
\hline $\mathfrak{s o}(5)_R$ irrep & $\Delta$ & $\Delta+1$ & $\Delta+2$ & $\Delta+3$ & $\Delta+4$ & $\Delta+5$ & $\Delta+6$ & $\Delta+7$ & $\Delta+8$ \\
\hline \hline $[p+4,0]$ & --- & --- & --- & --- & --- & --- & --- & --- & --- \\
\hline $[p+2,2]$ & --- & --- & --- & --- & --- & --- & --- & --- & --- \\
\hline $[p,4]$ & --- & --- & --- & --- & --- & --- & --- & --- & --- \\
\hline $[p+2,0]$ & --- & --- & $\ell+2$ & --- & --- & --- & --- & --- & --- \\
\hline $[p,2]$ & --- & $\ell+1$ & --- & $\ell+3$, & --- & --- & --- & --- & --- \\
\hline $[p,0]$ & $\ell$ & --- & $\ell+2$ & --- & $\ell+4$, & --- & --- & --- & --- \\
\hline
\end{tabular}
\caption{All possible conformal primaries in $\BB[0,0]_{4+\ell,\ell}$ multiplets. We note that these multiplets correspond to higher-spin conserved currents and, neglecting external $S_1$ operators, these multiplets are only exchanged in $\langle\OO_{k}\OO_{k}\OO_{l}\OO_{l}\rangle$. Furthermore, these multiplets can consistently be decoupled from four-point correlators of interacting theories \cite{Maldacena:2011jn}.}
\label{B00}
\end{table}
\begin{table}[H]
\begin{tabular}{|l||c|c|c|c|c|c|c|c|c|}
\hline $\BB[p,0]_{2p+4+\ell,\ell}$: & \multicolumn{9}{|c|}{dimension $\Delta=2p+4+\ell$} \\
\hline $\mathfrak{s o}(5)_R$ irrep & $\Delta$ & $\Delta+1$ & $\Delta+2$ & $\Delta+3$ & $\Delta+4$ & $\Delta+5$ & $\Delta+6$ & $\Delta+7$ & $\Delta+8$ \\
\hline \hline $[p+4,0]$ & --- & --- & --- & --- & --- & --- & --- & --- & --- \\
\hline $[p+2,2]$ & --- & --- & --- & --- & --- & --- & --- & --- & --- \\
\hline $[p,4]$ & --- & --- & --- & --- & --- & --- & --- & --- & --- \\
\hline $[p+2,0]$ & --- & --- & $\ell+2$ & --- & --- & --- & --- & --- & --- \\
\hline $[p,2]$ & --- & $\ell+1$ & \textcolor{red}{$\ell+2$} & $\ell+1$, & --- & --- & --- & --- & --- \\
               &  &  &  & $\ell+3$ &  &  &  &  &  \\
\hline $[p,0]$ & $\ell$ & \textcolor{red}{$\ell+1$} & $\ell$, & \textcolor{red}{$\ell+1$}, & $\ell$, & --- & --- & --- & --- \\
               &  &  & $\ell+2$ & \textcolor{red}{$\ell+3$} & $\ell+2$, &  &  &  &  \\
               &  &  &  &  & $\ell+4$ &  &  &  &  \\
\hline
\end{tabular}
\caption{All possible conformal primaries in $\BB[p,0]_{2p+4+\ell,\ell}$ multiplets exchanged in $\EE=2$ correlators $\langle\OO_{k_1}\OO_{k_2}\OO_{k_3}\OO_{k_1+k_2+k_3-4}\rangle$.}
\label{Bp0}
\end{table}
\begin{table}[H]
\begin{tabular}{|l||c|c|c|c|c|c|c|c|c|}
\hline $\BB[p+2,0]_{2p+8+\ell,\ell}$: & \multicolumn{9}{|c|}{dimension $\Delta=2p+8+\ell$} \\
\hline $\mathfrak{s o}(5)_R$ irrep & $\Delta$ & $\Delta+1$ & $\Delta+2$ & $\Delta+3$ & $\Delta+4$ & $\Delta+5$ & $\Delta+6$ & $\Delta+7$ & $\Delta+8$ \\
\hline \hline $[p+4,0]$ & --- & --- & $\ell+2$ & --- & --- & --- & --- & --- & --- \\
\hline $[p+2,2]$ & --- & $\ell+1$ & \textcolor{red}{$\ell+2$} & $\ell+1$, & --- & --- & --- & --- & ---\\
& & & & $\ell+3$ &  &  &  &  &   \\
\hline $[p,4]$ & --- & --- & $\ell$, & \textcolor{red}{$\ell+1$} & $\ell+2$ & --- & --- & --- & ---  \\
&  &  & $\ell+2$ &  &  &  &  &  &  \\
\hline $[p+2,0]$ & $\ell$ & \textcolor{red}{$\ell+1$}
& $\ell$, & \textcolor{red}{$\ell+1$}, & $\ell$, & --- & --- & --- & --- \\
               &  &  & $\ell+2$ & \textcolor{red}{$\ell+3$} & $\ell+2$, & & &  &  \\
               &  &  & & & $\ell+4$ & & &  &  \\
\hline $[p,2]$ & --- & $\ell\pm1$ & \textcolor{red}{$\ell$}, & $\ell\pm1$, & \textcolor{red}{$\ell$}, & $\ell+1$, & --- & --- & --- \\
               &  &  & \textcolor{red}{$\ell+2$} & $\ell+3$ & \textcolor{red}{$\ell+2$} & $\ell+3$ &  &  &  \\
\hline $[p,0]$ & --- & --- & $\ell$ & \textcolor{red}{$\ell\pm1$} & $\ell$, & \textcolor{red}{$\ell+1$} & $\ell+2$ & --- & --- \\
               &  &  & $\ell\pm2$ &  & $\ell+2$ &  &  &  &  \\
\hline
\end{tabular}
\caption{All possible conformal primaries in $\BB[p+2,0]_{2p+8+\ell,\ell}$ multiplets exchanged in $\EE=2$ correlators $\langle\OO_{k_1}\OO_{k_2}\OO_{k_3}\OO_{k_1+k_2+k_3-4}\rangle$.}
\label{Bp20}
\end{table}
\begin{table}[H]
\begin{tabular}{|l||c|c|c|c|c|c|c|c|c|}
\hline $\BB[p,2]_{2p+8+\ell,\ell}$: & \multicolumn{9}{|c|}{dimension $\Delta=2p+8+\ell$} \\
\hline $\mathfrak{s o}(5)_R$ irrep & $\Delta$ & $\Delta+1$ & $\Delta+2$ & $\Delta+3$ & $\Delta+4$ & $\Delta+5$ & $\Delta+6$ & $\Delta+7$ & $\Delta+8$ \\
\hline \hline $[p+4,0]$ & --- & --- & --- & $\ell+1$ & --- & --- & --- & --- & --- \\
\hline $[p+2,2]$ & --- & --- & $\ell$, & \textcolor{red}{$\ell+1$} & $\ell$, & --- & --- & --- & ---\\
 & & & $\ell+2$ &  & $\ell+2$ &  &  &  & \\
\hline $[p,4]$ & --- & $\ell+1$ & \textcolor{red}{$\ell$}, & $\ell\pm1$, & \textcolor{red}{$\ell$}, & $\ell+1$ & --- & --- & ---  \\
&  &  & \textcolor{red}{$\ell+2$} & $\ell+3$ & \textcolor{red}{$\ell+2$} &  &  &  &  \\
\hline $[p+2,0]$ & --- & $\ell\pm1$ & \textcolor{red}{$\ell$}, & $\ell\pm1$, & \textcolor{red}{$\ell$} & $\ell\pm1$, & --- & --- & ---  \\
&  & & \textcolor{red}{$\ell+2$} & $\ell+3$ & \textcolor{red}{$\ell+2$} & $\ell+3$ &  &  &  \\
               &  &  &  &  &  &  & &  &  \\
\hline $[p,2]$ & $\ell$ & \textcolor{red}{$\ell\pm1$} & $\ell$, & \textcolor{red}{$\ell\pm1$}, & $\ell$, & \textcolor{red}{$\ell\pm1$}, & $\ell$, & --- & ---  \\
&  & & $\ell\pm2$ & \textcolor{red}{$\ell+3$} & $\ell\pm2$, & \textcolor{red}{$\ell+3$} & $\ell+2$ &  &  \\
               &  &  &  &  & $\ell+4$ &  & &  &  \\
\hline $[p,0]$ & --- & $\ell\pm1$ & \textcolor{red}{$\ell$}, & $\ell\pm1$, & \textcolor{red}{$\ell$}, & $\ell\pm1$, & \textcolor{red}{$\ell$}, & $\ell+1$ & ---  \\
&  & & \textcolor{red}{$\ell\pm2$} & $\ell\pm3$ & \textcolor{red}{$\ell\pm2$}, & $\ell+3$ & \textcolor{red}{$\ell+2$} &  &  \\
\hline
\end{tabular}
\caption{All possible conformal primaries in $\BB[p,2]_{2p+8+\ell,\ell}$ multiplets exchanged in $\EE=2$ correlators $\langle\OO_{k_1}\OO_{k_2}\OO_{k_3}\OO_{k_1+k_2+k_3-4}\rangle$.}
\label{Bp2}
\end{table}
\begin{table}[H]
\begin{tabular}{|l||c|c|c|c|c|c|c|c|c|}
\hline $\LL[p,0]_{\Delta, \ell}$: & \multicolumn{9}{|c|}{dimension $\Delta> 2p+6+\ell$} \\
\hline $\mathfrak{s o}(5)_R$ irrep & $\Delta$ & $\Delta+1$ & $\Delta+2$ & $\Delta+3$ & $\Delta+4$ & $\Delta+5$ & $\Delta+6$ & $\Delta+7$ & $\Delta+8$ \\
\hline \hline $[p+4,0]$ & --- & --- & --- & --- & $\ell$ & --- & --- & --- & --- \\
\hline $[p+2,2]$ & --- & --- & --- & $\ell\pm1$ & \textcolor{red}{$\ell$} & $\ell\pm1$ & --- & --- & \\
\hline $[p,4]$ & --- & --- & $\ell$ & \textcolor{red}{$\ell\pm1$} & $\ell$ & \textcolor{red}{$\ell\pm1$} & $\ell$ & --- & ---  \\
&  &  &  &  & $\ell\pm2$ &  &  &  &  \\
\hline $[p+2,0]$ & --- & --- & $\ell$ & \textcolor{red}{$\ell\pm1$} & $\ell$ & \textcolor{red}{$\ell\pm1$} & $\ell$ & --- & --- \\
               &  &  & $\ell\pm2$ &  & $\ell\pm2$ &  & $\ell\pm2$ &  &  \\
\hline $[p,2]$ & --- & $\ell\pm1$ & \textcolor{red}{$\ell$} & $\ell\pm1$ & \textcolor{red}{$\ell$} & $\ell\pm1$ & \textcolor{red}{$\ell$} & $\ell\pm1$ & --- \\
               &  &  & \textcolor{red}{$\ell\pm2$} & $\ell\pm3$ & \textcolor{red}{$\ell\pm2$} & $\ell\pm3$ & \textcolor{red}{$\ell\pm2$} &  &  \\
\hline $[p,0]$ & $\ell$ & \textcolor{red}{$\ell\pm1$} & $\ell$ & \textcolor{red}{$\ell\pm1$} & $\ell$ & \textcolor{red}{$\ell\pm1$} & $\ell$ & \textcolor{red}{$\ell\pm1$} & $\ell$ \\
               &  &  & $\ell\pm2$ & \textcolor{red}{$\ell\pm3$} & $\ell\pm2$ & \textcolor{red}{$\ell\pm3$} & $\ell\pm2$ &  &  \\
               &  &  &  &  & $\ell\pm4$ &  &  &  &  \\
\hline
\end{tabular}
\caption{All possible conformal primaries in $\LL[p,0]_{\Delta, \ell}$ multiplets exchanged in $\EE=2$ correlators $\langle\OO_{k_1}\OO_{k_2}\OO_{k_3}\OO_{k_1+k_2+k_3-4}\rangle$.}
\label{Lp0}
\end{table}

\chapter{$\mathcal{W}$-algebra structure constant relations from the VOA bootstrap}
\label{chapter:VOAbootstrapconstraints}
\section{$\mathcal{W}_{A_{N-1}}=\mathcal{W}_N$}
\label{section:VOAbootstrapconstraintsA}
Here, we list the explicit $\mathcal{W}_N$ structure constants that appear in the 6d four-point functions considered in this work. The complete set of data determined by Jacobi identities $(W_iW_jW_k)$ up to $i+j+k\leq12$ can be found in the ancilliary \texttt{Mathematica} file. The latter corrects a small number of typos in \cite{Prochazka:2014gqa}. From the $(W_3W_3W_4)$ Jacobi identities, we have
\begin{align}
C_{34}^3=&\;\frac{C_{33}^4 C_{44}^0}{C_{33}^0},
&\;C_{35}^4=&\;\frac{5 (c+7) (5 c+22)}{(c+2) (7 c+114)}\frac{ \left(C_{33}^4\right)^2 C_{44}^0}{C_{33}^0 C_{34}^5}-\frac{60}{c}\frac{C_{33}^0}{C_{34}^5},
\nonumber \\
C_{44}^4=&\;\frac{3 (c+3) }{c+2}\frac{C_{33}^4 C_{44}^0}{C_{33}^0}-\frac{288 (c+10) }{c (5 c+22) }\frac{C_{33}^0}{C_{33}^4},
&\;&\; 
\nonumber \\
C_{44}^6=&\; \frac{4}{5}\frac{C_{34}^5 C_{35}^6}{C_{33}^4 },
&\;C_{44}^{[33]^{(0)}}=&\; \frac{4}{5}\frac{ C_{34}^5 C_{35}^{[33]^{(0)}}}{ C_{33}^4}+\frac{30 (5 c+22) }{(c+2) (7 c+114)}\frac{C_{44}^0}{C_{33}^{0}}.
\nonumber \\
\label{eq:WArelations}
\end{align}
The normalization of $W_6$ is indirectly captured by the structure constant $C_{35}^6$. The shift symmetry of $W_6$ with respect to the spin-6 composite primary $[W_3W_3]^{(0)}$ is fixed by $C_{35}^{[33]^{(0)}}$. However, these choices drop out of the correlators we will consider. From the $(W_3W_4W_5)$ Jacobi identities, we have
\begin{align}
C_{55}^0= \frac{5 (c+7) (5 c+22) }{(c+2) (7 c+114) }\frac{\left(C_{33}^4\right)^2 \left(C_{44}^0\right)^2}{C_{33}^0 \left(C_{34}^5\right)^2}-\frac{60}{c}\frac{C_{33}^0 C_{44}^0}{ \left(C_{34}^5\right)^2},
\label{eq:C550}
\end{align}
where normalizing $W_5$ through $C_{55}^0$ fixes $\left(C_{34}^5\right)^2$.
For brevity, we will not list structure constants involving $T$ and composites thereof. These are determined by Virasoro symmetry and are automatically computed using the \texttt{MakeOPE} command in \texttt{OPEconf}.

We should point out that, in contrast to our case-by-case approach using \texttt{OPEdefs}, other methods conjecture more general expressions for $\WW_N$ structure constants $C_{ij}^k$. For example, \cite{Campoleoni:2011hg} provides a closed form expression for all structure constants in the classical $\WW_\infty[\mu]$ algebra in the primary basis. When $\mu=N$, \cite{Beem:2014kka} argue these should match those of $\WW_N$ to leading order in the double scaling limit $N\rightarrow\infty,c\rightarrow\infty,\frac{c}{4N^3}\rightarrow1$. Alternatively, the bounded nonlinearity of the quadratic basis allowed \cite{Prochazka:2014gqa} to conjecture a closed-form expression for all $\WW_N$ structure constants in this basis.

\section{$\mathcal{W}_{D_{N}}$}
\label{section:VOAbootstrapconstraintsD}
The complete set of $\mathcal{W}_{D_N}$ associativity relations determined from Jacobi identities $(W_iW_jW_k)$ up to $i+j+k\leq16$ can be found in Appendix A of \cite{Prochazka:2019yrm}, where no normalizations and orthogonality conditions were imposed. The only relation we need in our work is derived from the Jacobi identities for $(W_4W_4W_4)$ and $(W_4W_4W_6)$ and reads
\begin{align}
    C_{66}^0= \frac{4 (5 c+22) }{9 (c+24) }\frac{C_{44}^0 \left(C_{44}^4\right)^2}{\left(C_{44}^6\right)^2}-\frac{96 ((c-172) c+196) }{c (2 c-1) (7 c+68) }\frac{\left(C_{44}^0\right)^2}{\left(C_{44}^6\right)^2}.
\end{align}
In analogy to \eqref{eq:C550}, this relation fixes $\left(C^6_{44}\right)^2$ in terms of $\left(C^4_{44}\right)^2$ upon choosing normalizations for $W_4$ and $W_6$ through $C^0_{44}$ and $C^0_{66}$. For the reader's convenience, we include the full list of relations from $(W_iW_jW_k)$ up to $i+j+k\leq14$ in the ancillary \texttt{Mathematica} file.

\section{$\mathcal{W}_{E_{n}}$ with $n=\{6,7,8\}$}
\label{section:VOAbootstrapconstraintsE}
For the curious reader, we list some low-lying associativity constraints on the structure constants of $\mathcal{W}$-algebras associated with the 6d (2,0) theories of exceptional type $\mathfrak{g}=E_6,E_7,E_8$. According to \eqref{eq:6d2dc}, these theories and their $\mathcal{W}$-algebras have central charges 
\begin{align}
    c(E_6)=
    3750, \hspace{2cm}c(E_7)=
    9583,\hspace{2cm} c(E_8)=
    29768.
\end{align}
We begin with $E_6$, where the algebra $\mathcal{W}_{E_6}$ should be generated by currents 
\begin{align}
    \{T,W_5,W_6,W_8,W_9,W_{12}\}. \nonumber
\end{align}
After encoding these and the most general ansatz for their OPEs in \texttt{OPEconf}, the Jacobi identites for $(W_5W_5W_5)$ and $(W_5W_5W_6)$ yield
\begin{align}
C_{55}^6=&\; \frac{30404351116253971248}{106383311368274257291175}\frac{C_{55}^0}{C_{66}^6}, 
&\;C_{55}^8=&\; \frac{10293716465979085952 }{44556149344718466714675 }\frac{C_{55}^0 C_{66}^8}{
\left(C_{66}^6\right)^2},\nonumber\\
C_{56}^5=&\; \frac{11914010550 }{1985085221}C_{66}^6,
&\;C_{58}^5=&\;\frac{37690828101055559033536725 }{1166128012510074836999206 }\frac{\left(C_{66}^6\right)^2}{C_{66}^8},&\;\nonumber\\
C_{59}^6=&\; \frac{1431429014008559307}{165914847495201472 } \frac{C_{59}^8 C_{66}^6}{ C_{66}^8},\nonumber
&\;C_{56}^9=&\;\frac{2235484260987977728 }{2032698883175699376625 } \frac{C_{55}^0 C_{66}^8}{ C_{59}^8 C_{66}^6},\nonumber \\ 
C_{68}^8=&\;-\frac{10511936419336 }{11642524821165}C_{66}^6,
&\;C_{68}^6=&\; \frac{45247875130269756381327932069}{1585934097013701778318920160 }\frac{\left(C_{66}^6\right)^2}{C_{66}^8}. 
\end{align}
Next we consider $E_7$, where the algebra $\mathcal{W}_{E_7}$ has generating currents 
\begin{align}\{T,W_6,W_8,W_{10},W_{12},W_{14},W_{18}\}, \nonumber \\
\nonumber
\end{align}
and the Jacobi identities from $(W_6,W_6,W_6)$ yield
\begin{align}
C_{66}^0=&\;\frac{2745805149620258838999485395069 }{1076044622523216113178984000}\left(C_{66}^6\right)^2\nonumber \\&\hspace{2cm}+\frac{46576717347116449213903}{115954583233039833405}C_{66}^8 C_{68}^6-\frac{148807403664908783431}{169839797234930640} C_{66}^{10} C_{6,10}^6,\nonumber \\
C_{6,10}^8=&\; \frac{93595}{65542 }\frac{C_{68}^8 C_{66}^8}{C_{66}^{10}}+\frac{209315479477}{128296806525}\frac{C_{66}^6 C_{66}^8}{C_{66}^{10}},
\hspace{2cm}C_{6,10}^{10}= \frac{76680}{32771}\frac{C_{66}^8 C_{68}^{10}}{C_{66}^{10}}-\frac{63943397}{160621980}C_{66}^6. 
\end{align}
Finally, we consider $E_8$, where $\mathcal{W}_{E_8}$ is generated by
\begin{align}
    \{T,W_8,W_{12},W_{14},W_{18},W_{20},W_{24},W_{30}\}. \nonumber
\end{align}
The $(W_8,W_8,W_8)$ Jacobi identities result in the constraints
\begin{align}
    C_{88}^0=&\; \frac{6925404577403590259188816316880997984169199616 }{88045345956435607219790306820008146219375}\left(C_{88}^8\right)^2\nonumber\\&\hspace{6cm}-\frac{1262945634053482878813101747538432 }{22228721313722652718481896625}C_{88}^{12} C_{8,12}^8,\nonumber\\
    C_{8,14}^8=&\;\frac{7746803635871960523136925916831176283}{286342000415603964136102039657877878 }\frac{C_{88}^{12} C_{8,12}^{8}}{C_{88}^{14}}\nonumber\\&\hspace{1.5cm}-\frac{6083452292682129493352095131537521402807334281560497720000 }{187613109448471242498376677968303642792143371445967210167 }\frac{\left(C_{88}^8\right)^2}{C_{88}^{14}},\nonumber\\
    C_{8,14}^{12}=&\; \frac{29467}{46649 }\frac{C_{8,12}^{12} C_{88}^{12}}{C_{88}^{14}}+\frac{22575331947537763420222641169 }{22923542293722842594405548875 }\frac{C_{88}^8 C_{88}^{12}}{C_{88}^{14}},\nonumber\\
    C_{8,14}^{14}=&\; \frac{285831 }{186596 }\frac{C_{88}^{12} C_{8,12}^{14}}{C_{88}^{14}}-\frac{175997875616173190655435383}{503814116345556980096825250}C_{88}^8.
\end{align}
We are not aware of results that determine these coefficients in analogy to the minimal representation strategies used to fix $C_{33}^4$ in $\mathcal{W}_{N}$ and $C_{44}^4$ in $\mathcal{W}_{D_N}$. Nonetheless, these results demonstrate non-trivial relations between three-point coefficients of 1/2-BPS chiral ring generator operators in the exceptional 6d (2,0) theories that are accessible neither via holography nor by any convenient string or M-theory construction. 

\chapter{A basis of quasi-primaries for 6d (2,0) $\WW$-algebras}
\label{chapter:orthonormalbasis}
In Chapter \ref{chapter:Walgebra}, we saw that the 6d/2d operator map is \textit{a priori} ambiguous and that numerous operators in the chiral algebra can naively be associated to a given 6d supermultiplet and vice versa. In this section, we will organize the multitude of quasi-primaries of fixed weight $h=k>3$ in an orthonormal basis. For brevity, we will focus on $\mathfrak{g}=A_{N-1}$ and emphasize that the $\mathfrak{g}=D_{N}$ results are analogous. As in the main text, it will be convenient to choose the strong generators $W_{k}$ to be Virasoro primaries, which automatically makes them orthogonal to any composite operator involving the Virasoro stress tensor $T$. After this choice, there are two kinds of residual freedom in presenting the algebra $\WW_\mathfrak{g}$ with arbitrary central charge $c_\mathfrak{g}$:
\begin{itemize}
    \item \underline{rescaling symmetry:} We are free to rescale our generating currents and the composite quasi-primaries thereof. This freedom can be fixed by specifying the norms of generators, which in our basis will be set to unity. While the most direct way to implement this for a current $W_k$ is to study the $z^{-2k}$ singularity in the OPE $W_k\times W_k$, it will be computationally cumbersome to take this approach in general and we will find that the norms of $W_k$ are captured indirectly by the structure constant $C_{3,k-1}^{k}$ appearing in $W_3\times W_{k-1}$ that is unfixed by the Jacobi identities.
    \item \underline{shift symmetry:} Distinct quasi-primaries with equal $h$ can have non-vanishing two-point functions, depending on the linear combination of operators in their definition. Our choice of orthonormal basis will fix this shift freedom by specifying particular structure constants that remain unconstrained by the OPE Jacobi identities. In practice, fixing the shift symmetry of $W_k$ will involve specifying a number of structure constants $C_{3,k-1}^{\hat{O}_{h,x}}$ that are also unfixed by the Jacobi identities.
\end{itemize}

In associating chiral algebra quasi-primaries to 6d operators, an important organizing principle we will use is to assign $\mathfrak{su}(2)\subset\mathfrak{so}(5)_R$ weights to generators of the chiral algebra, such that the highest weight representation of the 6d operator can be read off from the leading term (i.e. the term with the least derivatives) in the quasi-primary. For example, under this organization, we would associate the $h=6$ quasi-primary\footnote{We will use $\OO_1\OO_2\dots\OO_n$ to abbreviate the nested normal-ordered product $(\OO_1(\OO_2(\OO_3(\dots\OO_n)\dots)$ and we will use $\OO'$ to denote the holomorphic derivative of $\OO$.} 
\begin{align}
    \hat{\OO}_{6,TTT}= \frac{1}{\sqrt{\frac{3c (2 c-1) (5 c+22) (7 c+68)}{4(70 c+29)}}}\left(:TTT:-\frac{3 (42 c+67) :T''T:}{2 (70 c+29)}+\frac{93 :T'T':}{70 c+29}-\frac{(10 c+13) T^{(4)}}{4 (70 c+29)}\right),
\end{align}
with the superprimary of the $\DD[6,0]$ multiplet, whereas we would associate the $h=6$ quasi-primary 
\begin{align}
    \hat{\OO}_{6,T''T}=&\; \frac{2}{3} \sqrt{\frac{7}{c(70 c+29)}}\left(T''T-\frac{5}{4}T'T'+\frac{5}{168}T^{(4)}\right),
\end{align}
with the $(\Delta,\ell)=(\ell+10,\ell+2)$ superdescendant of the $\BB[2,0]_0$, which transforms in the $[4,0]$. This interpretation is corroborated by the appearance of these 2d operators in various correlators.

In the following subsections, we will implement these strategies to explicitly construct orthonormal bases for quasi-primaries of weight $4\leq h\leq7$. We will highlight organizational choices informed by 6d representation theory and also comment on the practical obstacles of explicitly computing such bases for $h\geq8$.

\section{$h<4$}
Lacking a $W_1$ operator, at $h=2$ we uniquely have the Virasoro stress tensor, which by construction is the chiral algebra twist of the 6d 1/2-BPS superconformal primary $S_2$ of the 6d stress tensor multiplet $\DD[2,0]$. If we unit normalize $S_2$ in 6d, we have that 
\begin{align}
    S_2\Big|_\rho=\sqrt{\frac{2}{c_\mathfrak{g}}}T,
\end{align}
in terms of the 6d anomaly polynomial which we will henceforth abbreviate $c_\mathfrak{g}\equiv c$ and the canonically normalized stress tensor $T$ which, in the language of Equation \eqref{eq:voaOPE}, has $\{TT\}_4=\frac{c}{2}$. For $h=3$, we similarly only have the $W_3$ current, which we choose to be a Virasoro primary and we unit-normalize by setting $\{W_3W_3\}_{6}=1$. By definition, $T$ and $W_3$ uplift unambiguously to $\sqrt{\frac{c}{2}}S_2$ and $S_3$ in 6d, respectively

\section{$h=4$}
In this case, our orthonormal basis is comprised of $\{W_4,\hat{\OO}_{4,TT}\}$, where we have the unit-normalized Virasoro primary $W_4$ and the unit-normalized composite quasi-primary
\begin{align}
    \hat{\OO}_{4,TT}= \sqrt{\frac{10}{c(5c+22)}}\left(TT-\frac{3}{10}T''\right).
\end{align}
The orthogonality of $\hat{\OO}_{4,TT}$ to $W_4$ is automatic, as a result of the Virasoro primary property of $W_4$. It will continue to be the case that Virasoro primaries are orthogonal to composite quasi-primaries involving $T$. 

\section{$h=5$}
Similarly, our orthonormal basis is comprised of $\{W_5,\hat{\OO}_{5,TW_3}\}$, where the unit-normalized composite quasi-primary takes the form
\begin{align}
    \hat{\OO}_{5,TW_3}= \sqrt{\frac{14}{7c+114}}\left(TW_3-\frac{3}{14}W_3''\right).
\end{align}
Again, orthogonality between $\hat{\OO}_{5,TW_3}$ and $W_5$ is a consequence of the Virasoro primary basis of strong generators.

\section{$h=6$}
Starting at $h=6$, there are multiple composite quasi-primaries which we list as
\begin{align}
    \{W_6,\hat{\OO}_{6,TW_4},\hat{\OO}_{6,W_3W_3},\hat{\OO}_{6,TTT},\hat{\OO}_{6,T''T},\hat{\OO}_{6,T'W_3}\}.
\label{eq:h6ops}
\end{align}
Aside from the Virasoro primary $W_6$, we have the composite quasi-primaries
\begin{align}
    \hat{\OO}_{6,TW_4}=&\; \sqrt{\frac{2}{c+24}}\left(TW_4-\frac{1}{6}W_4''\right),\\
    \hat{\OO}_{6,W_3W_3}=&\;\NN_{6,W_3W_3}\Bigg(W_3W_3-\frac{16 (191 c+22) }{c (2 c-1) (5 c+22) (7 c+68)}TTT-\frac{22 C_{33}^4 }{3 (c+24)}TW_4\nonumber \\
    -&\;\frac{6 \left(67 c^2+178 c-752\right)}{c (2 c-1) (5 c+22) (7 c+68)}T''T-\frac{3 \left(225 c^2+1978 c+776\right) }{2 c (2 c-1) (5 c+22) (7 c+68)}T'T'\nonumber \\
    -&\;\frac{(5 c+76) C_{33}^4 }{36 (c+24)}W_4''+\frac{\left(-5 c^3-20 c^2+476 c+32\right) }{2 c (2 c-1) (5 c+22) (7 c+68)}T^{(4)}\Bigg),\\
    \hat{\OO}_{6,TTT}=&\;\NN_{6,TTT}\Bigg(
    TTT-\frac{3(42 c+67)}{2(70 c+29)}T''T+\frac{93}{70 c+29}T'T'-\frac{10 c+13}{4(70 c+29)}T^{(4)}\Bigg),
\end{align}
with
\begin{align}
    \NN_{6,W_3W_3}=&\;3\left(\sqrt{\frac{2 (c-97) \left(C_{33}^4\right)^2}{c+24}+\frac{36 (c+2) (c+23) (5 c-4) (7 c+114)}{c (2 c-1) (5 c+22) (7 c+68)}}\right)^{-1},\\
    \NN_{6,TTT}=&\;2\sqrt{\frac{(70 c+29)}{3c(2 c-1) (5 c+22) (7 c+68)}}.
\end{align}
While we initially only demanded that $W_6$ is a Virasoro primary, the orthonormality condition will force $\hat{\OO}_{6,W_3W_3}$ to also be a Virasoro primary. The Jacobi identities leave the structure constant $C_{35}^{\hat{\OO}_{6,W_3W_3}}$ unfixed, which we will use to make $\hat{\OO}_{6,W_3W_3}$ and $W_6$ orthogonal by setting
\begin{align}
    &C_{35}^{\hat{\OO}_{6,W_3W_3}}=\nonumber\\
    &\frac{3c (2 c-1) (5 c+22) (7 c-8) (7 c+68) C_{33}^4 \sqrt{\frac{5 (c+7) (5 c+22) \left(C_{33}^4\right)^2}{(c+2) (7 c+114)}-\frac{60}{c}}}{4 (c-97) c (2 c-1) (5 c+22) (7 c+68) \left(C_{33}^4\right)^2+72 (c+2) (c+23) (c+24) (5 c-4) (7 c+114)}.
\label{eq:W6orth}
\end{align}
A consequence of this choice is $C_{363}=0$,
which is consistent with the vanishing of the extremal coupling between single-particle operators $\phi_3$ and $\phi_6$ in $AdS_7\times S^4/\mathbb{Z}_\mathfrak{o}$ dual. 

For completeness, we also show the unit-normalized form of the $\hat{\OO}_{6,T'W_3}$ and $\hat{\OO}_{6,T''T}$ operators which turn out to not give rise to 1/2-BPS operators in 6d:
\begin{align}
    \hat{\OO}_{6,T'W_3}=&\;\sqrt{\frac{3}{10(c+2)}}\left(T'W_3-\frac{2}{3}TW_3'+\frac{1}{12}W_3{}^{(3)}\right),\\
    \hat{\OO}_{6,T''T}=&\; \frac{2}{3} \sqrt{\frac{7}{c(70 c+29)}}\left(T''T-\frac{5}{4}T'T'+\frac{5}{168}T^{(4)}\right).
\end{align}
Correlators $\langle S_2S_3S_2S_3\rangle$ and $\langle S_2S_2S_pS_p\rangle$ imply that $\hat{\OO}_{6,T'W_3}$ and $\hat{\OO}_{6,T''T}$ give rise to superdescendants in $\DD[3,2]$ and $\BB[2,0]_0$ multiplets, respectively. With these, we conclude that the space of $h=6$ quasi-primaries giving rise to 6d 1/2-BPS operators $\DD[6,0]$ is spanned by $\{W_6,\hat{\OO}_{6,TW_4},\hat{\OO}_{6,W_3W_3},\hat{\OO}_{6,TTT}\}$. This allows us to decompose 6d CFT data into contributions from different 2d operators, e.g. by re-writing \eqref{eq:data3333} as
\begin{align}
    \lambda_{33\mathcal{D}[6,0]}^2&\;=\frac{1}{10}+\frac{971}{308 c}+\frac{1}{90} \left(C_{33}^4\right)^2-\frac{128}{55 (5 c+22)}-\frac{3}{10} \lambda_{3,3,\mathcal{B}[2,0]_0}^2\nonumber \\
    &\;=\frac{1}{20}\Bigg(\underbrace{\frac{2 (c-97) \left(C_{33}^4\right)^2}{9 (c+24)}+\frac{4 (c+2) (c+23) (5 c-4) (7 c+114)}{c (2 c-1) (5 c+22) (7 c+68)}}_{\hat{\OO}_{6,W_3W_3}}\nonumber\\&\hspace{1.5cm}+\underbrace{\frac{242 \left(C_{33}^4\right)^2}{9 (c+24)}}_{\hat{\OO}_{6,TW_4}}+\underbrace{\frac{192 (191 c+22)^2}{c (2 c-1) (5 c+22) (7 c+68) (70 c+29)}}_{\hat{\OO}_{6,TTT}}\Bigg),\\
    \lambda_{33\mathcal{B}[2,0]_0}^2&\;=\underbrace{\frac{1849}{42 c (70c+29)}}_{\hat{\OO}_{6,T''T}}.
\end{align}

\section{$h=7$}
Our basis of $h=7$ quasi-primaries involves the operators
\begin{align}
    \{W_7,\hat{\OO}_{7,TW_5},\hat{\OO}_{7,W_3W_4},\hat{\OO}_{7,TTW_3},\hat{\OO}_{7,T'W_4},\hat{\OO}_{7,T''W_3}\}.
\end{align} 
In analogy to the $h=6$ case, the only solution to this diagonalization problem that is consistent with our system of 6d correlators is the one in which the composite operator $\hat{\OO}_{7,W_3W_4}$ is also a Virasoro primary. Beside the Virasoro primary $W_7$, we have
\begin{align}
    \hat{\OO}_{7,TW_5}=&\; \sqrt{\frac{22}{350+11c}}\left(TW_5-\frac{3}{22}W_5''\right),
\end{align}
\newpage
\begin{align}
    \hat{\OO}_{7,W_3W_4}=&\;\NN_{7,W_3W_4}\Bigg(W_3W_4-\frac{4 (257 c+83) C_{33}^4 }{(c+23) (5 c-4) (7 c+114)}TTW_3\nonumber\\
    &\;\hspace{2cm}-\frac{94}{11 c+350}\sqrt{\frac{5 (c+7) (5 c+22) \left(C_{33}^4\right)^2}{(c+2) (7 c+114)}-\frac{60}{c}}\left(TW_5+\frac{c+19}{94}W_5''\right)\nonumber\\
    &\;\hspace{2cm}+\frac{(c (c (329-355 c)+52214)+12072) C_{33}^4}{18 (c+2) (c+23) (5 c-4) (7 c+114)}TW_3''\nonumber\\
    &\;\hspace{2cm}-\frac{(c (c (437 c+9089)+22454)-76152) C_{33}^4}{12 (c+2) (c+23) (5 c-4) (7 c+114)}T''W_3\nonumber\\
    &\;\hspace{2cm}-\frac{(5 c+22) (c (313 c+5783)+2964) C_{33}^4}{36 (c+2) (c+23) (5 c-4) (7 c+114)}T'W_3'\nonumber\\
    &\;\hspace{2cm}+\frac{(c (c (5 c (186-5 c)+17157)-115358)-26904)  C_{33}^4}{432 (c+2) (c+23) (5 c-4) (7 c+114)}W_3^{(4)}\Bigg),\\
    \hat{\OO}_{7,TTW_3}=&\;\NN_{7,TTW_3}\Bigg(TTW_3-\frac{3 (7 c+67)}{2(35 c+53)}T''W_3+\frac{282}{2(35 c+53)}T'W_3'\nonumber\\
    &\;\hspace{4cm}-\frac{3 (5 c+21)}{35 c+53}TW_3''+\frac{(5 c+21)}{4 (35 c+53)}W_3{}^{(4)}\Bigg),
\end{align}
with
\begin{align}
    \NN_{7,W_3W_4}=&\;3 \sqrt{2}\Bigg(\frac{(5 c+22) (c (c (457 c-2188)-156865)+78820) \left(C_{33}^4\right)^2}{(c+2) (c+23) (5 c-4)(11 c+350)}\nonumber\\
    &\;\hspace{5cm}+\frac{18}{11 c+350} \left(11 c+\frac{32880}{c}+626\right)\Bigg)^{-\frac{1}{2}},\\
    \NN_{7,TTW_3}=&\;\sqrt{\frac{2(35 c+53)}{(c+23) (5 c-4) (7 c+114)}},
\end{align}
where $\hat{\OO}_{7,W_3W_4}$ turns out to be a Virasoro primary. The normalization of $W_7$ is indirectly captured by the unfixed constant $C_{36}^7$ and to correctly specify a unit normalization, we need to compute $W_7\times W_7$. The constant $C_{36}^7$ thankfully drops out of the definitions of $h=7$ operators but will appear in other structure constants. The operators $W_7$ and $\hat{\OO}_{7,W_3W_4}$ can be made orthogonal by specifying the unfixed structure constant $C_{36}^{[34]^{(0)}}$.

The unit-normalized operators $\hat{\OO}_{7,T'W_4}$ and $\hat{\OO}_{7,T''W_3}$ operators which are unrelated to 1/2-BPS operators take the form
\begin{align}
    \hat{\OO}_{7,T'W_4}=&\;\frac{\sqrt{5}}{\sqrt{15 c+66}}\left(T'W_4-\frac{1}{2} TW_4'+\frac{1}{20}W_4{}^{(3)}\right),\\
    \hat{\OO}_{7,T''W_3}=&\;\frac{7}{2 \sqrt{22} \sqrt{35 c+53}}\left(T''W_3-\frac{5}{3} T'W_3'+\frac{10}{21} TW_3''-\frac{5}{126}W_3^{(4)}\right).
\end{align}
The correlators $\langle S_2S_3S_2S_3\rangle$ and $\langle S_2S_4S_2S_4\rangle$ imply that $\hat{\OO}_{7,T'W_4}$ and $\hat{\OO}_{7,T''W_3}$ give rise to superdescendants in $\DD[4,2]$ and $\BB[3,0]_0$ multiplets, respectively.

\section{$h=8$}
For sufficiently large $N$, our orthonormal basis of $h=8$ operators will take the schematic form 
\begin{align}
    \{&W_8,\hat{\OO}_{8,W_4W_4},\hat{\OO}_{8,W_3W_5},\hat{\OO}_{8,TW_6},\hat{\OO}_{8,TW_3W_3},\hat{\OO}_{8,TTW_4},\hat{\OO}_{8,TTTT},\nonumber\\
    &\;\hat{\OO}_{8,T'W_5},\hat{\OO}_{8,W_3'W_4},\hat{\OO}_{8,T'TW_3},\hat{\OO}_{8,T''W_4},\hat{\OO}_{8,W_3''W_3},\hat{\OO}_{8,T''TT},\hat{\OO}_{8,T'''W_3},\hat{\OO}_{8,T^{(4)}T}\},
\end{align}
where the subscripts indicate the leading term in the explicit quasi-primary. To explicitly realize orthonormal bases of such operators, we need to perform the VOA bootstrap on OPEs of currents $W_{k_1}\times W_{k_2}$ for all $k_1+k_2\leq16$, which becomes a considerable computational task even using \texttt{OPEdefs}\footnote{In particular, to correctly normalize $\hat{\OO}_{8,W_4W_4},\hat{\OO}_{8,W_3W_5}$ we need explicit OPEs $W_{k_1}\times W_{k_2}$ for all $k_1+k_2=12$, while to correctly specify $C_{37}^8$ so that $W_8$ is unit-normalized, we need to compute $W_8\times W_8$, which necessarily involves all lower-weight OPEs.}. While we have generated the OPEs for $k_1+k_2\leq12$, we have only imposed OPE associativity on the OPES with $k_1+k_2\leq10$. 

While one \textit{a priori} has freedom in organizing an orthonormal basis of this many $h=8$ quasi-primaries, 6d superconformal representation theory forces the form of certain operators. For instance, if one continues to assume that the composite operators without derivatives, i.e. $W_8,\hat{\OO}_{8,W_4W_4},\hat{\OO}_{8,W_3W_5},\hat{\OO}_{8,TW_6},\hat{\OO}_{8,TW_3W_3},\hat{\OO}_{8,TTW_4},\hat{\OO}_{8,TTTT}$ give rise to $\DD[8,0]$ superprimaries in 6d, then these operators must be tuned to be orthogonal to the $\{W_3W_3\}_{-2}$ term in the $W_3\times W_3$ OPE, which from a 6d perspective is necessarily comprised only of $\BB[2,0]_2$ and $\BB[4,0]_{0}$ operators. This consideration rules out the quasi-primary involving $T^4$ proposed in \cite{Heckman:2024erd} for theories beyond $\mathfrak{g}=A_1$.

\end{appendices}

\begin{singlespace}


\printbibliography
%


\end{singlespace}

\listoftables

\end{document}